\documentclass[11pt]{article}
\usepackage[a4paper,hmargin=25mm,vmargin=27mm]{geometry}
\usepackage{amsmath,amssymb,amsthm,mathtools}
\usepackage{booktabs,array}
\usepackage[T1]{fontenc}
\usepackage{lmodern}
\usepackage[colorlinks=true,linkcolor=blue,citecolor=blue,urlcolor=blue]{hyperref}
\hypersetup{pdftitle={R\'enyi quantum conditional mutual information}}
\usepackage{microtype}
\usepackage{xcolor}

\usepackage{tikz}
\usepackage{placeins}
\usetikzlibrary{arrows.meta}
\usepackage[notrig]{physics}
\let\Re\real

\usepackage{mathrsfs,enumitem,tcolorbox}
\tcbuselibrary{breakable,skins}

\newtheorem{theorem}{Theorem}[section]
\newtheorem{lemma}[theorem]{Lemma}
\newtheorem{proposition}[theorem]{Proposition}
\newtheorem{corollary}[theorem]{Corollary}
\theoremstyle{remark}
\newtheorem{remark}[theorem]{Remark}
\DeclareMathOperator{\supp}{supp}
\DeclareMathOperator{\id}{id}
\newcommand{\I}{\mathcal I}
\newcommand{\wt}{\widetilde}
\newcommand{\Frec}{F_{\mathrm{rec}}}

\renewcommand{\dyad}[1]{\lvert #1\rangle\langle #1\rvert}
\renewcommand{\norm}[1]{\left\lVert #1\right\rVert}
\newcommand{\hnorm}[2][B\to A]{\norm{#2}_{#1}}
\newcommand{\hdnorm}[2][B\to A]{\norm{#2}_{#1}^{*}}
\newcommand{\inorm}[3][B\to A]{\norm{#3}_{(#1)^{#2}}}
\newcommand{\idnorm}[3][B\to A]{\norm{#3}_{(#1)^{#2}}^{*}}
\newcommand{\bits}{\log_2}

\makeatletter
\NewCommandCopy{\rqcmi@texttie}{\t}
\renewcommand{\t}{\ifmmode{\scriptscriptstyle\mathsf{T}}\else\expandafter\rqcmi@texttie\fi}
\makeatother

\renewcommand{\real}{\mathbb{R}}

\newcommand{\cA}{\mathcal{A}}
\newcommand{\cB}{\mathcal{B}}
\newcommand{\cC}{\mathcal{C}}
\newcommand{\cD}{\mathcal{D}}

\newcommand{\cK}{\mathcal{K}}

\newcommand{\cP}{\mathcal{P}}

\newcommand{\cR}{\mathcal{R}}

\newcommand{\Lin}{\mathrm{L}}

\newenvironment{mylist}[1]{\begin{list}{}{
	\setlength{\leftmargin}{#1}
	\setlength{\rightmargin}{0mm}
	\setlength{\labelsep}{2mm}
	\setlength{\labelwidth}{8mm}
	\setlength{\itemsep}{0mm}}}
	{\end{list}}

\newcounter{problemcounter}

\theoremstyle{definition}

\newtheorem{definition}{Definition}[section]

\theoremstyle{remark}

\newcounter{protocol}
\providecommand{\protocolname}{Protocol}

\tcbset{research protocol/.style={
  enhanced,breakable,sharp corners,
  colback=white,colframe=black,colbacktitle=white,coltitle=black,
  fonttitle=\normalfont, fontupper=\normalfont,
  boxrule=0pt,toprule=.5pt,bottomrule=.5pt,titlerule=.4pt,
  boxsep=0pt,left=0pt,right=0pt,top=5pt,bottom=5pt,
  toptitle=3pt,bottomtitle=3pt,
  before skip=10pt,after skip=10pt,
  title after break={\protocolname~\theprotocol\ (continued)}
}}

\newtcolorbox[use counter=protocol]{protocol}[2][]{
  research protocol,
  title={\textbf{\protocolname~\theprotocol}\quad #2},#1}
\newtcolorbox{protocol*}[2][]{
  research protocol,
  title={\textbf{\protocolname}\quad #2},
  title after break={\protocolname\ (continued)},#1}

\newlist{protocolsteps}{enumerate}{3}
\setlist[protocolsteps]{leftmargin=*,labelsep=.6em,itemsep=3pt,topsep=5pt,parsep=0pt}
\setlist[protocolsteps,1]{label=\arabic*.,ref=\theprotocol.\arabic*}
\setlist[protocolsteps,2]{label=(\alph*),ref=\theprotocolstepsi(\alph*)}
\setlist[protocolsteps,3]{label=(\roman*),ref=\theprotocolstepsii(\roman*)}

\newtcolorbox{llmconcern}[2][]{
  enhanced,breakable,sharp corners,
  colback=orange!4!white,colframe=orange!55!black,
  colbacktitle=orange!4!white,coltitle=orange!45!black,
  coltext=black,fonttitle=\normalfont\bfseries,fontupper=\normalfont,
  boxrule=0pt,leftrule=2pt,titlerule=0pt,
  boxsep=0pt,left=8pt,right=8pt,top=5pt,bottom=7pt,
  toptitle=6pt,bottomtitle=3pt,
  before skip=10pt,after skip=10pt,
  title={LLM concern --- for the researcher: #2},
  title after break={LLM concern --- for the researcher (continued)},#1}

\providecolor{igpurple}{rgb}{0.45,0.12,0.55}

\title{R\'enyi quantum conditional mutual information}
\author{Ian George, Mario Berta, Marco Tomamichel}
\date{\today}

\begin{document}
\maketitle
\begin{abstract}
Quantum conditional mutual information (QCMI) is a central object in information theory characterizing conditional independence and quantum Markov chains. It has been a long-standing problem to define R\'{e}nyi generalizations of QCMI that satisfy all operationally relevant mathematical properties. Here we introduce such a family of R\'{e}nyi QCMIs for orders in $[1/2,1]$, interpolating between QCMI at order $1$ and the negative logarithm of the fidelity of recovery at order $1/2$.  They generalize many properties of the standard QCMI: additivity over tensor products, data processing under local channels at the terminals, duality for pure states, and various entropic chain rules.
These quantities were found because they determine the strong-converse exponent for quantum state redistribution with non-signalling assistance and free backward classical communication, a task that itself satisfies the desired data-processing inequalities. 
For state merging and splitting, the same formula holds with shared entanglement and forward communication alone. 
Our proofs combine a characterisation of exact channel simulation in terms of the completely positive order with complex and real interpolation.
\end{abstract}

\paragraph*{Use of artificial intelligence.}
OpenAI ChatGPT~6.2 Astra assisted with exploring and checking proof
strategies, and with preparing the manuscript. The current exposition of the material and proofs is due to the authors, who take responsibility for any remaining errors.

\tableofcontents

\section{Introduction}\label{sec:summary}

\subsection{Motivation}\label{sec:motivation}

Understanding the structure of correlations in multipartite quantum systems requires us to ask how the correlations between two systems depend on the information available in a third. For instance, two independent, uniformly random bits $A$ and $C$ become perfectly correlated or anticorrelated once their parity $B$ is known.
For a tripartite quantum state $\rho_{ABC}$, the \emph{quantum conditional mutual information} (QCMI) measures how much additional information $C$ provides about $A$ given access to $B$. By the chain rule,
\begin{align}
 I(A:C|B)_\rho &{}= I(A:BC)_\rho-I(A:B)_\rho
 = H(A|B)_\rho-H(A|BC)_\rho \ .
 \label{eq:overview-qcmi}
\end{align}
Strong subadditivity of the von Neumann entropy guarantees that this quantity is nonnegative~\cite{LRSSA}. It vanishes precisely when $\rho_{ABC}$ forms a quantum Markov chain $A$--$B$--$C$~\cite{HJPWMarkov}. The QCMI enters the definition of squashed entanglement~\cite{CW04} and has been used to study Gibbs states of quantum spin chains~\cite{KB19} and topological entanglement entropy~\cite{LW06,Kim12}.

In quantum information theory, the QCMI has a direct operational interpretation in \emph{quantum state redistribution}~\cite{DY,YD}. Consider a pure state $|\psi\rangle_{RABC}$ with marginal $\rho_{RBC}$. Initially, Alice holds $A$ and $C$, Bob holds $B$, and neither has access to the reference $R$. Alice's task is to transfer $C$ to Bob while retaining $A$ and preserving the joint state $|\psi\rangle_{RABC}$. By \eqref{eq:overview-qcmi}, receiving $C$ increases Bob's mutual information with $R$ by $I(R:C|B)_\rho$. With unlimited shared entanglement, this gain is exactly the minimum asymptotic number of classical bits per copy that Alice must send to Bob.
At any fixed rate above this threshold, the optimal error decays exponentially in the number of copies. At any fixed rate below it, the optimal fidelity decays exponentially~\cite{BCT}. The corresponding rates of decay are the \emph{error exponent} and the \emph{strong-converse exponent}, respectively.
In many information-theoretic tasks, the first-order rate is expressed in terms of an entropy, a relative entropy or a mutual information. R\'enyi generalizations of that same quantity often govern both exponents. For instance, in quantum state merging~\cite{LYdec} and quantum channel simulation~\cite{LYsim}, optimizing over the R\'enyi order yields the exact error exponent for communication rates above the first-order threshold and up to a critical rate. Similar optimizations yield exact strong-converse exponents for a range of quantum information tasks~\cite{MOHT,MOCQ,LYEA,LYSC,BCRT}.

For state redistribution, Leditzky, Wilde and Datta~\cite{LWD} derived two lower bounds on the strong-converse exponent that mirror the two expressions for the QCMI in \eqref{eq:overview-qcmi}. One involves a difference of R\'enyi mutual informations and the other a difference of conditional R\'enyi entropies. Both differences converge to $I(R:C|B)_\rho$ as the orders tend to one. Generalizing the terms separately thus recovers the correct communication threshold, but the resulting bounds on the exponent need not be tight.
This motivates the search for R\'enyi generalizations of the QCMI itself. Finding a family that preserves the basic properties of the QCMI as a measure of conditional correlations has proved difficult~\cite{BSWCMI,RAWCMI}. Can such a family characterize both the error exponent above the communication threshold and the strong-converse exponent below it?

Even in the classical case, equivalent expressions for the conditional mutual information lead to different R\'enyi generalizations. For a joint distribution $P_{ABC}$, the chain rule for relative entropy gives
\begin{align}
 I(A:C|B)_P
 &{}=\min_{Q_{ABC}:A-B-C}D(P_{ABC}\Vert Q_{ABC})
 =\min_{Q_{C|B}}D(P_{ABC}\Vert P_{AB}Q_{C|B}) \ .
\end{align}
The first minimum measures how close $P_{ABC}$ is to a Markov distribution $Q_{ABC}=Q_{AB}Q_{C|B}$. The second asks how well we can reconstruct $P_{ABC}$ after losing $C$. Starting from $P_{AB}$, we keep $B$ unchanged and generate $C$ from $B$ using a recovery channel $Q_{C|B}$. We optimize over all such conditional distributions. Both minima are attained at $P_{AB}P_{C|B}$.
Replacing $D$ by the R\'enyi divergence $D_\alpha$ can give different values for the two minima. Both arise in hypothesis testing against Markov distributions, depending on whether the $AB$ marginal is left free or fixed to $P_{AB}$~\cite{THCMI}. At order $1/2$, the recovery problem has a particularly simple interpretation. Since $D_{1/2}(P\Vert Q)=-\bits F(P,Q)$, where $F$ denotes squared fidelity, minimizing the divergence amounts to maximizing the fidelity between $P_{ABC}$ and the recovered distribution $P_{AB}Q_{C|B}$.

The classical product $P_{AB}P_{C|B}$ has no unique quantum analogue, since the marginal density operators need not commute. To see where the ambiguity arises, consider the identity
\begin{align}
 I(A:C|B)_\rho
 &=\Tr\!\left[\rho_{ABC}\bigl(\bits\rho_{ABC}-\bits\rho_{AB}-\bits\rho_{BC}+\bits\rho_B\bigr)\right] \ .
 \label{eq:overview-qcmi-trace}
\end{align}
In the classical case, the last three terms in parentheses combine to give $-\bits(P_{AB}P_{C|B})$. In the quantum case, replacing sums of logarithms by products of powers requires a choice of ordering. Berta, Seshadreesan and Wilde~\cite{BSWCMI} explored several such orderings in their construction of R\'enyi QCMIs. In their two log-Euclidean R\'enyi QCMIs, Rubboli, Arqand and Wilde~\cite{RAWCMI} avoided this choice by exponentiating a weighted sum of logarithms. Neither work established that a single family obeys data processing under local channels on both $A$ and $C$, satisfies purification duality, and admits R\'enyi chain rules. To our knowledge, no general operational interpretation of these R\'enyi QCMIs has yet been found.

Our approach starts from the recovery task itself, which has a natural quantum analogue. How faithfully can we reconstruct $\rho_{ABC}$ from $\rho_{AB}$ by acting on $B$ alone? Since recovering $C$ may disturb $B$, we optimize over all quantum channels $\mathcal D:B\to BC$. The maximum achievable fidelity is the \emph{fidelity of recovery}~\cite{SW},
\begin{align}
 \Frec(A;C|B)_\rho
 &{}:=\max_{\mathcal D:B\to BC} F\bigl(\rho_{ABC},(\id_A\otimes\mathcal D)(\rho_{AB})\bigr) \ ,
 \label{eq:overview-recovery}
\end{align}
where $F$ denotes squared Uhlmann fidelity. We list the untouched system $A$ first and the recovered system $C$ second, reversing the order used in Refs.~\cite{SW,BTRecovery}. In state redistribution, when Alice sends no message, Bob must reconstruct the marginal $\rho_{RBC}$ from $\rho_{RB}$ by acting on $B$ alone. Since discarding Alice's system cannot decrease fidelity, the fidelity with the full target state $|\psi\rangle_{RABC}$ is at most $\Frec(R;C|B)_\rho$.

Exact recovery is possible precisely when the QCMI vanishes~\cite{HJPWMarkov}. More generally, Fawzi and Renner~\cite{FR15} showed that
\begin{align}
 -\bits\Frec(A;C|B)_\rho \leq I(A:C|B)_\rho \ .
\end{align}
Since the sandwiched R\'enyi divergence satisfies $\widetilde D_{1/2}(\rho\Vert\sigma)=-\bits F(\rho,\sigma)$~\cite{MLDSFT}, the left-hand side is the minimum of this divergence over all recovered states. It is thus natural to regard $-\bits\Frec(A;C|B)_\rho$ as a R\'enyi QCMI of order $1/2$.
Both sides of the Fawzi--Renner inequality are additive on tensor products, obey data processing under local channels on either of the \emph{terminals} $A$ and $C$, and satisfy purification duality~\cite{SW,BTRecovery}. We seek a family of R\'enyi QCMIs that interpolates monotonically between the two sides while retaining these properties.


To find such a family, we return to state redistribution. How fast does the optimal fidelity decay below the communication threshold? We consider a variant of state redistribution with non-signalling assistance and free backward classical communication. In this setting the two sides of the Fawzi--Renner inequality for $\rho_{RBC}$ describe the same task. With no forward communication, the optimal fidelity for one copy attains the recovery bound $\Frec(R;C|B)_\rho$, so the decay exponent is $-\bits\Frec(R;C|B)_\rho$ by multiplicativity~\cite{BTRecovery}. The threshold for faithful redistribution remains $I(R:C|B)_\rho$ bits per copy.
To study intermediate rates, we introduce two norms on the same space of operators. We obtain one by optimizing over channels that allow no forward signalling and the other by lifting this restriction. Complex interpolation between these norms yields our family of R\'enyi QCMIs. For this variant of state redistribution, we show that optimizing over the R\'enyi order yields the exact strong-converse exponent.

\subsection[Summary of results]{Summary of results and key ideas}\label{sec:summary-results}

Our main result is a family of measures of conditional correlations $\I_\alpha(A;C|B)_\rho$ for $1/2\leq\alpha\leq1$. We show that
\begin{align}
 -\bits\Frec(A;C|B)_\rho
 =\I_{1/2}(A;C|B)_\rho
 \leq\I_\alpha(A;C|B)_\rho
 \leq\I_1(A;C|B)_\rho
 =I(A:C|B)_\rho \ .
\end{align}
The interpolation is continuous and monotone in $\alpha$. At every order, these quantities vanish exactly on quantum Markov chains, are additive on tensor products, obey data processing on both $A$ and $C$, and satisfy purification duality.

\subsubsection{Interpolated R\'enyi QCMIs and their properties}\label{sec:overview-properties}

The key step in our construction is to express the square root of the fidelity of recovery as a norm. To do so, fix product bases and consider the canonical purifications of the input $\rho_{AB}$ and the target $\rho_{ABC}$ in \eqref{eq:overview-recovery},
\begin{align}
 |\lambda\rangle_{AB\,A'B'}:=\operatorname{vec}(\sqrt{\rho_{AB}}) \ ,\qquad
 |\kappa\rangle_{ABC\,A'B'C'}:=\operatorname{vec}(\sqrt{\rho_{ABC}}) \ .
\end{align}
By \eqref{eq:vectorization-partial-traces}, their marginals on $A'B'$ and $A'B'C'$ are $\rho_{AB}^{\mathsf T}$ and $\rho_{ABC}^{\mathsf T}$, respectively. Conjugating the Kraus operators of a recovery channel gives a channel that takes the transposed input to the transpose of the recovered state. Thus the recovery problem has the same value on the primed systems.

We can now regard $A'$ as the inaccessible reference, with Alice holding $AB$ and Bob holding $B'$. Let $\mathfrak C_{\leftarrow}$ denote the channels $AB\otimes B'\to ABC\otimes B'C'$ that allow no signalling from Alice to Bob. We claim that
\begin{align}\label{eq:overview-purified-FoR}
 \Frec(A;C|B)_\rho
 &{}=\max_{\Omega\in\mathfrak C_{\leftarrow}}
 \langle\kappa|(\id_{A'}\otimes\Omega)(|\lambda\rangle\langle\lambda|)|\kappa\rangle \ .
\end{align}
Indeed, Bob's output depends only on $B'$, so discarding Alice's output bounds the right-hand side from above by $\Frec(A;C|B)_\rho$. Conversely, Bob can apply an isometric extension of an optimal recovery channel on $B'$ and send its environment $E$ to Alice. Since $ABE$ then purifies the recovered state on $A'B'C'$, Uhlmann's theorem gives a channel from $ABE$ to $ABC$ attaining the same fidelity with $|\kappa\rangle$.

For a channel $\Omega$ with Kraus operators $K_j$, the objective in \eqref{eq:overview-purified-FoR} is $\sum_j|\langle\kappa|(I_{A'}\otimes K_j)|\lambda\rangle|^2$. Since $A'$ is untouched, we can trace it out of the outer product of the target and input vectors. This gives the \emph{canonical source operator}
\begin{align}
 K_\rho^{\rm can}
 &{}:=\Tr_{A'}\!\left(|\kappa\rangle\langle\lambda|\right)
 \colon AB\otimes B'\to ABC\otimes B'C' \ .
 \label{eq:overview-source}
\end{align}
Using the Choi notation of Section~\ref{sec:linear-maps}, we then obtain
\begin{align}
 \Frec(A;C|B)_\rho
 &{}=\max_{\Omega\in\mathfrak C_{\leftarrow}}\sum_j
 \bigl|\Tr[(K_\rho^{\rm can})^\dagger K_j]\bigr|^2
 =\max_{\Omega\in\mathfrak C_{\leftarrow}}\Tr[J(K_\rho^{\rm can})J(\Omega)] \ .
 \label{eq:overview-recovery-sdp}
\end{align}

Replacing $K_\rho^{\rm can}$ by an arbitrary operator $Z$ with the same input and output spaces gives the square of the \emph{dual causal norm} (Section~\ref{sec:norm-properties}),
\begin{align}
 \bigl(\hdnorm[B'\to AB]{Z}\bigr)^2
 &{}=\max_{\Omega\in\mathfrak C_{\leftarrow}}\Tr[J(Z)J(\Omega)] \ .
 \label{eq:overview-dual-causal-norm}
\end{align}
If we drop the restriction on signalling and optimize over all channels $\mathfrak C$, we obtain the square of the trace norm by Corollary~\ref{cor:trace-norm-channels},
\begin{align}
 \norm Z_1^2
 &{}=\max_{\Omega\in\mathfrak C}\Tr[J(Z)J(\Omega)] \ .
\end{align}
For $Z=K_\rho^{\rm can}$ the unrestricted optimum is one, since the two purifications have the same marginal on $A'$. Thus
\begin{align}
 \norm{K_\rho^{\rm can}}_1
 &{}=1 \ ,
 &\hdnorm[B'\to AB]{K_\rho^{\rm can}}
 &{}=\sqrt{\Frec(A;C|B)_\rho} \ .
 \label{eq:overview-norms}
\end{align}
We apply complex interpolation~\cite{BLinterpolation} to these two norms and evaluate the resulting norms on the same source operator.

\begin{definition}[Interpolated R\'enyi QCMI]\label{def:overview-qcmi}
Let $\rho_{ABC}$ be a state and let $K_\rho^{\rm can}$ be as in \eqref{eq:overview-source}. For $1/2\leq\alpha<1$, put $s=(1-\alpha)/\alpha$ and define
\begin{align}
 \I_\alpha(A;C|B)_\rho
 &{}:=-\frac{2}{s}\bits\idnorm[B'\to AB]{s}{K_\rho^{\rm can}} \ ,
 \label{eq:overview-definition}\\
 \idnorm[B'\to AB]{s}{Z}
 &{}:=\norm{Z}_{[\norm{\cdot}_1,\,\hdnorm[B'\to AB]{\cdot}]_s} \ .
 \label{eq:overview-interpolation}
\end{align}
For $0<s<1$, the brackets denote complex interpolation as in \eqref{eq:complex-interpolation-infimum}. At $s=0$ and $s=1$ we use the trace norm and the dual causal norm, respectively. At order $\alpha=1$ we set $\I_1(A;C|B)_\rho=I(A:C|B)_\rho$.
\end{definition}

The factor $1/s$ in \eqref{eq:overview-definition} has a simple interpretation. At $s=1$ the negative logarithm of the squared norm already equals $-\bits\Frec(A;C|B)_\rho$. At $s=0$ it vanishes for every state, so dividing by $s$ gives a difference quotient. We prove in Theorem~\ref{thm:order-one} that its limit is the QCMI,
\begin{align}
 \left.\frac{d}{ds}\left(-2\bits\idnorm[B'\to AB]{s}{K_\rho^{\rm can}}\right)\right|_{s=0^+}
 &{}= I(A:C|B)_\rho \ .
 \label{eq:overview-initial-slope}
\end{align}
The following theorem summarizes the properties of the resulting family.

\begin{theorem}[Properties of the interpolated R\'enyi QCMIs, proved in Section~\ref{sec:property-proofs}]
\label{thm:overview-properties}\label{thm:properties}
Let $1/2\leq\alpha\leq1$ and $\beta=\alpha/(2\alpha-1)$, with $\beta=\infty$ at $\alpha=1/2$. The following hold for every finite-dimensional state $\rho_{ABC}$.

\begin{enumerate}[label=(\roman*),leftmargin=*,itemsep=0.4em]
 \item \textbf{Orders one-half and one.} The endpoint values are the limits from $1/2<\alpha<1$,

 \begin{align}
  \I_{1/2}(A;C|B)_\rho
  &{}=-\bits\Frec(A;C|B)_\rho \ ,
  &\I_1(A;C|B)_\rho
  &{}=I(A:C|B)_\rho \ .
  \label{eq:overview-orders}
 \end{align}

 \item \textbf{Bounds and conditional independence.} For the marginal R\'enyi entropies $H_\beta$, we have

 \begin{align}
  0\leq\I_\alpha(A;C|B)_\rho
  &{}\leq2\min\{H_\beta(A)_\rho,H_\beta(C)_\rho\} \ .
  \label{eq:overview-entropy-bound}
 \end{align}

 The lower bound is attained exactly on quantum Markov states $A$--$B$--$C$.

 \item \textbf{Additivity.} For any two states $\rho_{A_1B_1C_1}$ and $\sigma_{A_2B_2C_2}$,

 \begin{align}
  \I_\alpha(A_1A_2;C_1C_2|B_1B_2)_{\rho\otimes\sigma}
  &{}=\I_\alpha(A_1;C_1|B_1)_\rho+\I_\alpha(A_2;C_2|B_2)_\sigma \ .
  \label{eq:overview-additivity}
 \end{align}

 \item \textbf{Invariance and continuity.} The quantity is independent of the choice of product bases, invariant under local isometries on $A,B,C$, and continuous in the state in fixed dimensions.

 \item \textbf{Duality.} For every purification $|\psi\rangle_{ABCD}$,

 \begin{align}
  \I_\alpha(A;C|B)_\psi &{}=\I_\alpha(A;C|D)_\psi \ .
  \label{eq:overview-duality}
 \end{align}

 \item \textbf{Data processing.} For channels $\mathcal E:A\to A'$ and $\mathcal D:C\to C'$,

 \begin{align}
  \I_\alpha(A';C'|B)_{(\mathcal E\otimes\id_B\otimes\mathcal D)(\rho)}
  &{}\leq\I_\alpha(A;C|B)_\rho \ .
  \label{eq:overview-dpi}
 \end{align}

 \item \textbf{Dependence on the order.} The function $C_\rho(s):=s\I_{1/(1+s)}(A;C|B)_\rho$ is concave and nondecreasing on $[0,1]$, with $C_\rho(0)=0$. The QCMI $\I_\alpha(A;C|B)_\rho$ is continuous and nondecreasing in $\alpha$ on $[1/2,1]$.

 \item \textbf{Chain-rule bounds.} Let $H^\uparrow$ denote the optimized sandwiched conditional R\'enyi entropy in \eqref{eq:sandwiched-conditional-entropy}. For $\alpha<1$ and $1<\gamma<\delta\leq\infty$ satisfying
 \begin{align}
  \frac{1}{\gamma-1}-\frac{1}{\delta-1}
  &{}\geq\frac{2\alpha}{1-\alpha} \ ,
  \label{eq:chain-upper-orders}
 \end{align}
 we have

 \begin{align}
  H_\beta^\uparrow(A|B)_\rho-H_\alpha^\uparrow(A|BC)_\rho
  &{}\leq\I_\alpha(A;C|B)_\rho
  \notag\\
  &{}\leq H_\gamma^\uparrow(A|B)_\rho-H_\delta^\uparrow(A|BC)_\rho \ .
  \label{eq:overview-chain}
 \end{align}

 The lower bound holds with equality at $\alpha=1$. Both bounds recover \eqref{eq:overview-qcmi} as $\alpha\uparrow1$ if $\gamma,\delta\to1$ subject to the condition above.
\end{enumerate}
\end{theorem}

With $R$ in place of $A$, the lower bound on $\I_\alpha(R;C|B)_\rho$ in \eqref{eq:overview-chain} is precisely the difference of conditional R\'enyi entropies that appears in the strong-converse bound of Leditzky, Wilde and Datta~\cite[Eq.~(3.8)]{LWD}.

Data processing on both $A$ and $C$ does not imply symmetry under their interchange. At order one-half, for instance, interchanging $A$ and $C$ changes which system must be recovered from $B$. The two values can differ even for a classical distribution with trivial $B$ (Proposition~\ref{prop:asymmetry}).

\subsubsection{Strong-converse exponent for state redistribution}

We now apply these quantities to quantum state redistribution. In this setting we denote the first terminal by $R$, the inaccessible reference, and the purifying system by $A$. Given a purification $|\psi\rangle_{RABC}$ of $\rho_{RBC}$, Alice holds $AC$ and Bob holds $B$. Alice wants to transfer $C$ to Bob while retaining $A$ and preserving the full state. With unlimited shared entanglement, the minimum asymptotic communication rate is $\tfrac12 I(R:C|B)_\rho$ qubits per copy~\cite{DY,YD}, or equivalently $I(R:C|B)_\rho$ classical bits per copy by teleportation and superdense coding.

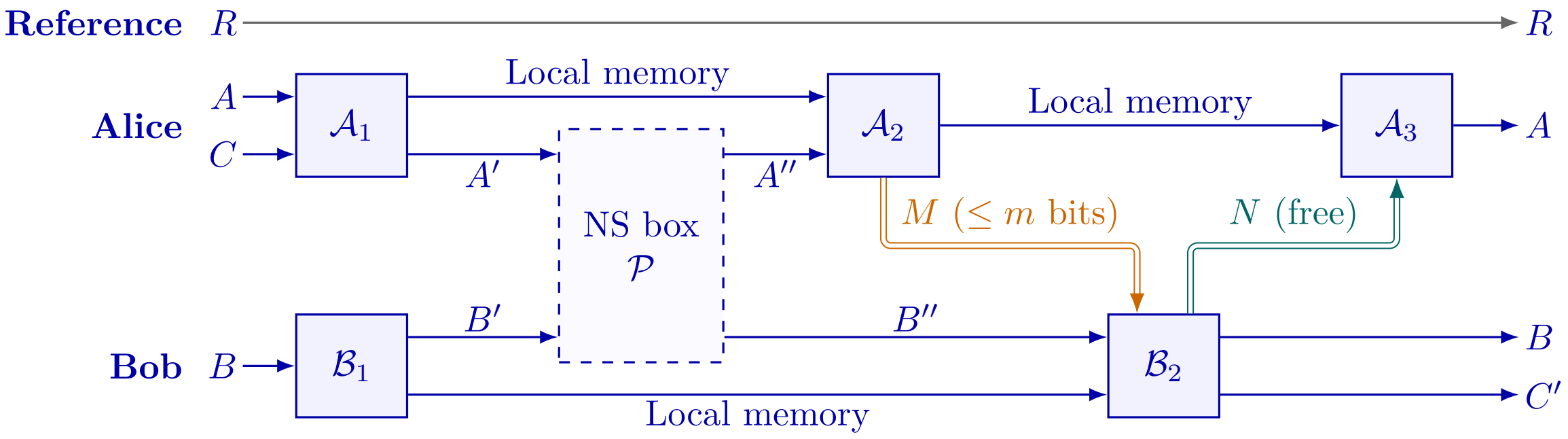
\begin{figure}[!htb]
\centering
\begin{tikzpicture}[
  x=1cm,y=1cm,font=\small,text=blue!65!black,
  gate/.style={draw=blue!65!black,fill=blue!5,semithick,
    minimum width=1.08cm,minimum height=1cm,inner sep=0pt},
  quantum/.style={draw=blue!65!black,semithick,-{Latex[length=1.75mm]}},
  classical/.style={double=white,double distance=1.15pt,line width=0.38pt,
    rounded corners=2pt,-{Latex[length=1.95mm]}},
  port/.style={inner sep=1.3pt},
  lane/.style={anchor=east,font=\small\bfseries,inner sep=0pt}]
  \node[lane] at (-0.58,1.00) {Reference};
  \node[lane] at (-0.58,0) {Alice};
  \node[lane] at (-0.58,-2.34) {Bob};
  \node[gate] (a1) at (1.06,0) {$\mathcal A_1$};
  \node[gate] (b1) at (1.06,-2.34) {$\mathcal B_1$};
  \node[gate,dashed,fill=blue!2,align=center,minimum width=1.6cm,
        minimum height=2.27cm] (ns) at (3.88,-1.17) {NS box\\$\mathcal P$};
  \node[gate] (a2) at (6.24,0) {$\mathcal A_2$};
  \node[gate] (b2) at (8.97,-2.34) {$\mathcal B_2$};
  \node[gate] (a3) at (11.24,0) {$\mathcal A_3$};

  \draw[quantum,draw=black!60] (0,1.00) node[left,port] {$R$}
    -- (12.43,1.00) node[right,port] {$R$};
  \draw[quantum] (0,0.28) node[left,port] {$A$} -- (a1.west |- 0,0.28);
  \draw[quantum] (0,-0.28) node[left,port] {$C$} -- (a1.west |- 0,-0.28);
  \draw[quantum] (0,-2.34) node[left,port] {$B$} -- (b1.west);
  \draw[quantum] (a1.east |- 0,0.28) -- node[above,port] {Local memory} (a2.west |- 0,0.28);
  \draw[quantum] (a1.east |- 0,-0.28) -- node[below,port] {$A'$} (ns.west |- 0,-0.28);
  \draw[quantum] (ns.east |- 0,-0.28) -- node[below,port] {$A''$} (a2.west |- 0,-0.28);
  \draw[quantum] (b1.east |- 0,-2.06) -- node[above,port] {$B'$} (ns.west |- 0,-2.06);
  \draw[quantum] (ns.east |- 0,-2.06) -- node[above,port] {$B''$} (b2.west |- 0,-2.06);
  \draw[quantum] (b1.east |- 0,-2.62) -- node[below,port] {Local memory} (b2.west |- 0,-2.62);
  \draw[quantum] (a2.east) -- node[above,port] {Local memory} (a3.west);

  \draw[classical,draw=orange!80!black] (a2.south) -- (6.24,-1.17)
    -- node[above=2pt,text=orange!80!black,port] {$M$ ($\leq m$ bits)}
       (8.71,-1.17) -- (8.71,0 |- b2.north);
  \draw[classical,draw=teal!80!black] (9.23,0 |- b2.north) -- (9.23,-1.17)
    -- node[above=2pt,text=teal!80!black,port] {$N$ (free)}
       (11.24,-1.17) -- (a3.south);
  \draw[quantum] (a3.east) -- (12.43,0) node[right,port] {$A$};
  \draw[quantum] (b2.east |- 0,-2.06) -- (12.43,-2.06) node[right,port] {$B$};
  \draw[quantum] (b2.east |- 0,-2.62) -- (12.43,-2.62) node[right,port] {$C'$};
\end{tikzpicture}
\caption[State redistribution with NS assistance and free backward communication]{One round of NS-assisted state redistribution. Single wires carry quantum registers and double wires carry classical messages. The target is $|\psi\rangle_{RABC}$ with $C$ relabelled as $C'$ at Bob. Over all rounds, Alice sends at most $m$ bits to Bob.}
\label{fig:overview-task}
\end{figure}

In the variant depicted in Figure~\ref{fig:overview-task}, Alice and Bob have access to quantum non-signalling (NS) boxes and Bob can send classical messages to Alice for free. We write $f^{\rm NS}(\rho,m)$ for the optimal squared fidelity with the target $|\psi\rangle_{RABC'}$ when Alice sends at most $m$ classical bits to Bob in the worst case. Here $C'$ denotes the system $C$ after transfer.

Suppose first that Alice sends no message. Bob must then produce $BC'$ from $B$ alone. Discarding Alice's output cannot decrease the fidelity, so \eqref{eq:overview-recovery} gives an upper bound on the fidelity with the full target. To attain it, Bob implements an isometric extension of an optimal recovery channel and teleports its environment to Alice. She now holds a purification of the recovered state on $RBC'$ and, by Uhlmann's theorem, can attain the same fidelity with the full target by acting on her registers alone. Hence
\begin{align}
 f^{\rm NS}(\rho,0)=\Frec(R;C|B)_\rho \ .
\end{align}
By multiplicativity of the fidelity of recovery~\cite{BTRecovery}, the decay exponent at zero forward rate is therefore $-\bits\Frec(R;C|B)_\rho$. At the other extreme, the usual redistribution protocol achieves fidelity tending to one at every forward rate above $I(R:C|B)_\rho$. We will see that this threshold remains optimal even with the additional resources.

The R\'enyi QCMIs of Definition~\ref{def:overview-qcmi} determine the decay exponent at every forward rate.

\begin{theorem}[Strong-converse exponent, Theorem~\ref{thm:ns-exponent}]
\label{thm:overview-exponent}
For every finite-dimensional source $\rho_{RBC}$ and forward rate $r\geq0$ in bits per copy, the limit exists and satisfies
\begin{align}
 E_{\rm sq}^{\rm NS}(\rho,r)
 &{}:=\lim_{n\to\infty}-\frac1n\bits f^{\rm NS}(\rho^{\otimes n},\lfloor nr\rfloor)
 {}=\max_{1/2\leq\alpha\leq1}\frac{1-\alpha}{\alpha}
 \bigl[\I_\alpha(R;C|B)_\rho-r\bigr] \ .
 \label{eq:overview-exponent}
\end{align}
\end{theorem}

By continuity and monotonicity in the order, the exponent is positive precisely when $r<I(R:C|B)_\rho$. For $r>I(R:C|B)_\rho$ the fidelity tends to one (Corollary~\ref{cor:zero-rate}). Teleportation converts any standard redistribution protocol using $q$ qubits per copy into one using $2q$ classical bits per copy. Thus $E_{\rm sq}^{\rm NS}(\rho,2q)$ is a lower bound on the strong-converse exponent for standard quantum state redistribution.

\paragraph{Why allow backward communication?}
A guiding principle in choosing the task was that processing either $R$ or $C$ locally should make redistribution no harder. Consider first $C=C_1C_2$. If Alice is asked to transfer only $C_1$, then $C_2$ becomes part of her purifying system. Running a protocol for $C_1C_2$ and having Bob discard $C_2$ would lose the correlations that Alice must preserve. With free backward classical communication, Bob can teleport $C_2$ back to Alice at no additional forward cost.

More generally, let $V:C\to\widetilde C E$ be an isometric extension of a channel on $C$. Alice initially holds $\widetilde C E$ and can undo the isometry. After the original protocol, Bob applies $V$ and teleports $E$ back to Alice. For a channel on $R$, Alice simply leaves the environment of its isometric extension untouched, since the isometry on $R$ commutes with the protocol. These constructions explain how the task reflects data processing at both terminals.

\paragraph{When do shared entanglement and forward communication suffice?}
Let $f^{\rm EA,\to}$ and $f^{\rm EA}$ denote the optimal squared fidelities with shared entanglement, respectively without and with free backward classical communication. Define the corresponding exponents by the limit in \eqref{eq:overview-exponent}. For state merging and splitting, we show that shared entanglement and forward communication alone attain the exponent in Theorem~\ref{thm:overview-exponent}.

\begin{proposition}[State merging and splitting, Corollary~\ref{cor:ea-merging-splitting}]
\label{prop:overview-merging-splitting}
If Alice retains no system $A$ (state merging) or Bob has no initial system $B$ (state splitting), then for every integer $m\geq0$,
\begin{align}
 \tfrac1{27} f^{\rm NS}(\rho,m)
 &{}\leq f^{\rm EA,\to}(\rho,m)\leq f^{\rm EA}(\rho,m)\leq f^{\rm NS}(\rho,m) \ .
 \label{eq:overview-ea}
\end{align}
Taking $m=\lfloor nr\rfloor$ on $n$ copies, the factor $27$ contributes at most $(\bits 27)/n$ to the difference of the normalized negative log fidelities. Thus for every $r\geq0$,
\begin{align}
 E_{\rm sq}^{\rm EA,\to}(\rho,r)
 &{}=E_{\rm sq}^{\rm EA}(\rho,r)=E_{\rm sq}^{\rm NS}(\rho,r) \ .
 \label{eq:overview-ea-exponents}
\end{align}
In particular, \eqref{eq:overview-exponent} gives the exact strong-converse exponent for standard entanglement-assisted merging and splitting at $r=2q$, where $q$ is the forward rate in qubits per copy.
\end{proposition}

For splitting, $B$ is trivial and $\I_\alpha(R;C|B)_\rho$ reduces to a R\'enyi mutual information. For merging, $A$ is trivial and purification duality gives the same reduction. Theorem~\ref{thm:club-mutual-information} in Appendix~\ref{sec:examples} gives an explicit formula for this mutual information.

For general redistribution, backward communication can strictly improve the exponent even with unlimited shared entanglement.

\begin{proposition}[Advantage of backward communication, Proposition~\ref{prop:ea-forward-counterexample}]
\label{prop:overview-separation}
Let $\rho_{RBC}$ be the marginal of the four-qubit pure state
\begin{align}
 |\psi\rangle_{RABC}
 &{}=\frac{|00\rangle_{RB}|\Phi^+\rangle_{AC}+|11\rangle_{RB}|00\rangle_{AC}}{\sqrt2} \ ,\qquad
 |\Phi^+\rangle=\frac{|00\rangle+|11\rangle}{\sqrt2} \ .
 \label{eq:overview-gap-source}
\end{align}
For every forward rate $0\leq r<0.00337$ bits per copy,
\begin{align}
 E_{\rm sq}^{\rm EA,\to}(\rho,r)
 &{}> E_{\rm sq}^{\rm EA}(\rho,r)\geq E_{\rm sq}^{\rm NS}(\rho,r) \ .
 \label{eq:overview-separation}
\end{align}
\end{proposition}

By grouping copies of the state in \eqref{eq:overview-gap-source}, one obtains a separation at any prescribed finite rate (Corollary~\ref{cor:ea-gap-positive-messages}). The strict inequality in \eqref{eq:overview-separation} concerns backward communication. Whether shared entanglement and free backward communication suffice to attain the NS-assisted exponent for every source remains open.

\subsubsection{Proof techniques}\label{sec:summary-techniques}

\paragraph{Exact channel simulation.}
The advantage of allowing NS assistance in our analysis is that we can characterize the channels implementable with a given forward communication budget by a single inequality in the completely positive order.

\begin{theorem}[Exact channel simulation, Theorem~\ref{thm:ns-exact-simulation}]
\label{thm:overview-simulation}
Let $\Lambda$ be a bipartite quantum channel and let $M\geq1$ be an integer. With NS assistance and free backward classical communication, Alice and Bob can implement $\Lambda$ exactly using a single forward message with $M$ possible values if and only if there is a channel $\Omega$ with no signalling from Alice to Bob such that
\begin{align}
 \Lambda &{}\leq_{\rm CP} M\Omega \ .
 \label{eq:overview-domination}
\end{align}
For $M=2^m$, the same condition characterizes exact implementation with at most $m$ forward bits spread over any number of rounds.
\end{theorem}

To see why the order condition is necessary for a single message, replace the message by a uniformly random guess at Bob's end. The resulting channel $\Omega$ cannot signal from Alice to Bob. The branch in which Bob guesses correctly contributes $\Lambda/M$, so $M\Omega-\Lambda$ is completely positive.

For the converse, we construct an NS box that gives Alice a random index and an encryption key. Alice sends the index to Bob, who uses it as an input to the box. When the indices match, Bob receives both outputs of $\Lambda$, with Alice's output encrypted by a quantum one-time pad. He teleports the encrypted output back to Alice, who decrypts it using her key (Figure~\ref{fig:exact-simulation-circuit}). The condition $\Lambda\leq_{\rm CP}M\Omega$ allows us to define the branches with mismatched indices so that the box is non-signalling. Expressing \eqref{eq:overview-domination} in terms of Choi operators now gives a semidefinite program for $f^{\rm NS}(\rho,m)$ (Corollary~\ref{cor:ns-finite-program}).

\paragraph{Real and complex interpolation.}
The one-shot optimization leads to a quantity $Q_s(\rho)$ that is the square of a \emph{real} interpolation norm between the trace norm and the dual causal norm (Lemma~\ref{lem:one-shot-real-interpolation}). This norm can fail to be multiplicative on tensor products (Remark~\ref{rem:failure-of-mult}), whereas the complex interpolation norm in Definition~\ref{def:overview-qcmi} is multiplicative (Proposition~\ref{prop:norm-tensor}). The key to the achievability proof is a comparison between the two norms. If the endpoint norms agree up to a factor $D>1$, the interpolated norms agree up to a factor $2^{5/4}\lceil\bits D\rceil$ (Lemma~\ref{lem:dyadic-comparison}). For $n$ copies, $D$ can grow exponentially in $n$, but the resulting comparison factor grows at most linearly. Its contribution to the exponent therefore vanishes.

\section[Mathematical preliminaries]{Mathematical preliminaries}\label{sec:preliminaries}
In this section, we introduce some of the basic machinery we will use in the rest of this paper. When possible, our notation follows standard texts on quantum information theory, e.g.~\cite{WatrousTQI,WildeQIT,TomamichelFiniteResources}. 

\subsection{Standard notation}\label{sec:standard-notation}
Throughout this work, all Hilbert spaces are finite dimensional, and $d_U=|U|=\dim U$.
We write $\mathcal L(U)$ for the linear operators on $U$ and $AB$ for $A\otimes B$. For a state $\rho_{ABC}$, we write $\rho$ with subsystem labels for its marginals, e.g.~$\rho_{AB}=\Tr_C[\rho_{ABC}]$. Tensor factors are canonically reordered when necessary. We use $\mathbf1$ to label a one-dimensional system. The maximally mixed state on $U$ is $\pi_U=I_U/d_U$. For a classical register $M$, $|M|$ is the number of possible values. For a positive integer $n$, we write $[n]=\{1,\ldots,n\}$.

Logarithms are base two unless otherwise stated. We take logarithms and powers of positive semidefinite operators on their supports and extend them by zero on their kernels. In particular, $\rho_U^0=P_U$, where $P_U$ is the support projection of $\rho_U$.

\paragraph{Vectorization and maximally entangled vectors}
A bar denotes entrywise complex conjugation in the chosen
input and output bases. When a primed system is a copy of an unprimed system, we use the corresponding copied basis.
For an operator $M:Y\to X$, we write its matrix expansion
in the chosen orthonormal bases as
$M=\sum_{i,j}M_{ij}|i\rangle_X\langle j|_Y$.
Let $Y'$ be a copy of $Y$. The vectorization of $M$ is
\begin{align}
 \operatorname{vec}(M)
 &{}:=\sum_{i,j}M_{ij}|i\rangle_X\otimes|j\rangle_{Y'}
 \in X\otimes Y' \ .
 \label{eq:vectorization-definition}
\end{align}
Thus vectorization replaces each basis operator
$|i\rangle_X\langle j|_Y$ by the vector
$|i\rangle_X\otimes|j\rangle_{Y'}$.
Complex conjugation acts entrywise, so
\begin{align}
 \overline{\operatorname{vec}(M)}
 &{}=\operatorname{vec}(\overline M) \ .
 \label{eq:vectorization-conjugation}
\end{align}
For every $M:Y\to X$, the two partial traces are
\cite[Equations~(1.133)--(1.134)]{WatrousTQI}
\begin{align}
 \Tr_{Y'}\bigl[\operatorname{vec}(M)
 \operatorname{vec}(M)^\dagger\bigr]
 &{}=MM^\dagger \ ,\notag\\
 \Tr_X\bigl[\operatorname{vec}(M)
 \operatorname{vec}(M)^\dagger\bigr]
 &{}=(M^\dagger M)^{\mathsf T} \ .
 \label{eq:vectorization-partial-traces}
\end{align}
The first identity is an operator identity on $X$.
In the second, the transpose is taken in the chosen basis of $Y$
and the resulting matrix acts on the copied system $Y'$.

For a system $X$ and a copy $X'$, we write
\begin{align}\label{eq:bell-vectors}
 \lvert\Omega\rangle_{XX'}
 &{}:=\sum_x\lvert x\rangle_X\lvert x\rangle_{X'}=\operatorname{vec}(I_X) \ ,\qquad
 \Phi_{XX'}:=\lvert\Omega\rangle\langle\Omega\rvert_{XX'} \ .
\end{align}
The maximally entangled vector $\lvert\Omega\rangle_{XX'}$ is unnormalized.

\paragraph{Norms and fidelity}
We write $\norm{K}$ for the operator norm (the largest singular value)
and $\norm{Z}_1$ for its Hilbert--Schmidt dual, the trace norm:
\begin{equation}\label{eq:trace-operator-duality}
 \norm{Z}_1:=\sup_{\norm{K}\le1}|\Tr[Z^\dagger K]|
             =\Tr\left[\sqrt{Z^\dagger Z}\right].
\end{equation}
Here $K$ and $Z$ have the same input and output spaces.
A linear operator $K$ is a \emph{contraction} if $\norm{K}\leq 1$,
or equivalently if $\norm{Kv}\leq\norm{v}$ for every vector $v$ in its domain.
For $1\le p<\infty$, we also use the Schatten norms
\begin{equation}\label{eq:schatten-norms}
 \norm{K}_p:=(\Tr\bigl[|K|^p\bigr])^{1/p},\qquad |K|=\sqrt{K^\dagger K},
 \quad\norm{K}_\infty=\norm{K}.
\end{equation}
In particular, the trace norm is the Schatten norm at $p=1$.

For states $\rho$ and $\sigma$, $F(\rho,\sigma)=\bigl(\norm{\sqrt\rho\sqrt\sigma}_1\bigr)^2$ denotes squared Uhlmann fidelity. For a state $\rho_{ABC}$, the fidelity of recovery~\cite{SW} of $C$ from $B$ is
\begin{align}\label{eq:for}
 \Frec(A;C|B)_\rho
 &{}=\max_{\mathcal R:B\to BC\ {\rm CPTP}}
 F\bigl(\rho_{ABC},(\id_A\otimes\mathcal R)(\rho_{AB})\bigr) \ .
\end{align}
We list the untouched system first and the recovered system second. We omit the conditioning system when it is trivial.

\paragraph{Entropies and divergences}
We write $H(X)_\rho=H(\rho_X)=-\Tr[\rho_X\log_2\rho_X]$ for the von Neumann entropy and $H(A|Y)_\rho=H(AY)_\rho-H(Y)_\rho$ for the conditional entropy. For a state $\omega$ and a positive semidefinite operator $\tau$, the relative entropy is $D(\omega\Vert\tau)=\Tr\bigl[\omega(\log_2\omega-\log_2\tau)\bigr]$ when $\supp\omega\subseteq\supp\tau$, and $D(\omega\Vert\tau)=+\infty$ otherwise. This convention also applies to unnormalized $\tau$. In both $I(A:C|B)_\rho$ and $\I_\alpha(A;C|B)_\rho$, the terminals are $A$ and $C$, and the conditioning system is $B$. The semicolon indicates that the order of the terminals can matter. We reserve the colon for the symmetric QCMI obtained at order one.

For $0<\alpha<\infty$ with $\alpha\ne1$, we write $H_{\alpha}(X)_\rho=(1-\alpha)^{-1}\bits\Tr[\rho_X^{\alpha}]$ for the marginal R\'enyi entropy, with $H_1(X)_\rho=H(\rho_X)$ and $H_\infty(X)_\rho=-\bits\norm{\rho_X}$. For a probability vector $p$, we write $H_\alpha(p)$ for the R\'enyi entropy of the diagonal state with entries $p$.

For probability distributions $P$ and $Q$ on the same finite set, the classical R\'enyi divergence is
\begin{align}\label{eq:classical-renyi-divergence}
 D_\gamma(P\Vert Q)
 &{}:=\frac1{\gamma-1}\log_2\sum_{x:P(x)>0}P(x)^\gamma Q(x)^{1-\gamma}
 \ ,\qquad \gamma>0,\quad\gamma\ne1 \ ,
\end{align}
with $D_1=D$ and $D_\infty(P\Vert Q)=\log_2\max_{x:P(x)>0}P(x)/Q(x)$. For $\gamma>1$ the divergence is $+\infty$ unless $P\ll Q$, i.e.~$\supp P\subseteq\supp Q$.

For a state $\omega$, a positive semidefinite operator $\zeta$, and $\alpha\in[1/2,\infty)\setminus\{1\}$, the sandwiched R\'enyi divergence is
\begin{align}\label{eq:sandwiched-divergence}
 \widetilde D_{\alpha}(\omega\Vert\zeta)
 &{}:=\frac{1}{\alpha-1}\bits\Tr\!
 \left[\left(\zeta^{(1-\alpha)/(2\alpha)}\omega
             \zeta^{(1-\alpha)/(2\alpha)}\right)^{\alpha}\right] \ .
\end{align}
For $\alpha>1$ the value is $+\infty$ unless $\supp\omega\subseteq\supp\zeta$. The optimized sandwiched conditional R\'enyi entropy introduced by M\"uller-Lennert et al.~\cite{MLDSFT} is
\begin{align}\label{eq:sandwiched-conditional-entropy}
 H_{\alpha}^\uparrow(A|Y)_\omega
 &{}:=-\inf_{\sigma_Y\ge0,\,\Tr[\sigma_Y]=1}
       \widetilde D_{\alpha}(\omega_{AY}\Vert I_A\otimes\sigma_Y) \ .
\end{align}
At $\alpha=1$ we use the continuous extensions to $D$ and $H(A|Y)_\omega$, respectively. At $\alpha=\infty$ we take the limit. In particular, $H_{1/2}^\uparrow=H_{\max}$ and $H_\infty^\uparrow=H_{\min}$. The infimum can equivalently be approached using full-rank density operators. For a trivial conditioning system, $H_\alpha^\uparrow(A|Y)_\omega$ reduces to the marginal R\'enyi entropy $H_{\alpha}(A)_\omega$.

\subsection{The causal norm}\label{sec:norms-interpolation}
Consider a linear map $K:A\otimes B\to A'\otimes B'$, with
$A,A'$ held by Alice and $B,B'$ by Bob. Primes distinguish the
output spaces, whose dimensions may differ from those of the inputs.
We can factor $K$ into two linear maps connected by a ``memory'' register $E$:
\begin{equation}\label{eq:factor-map}
 K=(L\otimes I_{B'})(I_A\otimes R),\qquad
 R:B\to E\otimes B',\quad L:A\otimes E\to A'.
\end{equation}
Note every $K$ has such a factorization. To see this, choose orthonormal bases
$\{|a\rangle\}$ of $A'$ and $\{|x\rangle\}$ of $A$, and write
\begin{align}
 K=\sum_{a,x}|a\rangle\langle x|\otimes K_{ax} \ ,\qquad
 K_{ax}:=(\langle a|\otimes I_{B'})K(|x\rangle\otimes I_B) \ .
\end{align}
Take $E=\mathbb C^{d_{A'}d_A}$ with orthonormal basis
$\{|a,x\rangle_E\}$ and define
\begin{align}
 Rv&=\sum_{a,x}|a,x\rangle_E\otimes K_{ax}v \ ,\\
 L(u\otimes|a,x\rangle_E)&=\langle x|u\rangle\,|a\rangle \ .
\end{align}
Then $(L\otimes I_{B'})(I_A\otimes R)=K$.

Using such factorizations, we define the Bob-to-Alice causal norm, also known as the Haagerup norm, as
\begin{equation}\label{eq:factor}
 \hnorm{K}:=\inf_{E,L,R}
          \norm{L}\norm{R},
\end{equation}
where the infimum runs over all factorizations \eqref{eq:factor-map} with finite $E$. Here the norm subscript labels each party by its input system and points
from the party that sends the memory to the party that receives it.
Thus $B\to A$ may be interpreted as Bob `acting' first on $B$ and sending the memory
to Alice, whose input is $A$. This is the Bob-to-Alice order of a semilocalizable
operation~\cite{ESW}, which is the motivation for the term ``causal norm.'' We stress that it is \textit{the dual} of this norm that is used to define our R\'{e}nyi QCMIs, but that this norm will play an important role in various proofs.

More generally, consider any finite product expansion

\begin{align}
 K
 &{}=\sum_{e=1}^r L_e\otimes R_e \ ,\qquad
 L_e:A\to A' \ ,\quad R_e:B\to B' \ .
\end{align}

As above, take $E=\mathbb C^r$ and define

\begin{align}
 Rv
 &{}=\sum_e|e\rangle_E\otimes R_ev \ ,\qquad
 L(u\otimes|e\rangle_E)=L_eu \ .
\end{align}

Then $(L\otimes I_{B'})(I_A\otimes R)(u\otimes v)=\sum_eL_eu\otimes R_ev=K(u\otimes v)$. Conversely, given any factorization \eqref{eq:factor-map}, expanding $R$ and $L$ in an orthonormal basis of $E$ gives such a product expansion. In either direction, orthonormality gives

\begin{align}
 LL^\dagger
 &{}=\sum_eL_eL_e^\dagger \ ,\qquad
 R^\dagger R=\sum_eR_e^\dagger R_e \ .
\end{align}

Substituting $\norm L^2=\norm{LL^\dagger}$ and $\norm R^2=\norm{R^\dagger R}$ into \eqref{eq:factor} therefore gives the usual product-sum formula for the causal norm~\cite[Section~4.1]{JKP},
\begin{equation}\label{eq:haagerup-factorization}
 \hnorm{K}=\inf_{K=\sum_e L_e\otimes R_e}
 \left\lVert\sum_eL_eL_e^\dagger\right\rVert^{1/2}
 \left\lVert\sum_eR_e^\dagger R_e\right\rVert^{1/2}.
\end{equation}

\subsubsection*{Example calculations of the causal norm}
By Proposition~\ref{prop:causal-norm-bounds}, the causal norm satisfies
\begin{equation}\label{eq:causal-elementary-bounds}
 \norm K\le\hnorm{K}\le d_A\norm K\ . 
\end{equation}
These bounds pertain to how $K$ can be factorized and that this is directionally dependent, i.e.~$\norm{K}_{A \to B} \neq \norm{K}_{B \to A}$ in general. As the causal norm is non-standard in quantum information theory, we provide the following cases to illustrate this asymmetry.

\emph{Product maps.} If $K=L_0\otimes R_0$, take a
one-dimensional memory. Submultiplicativity of the operator norm gives the reverse bound,
so
\begin{align}
 \hnorm{L_0\otimes R_0}=\norm{L_0}\norm{R_0}
 =\norm{L_0\otimes R_0} \ .
\end{align}
In particular, the identity on $AB$ has causal norm one.
This is the smallest possible value relative to the operator norm.

\phantomsection\label{ex:causal-transmission}
\emph{Transmission in either direction.} First take
$A=B'=\mathbb C$ and $B=A'=\mathbb C^d$.
Using matching orthonormal bases, the identity map
\begin{align}
 \mathbf{1}_{B\to A'}:=\sum_{i=1}^d|i\rangle_{A'}\langle i|_B
\end{align}
transfers Bob's input to Alice. Choosing $E=\mathbb C^d$
and $R=\mathbf{1}_{B\to E}$ and $L=\mathbf{1}_{E\to A'}$
gives $\hnorm{\mathbf{1}_{B\to A'}}=1$, for every $d$.
Now take $B=A'=\mathbb C$ and $A=B'=\mathbb C^d$, so the identity
map $\mathbf{1}_{A\to B'}$ transfers Alice's input to Bob. Its expansion
\begin{align}
 \mathbf{1}_{A\to B'}=\sum_{i=1}^d\langle i|_A\otimes|i\rangle_{B'}
\end{align}
has cost $d$ in \eqref{eq:haagerup-factorization}: each row
$L_i=\langle i|_A$ and column $R_i=|i\rangle_{B'}$ has norm one,
and the two square sums are the scalars
\begin{align}
 \sum_{i=1}^dL_iL_i^\dagger=d \ ,\qquad
 \sum_{i=1}^dR_i^\dagger R_i=d \ .
\end{align}
Their square roots have product $d$, proving
$\hnorm{\mathbf{1}_{A\to B'}}\le d$.

For the reverse inequality, consider an arbitrary product
decomposition $\mathbf{1}_{A\to B'}=\sum_eL_e\otimes R_e$.
Since $A'=B=\mathbb C$, we can write
$L_e=\langle\ell_e|_A$ and $R_e=|r_e\rangle_{B'}$.
Suppressing the one-dimensional tensor factors, their action on
an input $|v\rangle_A$ is
\begin{align}
 (L_e\otimes R_e)|v\rangle_A
 &=\langle\ell_e|v\rangle\,|r_e\rangle_{B'}\notag\\
 &=\bigl(|r_e\rangle_{B'}\langle\ell_e|_A\bigr)|v\rangle_A \ .
\end{align}
Summing over $e$ gives the identity map on every input, so
\begin{align}
 \sum_e|r_e\rangle_{B'}\langle\ell_e|_A
 =\mathbf{1}_{A\to B'} \ .
\end{align}
Identify $A$ and $B'$ with $\mathbb C^d$ using their
matching orthonormal bases. The right-hand side is then the matrix
$I_d$, whose trace is $d$. By linearity of the trace,
\begin{align}
 d=\Tr[I_d]=\Tr\left(\sum_e|r_e\rangle\langle\ell_e|\right)
 =\sum_e\Tr(|r_e\rangle\langle\ell_e|) \ .
\end{align}
In these common coordinates, the trace of each outer
product is the corresponding inner product:
\begin{align}
 \Tr(|r_e\rangle\langle\ell_e|)
 &=\sum_{i=1}^d\langle i|r_e\rangle\langle\ell_e|i\rangle
 =\langle\ell_e|r_e\rangle \ .
\end{align}
Consequently,
\begin{align}
 d=\left|\sum_e\Tr(|r_e\rangle\langle\ell_e|)\right|
 &\le\sum_e|\langle\ell_e|r_e\rangle|\notag\\
 &\le\sum_e\norm{\ell_e}\norm{r_e}\notag\\
 &\le\left(\sum_e\norm{\ell_e}^2\right)^{1/2}
          \left(\sum_e\norm{r_e}^2\right)^{1/2} \ .
\end{align}
The first inequality is the triangle inequality. The second
uses Cauchy--Schwarz for each pair of vectors, and the third uses
Cauchy--Schwarz for the two sequences of their lengths.
Finally, $L_eL_e^\dagger=\norm{\ell_e}^2$ and
$R_e^\dagger R_e=\norm{r_e}^2$ are scalars, so the last expression
is exactly the cost of this decomposition in
\eqref{eq:haagerup-factorization}. Every decomposition therefore
has cost at least $d$. Combining the two bounds gives
\begin{align}
 \hnorm{\mathbf{1}_{A\to B'}}=d \ .
\end{align}
Both transmission maps have operator norm one. Their different
causal norms reflect the prescribed direction of the factorization;
transmission along the memory direction has norm one even when
the transmitted system is large.

\emph{Swap.} Let $A=A'=B=B'=\mathbb C^d$ and
$S(u\otimes v)=v\otimes u$. With $E_{ij}=|i\rangle\langle j|$,
\begin{align}\label{eq:swap-matrix-unit-expansion}
 S=\sum_{i,j}E_{ij}\otimes E_{ji} \ ,\qquad
 \sum_{i,j}E_{ij}E_{ij}^\dagger
 =\sum_{i,j}E_{ji}^\dagger E_{ji}=dI_d \ .
\end{align}
Thus $\hnorm{S}\le d$. To prove equality, apply the linear
map $X\otimes Y\mapsto XY$ to any decomposition
$S=\sum_eL_e\otimes R_e$. Using \eqref{eq:swap-matrix-unit-expansion}, one finds $\sum_eL_eR_e=dI_d$, so
\begin{align}
 d=\left\Vert\sum_eL_eR_e\right\Vert
 &\le\left\Vert\sum_eL_eL_e^\dagger\right\Vert^{1/2}
          \left\Vert\sum_eR_e^\dagger R_e\right\Vert^{1/2} \ .
\end{align}
Here the inequality is submultiplicativity for the block row
$[L_1\ \cdots\ L_r]$ and block column $[R_1\ \cdots\ R_r]^{\mathsf T}$.
Consequently $\hnorm{S}=d$, whereas $\norm S=1$.
Swap attains the largest possible ratio in
\eqref{eq:causal-elementary-bounds}: its global action preserves
lengths, but every factorization in the prescribed order has
$\norm L\norm R\ge d$.

\paragraph{The dual causal norm}
For a linear map $Z:A\otimes B\to A'\otimes B'$, the dual causal norm is defined by
\begin{equation}\label{eq:nu}
 \hdnorm{Z}=\sup_{K\ne0}
       \frac{|\Tr[Z^\dagger K]|}{\hnorm{K}}.
\end{equation}
Here $K$ ranges over all nonzero maps with the same input and output spaces as $Z$.
This is the standard dual of the causal norm~\cite{ERHaagerupDual}. Dualizing \eqref{eq:causal-elementary-bounds} gives
\begin{equation}\label{eq:dual-causal-trace-bounds}
 d_A^{-1}\norm{Z}_1\le\hdnorm{Z}\le\norm{Z}_1.
\end{equation}
For the upper bound, \eqref{eq:causal-elementary-bounds} gives
$\norm K\le\hnorm{K}$. Thus every $K$ with $\hnorm{K}\le1$ also satisfies
$\norm K\le1$. Taking the supremum of $|\Tr[Z^\dagger K]|$ over the first
unit ball gives $\hdnorm{Z}$ by \eqref{eq:nu}, and taking it over the
larger unit ball gives $\norm Z_1$.

\subsection{Formalism for linear maps}\label{sec:linear-maps}
\paragraph{Choi operators}
As we will see, the dual causal norm has a useful semidefinite formulation, which relies upon the Choi operator. As such, we briefly recall this. For a linear map $\Phi:\mathcal L(AB)\to\mathcal L(A'B')$, its
unnormalized Choi operator, with registers ordered as $ABA'B'$, is
\begin{align}\label{eq:choi-operator}
 J(\Phi)_{ABA'B'}&=\sum_{i,j}|i\rangle\langle j|_{AB}\otimes
                         \Phi(|i\rangle\langle j|_{AB}) \ ,
\end{align}
where $\{|i\rangle\}$ is an orthonormal basis of the input $AB$.
For a linear operator $Z$, we write $J(Z)$
for the Choi operator of the map $X\mapsto ZXZ^\dagger$. Thus
\begin{equation}\label{eq:choi-conjugation}
 J(Z):=\sum_{i,j}|i\rangle\langle j|\otimes
                       Z|i\rangle\langle j|Z^\dagger.
\end{equation}
For $K\ne0$, $J(K)$ is positive and rank one, and every positive rank-one Choi operator has this form. For $Z,K:AB\to A'B'$, we have
\begin{align}
 \Tr[J(Z)J(K)]
 &{}=|\Tr[Z^\dagger K]|^2 \ ,\qquad
 \Tr_{A'B'}[J(K)]=(K^\dagger K)^{\mathsf T} \ .
 \label{eq:choi-rank-one}
\end{align}

\paragraph[CP order and trace conditions.]{CP order and trace conditions.} 
By Choi's theorem, $\Phi$ is completely positive (CP) if and only if
$J(\Phi)\ge0$. For maps $\Phi$ and $\Psi$ with the same input and output
spaces, linearity of $J$ therefore gives
\begin{align*}
 \Phi\le_{\rm CP}\Psi
 &\quad\Longleftrightarrow\quad \Psi-\Phi\ \text{is CP}
 \quad\Longleftrightarrow\quad J(\Phi)\le J(\Psi).
\end{align*}
For an input operator $X$, taking the trace of the output gives
$\Tr[\Phi(X)]=\Tr[X^{\mathsf T}\Tr_{A'B'}[J(\Phi)]]$, with the transpose
in the chosen input basis. It follows that
\begin{align*}
 \Phi\ \text{is trace preserving}
 &\quad\Longleftrightarrow\quad \Tr_{A'B'}[J(\Phi)]=I_{AB},\\
 \Phi\ \text{is CP and trace-nonincreasing (CPTNI)}
 &\quad\Longleftrightarrow\quad J(\Phi)\ge0,\quad
                                \Tr_{A'B'}[J(\Phi)]\le I_{AB}.
\end{align*}
In particular, $\Phi$ is a channel (CPTP) precisely when $J(\Phi)\ge0$
and $\Tr_{A'B'}[J(\Phi)]=I_{AB}$.

\paragraph{Special channels}

For a state $\omega_B$, the \emph{replacer channel}
$\mathcal R_{\omega_B}:A\to B$ discards its input and prepares $\omega_B$.
On any operator $H$ on $A$, it acts as
$\mathcal R_{\omega_B}(H)=\Tr[H]\,\omega_B$.

For a classical register $M$, the noiseless classical channel $\Delta_M$ transmits each classical symbol $m$ unchanged. On operators it acts by complete dephasing in the classical basis,
\begin{align*}
 \Delta_M(X)
 &{}=\sum_{m\in[|M|]}\langle m|X|m\rangle\,|m\rangle\langle m| \ .
\end{align*}
If the input and output registers are labelled $I$ and $J$, respectively, we write $\Delta_{I\to J}$.

\begin{definition}[No signalling from Alice to Bob]\label{def:no-alice-to-bob-signalling}
A bipartite channel
$\Omega:AB\to A'B'$, with $A,A'$ held by Alice and $B,B'$ by Bob,
allows \emph{no Alice-to-Bob signalling} if there is a channel $\mathcal N:B\to B'$ such that
\begin{align*}
 \Tr_{A'}\circ\Omega &=\mathcal N\circ\Tr_A \ .
\end{align*}
Equivalently, the unnormalized Choi operators satisfy
\begin{align*}
 \Tr_{A'}[J(\Omega)_{ABA'B'}] &=I_A\otimes J(\mathcal N)_{BB'} \ .
\end{align*}
Thus Bob's output depends only on his input. This condition permits signalling
from Bob to Alice.
\end{definition}

Tracing the last Choi identity over $A$ gives
$J(\mathcal N)_{BB'}=\Tr_{AA'}[J(\Omega)]/d_A$. Substituting this
expression gives the first identity below. Exchanging Alice and Bob
gives the second.
\begin{align*}
 \text{No signalling from Alice to Bob}
 &\quad\Longleftrightarrow\quad
 \Tr_{A'}[J(\Omega)]=\frac{I_A}{d_A}\otimes\Tr_{AA'}[J(\Omega)],\\
 \text{No signalling from Bob to Alice}
 &\quad\Longleftrightarrow\quad
 \Tr_{B'}[J(\Omega)]=\Tr_{BB'}[J(\Omega)]\otimes\frac{I_B}{d_B}.
\end{align*}
We say a bipartite channel is non-signalling (NS) if and only if both identities hold.

\subsection[Complex interpolation]{Complex interpolation}\label{sec:interpolation-preliminaries}
As explained in the paper summary, we interpolate between the trace norm $\norm{\cdot}_1$ and
the dual causal norm $\hdnorm{\cdot}$ on the same space
of maps $AB\to A'B'$. This will result in using quite a few canonical tools from the theory of interpolation spaces \cite{BLinterpolation}. Those which we believe helpful to be presented together, we present here.

First, we define our interpolated norms.
For $0\le s\le1$, write
\begin{equation}\label{eq:Ns}
 \idnorm{s}{Z}:=\norm{Z}_{[\norm{\cdot}_1,\hdnorm{\cdot}]_s}.
\end{equation}
The exponent $s$ in the subscript is the interpolation parameter.
The bracket notation means complex interpolation. Explicitly, for
$0<s<1$,
\begin{equation}\label{eq:complex-interpolation-infimum}
 \idnorm{s}{Z}=\inf_{G(s)=Z}\max\left\{
       \sup_{t\in\mathbb R}\norm{G(it)}_1,
       \sup_{t\in\mathbb R}\hdnorm{G(1+it)}\right\},
\end{equation}
where $G$ ranges over bounded continuous matrix-valued functions on
the strip $0\le\Re z\le1$ that are analytic in its interior.
The two boundary lines of the strip are $\Re z=0$ and $\Re z=1$.
On the first, $z=it$ and we take the trace norm of $G(it)$.
On the second, $z=1+it$ and we take the dual causal norm of $G(1+it)$.
In both cases $t$ ranges over $\mathbb R$.
The infimum finds the smallest common bound compatible with
$G(s)=Z$. At $s=0$ and $s=1$,
\begin{equation}
 \idnorm{0}{Z}=\norm{Z}_1,\qquad \idnorm{1}{Z}=\hdnorm{Z}.
\end{equation}
We remark this construction is one of the standard functors for constructing interpolation norms \cite[Section 4.1]{BLinterpolation} and to the best of our knowledge has not been used directly previously in quantum information theory.

We will use the following scalar form of the interpolation bound
\cite[Lemma~1.1.2]{BLinterpolation}.
\begin{lemma}[Hadamard's three-lines lemma]
\label{lem:hadamard-three-lines}
Let $f$ be a bounded continuous complex-valued function on
$\{z\in\mathbb C:0\le\Re z\le1\}$, analytic where $0<\Re z<1$.
Then, for every $0<s<1$,
\begin{align}
 |f(s)|&{}\le
 \left(\sup_{t\in\mathbb R}|f(it)|\right)^{1-s}
 \left(\sup_{t\in\mathbb R}|f(1+it)|\right)^s \ .
 \label{eq:hadamard-three-lines}
\end{align}
In particular, a common bound on both suprema also bounds
$|f(s)|$.
\end{lemma}

We will also use one of the more general bounds from complex interpolation.
\begin{lemma}[Multilinear complex interpolation {\cite[Theorem~4.4.1]{BLinterpolation}}]
\label{lem:multilinear-complex-interpolation}
Let $V_1,\ldots,V_m$ and $W$ be finite-dimensional complex vector
spaces, each equipped with two norms. Write $V_{j,0}$ and $V_{j,1}$ for
$V_j$ with its two norms, and likewise $W_0$ and $W_1$ for $W$.
These are compatible pairs because the two norms on each space are
equivalent. Suppose $F:V_1\times\cdots\times V_m\to W$ is complex-linear
in each variable and, for $k=0,1$, satisfies
\begin{align}\label{eq:bound-on-individual-norms}
 \norm{F(v_1,\ldots,v_m)}_{W_k}
 &\le M_k\prod_{j=1}^m\norm{v_j}_{V_{j,k}}
 \qquad (v_j\in V_j)\ .
\end{align}
Then for every $0<s<1$,
\begin{align}
 \norm{F(v_1,\ldots,v_m)}_{[W_0,W_1]_s}
 &\le M_0^{1-s}M_1^s
       \prod_{j=1}^m\norm{v_j}_{[V_{j,0},V_{j,1}]_s}\ , \notag
\end{align}
where $[\cdot,\cdot]_s$ denotes complex interpolation of the indicated pair.
\end{lemma}

\paragraph[Duality]{Duality}
Many of the proofs in this paper rely on both the interpolated norm and its dual. In finite dimensions, these are easy to relate as we summarize here. Let $V$ be the space of linear maps $AB\to A'B'$. The trace norm
and the dual causal norm are defined on the same finite-dimensional space,
so their interpolation spaces are reflexive.
For $0<s<1$, the complex interpolation duality theorem
\cite[Corollary~4.5.2]{BLinterpolation} identifies the dual of the
interpolated space with the interpolation of the dual spaces, with equal norms.
Writing each linear functional on $V$ as $Z\mapsto\Tr[K^\dagger Z]$ gives
\begin{align}\label{eq:app-interpolation-duality}
 \begin{aligned}
 \idnorm{s}{Z}
 &{}=\sup_{K\ne0}\frac{|\Tr[K^\dagger Z]|}{\inorm{s}{K}} \ ,\\
 \inorm{s}{K}
 &{}:=\norm K_{[\norm{\cdot},\hnorm{\cdot}]_s}\\
 &{}=\inf_{F(s)=K}\max\left\{
       \sup_{t\in\mathbb R}\norm{F(it)}_\infty \ ,
       \sup_{t\in\mathbb R}\hnorm{F(1+it)}\right\} \ .
 \end{aligned}
\end{align}
Here $F$ ranges over bounded continuous functions on the strip
$0\le\Re z\le1$, analytic in its interior, with values in $V$.
For the norm of $K$ in the denominator, the strip construction uses
the operator norm on $\Re z=0$ and the causal norm defined in
\eqref{eq:factor} on $\Re z=1$.
Indeed, the dual of the trace norm is the operator norm, and
the dual of $\hdnorm{\cdot}$ is $\hnorm{\cdot}$ in finite dimensions.
Here finite-dimensional reflexivity identifies the two complex interpolation methods in the general duality theorem \cite[Theorem~4.5.1]{BLinterpolation}.

\part{Interpolated R\'{e}nyi QCMIs}
We now turn to establishing the properties of the interpolated R\'{e}nyi QCMI quantities given in Theorem \ref{thm:overview-properties}. We will split this into two sections. In Section \ref{sec:norm-properties}, we will establish many properties of the norms used to define the interpolated R\'enyi QCMI quantities. In Section \ref{sec:property-proofs}, we will establish the R\'enyi QCMI properties.

\section{Norm properties}\label{sec:norm-properties}
In this section we establish the various properties of the causal norm, dual causal norm, and introduced interpolated norms that we will require for establishing properties of the interpolated R\'enyi QCMIs.

\subsection{Elementary properties}\label{app:causal-norm}

\begin{proposition}[Bounds on the causal norm and being a norm]\label{prop:causal-norm-bounds}
The function $\hnorm{\cdot}$ defined in \eqref{eq:factor} is a norm. For every linear map $K:A\otimes B\to A'\otimes B'$,
\begin{align*}
 \norm K
 &{}\leq\hnorm{K}\leq d_A\norm K \ .
\end{align*}
\end{proposition}
\begin{proof}
For any factorization of the form in \eqref{eq:factor-map}, submultiplicativity of the operator norm gives $\norm K\leq\norm L\norm R$. As this held for any such factorization, by \eqref{eq:factor}, taking the infimum over all such factorizations proves the lower bound in \eqref{eq:causal-elementary-bounds}.

For the upper bound, choose orthonormal bases $\{|a\rangle\}$ of $A'$ and $\{|x\rangle\}$ of $A$. Write $K=\sum_{a,x}L_{ax}\otimes R_{ax}$ with $L_{ax}=|a\rangle\langle x|$ and $R_{ax}=(\langle a|\otimes I_{B'})K(|x\rangle\otimes I_B)$. Then
\begin{equation}
 \sum_{a,x}L_{ax}L_{ax}^\dagger=d_A I_{A'},
 \qquad
 \sum_{a,x}R_{ax}^\dagger R_{ax}
       =\Tr_A(K^\dagger K)\le d_A\norm K^2 I_B,
\end{equation}
so \eqref{eq:haagerup-factorization} gives $\hnorm{K}\leq\sqrt{d_A}\sqrt{d_A\norm K^2}=d_A\norm K$.

Now we prove that in fact $\norm{K}_{B \to A}$ is a norm. Absolute homogeneity is immediate. For the triangle inequality,
take factorizations of $K_1,K_2$ with costs $c_1,c_2$, and rescale
their factors inversely so that
$\norm{L_i}=\norm{R_i}=\sqrt{c_i}$.
Use the memory $E_1\oplus E_2$, with
\begin{equation}
 Rv=R_1v\oplus R_2v,\qquad
 L(w_1\oplus w_2)=L_1w_1+L_2w_2.
\end{equation}
These factors represent $K_1+K_2$, and both norms are at most
$\sqrt{c_1+c_2}$. Taking infima proves
$\hnorm{K_1+K_2}\le\hnorm{K_1}+\hnorm{K_2}$.
Together with the lower bound in \eqref{eq:causal-elementary-bounds},
this proves that $\hnorm{\cdot}$ is a norm.
\end{proof}

\begin{lemma}[Local contractions and isometries]
\label{lem:local-contractions}
Let $U_A:A\to\widehat A$, $U_B:B\to\widehat B$,
$V_{A'}:A'\to\widehat A'$, and $V_{B'}:B'\to\widehat B'$
be contractions. For operators $Z:AB\to A'B'$, define
\begin{align}
 \mathsf T(Z)
 &{}:=(V_{A'}\otimes V_{B'})Z(U_A\otimes U_B)^\dagger \ .
 \label{eq:local-multiplication-map}
\end{align}
Then
\begin{align}
 \norm{\mathsf T(Z)}&{}\le\norm Z \ ,
 &\norm{\mathsf T(Z)}_1&{}\le\norm{Z}_1 \ ,
 \label{eq:local-schatten-contractions}\\
 \hnorm[\widehat B\to\widehat A]{\mathsf T(Z)}
 &{}\le\hnorm[B\to A]{Z} \ ,
 &\hdnorm[\widehat B\to\widehat A]{\mathsf T(Z)}
 &{}\le\hdnorm[B\to A]{Z} \ ,
 \label{eq:local-causal-contractions}\\
 \idnorm[\widehat B\to\widehat A]{s}{\mathsf T(Z)}
 &{}\le\idnorm[B\to A]{s}{Z} \ ,
 &0\le s\le1&\ .
 \label{eq:local-interpolation-contraction}
\end{align}
If all four maps are isometries, each inequality above is an equality.
\end{lemma}
\begin{proof}
Multiplication on the left and right by contractions does not
increase the operator or trace norm, giving
\eqref{eq:local-schatten-contractions}. To prove the causal-norm
bound, let $K=(L\otimes I_{B'})(I_A\otimes R)$ be any factorization
in \eqref{eq:factor-map}. Define
\begin{align}
 \widetilde L&{}:=V_{A'}L(U_A^\dagger\otimes I_E) \ ,
 &\widetilde R&{}:=(I_E\otimes V_{B'})RU_B^\dagger \ .
 \label{eq:local-contraction-factors}
\end{align}
These give a factorization of $\mathsf T(K)$ with the same memory $E$:
\begin{align}
 \mathsf T(K)
 &{}=(\widetilde L\otimes I_{\widehat B'})
            (I_{\widehat A}\otimes\widetilde R) \ ,\notag\\
 \hnorm[\widehat B\to\widehat A]{\mathsf T(K)}
 &{}\le\norm{\widetilde L}\norm{\widetilde R}
          \le\norm L\norm R \ .
 \label{eq:local-causal-factor-bound}
\end{align}
The first inequality uses the defining infimum for the causal
norm; the second follows because the four local maps are contractions.
Taking the infimum over $L,R$ proves the causal-norm bound.

The Hilbert--Schmidt adjoint of $\mathsf T$ is
\begin{align}
 \mathsf T^*(Y)
 &{}=(V_{A'}^\dagger\otimes V_{B'}^\dagger)Y(U_A\otimes U_B) \ .
 \label{eq:local-multiplication-adjoint}
\end{align}
The same factorization argument applies to $\mathsf T^*$,
since adjoints of contractions are contractions. Consequently,
\begin{align}
 \hdnorm[\widehat B\to\widehat A]{\mathsf T(Z)}
 =\sup_{\hnorm[\widehat B\to\widehat A]{Y}\le1}
          \left|\Tr \left[Z^\dagger\mathsf T^*(Y)\right] \right| \le\sup_{\hnorm[B\to A]{K}\le1} \left|\Tr \left[Z^\dagger K\right] \right|
          =\hdnorm[B\to A]{Z} \ .
 \label{eq:local-dual-causal-bound}
\end{align}
The first equality follows from the definition of the dual causal norm
in \eqref{eq:nu} and the defining identity for the adjoint $\mathsf T^*$. The inequality
uses $\hnorm[B\to A]{\mathsf T^*(Y)}\le1$ for every $Y$ in the
first supremum.

For any feasible $G$ in \eqref{eq:complex-interpolation-infimum}
with $G(s)=Z$, the function $z\mapsto\mathsf T(G(z))$ is feasible
for $\mathsf T(Z)$. The trace-norm bound at $z=it$ and the dual
causal-norm bound at $z=1+it$ give
\begin{align}
 \idnorm[\widehat B\to\widehat A]{s}{\mathsf T(Z)}
 &{}\le\max\left\{
       \sup_t\norm{G(it)}_1,
       \sup_t\hdnorm[B\to A]{G(1+it)}\right\} \ .
 \label{eq:local-contraction-strip-bound}
\end{align}
Taking the infimum over $G$ proves
\eqref{eq:local-interpolation-contraction} for $0<s<1$;
the cases $s=0,1$ are the trace and dual causal bounds already proved.

If the four maps are isometries, then
$\mathsf T^*\mathsf T(Z)=Z$. Applying the contraction bounds
to both $\mathsf T$ and $\mathsf T^*$ gives both inequalities
for each norm. For example,
\begin{align}
 \idnorm[B\to A]{s}{Z}
 =\idnorm[B\to A]{s}{\mathsf T^*\mathsf T(Z)} \le\idnorm[\widehat B\to\widehat A]{s}{\mathsf T(Z)}
          \le\idnorm[B\to A]{s}{Z} \ ,
 \label{eq:local-isometry-norm-equality}
\end{align}
so equality holds throughout.
\end{proof}

\subsection{Semidefinite formulations and duality}\label{sec:factorization}
In this section we prove semidefinite characterizations of the causal norm and dual causal norm. Here the local input and output spaces are denoted by $A,B$ and $A',B'$,
respectively, with $A,A'$ held by Alice and $B,B'$ by Bob. For a completely positive map $\Phi:AB\to A'B'$ with Choi operator $J(\Phi)$ as in \eqref{eq:choi-operator}, we define
\begin{align}
 k(J(\Phi))&:=\norm{\Tr_{A'B'}[J(\Phi)]} \ ,\label{eq:k}\\
 g(J(\Phi))&:=\inf_{T_{BB'}\ge0}\left\{
 \norm{\Tr_{B'}[T_{BB'}]}:
 \Tr_{A'}[J(\Phi)]\le I_A\otimes T_{BB'}\right\} \ .\label{eq:g}
\end{align}
Both of these quantities will be useful in establishing the strong-converse exponents but do not \textit{directly} have operational interpretations, which is why we define them as functionals with simple expressions.

We first give a semidefinite reformulation of the causal norm. 
\begin{lemma}[Semidefinite formula for the causal norm]\label{lem:factor}
The causal norm in \eqref{eq:factor} satisfies
\begin{equation}\label{eq:gamma}
 \hnorm[B\to A]{K}^2=g(J(K))
 =\inf_{T_{BB'}\ge0}\left\{
 \norm{\Tr_{B'}[T]}:
 \Tr_{A'}[J(K)]\le I_A\otimes T\right\}.
\end{equation}
The dual SDP is
\begin{equation*}\tag{\theequation a}\label{eq:gamma-dual}
\begin{aligned}
 \hnorm[B\to A]{K}^2
 &=\max_{P_{ABB'},\,\sigma_B\ge0}
       \Tr\!\left[P_{ABB'}\Tr_{A'}[J(K)]\right]\\
 &\phantom{{}={}}\text{subject to }\quad
       \Tr_A[P_{ABB'}]\le\sigma_B\otimes I_{B'} \ ,\qquad
       \Tr[\sigma_B]=1 \ .
\end{aligned}
\end{equation*}
\end{lemma}

\begin{proof}
The proof is a series of conversions from \eqref{eq:factor} to the stated SDP. First, we will remove $\Vert L \Vert$ from the objective and replace it with a constraint on $L$. Second, we will show we can rewrite the objective in terms of the Choi operator of conjugation by $R$. Third, we will rewrite the factorization constraint in terms of the Choi operator of $K$ and the Choi operator of conjugation by $R$. Finally, we will combine these two steps to obtain the desired SDP.

To remove $\Vert L \Vert$ from the objective, we will show it can always be a contraction. If $K=0$, taking $L=R=0$ in \eqref{eq:factor} and $T_{BB'}=0$ in \eqref{eq:g} gives zero on both sides of \eqref{eq:gamma}. Now suppose $K\ne0$. Take any factorization \eqref{eq:factor-map}, so $L\ne0$. Replacing $L$ by $L/\norm{L}$ and $R$ by $\norm{L}R$
preserves $K$ and gives Bob's factor norm $\norm{L}\norm{R}$. Thus, squaring both sides of \eqref{eq:factor} gives the equivalent expression
\begin{equation}\label{eq:factor-normalized-alice}
 \hnorm[B\to A]{K}^2
 =\inf\left\{\norm R^2:
 K=(L\otimes I_{B'})(I_A\otimes R),\ \norm L\le1\right\}.
\end{equation}

Next, we rewrite the objective in \eqref{eq:factor-normalized-alice} in terms of the Choi operator of $R$. For any $R:B\to E\otimes B'$, let $J(R)$ be as in \eqref{eq:choi-conjugation} and let $U_{\pi}:E\otimes B'\otimes B\to B\otimes E\otimes B'$ move the input
reference $B$ from the last register of $\operatorname{vec}(R)$ to the first
register of the Choi operator. Then
\begin{align}
 J(R)_{BEB'}&=U_{\pi}\,\operatorname{vec}(R)\operatorname{vec}(R)^\dagger U_{\pi}^\dagger \ .
 \label{eq:factor-choi-bob}
\end{align}
By \eqref{eq:vectorization-partial-traces}, $\Tr_{EB'}[J(R)]=(R^\dagger R)^{\mathsf T}$. Since transposition preserves
the operator norm,
\begin{align}
 \norm R^2&=\norm{R^\dagger R}=\norm{\Tr_{B'}[J(R)_{BB'}]} \ .
 \label{eq:factor-bob-objective}
\end{align}
Thus, for any $R$, we can construct the operator $T_{BB'} \coloneq J(R)_{BB'}$ such that $\norm R^2=\norm{R^\dagger R} =\norm{\Tr_{B'}[T_{BB'}]}$. Conversely, let $T_{BB'}\ge0$. We will construct an $R$ such that $J(R)_{BB'}=T_{BB'}$. Choose a register $E$ such that $\vert E \vert \geq \rank(T_{BB'})$. Then there exists a purification $|t\rangle$ on $BEB'$, that is, a vector $\ket{t} \in B \otimes E \otimes B'$ such that $\Tr_E[\dyad{t}]=T_{BB'}$. To construct $R:B\to E\otimes B'$, define its action on each vector $|j\rangle$ of the chosen basis of $B$ by
\begin{align*}
 R|j\rangle&=(\langle j|_B\otimes I_{EB'})|t\rangle \ .
\end{align*}
Then $U_{\pi}\operatorname{vec}(R)=\sum_j |j\rangle_B\otimes R|j\rangle
=|t\rangle$. Substituting in \eqref{eq:factor-choi-bob} gives
\begin{align*}
 J(R)_{BEB'}=\dyad{t} \, \text{ and } \,
 J(R)_{BB'}=\Tr_E[\dyad{t}]=T_{BB'} \ .
\end{align*}
Tracing $B$ out of $\dyad{t}$ gives $RR^\dagger$ on $EB'$. Tracing $EB'$ out of $\dyad{t}$ gives $(R^\dagger R)^{\mathsf T}$ on $B$. As these operators have the same nonzero eigenvalues with multiplicity, both operators have norm $\norm R^2$, so the constructed $R$ has
$\norm R^2=\norm{\Tr_{B'}[T_{BB'}]}$, as wanted.

We now show that the constraints in \eqref{eq:factor-normalized-alice} and
\eqref{eq:g} are equivalent. For the first direction, suppose $K=(L\otimes I_{B'})(I_A\otimes R)$ with $\norm L\le 1$ as in \eqref{eq:factor-normalized-alice} and set $T_{BB'} \coloneq J(R)_{BB'}$. We will show $\Tr_{A'}[J(K)]\le I_A\otimes T_{BB'}$ holds. For clarity, let $A_0$ denote the output copy of $A$ in $I_A\otimes R$. Up to the ordering of tensor factors, the Choi vectors of $I_A\otimes R$ and $K$ are
\begin{align}
 |u\rangle_{A_0 A\,E B' B}
 &=\operatorname{vec}(I_{A\to A_0})\otimes
   \operatorname{vec}(R_{B\to EB'}) \ ,\notag\\
 |v\rangle_{A'B'\,AB}
 &=\operatorname{vec}(K_{AB\to A'B'}) \ .
 \label{eq:factor-choi-vectors}
\end{align}
Both vectors contain the registers $ABB'$. Their remaining registers are $A_0E$ and $A'$, respectively, which we will trace out to obtain the constraint in \eqref{eq:g}. By \eqref{eq:vectorization-definition}, $|v\rangle_{A'B'AB}=\sum_i K|i\rangle\otimes |i\rangle$.
Reordering the spaces gives $|v\rangle_{ABA'B'}=\sum_i |i\rangle\otimes K|i\rangle$.
It follows $\dyad{v}_{ABA'B'} = \sum_{i,j}|i\rangle\langle j|\otimes K|i\rangle\langle j|K^\dagger=J(K)$. Furthermore, observe that the two factors of $|u\rangle$ satisfy
\begin{align*}
 \Tr_{A_{0}}\bigl[\operatorname{vec}(I_{A \to A_{0}})\operatorname{vec}(I_{A \to A_{0}})^{\dagger}\bigr]
 &= I_{A} \ ,\\
 \Tr_{E}\bigl[U_\pi\operatorname{vec}(R)\operatorname{vec}(R)^{\dagger}U_\pi^\dagger\bigr]
 &=\Tr_E[J(R)_{BEB'}]=T_{BB'} \ ,
\end{align*}
by \eqref{eq:vectorization-partial-traces} and \eqref{eq:factor-choi-bob}, respectively.
Since $|u\rangle$ is a tensor product, its marginal on $ABB'$ is $I_A\otimes T_{BB'}$.
Combining these identifications and writing both marginals in the order $ABB'$, we can express the constraint we must prove as
\begin{align}
 \Tr_{A'}[\dyad{v}] = \Tr_{A'}[J(K)] \le I_A\otimes T_{BB'} = \Tr_{A_0E}[\dyad{u}] \ .
 \label{eq:factor-choi-order}
\end{align}

Group the registers of $ABB'$ first in both vectors. By vectorizing the factorization $K=(L\otimes I_{B'})(I_A\otimes R)$ and using \eqref{eq:factor-choi-vectors},
\begin{align*}
 |v\rangle_{ABB'\,A'} &=(I_{ABB'}\otimes L)|u\rangle_{ABB'\,A_0E} \ .
\end{align*}
Since $L$ is a contraction, $I_{A_0E}-L^\dagger L\ge0$. Set $D=(I_{A_0E}-L^\dagger L)^{1/2}$.
We prove \eqref{eq:factor-choi-order} by showing that the difference of the operators is positive semidefinite.
\begin{align}
 \Tr_{A_0E}[\dyad{u}]-\Tr_{A'}[\dyad{v}]
  &=\Tr_{A_0E}[\dyad{u}]
 -\Tr_{A'}\!\left[(I_{ABB'}\otimes L)\dyad{u}(I_{ABB'}\otimes L^\dagger)\right] \notag\\
 &=\Tr_{A_0E}\!\left[
  \bigl(I_{ABB'}\otimes(I_{A_0E}-L^\dagger L)\bigr)\dyad{u}\right] \notag\\
 &=\Tr_{A_0E}\!\left[(I_{ABB'}\otimes D)\dyad{u}(I_{ABB'}\otimes D)\right]\ge0 \ .
 \label{eq:factor-marginal-difference}
\end{align}
The second equality uses the following identity with $S \to ABB'$ and $X \to \dyad{u}$, which follows from direct calculation and is like cyclicity of trace:
\begin{align}
      \Tr_{A'}\!\left[(I_S\otimes L)X(I_S\otimes L^\dagger)\right] = \Tr_{A_0E}\!\left[(I_S\otimes L^\dagger L)X\right].
      \label{eq:factor-rectangular-trace}
\end{align}
Applying \eqref{eq:factor-rectangular-trace} with $D:A_0E\to A_0E$ in place of $L:A_0E\to A'$ gives the last equality in \eqref{eq:factor-marginal-difference}. The operator inside the last partial trace is the outer product of $(I_{ABB'}\otimes D)|u\rangle$ with itself, so its partial trace is positive semidefinite. This proves the constraint in \eqref{eq:g} and completes this direction of the proof.

Conversely, suppose $T_{BB'}\ge0$ satisfies $\Tr_{A'}[J(K)]\le I_A\otimes T_{BB'}$.
Construct $R$ from $T_{BB'}$ as in the first step so that $J(R)_{BB'}=T_{BB'}$ and define $|u\rangle$ and $|v\rangle$ as in \eqref{eq:factor-choi-vectors}. Now \eqref{eq:factor-choi-order} holds by assumption.
To construct $L$, we order the registers so that $ABB'$ are last and use \eqref{eq:vectorization-definition}
to define two operators with the same input by
\begin{equation}\label{eq:U-V-operators-inverse-vec}
\begin{aligned}
 |u\rangle_{A_0E\,ABB'} &=\operatorname{vec}(U) \ ,\qquad U:ABB'\to A_0E \ ,\\
 |v\rangle_{A'\,ABB'} &=\operatorname{vec}(V) \ ,\qquad V:ABB'\to A' \ .
\end{aligned}
\end{equation}
By \eqref{eq:vectorization-partial-traces}, the inequality in \eqref{eq:factor-choi-order} becomes
\begin{align*}
 (V^\dagger V)^{\mathsf T}
 &=\Tr_{A'}[\dyad{v}]\le\Tr_{A_0E}[\dyad{u}]=(U^\dagger U)^{\mathsf T} \ .
\end{align*}
Transposing gives $V^\dagger V\le U^\dagger U$, so $\norm{V\ket{z}}\le\norm{U\ket{z}}$ for every $\ket{z}\in ABB'$.
Define $L$ on the range of $U$ by $L(U\ket{z})=V\ket{z}$. If $U\ket{z}=U\ket{z'}$, the norm inequality applied to $\ket{z}-\ket{z'}$
gives $V\ket{z}=V\ket{z'}$, so this defines a linear map. The same inequality gives $\norm{L(U\ket{z})}\le\norm{U\ket{z}}$.
Extending this contraction by zero on the orthogonal complement gives
$L:A_0\otimes E\to A'$ with $V=LU$. Thus $\operatorname{vec}(V)=(L\otimes I_{ABB'})\operatorname{vec}(U)$.
Reordering the registers so that $ABB'$ are first and then using \eqref{eq:factor-choi-vectors}, we obtain
\begin{align}
 |v\rangle&=(I_{ABB'}\otimes L)|u\rangle \ ,\qquad
 K=(L\otimes I_{B'})(I_A\otimes R) \ .
\end{align}
The second identity follows by undoing vectorization, since $L$ acts
only on the outputs $A_0E$ of $I_A\otimes R$. Thus, we can go between the factorization constraint and the constraint in \eqref{eq:g}.

Combining our two steps, we conclude that we can take the infimum in \eqref{eq:factor-normalized-alice} over precisely the $T_{BB'}\ge0$ satisfying $\Tr_{A'}[J(K)]\le I_A\otimes T_{BB'}$, with objective $\norm{\Tr_{B'}[T_{BB'}]}$ by \eqref{eq:factor-bob-objective} to obtain $g(J(K))$ by \eqref{eq:g}.

To derive \eqref{eq:gamma-dual} for any $K$, we rewrite the primal objective as 
\begin{align}\label{eq:g-reformulated-with-M}
 g(J(\Phi)) = \inf\{M: T_{BB'}\ge0, \Tr_{A'}[J(\Phi)_{ABA'B'}] \le I_A\otimes T_{BB'} \ ,
 &\Tr_{B'}[T_{BB'}] \le M I_B \} \ .
\end{align}
This gives the operator norm because $\Tr_{B'}[T_{BB'}]\ge0$ so the smallest $M$ satisfying $M I_B \geq \Tr_{B'}[T_{BB'}]$ is the operator norm. To define the Lagrangian, we introduce positive semidefinite multipliers $P_{ABB'}$ for $\Tr_{A'}[J(K)]\le I_A\otimes T_{BB'}$ and $\sigma_B$ for $\Tr_{B'}[T_{BB'}]\le M I_B$. The Lagrangian then is
\begin{align*}
 \mathcal L(M,T;P,\sigma)
 &= M + \Tr\!\left[P_{ABB'}\bigl(\Tr_{A'}[J(K)]-I_A\otimes T_{BB'}\bigr)\right] + \Tr\!\left[\sigma_B\bigl(\Tr_{B'}[T_{BB'}]-M I_B\bigr)\right]\\
 &= \Tr\!\left[P_{ABB'}\Tr_{A'}[J(K)]\right]
         + M\bigl(1-\Tr[\sigma_B]\bigr) + \Tr\!\left[T_{BB'}\bigl(\sigma_B\otimes I_{B'}-\Tr_A[P_{ABB'}]\bigr)\right] \ .
\end{align*}
Since $M$ ranges over all real numbers, the infimum is finite only if $\Tr[\sigma_B]=1$. Since $T_{BB'}\ge0$ can be scaled along any rank-one projection, its coefficient must be positive semidefinite. Under these two conditions the infimum equals $\Tr[P_{ABB'}\Tr_{A'}[J(K)]]$. Maximizing over the multipliers gives the program in \eqref{eq:gamma-dual}. For strict primal feasibility, take $T_{BB'}=c I_{BB'}$ with $c>\norm{\Tr_{A'}[J(K)]}$ and $M>c d_{B'}$. The primal value is finite, so Slater's criterion gives equality of the two values and attainment of the dual maximum.
\end{proof}

We convert the above SDP into an operational interpretation in terms of channel domination by a channel with no signalling from Alice to Bob.
\begin{proposition}[Domination by a channel with no signalling from Alice to Bob]\label{prop:causal-domination}
For a completely positive map $\Phi:\mathcal L(A\otimes B)\to\mathcal L(A'\otimes B')$,
\begin{equation}\label{eq:causal-domination}
 g(J(\Phi)_{ABA'B'})=\min\{M\ge0:\Phi\le_{\rm CP}M\Omega,
 \ \Omega\text{ CPTP, no Alice-to-Bob signalling}\}.
\end{equation}
Here $\Omega$ also maps $AB$ to $A'B'$ and satisfies Definition~\ref{def:no-alice-to-bob-signalling}.
\end{proposition}
\begin{proof}
For $\Phi=0$, both sides are zero and $M=0$ is feasible with any channel $\Omega$ with no signalling from Alice to Bob. Thus we assume $\Phi$ is not the zero map. We show that the two optimizations in \eqref{eq:g} and \eqref{eq:causal-domination} can be written such that they have the same feasible values of the positive scalar $M$. To do this, we use that \eqref{eq:g} can be written as in \eqref{eq:g-reformulated-with-M}, which we restate here for reference:
\begin{align*}
 g(J(\Phi)) = \inf\{M: T_{BB'}\ge0, \Tr_{A'}[J(\Phi)_{ABA'B'}] \le I_A\otimes T_{BB'} \ ,
 &\Tr_{B'}[T_{BB'}] \le M I_B \} \ .
\end{align*}

We begin with the simple direction. Suppose $\Phi\le_{\rm CP}M\Omega$ for a channel $\Omega$ with no Alice-to-Bob signalling. Let $\mathcal N:B\to B'$ be the marginal channel on Bob's side whose existence is guaranteed by Definition~\ref{def:no-alice-to-bob-signalling}. Define $T_{BB'} \coloneq M J(\mathcal N)_{BB'}$. Tracing out $A'$ in the Choi operator inequality gives
\begin{align*}
 \Tr_{A'}[J(\Phi)_{ABA'B'}]
 &\le M\Tr_{A'}[J(\Omega)_{ABA'B'}]
 = I_A\otimes M J(\mathcal N)_{BB'}
 = I_A\otimes T_{BB'} \ .
\end{align*}
Because $\mathcal N$ is trace preserving, $\Tr_{B'}[T_{BB'}]=M I_B$.
Thus $T_{BB'}$ satisfies both constraints at the same $M$. This can be done for any feasible point, so we conclude the RHS of \eqref{eq:causal-domination} is at least the RHS of \eqref{eq:g-reformulated-with-M}.

Now we turn to the more involved direction. Let $M > 0$ and $T_{BB'}$ be feasible in \eqref{eq:g-reformulated-with-M}. We will construct a channel $\Omega$ that satisfies the required CP ordering and allows no Alice-to-Bob signalling. We begin by constructing a channel from $B$ to $B'$. Define the difference operator $0 \leq \Delta_B=M I_B-\Tr_{B'}[T_{BB'}]$. Positive semidefiniteness follows from a constraint in \eqref{eq:g-reformulated-with-M}. Choose any state $\sigma_{B'}$ and define the positive-semidefinite operator
\begin{align*}
 C_{BB'} &\coloneq T_{BB'}+\Delta_B\otimes\sigma_{B'} \ .
\end{align*}
It follows $C_{BB'}\ge T_{BB'}$, and $\Tr_{B'}[C_{BB'}]=\Tr_{B'}[T_{BB'}]+\Delta_B=M I_B$ by linearity. Thus $C_{BB'}/M$ is positive and $\Tr_{B'}[C_{BB'}/M]=I_B$. It follows that it is the Choi operator of a channel $\mathcal N:B\to B'$.

Next, we want an operator dominating $J(\Phi)_{ABA'B'}$ in the L\"{o}wner order whose marginal on $ABB'$ is $I_A\otimes C_{BB'}$ to guarantee no signalling from Alice to Bob. The inequalities $C_{BB'}\ge T_{BB'}$ and
$\Tr_{A'}[J(\Phi)_{ABA'B'}]\le I_A\otimes T_{BB'}$ give
\begin{align}\label{eq:definition-of-Xi-map}
 \Xi_{ABB'} &\coloneq I_A\otimes C_{BB'}-\Tr_{A'}[J(\Phi)_{ABA'B'}]\ge0 \ .
\end{align}
Choose any state $\tau_{A'}$ and define, with tensor factors ordered as $ABA'B'$,
\begin{align}
 Q_{ABA'B'} &\coloneq J(\Phi)_{ABA'B'}+\tau_{A'}\otimes\Xi_{ABB'} \ .
\end{align}
The added term is positive, so $Q_{ABA'B'}\ge J(\Phi)_{ABA'B'}$. Using the definition of $Q_{ABA'B'}$ and \eqref{eq:definition-of-Xi-map},
\begin{align*}
 \Tr_{A'}[Q_{ABA'B'}]
 &=\Tr_{A'}[J(\Phi)_{ABA'B'}]+\Xi_{ABB'}
 = I_A\otimes C_{BB'} \ .
\end{align*}
Tracing out $B'$ as well gives $M I_A\otimes I_B$. Hence $Q_{ABA'B'}/M$
is the Choi operator of a channel $\Omega:AB\to A'B'$. Its marginal on $ABB'$ is
$I_A\otimes J(\mathcal N)_{BB'}$, the Choi operator of $\mathcal N\circ\Tr_A$.
Thus $\Tr_{A'}\circ\Omega=\mathcal N\circ\Tr_A$, so $\Omega$ cannot signal from Alice to Bob.
Finally, $M J(\Omega)_{ABA'B'}-J(\Phi)_{ABA'B'}=Q_{ABA'B'}-J(\Phi)_{ABA'B'}\ge0$,
which gives $\Phi\le_{\rm CP}M\Omega$ as required in \eqref{eq:causal-domination}. Thus the two optimizations have the same infimum. Moreover, this infimum is attained because, in fixed finite dimensions, the Choi operators of channels with no signalling from Alice to Bob form a closed and bounded set.
\end{proof}

\begin{remark} The two completions above can be interpreted using
replacer channels $\mathcal R_{\sigma_{B'}}$ and $\mathcal R_{\tau_{A'}}$. In the first, the term
$\Delta_B\otimes\sigma_{B'}$ restores the missing trace by preparing the fixed
state $\sigma_{B'}$ on Bob's output. In the second, $\tau_{A'}\otimes\Xi_{ABB'}$
supplies the missing part of Bob's marginal channel while preparing the fixed
state $\tau_{A'}$ on Alice's output.
\end{remark}

We now give a semidefinite reformulation of the dual causal norm.
\begin{proposition}[Semidefinite formula for the dual causal norm]\label{prop:dual-sdp}
For $Z:A\otimes B\to A'\otimes B'$, the dual causal norm defined in \eqref{eq:nu} satisfies
\begin{align}\label{eq:nu-sdp}
 \bigl(\hdnorm[B\to A]{Z}\bigr)^2
 &{}=\max_{Q,T\ge0}\left\{\Tr[J(Z)Q]:
 \Tr_{A'}[Q]\le I_A\otimes T,\quad
 \Tr_{B'}[T]\le I_B\right\} \ .
\end{align}
Here $Q$ acts on $ABA'B'$ and $T$ on $BB'$. The dual minimization gives
\begin{equation}\label{eq:nu-dual}
 \bigl(\hdnorm[B\to A]{Z}\bigr)^2
 =\min_{X,Y\ge0}\left\{\Tr[Y_B]:
 I_{A'}\otimes X_{ABB'}\ge J(Z),\quad
 \Tr_A[X_{ABB'}]\le Y_B\otimes I_{B'}\right\}.
\end{equation}
\end{proposition}
\begin{proof}
The case $Z=0$ is immediate, so assume $Z \neq 0$. To recover the dual norm in \eqref{eq:nu}, we want to maximize over operators $K$ with $\hnorm[B\to A]{K}\le1$. The SDP in \eqref{eq:nu-sdp} allows $Q$ of any rank. We first show that a rank-one $Q$ attains the same maximum. Such a $Q$ is $J(K)$ for a single operator $K$, so we can then
apply Lemma~\ref{lem:factor} to its feasibility constraints. As $Z \neq 0$, the SDP in
\eqref{eq:nu-sdp} has a positive maximum: its feasible set is compact, and sufficiently small positive multiples of the identity are feasible. Take an optimizer $(Q,T)$, and define
\begin{equation}
 a:=\Tr(J(Z)Q)>0,\qquad Q(Z):=\frac{QJ(Z)Q}{a}.
\end{equation}
Using the above identities along with the fact that the Choi operator of conjugation by $Z$ is rank one, the operator $Q^{1/2}J(Z)Q^{1/2}$ is positive, rank one, and has trace $a$. Thus $Q^{1/2}J(Z)Q^{1/2} \leq aI$. By multiplying by $Q^{1/2}$ on both sides and dividing by $a$, we obtain $0\le Q(Z)\le Q$. Since $J(Z)QJ(Z)=aJ(Z)$, we have $\Tr[J(Z)Q(Z)]=a$.
Also, $Q(Z)=QJ(Z)Q/a$ has rank at most one because $J(Z)$ has rank one.
Its positive objective value rules out $Q(Z)=0$.

Define $J(K) \coloneq Q(Z)$. Such a $K$ exists as $Q(Z) = \dyad{\psi}$ for some vector $\ket{\psi}$ on $ABA'B'$. Reorder the registers and set $K = \operatorname{vec}^{-1}(\ket{\psi}_{A'B'\,AB})$. Since
$Q(Z)\le Q$, the same $T_{BB'}$ that was feasible with $Q$ satisfies
\begin{align*}
 \Tr_{A'}[J(K)] &=\Tr_{A'}[Q(Z)]\le\Tr_{A'}[Q]\le I_A\otimes T_{BB'} \ ,
 &\Tr_{B'}[T_{BB'}] &\le I_B \ .
\end{align*}
Thus $T_{BB'}$ is feasible in the infimum of Lemma~\ref{lem:factor}
for this $K$, and it gives the bound
\begin{align*}
 \hnorm[B\to A]{K}^{2} &=g(J(K))\le\norm{\Tr_{B'}[T_{BB'}]}\le1 \ .
\end{align*}
Conversely, if $\hnorm[B\to A]{K}\le1$, Lemma~\ref{lem:factor}
gives a minimizing $T_{BB'}$ with $\norm{\Tr_{B'}[T_{BB'}]}\le1$, so
$(J(K),T_{BB'})$ is feasible in \eqref{eq:nu-sdp}. The infimum is attained
because the constraint is closed and any minimizing sequence has bounded trace
by $\Tr[T_{BB'}]\le d_B\norm{\Tr_{B'}[T_{BB'}]}$.
Therefore, using \eqref{eq:choi-rank-one},
\begin{equation}
 \bigl(\hdnorm[B\to A]{Z}\bigr)^2
 =\max_{\hnorm[B\to A]{K}\le1}\Tr(J(Z)J(K))
 =\max_{\hnorm[B\to A]{K}\le1}|\Tr[Z^\dagger K]|^2,
\end{equation}
which proves \eqref{eq:nu-sdp} by the definition in \eqref{eq:nu} and, in particular, shows that the square
root of the SDP value is a norm.

To derive \eqref{eq:nu-dual}, return to the maximization in
\eqref{eq:nu-sdp}. For fixed $Z$, we maximize $\Tr[J(Z)Q]$ over
$Q,T\ge0$ subject to $\Tr_{A'}[Q]\le I_A\otimes T$ and
$\Tr_{B'}[T]\le I_B$. Introduce positive semidefinite multipliers
$X_{ABB'}$ for the first inequality and $Y_B$ for the second. The
Lagrangian is
\begin{align*}
 \mathcal L(Q,T;X,Y)
 =\Tr[J(Z)Q]+\Tr\!\left[X_{ABB'}\bigl(I_A\otimes T-\Tr_{A'}[Q]\bigr)\right]+\Tr\!\left[Y_B\bigl(I_B-\Tr_{B'}[T]\bigr)\right].
\end{align*}
Moving each partial trace to the other factor in its trace pairing
and collecting the terms in $Q$ and $T$ gives
\begin{equation}
\begin{aligned}
 \mathcal L(Q,T;X,Y)
 &=\Tr[Y_B]+\Tr\!\left[Q\bigl(J(Z)-I_{A'}\otimes X_{ABB'}\bigr)\right]
 +\Tr\!\left[T\bigl(\Tr_A[X_{ABB'}]-Y_B\otimes I_{B'}\bigr)\right].
\end{aligned}
\end{equation}
If either coefficient of $Q$ or $T$ has a positive eigenvalue,
we can take the corresponding variable to be an arbitrarily large
multiple of the associated rank-one projection and set the other variable
to zero. Thus the supremum over $Q,T\ge0$ is finite exactly when both
coefficients are negative semidefinite, which gives the two inequalities
in \eqref{eq:nu-dual}. In that case $Q=T=0$ attains the supremum
$\Tr[Y_B]$. Minimizing this value over the feasible multipliers gives
the dual program.
Both programs are strictly feasible using appropriate positive
multiples of the identity, so strong duality using Slater's criterion gives
\eqref{eq:nu-dual}.
\end{proof}

Before ending this section, we show that relaxing the constraint in the SDP for the dual causal norm gives rise to the Schatten-$1$ norm instead.
\begin{corollary}\label{cor:trace-norm-channels}
For every linear operator $Z:A\otimes B\to A'\otimes B'$,
\begin{align*}
 \norm Z_1^2
 &{}=\max_{\Omega:AB\to A'B'\ {\rm CPTP}}\Tr[J(Z)J(\Omega)] \ .
\end{align*}
\end{corollary}
\begin{proof}
Let $X=AB$ and $Y=A'B'$. We apply Proposition~\ref{prop:dual-sdp} to $Z:X\otimes\mathbf1\to Y\otimes\mathbf1$, so both of Bob's systems are trivial. In this case, $\hnorm[\mathbf1\to X]{K}=\norm K$ for every $K:X\to Y$. Indeed, taking a one-dimensional memory, $R=I_{\mathbf1}$ and $L=K$ gives the upper bound, and the reverse inequality follows from \eqref{eq:causal-elementary-bounds}. By \eqref{eq:trace-operator-duality}, the dual causal norm is therefore the trace norm. Thus, we just need to simplify the SDP in Proposition~\ref{prop:dual-sdp}.

In \eqref{eq:nu-sdp}, $T$ is now a scalar $0\leq T\leq1$ and the remaining constraint is $\Tr_Y[Q]\leq T I_X$. We may thus take $T=1$, giving
\begin{align*}
 \norm Z_1^2
 &{}=\max_{\substack{Q\geq0\\ \Tr_Y[Q]\leq I_X}}\Tr[J(Z)Q] \ .
\end{align*}
Every channel $\Omega:X\to Y$ has a feasible Choi operator $J(\Omega)$. Conversely, given any feasible $Q$, fix a state $\sigma_Y$ and set
\begin{align*}
 \widetilde Q
 &{}:=Q+\bigl(I_X-\Tr_Y[Q]\bigr)\otimes\sigma_Y \ .
\end{align*}
Then $\widetilde Q\geq Q\geq0$ and $\Tr_Y[\widetilde Q]=I_X$, so $\widetilde Q$ is the Choi operator of a channel. Since $J(Z)\geq0$, we have $\Tr[J(Z)\widetilde Q]\geq\Tr[J(Z)Q]$. Hence restricting the maximum to Choi operators of channels does not change its value. This is the promised RHS in the corollary statement, and thus completes the proof.
\end{proof}

\subsection{Tensor multiplicativity}\label{sec:tensor}
\label{sec:tensor-proof}

We now prove multiplicativity over tensor products when we group the two Alice inputs together, the two Bob inputs together, and likewise their outputs. This is the grouping we will need to establish additivity of our interpolated R\'{e}nyi QCMI quantities.
\begin{proposition}\label{prop:norm-tensor}
For maps $K_i,Z_i:A_i\otimes B_i\to A'_i\otimes B'_i$, $i=1,2$,
\begin{align}
 \hnorm[B_1B_2\to A_1A_2]{K_1\otimes K_2}
 &=\hnorm[B_1\to A_1]{K_1}\hnorm[B_2\to A_2]{K_2} \ ,\\
 \hdnorm[B_1B_2\to A_1A_2]{Z_1\otimes Z_2}
 &=\hdnorm[B_1\to A_1]{Z_1}\hdnorm[B_2\to A_2]{Z_2} \ ,\\
 \idnorm[B_1B_2\to A_1A_2]{s}{Z_1\otimes Z_2}
 &=\idnorm[B_1\to A_1]{s}{Z_1}\idnorm[B_2\to A_2]{s}{Z_2} \ ,\qquad 0\le s\le1 \ .
\end{align}
\end{proposition}
\begin{proof}
We first prove the multiplicativity of the causal norm and its dual using the SDP characterizations in Lemma \ref{lem:factor} and Proposition~\ref{prop:dual-sdp} with strong duality. The multiplicativity of the interpolation norms then follows from the multiplicativity of the causal norm and its dual, together with the complex interpolation theorem. 

First consider the SDP in \eqref{eq:nu-sdp}. If \((Q_i,T_i)\) is feasible
for its \(i\)-th instance, then \((Q_1\otimes Q_2,T_1\otimes T_2)\)
is feasible for the product instance. Indeed, tensoring inequalities
between positive operators preserves their order. The objective is the
product of the two objectives. Thus \(\hdnorm[B_1B_2\to A_1A_2]{Z_1\otimes Z_2}\ge
\hdnorm[B_1\to A_1]{Z_1}\hdnorm[B_2\to A_2]{Z_2}\). To prove the reverse inequality, take feasible pairs \((X_i,Y_i)\) in \eqref{eq:nu-dual}. Their tensor products satisfy
\begin{equation}
 I_{A'_1A'_2}\otimes(X_1\otimes X_2)
 \ge J(Z_1\otimes Z_2),\qquad
 \Tr_{A_1A_2}(X_1\otimes X_2)
 \le(Y_1\otimes Y_2)\otimes I_{B'_1B'_2}.
\end{equation}
The dual objective is \((\Tr[Y_1])(\Tr[Y_2])\). Thus, applying strong duality allows us to conclude multiplicativity.

We proceed similarly for the causal norm itself. For $K_{1}$ and $K_{2}$, we use \eqref{eq:gamma}. Note $J(K_{1})$ and $J(K_{2})$ are positive semidefinite. Let $T_{B_{1}B_{1}'}^{1}$ and $T_{B_{2}B_{2}'}^{2}$ be optimizers in \eqref{eq:gamma} for $K_{1}$ and $K_{2}$, respectively. Then $T_{B_{1}B_{1}'}^{1} \otimes T_{B_{2}B_{2}'}^{2}$ with systems re-ordered gives a feasible solution for $J(K_{1}\otimes K_{2})$, whose objective value is the product of the two minima since the operator norm is multiplicative. Taking square roots gives $\hnorm[B_1B_2\to A_1A_2]{K_1\otimes K_2} \leq \hnorm[B_1\to A_1]{K_1}\hnorm[B_2\to A_2]{K_2}$.

For the reverse inequality, use the dual SDP \eqref{eq:gamma-dual} of Lemma~\ref{lem:factor}. Let $(P^1_{A_1B_1B_1'},\sigma^1_{B_1})$ and $(P^2_{A_2B_2B_2'},\sigma^2_{B_2})$ be dual optimizers for $K_1$ and $K_2$, respectively. Then $(P^1\otimes P^2,\sigma^1\otimes\sigma^2)$ is feasible for $K_1\otimes K_2$. Indeed, tensoring the two partial-trace inequalities gives the required inequality on $B_1B_2B_1'B_2'$, and $\Tr[\sigma^1\otimes\sigma^2]=1$. Since $J(K_1\otimes K_2)=J(K_1)\otimes J(K_2)$ after reordering registers, the value attained by this pair is
\begin{align*}
 \Tr\!\left[(P^1\otimes P^2)\Tr_{A_1'A_2'}[J(K_1\otimes K_2)]\right]
 =\prod_{i=1}^2\Tr\!\left[P^i\Tr_{A_i'}[J(K_i)]\right] =\prod_{i=1}^2\hnorm[B_i\to A_i]{K_i}^2 \ .
\end{align*}
The dual maximum for $K_1\otimes K_2$ is at least this value. Taking square roots gives the reverse inequality. Thus, we conclude multiplicativity of the causal norm.

It remains to prove the equality for the interpolated norm in \eqref{eq:Ns}.
At $s=0$ this is multiplicativity of the trace norm, and at $s=1$ it is the multiplicativity of the dual causal norm proved above.
For $0<s<1$, we will apply Lemma~\ref{lem:multilinear-complex-interpolation} to the bilinear map $(Z_1,Z_2)\mapsto Z_1\otimes Z_2$. To do so, we equip the two input spaces and the output space with the trace norm at $s=0$ and the corresponding dual causal norm at $s=1$. Lemma~\ref{lem:multilinear-complex-interpolation} also requires an upper bound on the norm of $Z_1\otimes Z_2$ by a scalar $M_0$ times the product of the two input norms at $s=0$, and by $M_1$ times the corresponding product at $s=1$ (see Eq.~\eqref{eq:bound-on-individual-norms}). Because $\norm{Z_1\otimes Z_2}_1=\norm{Z_1}_1\norm{Z_2}_1$ and $\hdnorm[B_1B_2\to A_1A_2]{Z_1\otimes Z_2}=\hdnorm[B_1\to A_1]{Z_1}\hdnorm[B_2\to A_2]{Z_2}$, we can take $M_0=M_1=1$. Thus the interpolated bound has constant
$M_0^{1-s}M_1^s=1$, and we obtain
\begin{equation}
 \idnorm[B_1B_2\to A_1A_2]{s}{Z_1\otimes Z_2}
       \leq \idnorm[B_1\to A_1]{s}{Z_1}\idnorm[B_2\to A_2]{s}{Z_2}.
\end{equation}
For the reverse inequality, use the dual formula \eqref{eq:app-interpolation-duality} from Section~\ref{sec:interpolation-preliminaries}.
It expresses $\idnorm{s}{Z}$ as the supremum of $|\Tr[K^\dagger Z]|$ over the unit ball of
\begin{equation}
 \inorm[B\to A]{s}{K}:=\norm{K}_{[\norm{\cdot},\hnorm[B\to A]{\cdot}]_s}.
\end{equation}
We apply Lemma~\ref{lem:multilinear-complex-interpolation} to the same tensor product map, now using the operator norm at $s=0$ and the causal norm at $s=1$. Both are multiplicative over tensor products, so again $M_0=M_1=1$, giving
\begin{equation}
 \inorm[B_1B_2\to A_1A_2]{s}{K_1\otimes K_2}
       \leq \inorm[B_1\to A_1]{s}{K_1}\inorm[B_2\to A_2]{s}{K_2}.
\end{equation}
Thus whenever $\inorm[B_i\to A_i]{s}{K_i}\le1$ for $i=1,2$, the product $K_1\otimes K_2$ is feasible in the dual formula for $Z_1\otimes Z_2$. Evaluating the trace pairing at this product gives
\begin{align*}
 \idnorm[B_1B_2\to A_1A_2]{s}{Z_1\otimes Z_2}
 \ge \left|\Tr\!\left[(K_1\otimes K_2)^\dagger(Z_1\otimes Z_2)\right]\right|= \left|\Tr[K_1^\dagger Z_1]\right|\left|\Tr[K_2^\dagger Z_2]\right| \ .
\end{align*}
Taking the supremum over $K_1$ and $K_2$ independently gives
$\idnorm[B_1\to A_1]{s}{Z_1}\idnorm[B_2\to A_2]{s}{Z_2}$ on the right by \eqref{eq:app-interpolation-duality}. This proves the reverse inequality. Thus, the interpolated norms are multiplicative over tensor products.
\end{proof}

\subsection{Adjoints}\label{sec:norm-adjoint}
Here we establish the relation between taking the adjoint of an operator and the interpolated norms. Note that this isn't trivial: For $K:A\otimes B\to A'\otimes B'$, its adjoint is $K^\dagger:A'\otimes B'\to A\otimes B$. In the adjoint factorization, Alice sends the memory to Bob, so the direction is $A'\to B'$. This will be relevant when considering duality for the R\'enyi QCMI quantities.

\begin{lemma}[Adjoint isometry]\label{lem:adjoint}
For maps $K,Z:A\otimes B\to A'\otimes B'$,
\begin{gather}
 \lVert K^\dagger\rVert_{A'\to B'}=\lVert K\rVert_{B\to A} \label{eq:causal-adjoint} \\
 \lVert Z^\dagger\rVert_{A'\to B'}^{*}=\lVert Z\rVert_{B\to A}^{*} \label{eq:causal-dual-adjoint}
 \\
 \lVert Z^\dagger\rVert_{(A'\to B')^s}^{*}
 =\lVert Z\rVert_{(B\to A)^s}^{*},\quad 0\le s\le1.
 \label{eq:interpolation-adjoint}
\end{gather}
\end{lemma}
\begin{proof}
Taking the adjoint of a factorization of $K$ in \eqref{eq:factor-map} gives
\begin{equation}
 K^\dagger=(I_A\otimes R^\dagger)(L^\dagger\otimes I_{B'}),
 \qquad
 L^\dagger:A'\to A\otimes E,\quad
 R^\dagger:E\otimes B'\to B.
\end{equation}
By definition of the causal norm, this factorization is admissible for $\hnorm[A'\to B']{K^\dagger}$ as $L^{\dagger}$ applies to the $A'$ system first and then $R^{\dagger}$ applies to the $E$ and $B'$ systems. As $\Vert X \Vert = \Vert X^{\dagger} \Vert$, both operator norms in the factorization are unchanged, so by taking the infimum over all factorizations of $K$ we obtain $\hnorm[A'\to B']{K^\dagger}\le\hnorm{K}$. As $(K^{\dagger})^{\dagger} = K$, taking the adjoint again and using the same argument proves equality.

For the dual norm of $Z^\dagger$, the equality follows from
\begin{align*}
 \hdnorm[A'\to B']{Z^\dagger}
 {}=\sup_{K\ne0}\frac{|\Tr[(Z^\dagger)^\dagger K]|}{\hnorm[A'\to B']{K}}
 =\sup_{W\ne0}\frac{|\Tr[Z^\dagger W]|}{\hnorm{W}}
 =\hdnorm{Z} \ .
\end{align*}
The first equality is \eqref{eq:nu} for a nonzero map $K:A'\otimes B'\to A\otimes B$. The second follows by defining $W \coloneq K^{\dagger}$, so the numerator follows from $\Tr_{A'B'}[(Z^\dagger)^\dagger K]=\Tr_{A'B'}[ZW^\dagger]=\Tr_{AB}[W^\dagger Z]=\overline{\Tr_{AB}[Z^\dagger W]}$ and the denominator follows from \eqref{eq:causal-adjoint}. The final equality is again \eqref{eq:nu}.

Finally, we prove \eqref{eq:interpolation-adjoint}. As the trace norm is also invariant under taking the adjoint, the adjoint is an isometry for both norms used in \eqref{eq:Ns}. Fix $0<s<1$ and let $F$ be any admissible function in \eqref{eq:complex-interpolation-infimum} with $F(s)=Z^\dagger$.
Define $G(z) \coloneq F(\overline z)^\dagger$. This function is bounded and continuous on the strip, and each entry $G_{ij}(z)=\overline{F_{ji}(\overline z)}$ is analytic in its interior. Since $s$ is real, $G(s)=F(s)^\dagger=(Z^\dagger)^\dagger=Z$, so $G$ is admissible for the norm of $Z$. On the two boundary lines, using $\Vert Z^\dagger \Vert_{1} = \Vert Z \Vert_{1}$ and \eqref{eq:causal-dual-adjoint}, respectively, we obtain
\begin{align*}
 \norm{G(it)}_1
 &{}=\norm{F(-it)^\dagger}_1=\norm{F(-it)}_1 \ ,\\
 \hdnorm{G(1+it)}
 &{}=\hdnorm{F(1-it)^\dagger}=\hdnorm[A'\to B']{F(1-it)} \ .
\end{align*}
As $t$ ranges over $\mathbb R$, so does $-t$. Thus each boundary supremum for $G$ equals the corresponding supremum for $F$. By \eqref{eq:complex-interpolation-infimum}, $\idnorm{s}{Z}$ is at most the larger of these two suprema for $G$, and hence at most the larger of the two for $F$. Taking the infimum over all $F$ with $F(s)=Z^\dagger$ gives $\idnorm{s}{Z}\le\idnorm[A'\to B']{s}{Z^\dagger}$.
Conversely, starting with any admissible $G$ with $G(s)=Z$ and setting $F(z)=G(\overline z)^\dagger$ gives the reverse inequality by the same boundary equalities. This proves \eqref{eq:interpolation-adjoint} for $0<s<1$. At $s=0$ it is trace-norm invariance, and at $s=1$ it is
\eqref{eq:causal-dual-adjoint}. This completes the proof.
\end{proof}

\subsection{Dependence of the interpolated norm on its parameter}
\label{sec:norm-order}
We begin with the following relations between the interpolated norm and its endpoint norms. These will be useful in the subsequent analysis of the interpolated norm and its parameter.
\begin{lemma}[Dimension-dependent norm comparisons]\label{lem:interpolated-norm-comparisons}
Let $K,Z:A\otimes B\to A'\otimes B'$ and $d_A=\dim A$. For $0<s<1$,
the interpolated norm of $K$ satisfies
\begin{align}
 \inorm{s}{K}
 &{}\le \norm{K}_\infty^{1-s}\bigl(\hnorm{K}\bigr)^s
 \le \min\bigl\{d_A^s\norm{K}_\infty,\hnorm{K}\bigr\} \ . \label{eq:interpolated-norm-endpoint-bounds-causal-bounds}
\end{align}
For the dual norm,
\begin{align}
 d_A^{-s}\norm{Z}_1
 &{}\le\idnorm{s}{Z}
 \le\norm{Z}_1^{1-s}\bigl(\hdnorm{Z}\bigr)^s\le\norm Z_1 \ ,
 \label{eq:interpolated-norm-endpoint-bounds-trace-bounds}\\
 \hdnorm{Z}
 &{}\le\idnorm{s}{Z}\le d_A^{1-s}\hdnorm{Z} \ .  \label{eq:interpolated-norm-endpoint-bounds-dual-causal-bounds}
\end{align}
At $s=0$ and $s=1$, the endpoint norms of $K$ are $\norm K_\infty$ and
$\hnorm{K}$, respectively, and those of $Z$ are $\norm Z_1$ and $\hdnorm{Z}$.
The corresponding comparisons are \eqref{eq:causal-elementary-bounds} and
\eqref{eq:dual-causal-trace-bounds}.
\end{lemma}
\begin{proof}
We first prove the bounds in \eqref{eq:interpolated-norm-endpoint-bounds-causal-bounds}. This will then be used for the dual norm as it is the denominator in the dual formula \eqref{eq:app-interpolation-duality}. For $K=0$ all terms in the first set of inequalities vanish. Thus, fix $K\ne0$. For notational simplicity, write $a=\norm K_\infty$ and $b=\hnorm K$. The constant function $F(z)=K$ has boundary norms $a$ and $b$. To make the two boundary norms equal, take $F(z)=(a/b)^{z-s}K$, which still satisfies $F(s)=K$. Then for every
$t\in\mathbb R$,
\begin{align*}
 \norm{F(it)}_\infty
 &=(a/b)^{-s}a=a^{1-s}b^s \ , &
 \hnorm{F(1+it)}
 &=(a/b)^{1-s}b=a^{1-s}b^s \ .
\end{align*}
Substituting this $F$ in the infimum in \eqref{eq:app-interpolation-duality}
gives $\inorm{s}{K}\le a^{1-s}b^s$, since both boundary suprema equal
$a^{1-s}b^s$. By \eqref{eq:causal-elementary-bounds}, $a\le b\le d_A a$.
Using $b\le d_A a$ gives $a^{1-s}b^s\le d_A^s a$, and using $a\le b$
gives $a^{1-s}b^s\le b$. This proves the bounds on $\inorm{s}{K}$.

Substituting these two upper bounds for the denominator in
\eqref{eq:app-interpolation-duality} gives, respectively,
\begin{align*}
\idnorm{s}{Z}
 &\ge d_A^{-s}\sup_{K\ne0}
   \frac{|\Tr[K^\dagger Z]|}{\norm K_\infty}
   =d_A^{-s}\norm Z_1 \ ,\\
 \idnorm{s}{Z}
 &{}\ge\sup_{K\ne0}\frac{|\Tr[K^\dagger Z]|}{\hnorm K}
   =\hdnorm{Z} \ .
\end{align*}
For the first equality, we use that the trace norm is the dual norm of the operator norm. The second equality is the definition of the dual causal norm in \eqref{eq:nu}. These prove the lower bounds in \eqref{eq:interpolated-norm-endpoint-bounds-trace-bounds} and \eqref{eq:interpolated-norm-endpoint-bounds-dual-causal-bounds}.
For the upper bounds in \eqref{eq:interpolated-norm-endpoint-bounds-trace-bounds} and \eqref{eq:interpolated-norm-endpoint-bounds-dual-causal-bounds}, we use the same argument as for $K$. The bounds are immediate if $Z=0$. Otherwise, set $a=\norm Z_1$ and $b=\hdnorm{Z}$ and take $G(z)=(a/b)^{z-s}Z$. Then $G(s)=Z$ and, for every $t\in\mathbb R$,
\begin{align*}
 \norm{G(it)}_1
 &{}=(a/b)^{-s}a=a^{1-s}b^s \ ,
 & \hdnorm{G(1+it)}
 &{}=(a/b)^{1-s}b=a^{1-s}b^s \ .
\end{align*}
Since both boundary suprema equal $a^{1-s}b^s$, substituting $G$ into \eqref{eq:complex-interpolation-infimum} gives
\begin{align*}
 \idnorm{s}{Z}
 &{}\leq a^{1-s}b^s=\norm Z_1^{1-s}\bigl(\hdnorm{Z}\bigr)^s \ .
\end{align*}
To bound this product by the trace norm, use
$\hdnorm{Z}\le\norm Z_1$ from \eqref{eq:dual-causal-trace-bounds}
in the factor with exponent $s$. To bound the same product by the dual causal norm times a dimension factor, use $\norm Z_1\le d_A\hdnorm{Z}$ in the factor with exponent $1-s$. This completes the proof.
\end{proof}

\begin{lemma}[Interpolation parameter]\label{lem:interpolation-order}
For every nonzero map $Z:A\otimes B\to A'\otimes B'$, the function
\begin{equation}
 s\longmapsto\log\idnorm[B\to A]{s}{Z}
\end{equation}
is convex, nonincreasing, and continuous on $[0,1]$.
\end{lemma}
\begin{proof}
For notational simplicity, define $g(s)=\log\idnorm[B\to A]{s}{Z}$. Let $V$ be the space of linear maps $AB\to A'B'$ and write $X_s=(V,\idnorm[B\to A]{s}{\cdot})$. For $0\le s_0<s_1\le1$ and $0<t<1$, the reiteration theorem~\cite[Theorem~4.6.1]{BLinterpolation} gives
\begin{align}\label{eq:app-reiteration}
 \norm{Z}_{[X_{s_0},X_{s_1}]_t}
 &{}=\idnorm[B\to A]{(1-t)s_0+ts_1}{Z} \ ,\qquad Z\in V \ .
\end{align}
Thus, interpolating the interpolated norms gives the same norm as interpolating directly at the corresponding parameter (this is in fact \textit{the point} of the reiteration theorem). As in the proof of Lemma~\ref{lem:interpolated-norm-comparisons}, set $a=\norm{Z}_{X_{s_0}}$ and $b=\norm{Z}_{X_{s_1}}$ and take $G(z)=(a/b)^{z-t}Z$. Then $G(t)=Z$ and both boundary suprema for the pair $(X_{s_0},X_{s_1})$ equal $a^{1-t}b^t$. Thus \eqref{eq:app-reiteration} gives

\begin{align}\label{eq:interpolation-log-convexity}
 \idnorm[B\to A]{(1-t)s_0+ts_1}{Z}
 &{}\le\bigl(\idnorm[B\to A]{s_0}{Z}\bigr)^{1-t}
     \bigl(\idnorm[B\to A]{s_1}{Z}\bigr)^t \ .
\end{align}
Equality holds trivially when $s_0=s_1$ or $t\in\{0,1\}$. Since $Z\ne0$, each norm in \eqref{eq:interpolation-log-convexity} is positive. Taking logarithms preserves the inequality and gives
\begin{align*}
 g((1-t)s_{0} +ts_{1}) &= \log\idnorm[B\to A]{(1-t)s_0+ts_1}{Z} \\
 &{}\le (1-t)\log\idnorm[B\to A]{s_0}{Z}
          +t\log\idnorm[B\to A]{s_1}{Z} = (1-t)\cdot g(s_0)+t\cdot g(s_1) \ .
\end{align*}
Thus, by definition, $s\mapsto\log\idnorm[B\to A]{s}{Z}$ is convex.

By \eqref{eq:interpolated-norm-endpoint-bounds-dual-causal-bounds} in Lemma~\ref{lem:interpolated-norm-comparisons},
$\hdnorm{Z}\le\idnorm{s}{Z}$ for every $s\in[0,1]$. Taking logarithms
gives $g(1)\le g(s)$. Now, for $0\le s<t\le1$, let $\theta=(t-s)/(1-s)$, so $t=(1-\theta)s+\theta$. By convexity and the fact that $g(s) \ge g(1)$, we have
\begin{align*}
 g(t) &{}\le (1-\theta)g(s)+\theta g(1)\le g(s) \ .
\end{align*}
Thus, $s \mapsto \log\idnorm[B\to A]{s}{Z}$ is nonincreasing.

Finally, we prove continuity. Since $g$ is finite and convex on $[0,1]$, it is continuous on its relative interior $(0,1)$ by \cite[Theorem~10.1, pp.~82--83]{RockafellarConvexAnalysis}. For $0<s<1$, monotonicity gives $g(s)\le g(0)$.
Taking logarithms in the lower bound in
\eqref{eq:interpolated-norm-endpoint-bounds-trace-bounds} of Lemma~\ref{lem:interpolated-norm-comparisons}
and using $g(0)=\log\norm{Z}_1$ gives $g(s)\ge g(0)-s\log d_A$.
Combining the two inequalities gives
\begin{align*}
 0 &{}\le g(0)-g(s)\le s\log d_A \ .
\end{align*}
The upper bound tends to zero as $s\downarrow0$, so $g(s)\to g(0)$.

At the other endpoint, monotonicity gives $g(1)\le g(s)$.
Since $s=(1-s)\cdot0+s\cdot1$, convexity gives
$g(s)\le(1-s)g(0)+sg(1)$. Subtracting $g(1)$ yields
\begin{align*}
 0 &{}\le g(s)-g(1)\le(1-s)\bigl(g(0)-g(1)\bigr) \ .
\end{align*}
The upper bound tends to zero as $s\uparrow1$, so $g(s)\to g(1)$.
\end{proof}

\section{Proofs of properties of interpolated R\'{e}nyi QCMIs}\label{sec:property-proofs}

We now prove all of the items in Theorem \ref{thm:overview-properties}. Most of these properties will require appealing to properties of the operator $K^{\rm can}_{\rho}$, which we collect and prove first. 

\begin{proposition}[Properties of $K_\rho^{\rm can}$]
\label{prop:source-operator-properties}
For every state $\rho_{ABC}$, the operator $K_\rho^{\rm can}$ defined
in \eqref{eq:overview-source} has the following properties.
\begin{enumerate}
\item[(i)] Its trace norm is $\norm{K_\rho^{\rm can}}_1=1$, and its
absolute values have the marginals
\begin{align}
 \Tr_{B'C'}\bigl[|(K_\rho^{\rm can})^\dagger|\bigr]&=\rho_{ABC} \ ,&
 \Tr_{ABC}\bigl[|(K_\rho^{\rm can})^\dagger|\bigr]&=\rho_{BC}^{\mathsf T} \ ,\notag\\
 \Tr_{B'}\bigl[|K_\rho^{\rm can}|\bigr]&=\rho_{AB} \ ,&
 \Tr_{AB}\bigl[|K_\rho^{\rm can}|\bigr]&=\rho_B^{\mathsf T} \ .
 \label{eq:source-absolute-marginals}
\end{align}
The transposed marginals act on the corresponding primed spaces.

\item[(ii)] For states $\rho_{A_1B_1C_1}$ and
$\sigma_{A_2B_2C_2}$, after regrouping the local input and output spaces,
\begin{align}
 K_{\rho\otimes\sigma}^{\rm can}&{}=K_\rho^{\rm can}\otimes K_\sigma^{\rm can} \ .
 \label{eq:source-tensor-product}
\end{align}

\item[(iii)] For $X=A,B,C$, let $V_X:X\to\widehat X$
be isometries. Define $W_{ABC}=V_A\otimes V_B\otimes V_C$,
$W_{AB}=V_A\otimes V_B$, and
$\widehat\rho=W_{ABC}\rho W_{ABC}^\dagger$. Then
\begin{align}
 K_{\widehat\rho}^{\rm can}
 &{}=\bigl(W_{ABC}\otimes\overline{V_B}\otimes\overline{V_C}\bigr)
 K_\rho^{\rm can}\bigl(W_{AB}\otimes\overline{V_B}\bigr)^\dagger \ .
 \label{eq:marginal-source-isometry}
\end{align}

\item[(iv)] For fixed $A,B,C$ and fixed product bases, the
map $\rho\mapsto K_\rho^{\rm can}$ is continuous in the trace norm.
\end{enumerate}
\end{proposition}
\begin{proof}
Let $A'$ be a copy of $A$ and consider the canonical purifications
\begin{align}
 |\kappa\rangle_{ABC\,A'B'C'}:=\operatorname{vec}(\sqrt{\rho_{ABC}}) \ ,\qquad
 |\lambda\rangle_{AB\,A'B'}:=\operatorname{vec}(\sqrt{\rho_{AB}}) \ .
 \label{eq:source-canonical-purifications}
\end{align}
By \eqref{eq:overview-source}, expanding both vectors using \eqref{eq:bell-vectors} and tracing out $A'$ gives
\begin{align}
 K_\rho^{\rm can}
 &{}=\Tr_{A'}\!\left(|\kappa\rangle\langle\lambda|\right)\notag\\
 &{}=(\sqrt{\rho_{ABC}}\otimes I_{B'C'})
 \bigl(I_A\otimes\Phi_{BB'}\otimes|\Omega\rangle_{CC'}\bigr)
 (\sqrt{\rho_{AB}}\otimes I_{B'}) \ ,
 \label{eq:source-canonical-outer-product}
\end{align}
where the last equality uses $\Tr_{A'}[\Phi_{AA'}]=I_A$.

For the identities in item (i) of the proposition, we use
\begin{align}
 |K_\rho^{\rm can}|
 &=(\sqrt{\rho_{AB}}\otimes I_{B'})
   (I_A\otimes\Phi_{BB'})
   (\sqrt{\rho_{AB}}\otimes I_{B'}) \ ,\notag\\
 |(K_\rho^{\rm can})^\dagger|
 &=(\sqrt{\rho_{ABC}}\otimes I_{B'C'})
   \bigl(I_A\otimes\Phi_{BB'}\otimes
          \lvert\Omega\rangle\langle\Omega\rvert_{CC'}\bigr)
   (\sqrt{\rho_{ABC}}\otimes I_{B'C'}) \ .
 \label{eq:source-absolute-values}
\end{align}
Both right-hand sides of \eqref{eq:source-absolute-values} are positive semidefinite. Squaring them and simplifying using \eqref{eq:bell-vectors}, \eqref{eq:source-canonical-outer-product}, and $\Tr_{BC}[\rho_{ABC}]=\Tr_B[\rho_{AB}]=\rho_A$ gives $(K_\rho^{\rm can})^\dagger K_\rho^{\rm can}$ and $K_\rho^{\rm can}(K_\rho^{\rm can})^\dagger$, respectively. Equation~\eqref{eq:source-absolute-values} follows by uniqueness of the positive square root. Taking partial traces gives \eqref{eq:source-absolute-marginals}.
In particular, \eqref{eq:source-absolute-marginals} gives
$\norm{K_\rho^{\rm can}}_1=\Tr\bigl[|K_\rho^{\rm can}|\bigr]=\Tr[\rho_{AB}]=1$ as claimed.

The canonical purifications factor over tensor products, so taking the partial traces over $A'_1$ and $A'_2$ separately in \eqref{eq:source-canonical-outer-product} proves \eqref{eq:source-tensor-product}.

For an isometry $W$ and a positive semidefinite operator $\tau$,
\begin{align}
 \sqrt{W\tau W^\dagger}
 &{}=W\sqrt\tau W^\dagger \ .
 \label{eq:square-root-isometry}
\end{align}
A direct calculation using \eqref{eq:source-canonical-outer-product} gives
\eqref{eq:marginal-source-isometry}.

Finally, taking marginals and positive square roots is
continuous in fixed dimensions. Tensor products and multiplication
are also continuous, so \eqref{eq:source-canonical-outer-product} proves
continuity of $\rho\mapsto K_\rho^{\rm can}$.
\end{proof}

\subsection[Item (i) of Theorem~\ref{thm:properties}: Orders one-half and one]{Item (i) of Theorem~\ref{thm:properties}: Orders one-half and one}\label{sec:endpoints}

\begin{theorem}[Fidelity of recovery at order one-half]\label{thm:half}
Let $\rho_{ABC}$ be a finite-dimensional quantum state. Then,
\begin{equation}\label{eq:half}
 \I_{1/2}(A;C|B)_\rho=-\bits\Frec(A;C|B)_\rho.
\end{equation}
Furthermore, the limit from $\alpha>1/2$ equals this value.
\end{theorem}
\begin{proof}
By \eqref{eq:overview-recovery-sdp}, we have $\Frec(A;C|B)_\rho
 =\max_{\Omega\in\mathfrak C_{\leftarrow}}\Tr[J(K_\rho^{\rm can})J(\Omega)]$. We now want to show 
\begin{align}\label{eq:nu-for}
       \max_{\Omega\in\mathfrak C_{\leftarrow}}\Tr[J(K_\rho^{\rm can})J(\Omega)]=\left(\hdnorm[B'\to AB]{K_\rho^{\rm can}}\right)^2 \  
\end{align}
to prove \eqref{eq:half}.

To do so, apply Proposition~\ref{prop:dual-sdp} with $Z=K_\rho^{\rm can}$. For any $\Omega\in\mathfrak C_{\leftarrow}$, let $\mathcal N:B'\to B'C'$ be Bob's marginal channel and set $Q=J(\Omega)$ and $T=J(\mathcal N)$. Since $\Omega$ cannot signal from Alice to Bob and $\mathcal N$ is trace preserving,
\begin{align*}
 \Tr_{ABC}[Q] &{}=I_{AB}\otimes T \ ,
 &\Tr_{B'C'}[T] &{}=I_{B'} \ .
\end{align*}
Thus $(Q,T)$ is feasible in \eqref{eq:nu-sdp} with the same objective value, so the left-hand side of \eqref{eq:nu-for} is at most the right-hand side.

Conversely, for any feasible pair $(Q,T)$ in \eqref{eq:nu-sdp}, the construction in the proof of Proposition~\ref{prop:causal-domination} with $M=1$ gives a channel $\Omega\in\mathfrak C_{\leftarrow}$ with $Q\leq J(\Omega)$. Since $J(K_\rho^{\rm can})\geq0$, we have
\begin{align*}
 \Tr[J(K_\rho^{\rm can})Q]
 &{}\leq\Tr[J(K_\rho^{\rm can})J(\Omega)] \ .
\end{align*}
Taking the maximum over all feasible pairs $(Q,T)$ gives the reverse inequality in \eqref{eq:nu-for}. This proves \eqref{eq:half}.

To prove the final claim about the limit, note that at $\alpha=1/2$ we have $s=1$, so Definition~\ref{def:overview-qcmi} and \eqref{eq:nu-for} give
\begin{align*}
 \I_{1/2}(A;C|B)_\rho
 &{}=-2\bits\hdnorm[B'\to AB]{K_\rho^{\rm can}}
 =-\bits\Frec(A;C|B)_\rho \ .
\end{align*}
By item (i) of Proposition~\ref{prop:source-operator-properties}, $\norm{K_\rho^{\rm can}}_1=1$, so $K_\rho^{\rm can}\ne0$. As $\alpha\downarrow1/2$, we have $s\uparrow1$, and continuity then follows from continuity in $s$ of the norm as shown in Lemma~\ref{lem:interpolation-order}.
\end{proof}

\begin{theorem}\label{thm:order-one}
Let $\rho_{ABC}$ be a finite-dimensional quantum state. Then,
\begin{align}
 \lim_{\alpha\uparrow1}\I_\alpha(A;C|B)_\rho
 &{}=I(A:C|B)_\rho \ .
 \label{eq:one}
\end{align}
\end{theorem}
\begin{proof}
For $1/2<\alpha<1$, choose
\begin{align*}
 \beta&{}=\frac{\alpha}{2\alpha-1} \ ,
 &\gamma&{}=1+\frac{1-\alpha}{4\alpha} \ ,
 &\delta&{}=1+\frac{1-\alpha}{2\alpha} \ .
\end{align*}
Then $\frac{1}{\gamma-1}-\frac{1}{\delta-1}=\frac{2\alpha}{1-\alpha}$, so \eqref{eq:chain-upper-orders} holds with equality. The chain rules proved in Lemmas~\ref{lem:lower-chain-rule} and~\ref{lem:upper-chain-rule} give
\begin{align*}
 H_\beta^\uparrow(A|B)_\rho-H_\alpha^\uparrow(A|BC)_\rho
 {}\leq\I_\alpha(A;C|B)_\rho
 {}\leq H_\gamma^\uparrow(A|B)_\rho-H_\delta^\uparrow(A|BC)_\rho \ .
\end{align*}
As $\alpha\uparrow1$, the orders $\beta,\gamma,\delta$ all tend to one. By continuity of the conditional R\'enyi entropies in \eqref{eq:sandwiched-conditional-entropy} at order one, both bounds converge to $H(A|B)_\rho-H(A|BC)_\rho=I(A:C|B)_\rho$, thereby completing the claim.
\end{proof}

\subsection[Item (ii) of Theorem~\ref{thm:properties}: Positivity, entropy bounds, and faithfulness]{Item (ii) of Theorem~\ref{thm:properties}: Positivity, entropy bounds, and faithfulness}
\label{sec:proof-bounds}

\begin{proposition}[Bounds and conditional independence]\label{prop:qcmi-bounds}
Let $\rho_{ABC}$ be a finite-dimensional quantum state and let $1/2\leq\alpha\leq1$. Set $\beta=\alpha/(2\alpha-1)$ for $\alpha>1/2$ and $\beta=\infty$ for $\alpha=1/2$. Then
\begin{align*}
 0\leq\I_\alpha(A;C|B)_\rho
 &{}\leq2\min\{H_\beta(A)_\rho,H_\beta(C)_\rho\} \ .
\end{align*}
Moreover, $\I_\alpha(A;C|B)_\rho=0$ if and only if $\rho_{ABC}$ is a quantum Markov state $A$--$B$--$C$.
\end{proposition}
\begin{proof}
Applying the log-convexity in Lemma~\ref{lem:interpolation-order}
between $s=0$ and $s=1$, combined with
$\norm{K_\rho^{\rm can}}_1=1$, gives
\begin{align}
 \idnorm[B'\to AB]{s}{K_\rho^{\rm can}}
 &{}\le\norm{K_\rho^{\rm can}}_1^{1-s}
       \bigl(\hdnorm[B'\to AB]{K_\rho^{\rm can}}\bigr)^s
       =\bigl(\hdnorm[B'\to AB]{K_\rho^{\rm can}}\bigr)^s \ ,
       \qquad 0<s\le1 \ .
\end{align}
Together with the recovery identity in Theorem~\ref{thm:half},
this gives $0\le-\bits\Frec(A;C|B)_\rho\le\I_\alpha(A;C|B)_\rho$.

For the marginal entropy bounds, choose a pure extension
$\rho_{ABCD}$. We then have
\begin{align}
 \I_\alpha(A;C|B)_\rho
 &\le\I_\alpha(A;CD|B)_\rho =\I_\alpha(A;CD)_\rho \le\I_\alpha(A;BCD)_\rho=2H_\beta(A)_\rho \ ,\\[2pt]
 \I_\alpha(A;C|B)_\rho
 &\le\I_\alpha(AD;C|B)_\rho =\I_\alpha(AD;C)_\rho \le\I_\alpha(ABD;C)_\rho=2H_\beta(C)_\rho \ .
\end{align}
In both lines, the first inequality follows by data processing under the partial trace over $D$. We have added $D$ to the terminal $C$ in the first line and to the terminal $A$ in the second. Since $\rho_{ABCD}$ is pure, duality replaces the conditioning system $B$ by a trivial system. The second inequality follows by adjoining $B$ to the same terminal, again by data processing under partial trace. Proposition~\ref{prop:examples} gives the final equality for the resulting pure bipartite state.

Finally, to show that $\I_\alpha$ vanishes on quantum Markov chains,
note that by monotonicity in $\alpha$ (item (vii) of
Theorem~\ref{thm:properties}),
\begin{align}
 \I_\alpha(A;C|B)_\rho
 &{}\le\I_1(A;C|B)_\rho=I(A:C|B)_\rho \ ,
 \qquad \frac12\le\alpha\le1 \ ,
 \label{eq:ordinary-cmi-upper-bound}
\end{align}
where the equality is item (i) of Theorem~\ref{thm:properties}.
Since $I(A:C|B)_\rho=0$ on quantum Markov
chains~\cite[Theorem~6]{HJPWMarkov}
and $\I_\alpha(A;C|B)_\rho\ge0$, we conclude that
$\I_\alpha(A;C|B)_\rho=0$ on quantum Markov chains. This completes the proof.
\end{proof}

\subsection[Item (iii) of Theorem~\ref{thm:properties}: Additivity]{Item (iii) of Theorem~\ref{thm:properties}: Additivity}

\begin{proposition}[Additivity]\label{thm:additivity}
For states $\rho_{A_1B_1C_1}$ and $\sigma_{A_2B_2C_2}$
and every $\alpha\in[1/2,1]$,
\begin{align}
 \I_\alpha(A_1A_2;C_1C_2|B_1B_2)_{\rho\otimes\sigma}
 &{}=\I_\alpha(A_1;C_1|B_1)_\rho
       +\I_\alpha(A_2;C_2|B_2)_\sigma \ .
 \label{eq:information-additivity}
\end{align}
\end{proposition}
\begin{proof}
By item (ii) of Proposition~\ref{prop:source-operator-properties},
$K_{\rho\otimes\sigma}^{\rm can}=K_\rho^{\rm can}\otimes K_\sigma^{\rm can}$ after regrouping
the local input and output spaces.
Proposition~\ref{prop:norm-tensor} gives multiplicativity of the
interpolated norms. Thus, for $0<s\le1$,
\begin{align}
 \idnorm[B'_1B'_2\to A_1A_2B_1B_2]{s}{K_{\rho\otimes\sigma}^{\rm can}}
 &{}=\idnorm[B'_1\to A_1B_1]{s}{K_\rho^{\rm can}}
           \idnorm[B'_2\to A_2B_2]{s}{K_\sigma^{\rm can}} \ .
 \label{eq:source-interpolated-product}
\end{align}
Applying $-\smash{\frac{2}{s}}\log_2$ and using the definition
of $\I_\alpha$ in \eqref{eq:overview-definition} proves the claim for $\alpha<1$.
At order one this is ordinary QCMI additivity.
\end{proof}

\subsection[Item (iv) of Theorem~\ref{thm:properties}: Local isometries and continuity]{Item (iv) of Theorem~\ref{thm:properties}: Local isometries and continuity}\label{sec:invariance}

\begin{theorem}[Basis independence, local invariance, and continuity]
\label{thm:invariance}
For every $\alpha\in[1/2,1]$ and state $\rho_{ABC}$,
$\I_\alpha(A;C|B)_\rho$ is independent of the product bases
used in its definition. For $X=A,B,C$, let
$V_X:X\to\widehat X$ be isometries and define
$\widehat\rho=(V_A\otimes V_B\otimes V_C)\rho
(V_A\otimes V_B\otimes V_C)^\dagger$. Then
\begin{align}
 \I_\alpha(\widehat A;\widehat C\mid\widehat B)_{\widehat\rho}
 &{}=\I_\alpha(A;C|B)_\rho \ .
 \label{eq:information-local-isometry}
\end{align}
Let $(\rho^{(n)})_{n\ge1}$ and $\rho$ be states on
$A\otimes B\otimes C$. If $\norm{\rho^{(n)}-\rho}_1\to0$, then
\begin{align}
 \lim_{n\to\infty}\I_\alpha(A;C|B)_{\rho^{(n)}}
 &{}=\I_\alpha(A;C|B)_\rho \ .
 \label{eq:information-state-continuity}
\end{align}
\end{theorem}
\begin{proof}
By item (iii) of Proposition~\ref{prop:source-operator-properties},
$K_{\widehat\rho}^{\rm can}$ is obtained from $K_\rho^{\rm can}$ by multiplication
on the left by local isometries and on the right by adjoints of local isometries. Here the local
input spaces are $AB$ and $B'$, and the local output spaces
are $ABC$ and $B'C'$.
Using $W_{ABC}=V_A\otimes V_B\otimes V_C$ and
$W_{AB}=V_A\otimes V_B$, the four isometries in Lemma~\ref{lem:local-contractions} are
$W_{AB}$, $\overline{V_B}$, $W_{ABC}$, and
$\overline{V_B}\otimes\overline{V_C}$, respectively.
Its equality statement therefore gives
\begin{align}
 \idnorm[\widehat B'\to\widehat A\widehat B]{s}{K_{\widehat\rho}^{\rm can}}
 &{}=\idnorm[B'\to AB]{s}{K_\rho^{\rm can}} \ ,
          \qquad 0\le s\le1 \ .
 \label{eq:source-interpolated-isometry}
\end{align}
Taking $-\smash{\frac{2}{s}}\log_2$ proves
\eqref{eq:information-local-isometry} for $\alpha<1$, where
$s=(1-\alpha)/\alpha$. At $\alpha=1$, the same conclusion
follows from local-isometry invariance of QCMI.
A change of product bases is a local unitary change of coordinates;
the same norm identity proves basis independence.
Thus, the quantities $\I_\alpha$ are invariant under local
isometries and independent of the product bases.

Lastly, we prove continuity.
For each fixed $\alpha<1$, the parameter $s=(1-\alpha)/\alpha$
is fixed. The interpolated norm is continuous, as is the map
$\rho\mapsto K_\rho^{\rm can}$ by item (iv) of
Proposition~\ref{prop:source-operator-properties}.
Also, $K_\rho^{\rm can}\ne0$ because $\norm{K_\rho^{\rm can}}_1=1$ by item (i)
of Proposition~\ref{prop:source-operator-properties}, so its interpolated norm is positive.
Continuity of the logarithm and the definition of $\I_\alpha$
in \eqref{eq:overview-definition} therefore imply
that $\rho\mapsto\I_\alpha(A;C|B)_\rho$ is continuous for
each $\alpha<1$. At $\alpha=1$, this follows from continuity
of the von Neumann entropies defining QCMI.
\end{proof}

\subsection[Item (v) of Theorem~\ref{thm:properties}: Purification duality]{Item (v) of Theorem~\ref{thm:properties}: Purification duality}\label{sec:duality}

We first express the interpolated norm of $K_\rho^{\rm can}$ using a
purification. Taking the adjoint of the resulting operator and
interchanging its two local factors will then prove duality of the interpolated R\'enyi QCMI on pure states.

\subsubsection[A purified representation]{A purified representation}
\label{sec:source-representations-proof}

The following expression for the interpolated norm of $K_\rho^{\rm can}$ is used to prove
purification duality. It is also used in proving subsequent QCMI inequalities
in Section~\ref{sec:dpi} and chain rules in
Section~\ref{sec:entropy-comparison}.

Let $\rho_{ABCD}=\lvert\psi\rangle\langle\psi\rvert$ be any pure
extension of $\rho_{ABC}$.
Define the purified source operator
$K_\rho^{\rm pur}:(D\otimes C)\otimes B\to D\otimes(B\otimes C)$ by
\begin{align}
 K_\rho^{\rm pur}
 &{}:=\Tr_A\bigl(
 |\psi\rangle_{ADBC}\langle\psi|_{ADCB}\bigr) \ .
 \label{eq:purified-source}
\end{align}
The ket and bra denote the same chosen vector with
its tensor factors ordered as shown.
Let $U:DC\otimes B\to D\otimes BC$ be the unitary that exchanges
the $B$ and $C$ spaces:
\begin{align}
 U(\lvert d\rangle_D\otimes\lvert c\rangle_C\otimes\lvert b\rangle_B)
 &{}=\lvert d\rangle_D\otimes\lvert b\rangle_B\otimes\lvert c\rangle_C \ .
\end{align}
The two orders of the systems in the chosen vector satisfy
\begin{align}
 |\psi\rangle_{ADCB}
 &{}=(I_A\otimes U^\dagger)|\psi\rangle_{ADBC} \ .
 \label{eq:source-purification-reordering}
\end{align}
Consequently,
\begin{align}
 K_\rho^{\rm pur}
 &{}=\Tr_A\bigl(|\psi\rangle_{ADBC}\langle\psi|_{ADCB}\bigr)
 =\Tr_A\bigl[|\psi\rangle_{ADBC}\langle\psi|_{ADBC}(I_A\otimes U)\bigr]
 =\rho_{DBC}U \ .
 \label{eq:source-reordered-outer-product}
\end{align}
The first equality is the definition \eqref{eq:purified-source}.
The second uses the adjoint of
\eqref{eq:source-purification-reordering}.
The third uses
$\rho_{DBC}=\Tr_A\bigl[|\psi\rangle_{ADBC}\langle\psi|_{ADBC}\bigr]$
and the fact that $U$ acts only on $DBC$.
Thus $U$ accounts for the different orders of $B$ and $C$ in
the ket and bra.

\begin{proposition}[Purified representation of the interpolated norm]
\label{prop:source-representations}
For every pure extension $\rho_{ABCD}$ of $\rho_{ABC}$ and
every $0\le s\le1$,
\begin{equation}\label{eq:source-representations}
 \idnorm[B'\to AB]{s}{K_\rho^{\rm can}}
 =\idnorm[B\to DC]{s}{K_\rho^{\rm pur}}.
\end{equation}
In particular, $\norm{K_\rho^{\rm can}}_1=\norm{K_\rho^{\rm pur}}_1=1$.
The right side of \eqref{eq:source-representations} is independent
of the choice of purification.
\end{proposition}

\begin{proof}[Proof of Proposition~\ref{prop:source-representations}]
We use vectorization and uniqueness of purifications to relate
$K_\rho^{\rm can}$ and $K_\rho^{\rm pur}$.
Write $|\kappa\rangle_{ABC\,A'B'C'}=
\operatorname{vec}(\sqrt{\rho_{ABC}})$ and
$|\lambda\rangle_{AB\,A'B'}=\operatorname{vec}(\sqrt{\rho_{AB}})$
for the canonical purifications in
\eqref{eq:source-canonical-purifications}.
The systems $A',B',C'$ are copies in the chosen bases.
By \eqref{eq:vectorization-conjugation}, conjugating these vectors
conjugates the entries of the square roots. The matrix identity
$\overline M=(M^\dagger)^{\mathsf T}$, together with
$(\sqrt{\rho_X})^\dagger=\sqrt{\rho_X}$, gives
\begin{align}
 |\overline\kappa\rangle
 &{}=\operatorname{vec}(\overline{\sqrt{\rho_{ABC}}})
 =\operatorname{vec}\bigl((\sqrt{\rho_{ABC}})^{\mathsf T}\bigr) \ ,
 \notag\\
 |\overline\lambda\rangle
 &{}=\operatorname{vec}(\overline{\sqrt{\rho_{AB}}})
 =\operatorname{vec}\bigl((\sqrt{\rho_{AB}})^{\mathsf T}\bigr) \ .
 \label{eq:source-conjugate-vectorizations}
\end{align}
For $M=(\sqrt{\rho_X})^{\mathsf T}$, we have
$(M^\dagger M)^{\mathsf T}=\rho_X$.
Applying \eqref{eq:vectorization-partial-traces} therefore gives
\begin{align}
 \Tr_{ABC}\bigl(|\overline\kappa\rangle
 \langle\overline\kappa|\bigr)
 &{}=\rho_{A'B'C'} \ ,\quad
 \Tr_{AB}\bigl(|\overline\lambda\rangle
 \langle\overline\lambda|\bigr)=\rho_{A'B'} \ .
 \label{eq:source-copied-marginals}
\end{align}
Here $\rho_{A'B'C'}$ and $\rho_{A'B'}$ are the copies of
$\rho_{ABC}$ and $\rho_{AB}$ on the indicated systems.
Conjugating \eqref{eq:source-canonical-outer-product} also gives
\begin{align}
 \overline{K_\rho^{\rm can}}
 &{}=\Tr_{A'}\bigl(
 |\overline\kappa\rangle\langle\overline\lambda|
 \bigr) \ .
 \label{eq:source-vectorized-partial-trace}
\end{align}

Let $|\psi\rangle_{DA'B'C'}$ denote the chosen pure extension
with $A,B,C$ relabelled $A',B',C'$ and the tensor factors ordered
as displayed. Likewise, $|\psi\rangle_{DCA'B'}$ relabels only
$A,B$ and uses the displayed order.
These vectors reduce to $\rho_{A'B'C'}$ and $\rho_{A'B'}$,
respectively. Uniqueness of purifications
\cite[Theorem~2.12]{WatrousTQI} therefore gives partial isometries
$V_D:ABC\to D$ and $V_{DC}:AB\to DC$ such that
\begin{align}
 |\psi\rangle_{DA'B'C'}
 &{}=(V_D\otimes I_{A'B'C'})|\overline\kappa\rangle
 \ ,\quad
 |\psi\rangle_{DCA'B'}
 =(V_{DC}\otimes I_{A'B'})|\overline\lambda\rangle \ .
 \label{eq:source-purification-isometries}
\end{align}
Using Schmidt decompositions, choose $V_D$ to map
$\supp(\rho_{ABC}^{\mathsf T})$ isometrically onto
$\supp\rho_D$ and to vanish on $\ker\rho_{ABC}^{\mathsf T}$.
Similarly, choose $V_{DC}$ to map
$\supp(\rho_{AB}^{\mathsf T})$ isometrically onto
$\supp\rho_{DC}$ and to vanish on $\ker\rho_{AB}^{\mathsf T}$.
These choices give
\begin{align}
 V_D^\dagger V_D
 &=P_{ABC}^{\mathsf T} \ ,\qquad
 V_{DC}^\dagger V_{DC}=P_{AB}^{\mathsf T} \ .
 \label{eq:source-isometry-initial-supports}
\end{align}

To compare with $K_\rho^{\rm pur}$, now identify $B'$ with $B$ and
$C'$ with $C$ in the copied bases, while keeping $A'$ explicit.
Relabelling $A$ as $A'$ in
\eqref{eq:purified-source} and substituting
\eqref{eq:source-purification-isometries} gives
\begin{align}
 K_\rho^{\rm pur}
 &{}=(V_D\otimes I_{BC})
 \Tr_{A'}\bigl(|\overline\kappa\rangle\langle\overline\lambda|\bigr)
 (V_{DC}^\dagger\otimes I_B)
 =(V_D\otimes I_{BC})\overline{K_\rho^{\rm can}}(V_{DC}^\dagger\otimes I_B) \ .
 \label{eq:source-extension}
\end{align}
The first equality pulls the maps acting outside $A'$
through the partial trace; the second uses
\eqref{eq:source-vectorized-partial-trace}.
Applying the adjoint maps gives the reverse identity:
\begin{align}
 (V_D^\dagger\otimes I_{BC})K_\rho^{\rm pur}(V_{DC}\otimes I_B)
 &{}=(P_{ABC}^{\mathsf T}\otimes I_{BC})
 \overline{K_\rho^{\rm can}}(P_{AB}^{\mathsf T}\otimes I_B)
 =\overline{K_\rho^{\rm can}} \ .
 \label{eq:source-compression}
\end{align}
The first equality uses \eqref{eq:source-extension} and
\eqref{eq:source-isometry-initial-supports}.
The second holds because $|\overline\kappa\rangle$ is supported
on $\supp(\rho_{ABC}^{\mathsf T})$ in system $ABC$ and
$|\overline\lambda\rangle$ is supported on
$\supp(\rho_{AB}^{\mathsf T})$ in system $AB$.
The projections therefore leave their partial trace in
\eqref{eq:source-vectorized-partial-trace} unchanged.

Consequently,
\begin{align}
 \idnorm[B\to DC]{s}{K_\rho^{\rm pur}}
 &{}=\idnorm[B'\to AB]{s}{\overline{K_\rho^{\rm can}}}
 =\idnorm[B'\to AB]{s}{K_\rho^{\rm can}} \ .
 \label{eq:source-norm-equality}
\end{align}
The first equality follows from
Lemma~\ref{lem:local-contractions} applied to
\eqref{eq:source-extension} and \eqref{eq:source-compression}.
For the second, complex conjugation preserves the trace and
dual causal norms, and takes an admissible analytic function
$G(z)$ to $\overline{G(\overline z)}$ with the same norm bounds.

The $s=0$ case gives
\begin{equation}
 \norm{K_\rho^{\rm can}}_1=\norm{K_\rho^{\rm pur}}_1
 =\norm{\rho_{DBC}U}_1=\Tr[\rho_{DBC}]=1.
\end{equation}

Since the left side of \eqref{eq:source-representations} uses only
$\rho_{ABC}$, the equality also proves independence of the pure
extension on the right.
\end{proof}

\subsubsection[Purification duality]{Purification duality}

\begin{theorem}[Same-order purification duality]\label{thm:duality}
For every pure \(\rho_{ABCD}\),
\begin{equation}\label{eq:duality}
 \I_\alpha(A;C|B)_\rho=\I_\alpha(A;C|D)_\rho,
 \qquad \tfrac12\le\alpha\le1.
\end{equation}
\end{theorem}

\begin{proof}
Let $\rho_{ABCD}=|\psi\rangle\langle\psi|$. We will relate the two purified source operators by taking the adjoint and then apply Lemma~\ref{lem:adjoint}. For $\I_\alpha(A;C|B)_\rho$, apply
Proposition~\ref{prop:source-representations} to $\rho_{ABC}$
with $D$ as the purifying system. For $\I_\alpha(A;C|D)_\rho$,
apply it to $\rho_{ADC}$ with $B$ as the purifying system.
Write $K_B^{\rm pur}$ and $K_D^{\rm pur}$ for the corresponding purified source operators, with the subscript indicating the conditioning system.
Equation~\eqref{eq:purified-source} gives
\begin{align}
 K_B^{\rm pur}
 &{}:=\Tr_A\bigl(|\psi\rangle_{ADBC}\langle\psi|_{ADCB}\bigr)
 :DC\otimes B\longrightarrow D\otimes BC \ ,\notag\\
 K_D^{\rm pur}
 &{}:=\Tr_A\bigl(|\psi\rangle_{ABDC}\langle\psi|_{ABCD}\bigr)
 :BC\otimes D\longrightarrow B\otimes DC \ .
 \label{eq:duality-operator-definitions}
\end{align}
By Definition~\ref{def:overview-qcmi} and Proposition~\ref{prop:source-representations}, it suffices to show that the two interpolated norms agree for $s=(1-\alpha)/\alpha$ when $1/2\leq\alpha<1$.

Taking the adjoint of the first identity in
\eqref{eq:duality-operator-definitions} interchanges the ket and bra,
\begin{align}
 (K_B^{\rm pur})^\dagger
 &{}=\Tr_A\bigl(|\psi\rangle_{ADCB}\langle\psi|_{ADBC}\bigr)
 :D\otimes BC\longrightarrow DC\otimes B \ .
 \label{eq:duality-adjoint-operator}
\end{align}
Let $S_{X,Y}:X\otimes Y\to Y\otimes X$ denote the swap
$S_{X,Y}(|x\rangle_X\otimes|y\rangle_Y)
 =|y\rangle_Y\otimes|x\rangle_X$
 for unit vectors $|x\rangle_X\in X$ and $|y\rangle_Y\in Y$.
Swapping the factors $D$ and $BC$ in the domain, and $DC$ and $B$
in the codomain, gives
\begin{align}
 S_{DC,B}(K_B^{\rm pur})^\dagger S_{BC,D}
 &{}=\Tr_A\bigl[(I_A\otimes S_{DC,B})
 |\psi\rangle_{ADCB}\langle\psi|_{ADBC}
 (I_A\otimes S_{BC,D})\bigr]\notag\\
 &{}=\Tr_A\bigl(|\psi\rangle_{ABDC}\langle\psi|_{ABCD}\bigr)
 =K_D^{\rm pur} \ .
 \label{eq:duality-swapped-adjoint}
\end{align}
The first equality moves the swaps inside the partial trace,
since they act outside $A$. The second reorders the ket and bra;
the last uses the definition of $K_D^{\rm pur}$ in
\eqref{eq:duality-operator-definitions}.

The two swaps in \eqref{eq:duality-swapped-adjoint} simply reverse the order in which the two parties' systems are written. For both $K_D^{\rm pur}$ and $(K_B^{\rm pur})^\dagger$, the direction $D\to BC$ in the causal norm specifies a first map $D\to E\otimes DC$ and a second map $BC\otimes E\to B$. Thus, using the convention of Section~\ref{sec:standard-notation} for reordering tensor factors and then applying \eqref{eq:interpolation-adjoint} of Lemma~\ref{lem:adjoint}, we obtain for every $0\leq s\leq1$

\begin{align}
 \idnorm[D\to BC]{s}{K_D^{\rm pur}}
 &{}=\idnorm[D\to BC]{s}{(K_B^{\rm pur})^\dagger}
 =\idnorm[B\to DC]{s}{K_B^{\rm pur}} \ .
 \label{eq:duality-interpolated-norms}
\end{align}

This proves \eqref{eq:duality} for $1/2\leq\alpha<1$. Taking $\alpha\uparrow1$ on both sides and using the limit
\eqref{eq:one} proves the equality at $\alpha=1$.
\end{proof}

\subsection[Item (vi) of Theorem~\ref{thm:properties}: Data processing under local channels on \texorpdfstring{$A$ and $C$}{A and C}]{Item (vi) of Theorem~\ref{thm:properties}: Data processing under local channels on \texorpdfstring{$A$ and $C$}{A and C}}\label{sec:dpi}

We first prove that transferring a subsystem from either terminal
to the conditioning system cannot increase $\I_\alpha$.
Applying these inequalities to isometric extensions of the local channels,
together with the purification duality proved in
Section~\ref{sec:duality}, gives data processing at both terminals.

\begin{proposition}[Transfer to the conditioning system]
\label{prop:transfer-conditioning}
For every state $\rho_{ABCE}$ and every $1/2\le\alpha\le1$,
\begin{align}
 \I_\alpha(A;C|BE)_\rho
 &{}\le\I_\alpha(AE;C|B)_\rho \ ,
 \label{eq:transfer-first-terminal}\\
 \I_\alpha(A;C|BE)_\rho
 &{}\le\I_\alpha(A;CE|B)_\rho \ .
 \label{eq:transfer-recovered-terminal}
\end{align}
\end{proposition}

\begin{proof}
Fix $1/2<\alpha<1$, put $s=(1-\alpha)/\alpha\in(0,1)$, and
let $\rho_{ABCED}=|\psi\rangle\langle\psi|_{ABCED}$ be a
purification of $\rho_{ABCE}$.
We use the purified source representation from
Proposition~\ref{prop:source-representations}.

First we prove the norm inequality corresponding to
\eqref{eq:transfer-first-terminal}. By
\eqref{eq:source-reordered-outer-product}, the purified sources are
\begin{align}
 K_{\rm old}^{\rm pur}
 &{}:=\Tr_{AE}\bigl(|\psi\rangle_{AEDBC}\langle\psi|_{AEDCB}\bigr)
 :DC\otimes B\longrightarrow D\otimes BC \ ,
 \label{eq:transfer-first-old-source}\\
 K_{\rm new}^{\rm pur}
 &{}:=\Tr_A\bigl(|\psi\rangle_{ADBEC}\langle\psi|_{ADCBE}\bigr)
 :DC\otimes BE\longrightarrow D\otimes BEC \ .
 \label{eq:transfer-first-new-source}
\end{align}
Let $\mathsf T_E$ contract the $E$
input and $E$ output in the second local factor\footnote{This is the
partial trace over $E$. We use the notation $\mathsf T_E$ because
the tensor factors in the input and output spaces are ordered
differently.}:
\begin{align}
 \mathsf T_E(Z)
 &{}:=\sum_e
 (I_D\otimes I_B\otimes\langle e|_E\otimes I_C)
 Z(I_{DC}\otimes I_B\otimes|e\rangle_E) \ .
 \label{eq:transfer-partial-trace-definition}
\end{align}
It follows from the definitions
\eqref{eq:transfer-first-old-source}--\eqref{eq:transfer-partial-trace-definition} that
\begin{align}
 \mathsf T_E(K_{\rm new}^{\rm pur})&{}=K_{\rm old}^{\rm pur} \ .
 \label{eq:transfer-source-partial-trace}
\end{align}
The adjoint map with respect to the Hilbert--Schmidt inner
product is $\mathsf T_E^*(X)=X\otimes I_E$, with the output
factors reordered as $DBEC$.
By multiplicativity of the operator norm over tensor products,
$\mathsf T_E^*$ preserves the operator norm. It thus also contracts
the causal norm. To see this, let $L$ and $R$ be factors in
the factorization of $K$ in \eqref{eq:factor}.
For $\mathsf T_E^*(K)$, let $L$ and $R\otimes I_E$ be factors. Then the operator norms
of the factors are unchanged, so taking the infimum over
factorizations in \eqref{eq:factor} shows that the causal norm
can only contract. In summary,
\begin{align}
 \norm{\mathsf T_E^*(K)}&{}=\norm K \ ,
 &\hnorm[BE\to DC]{\mathsf T_E^*(K)}
 &{}\le\hnorm[B\to DC]{K} \ .
 \label{eq:transfer-adjoint-norm-bounds}
\end{align}
To pass to the dual norms, let
$K:DC\otimes BE\to D\otimes BEC$.
The definition of the Hilbert--Schmidt adjoint map gives
$\Tr[\mathsf T_E(K)^\dagger X]=\Tr[K^\dagger\mathsf T_E^*(X)]$
for every $X:DC\otimes B\to D\otimes BC$.
The bounds in \eqref{eq:transfer-adjoint-norm-bounds} show that $\mathsf T_E^*$ maps each unit ball
into the corresponding unit ball. Hence
\begin{align}
 \norm{\mathsf T_E(K)}_1
 &{}=\sup_{\norm X\le1}
 |\Tr[K^\dagger\mathsf T_E^*(X)]|\le\norm K_1 \ ,
 \label{eq:transfer-trace-contraction}\\
 \hdnorm[B\to DC]{\mathsf T_E(K)}
 &{}=\sup_{\hnorm[B\to DC]{X}\le1}
 |\Tr[K^\dagger\mathsf T_E^*(X)]|
 \le\hdnorm[BE\to DC]{K} \ .
 \label{eq:transfer-dual-causal-contraction}
\end{align}
We now apply these two bounds directly to the definition
of the interpolated norm as given in
\eqref{eq:complex-interpolation-infimum}. For any admissible analytic
family $F$ with $F(s)=K_{\rm new}^{\rm pur}$, the family
$G(z):=\mathsf T_E(F(z))$ is admissible and satisfies
$G(s)=K_{\rm old}^{\rm pur}$. The bound in \eqref{eq:transfer-trace-contraction} gives
$\norm{G(it)}_1\le\norm{F(it)}_1$ on the first boundary of the strip,
and the bound in \eqref{eq:transfer-dual-causal-contraction} gives
$\hdnorm[B\to DC]{G(1+it)}\le\hdnorm[BE\to DC]{F(1+it)}$
on the second. Thus every admissible family for $K_{\rm new}^{\rm pur}$
gives one for $K_{\rm old}^{\rm pur}$ with no larger boundary bounds.
Taking the infimum in \eqref{eq:complex-interpolation-infimum} gives
\begin{align}
 \idnorm[B\to DC]{s}{K_{\rm old}^{\rm pur}}
 &{}\le\idnorm[BE\to DC]{s}{K_{\rm new}^{\rm pur}} \ .
 \label{eq:transfer-first-source-norm}
\end{align}

We now prove the norm inequality corresponding to
\eqref{eq:transfer-recovered-terminal}. This requires a separate
argument because the causal norm depends on which spaces are input and which spaces are
output (recall the \hyperref[ex:causal-transmission]{examples of calculating the causal norm}). The purified sources are
\begin{align}
 K_{\rm old}^{\rm pur}
 &{}:=\Tr_A\bigl(|\psi\rangle_{ADBCE}\langle\psi|_{ADCEB}\bigr)
 :DCE\otimes B\longrightarrow D\otimes BCE \ ,\\
 K_{\rm new}^{\rm pur}
 &{}:=\Tr_A\bigl(|\psi\rangle_{ADBCE}\langle\psi|_{ADCBE}\bigr)
 :DC\otimes BE\longrightarrow D\otimes BCE \ .
\end{align}
Define the permutation $U_\pi:DC\otimes BE\to DCE\otimes B$
by $U_\pi(|d,c\rangle\otimes|b,e\rangle)
=|d,c,e\rangle\otimes|b\rangle$. Then
$K_{\rm new}^{\rm pur}=K_{\rm old}^{\rm pur}U_\pi$.
For each linear operator $K:DCE\otimes B\to D\otimes BCE$,
define $\Gamma(K):=KU_\pi$. By unitary invariance of the operator norm,
$\norm{\Gamma(K)}=\norm K$. We also have
\begin{align}
 \hnorm[BE\to DC]{\Gamma(K)}
 &{}\le\hnorm[B\to DCE]{K} \ .
 \label{eq:transfer-recovered-factorization}
\end{align}
To see this, we show how to take a factorization of $K$ to a
factorization of $\Gamma(K)$ with the same product of operator
norms, which shows that $\hnorm[BE\to DC]{\Gamma(K)}$ is a
lower bound on $\hnorm[B\to DCE]{K}$ by \eqref{eq:factor}. For clarity, we write $E_{\rm in}$ and $E_{\rm out}$ for
the distinct input and output copies of $E$, respectively, in
the factorization. Consider an arbitrary factorization as in
\eqref{eq:factor-map}:
\begin{align}
 K&{}=(L\otimes I_{BCE_{\rm out}})(I_{DCE_{\rm in}}\otimes R) \ ,
 \label{eq:transfer-original-factorization}\\
 R&{}:B\longrightarrow M\otimes BCE_{\rm out} \ ,\qquad
 L:DCE_{\rm in}\otimes M\longrightarrow D \ .
\end{align}
Define the new memory
space $N:=E_{\rm in}\otimes M$, and define
$R_{\rm new}:BE_{\rm in}\to N\otimes BCE_{\rm out}$ by
\begin{align}
 R_{\rm new}(|b\rangle_B\otimes|e\rangle_{E_{\rm in}})
 &{}:=|e\rangle_{E_{\rm in}}\otimes R|b\rangle_B \ .
 \label{eq:transfer-new-right-factor}
\end{align}
Thus $R_{\rm new}$ applies $R$ to $B$ and includes the
unchanged input $E_{\rm in}$ in the memory.
The separate register $E_{\rm out}$ is part of the output of $R$.
The map $R_{\rm new}$ is $R\otimes I_{E_{\rm in}}$ followed
by the unitary permutation from $M\otimes BCE_{\rm out}\otimes E_{\rm in}$ to
$E_{\rm in}\otimes M\otimes BCE_{\rm out}$. Consequently,
$\norm{R_{\rm new}}=\norm{R\otimes I_{E_{\rm in}}}=\norm R$.

Similarly, define $L_{\rm new}:DC\otimes N\to D$ by
\begin{align}
 L_{\rm new}(|d,c\rangle_{DC}\otimes|e,m\rangle_{E_{\rm in}M})
 &{}:=L(|d,c,e\rangle_{DCE_{\rm in}}\otimes|m\rangle_M) \ .
 \label{eq:transfer-new-left-factor}
\end{align}
This is $L$ with its input tensor factors regrouped, so
$\norm{L_{\rm new}}=\norm L$. Applying these two factors to
$|d,c\rangle_{DC}\otimes|b,e\rangle_{BE_{\rm in}}$ first applies $R$ to $B$ and
then $L$ to $DCE_{\rm in}$ and $M$. This is the definition of the action of $K U_\pi$, and hence
\begin{align}
 \Gamma(K)&{}=(L_{\rm new}\otimes I_{BCE_{\rm out}})
 (I_{DC}\otimes R_{\rm new}) \ .
 \label{eq:transfer-new-factorization}
\end{align}
This is an admissible factorization of $\Gamma(K)$ for the causal norm
with subscript $BE_{\rm in}\to DC$. We have just shown
$\norm{L_{\rm new}}\norm{R_{\rm new}}=\norm L\norm R$.
As \eqref{eq:factor} is an infimum over factorizations,
we conclude \eqref{eq:transfer-recovered-factorization}.

We next show that the adjoint of $\Gamma$ contracts the trace
norm and the dual causal norm. For
$Z:DC\otimes BE\to D\otimes BCE$ and
$X:DCE\otimes B\to D\otimes BCE$,
\begin{align}
 \Tr[Z^\dagger\Gamma(X)]
 &{}=\Tr[Z^\dagger XU_\pi]
 =\Tr[(ZU_\pi^\dagger)^\dagger X] \ .
\end{align}
By the definition of the adjoint with respect to the
Hilbert--Schmidt inner product, this gives
\begin{align}
 \Gamma^*(Z)&{}=ZU_\pi^\dagger
 :DCE\otimes B\longrightarrow D\otimes BCE \ .
 \label{eq:transfer-permutation-adjoint}
\end{align}
Unitary invariance of the trace norm therefore gives
\begin{align}
 \norm{\Gamma^*(Z)}_1
 &{}=\norm{ZU_\pi^\dagger}_1=\norm Z_1 \ .
 \label{eq:transfer-permutation-trace}
\end{align}
By \eqref{eq:transfer-recovered-factorization},
$\hnorm[B\to DCE]{X}\le1$ implies
$\hnorm[BE\to DC]{\Gamma(X)}\le1$.
Using the definition \eqref{eq:nu} and the adjoint identity above,
we obtain
\begin{align}
 \hdnorm[B\to DCE]{\Gamma^*(Z)}
 &{}=\sup_{\hnorm[B\to DCE]{X}\le1}
 |\Tr[(\Gamma^*(Z))^\dagger X]| \notag\\
 &{}=\sup_{\hnorm[B\to DCE]{X}\le1}
 |\Tr[Z^\dagger\Gamma(X)]|
 \le\hdnorm[BE\to DC]{Z} \ .
 \label{eq:transfer-permutation-dual}
\end{align}
The last inequality holds because every $\Gamma(X)$ in the
supremum belongs to the unit ball defining
$\hdnorm[BE\to DC]{Z}$. Equations~\eqref{eq:transfer-permutation-trace} and
\eqref{eq:transfer-permutation-dual} show that $\Gamma^*$ contracts
both norms in \eqref{eq:complex-interpolation-infimum}. Since
$\Gamma^*(K_{\rm new}^{\rm pur})=K_{\rm old}^{\rm pur}$, the same argument with admissible analytic families
for concluding \eqref{eq:transfer-first-source-norm} works
again, but now using $G(z):=\Gamma^*(F(z))$. We thus conclude
\begin{align}
 \idnorm[B\to DCE]{s}{K_{\rm old}^{\rm pur}}
 &{}\le\idnorm[BE\to DC]{s}{K_{\rm new}^{\rm pur}} \ .
 \label{eq:transfer-recovered-source-norm}
\end{align}
In both cases, applying $-\smash{\frac{2}{s}}\log_2$ reverses the
inequality and proves the desired comparison for $0<s<1$.
For each fixed state, taking $\alpha\downarrow1/2$ and
$\alpha\uparrow1$ in both inequalities proves the cases
$\alpha=1/2$ and $\alpha=1$, respectively, by the continuity
established in item~(i) of Theorem~\ref{thm:properties}.
\end{proof}

\begin{remark}[Direct proofs at orders one-half and one]
At $\alpha=1/2$, both inequalities also admit direct proofs by
constructing recovery channels for the fidelity of recovery.
In particular, \eqref{eq:transfer-recovered-terminal} is the weak
chain rule of Seshadreesan--Wilde
\cite[Proposition~10]{SW}.
At $\alpha=1$, both inequalities follow directly from the
ordinary QCMI chain rule and strong subadditivity; see
Wakakuwa~\cite[Section~II-C, Lemma~2]{WakakuwaNonMarkov}
for monotonicity under quantum communication to the conditioning system.
\end{remark}

We now derive data processing at both terminals from
Proposition~\ref{prop:transfer-conditioning} and the purification
duality established in Theorem~\ref{thm:duality}.

\begin{theorem}[Data processing under local channels on $A$ and $C$]\label{thm:dpi}
For every state $\rho_{ABC}$ and channels $\mathcal E:A\to A'$ and $\mathcal F:C\to C'$,
\begin{equation}\label{eq:dpi}
 \I_\alpha(A';C'|B)_{(\mathcal E\otimes\id_B\otimes\mathcal F)(\rho)}
 \le\I_\alpha(A;C|B)_\rho,
 \qquad\tfrac12\le\alpha\le1.
\end{equation}
\end{theorem}
\begin{proof}
Let $V_A:A\to A'F$ dilate $\mathcal E$,
and let $\sigma_{A'FBCD}$ be the pure state obtained by applying
$V_A$ to a purification of $\rho_{ABC}$. Then
\begin{align}
 \I_\alpha(A';C|B)_\sigma
 &{}=\I_\alpha(A';C|DF)_\sigma\\
 &{}\le\I_\alpha(A'F;C|D)_\sigma\\
 &{}=\I_\alpha(A'F;C|B)_\sigma
 =\I_\alpha(A;C|B)_\rho \ .
 \label{eq:transfer-direct-first-dpi}
\end{align}
Here the first and second equalities use purification
 duality (Theorem~\ref{thm:duality}), the inequality is
\eqref{eq:transfer-first-terminal}, and the last equality uses
local-isometry invariance \eqref{eq:information-local-isometry}.
The same argument, but using \eqref{eq:transfer-recovered-terminal},
establishes
\begin{align}
 \I_\alpha(A;C'|B)_{(\id_{AB}\otimes\mathcal F)(\rho)}
 &{}\le\I_\alpha(A;C|B)_\rho \ .
 \label{eq:transfer-direct-recovered-dpi}
\end{align}
Applying the two channel inequalities successively proves
\eqref{eq:dpi}.
\end{proof}

We can in fact use data processing and the transfer inequalities
to show that $\I_\alpha$ decreases under the following channels
that signal to the conditioning system.

\begin{corollary}[Semicausal processing with retained memory]
\label{cor:semicausal-dpi}
Let $\mathcal E:A\to A'E_A$ and
$\mathcal D:C\to C'E_C$ be channels. Define the output state
\begin{align}
 \tau_{A'E_A B C'E_C}
 &{}=(\mathcal E\otimes\id_B\otimes\mathcal D)(\rho) \ .
\end{align}
Conditioning on all three systems $B$, $E_A$, and $E_C$, we have
\begin{align}
 \I_\alpha(A';C'|BE_AE_C)_\tau
 &{}\le\I_\alpha(A;C|B)_\rho \ ,
 \qquad\tfrac12\le\alpha\le1 \ .
 \label{eq:semicausal-dpi}
\end{align}
\end{corollary}
\begin{proof}
Data processing at both terminals, followed by the two
inequalities in Proposition~\ref{prop:transfer-conditioning}, gives
\begin{align}
 \I_\alpha(A;C|B)_\rho
 &{}\ge\I_\alpha(A'E_A;C'E_C|B)_\tau
 \ge\I_\alpha(A';C'E_C|BE_A)_\tau
 \ge\I_\alpha(A';C'|BE_AE_C)_\tau \ .
\end{align}
\end{proof}

\subsection[Item (vii) of Theorem~\ref{thm:properties}: Concavity and order monotonicity]{Item (vii) of Theorem~\ref{thm:properties}: Concavity and order monotonicity}
\label{sec:order-dependence}
\label{sec:proof-cgf}

\begin{theorem}[Concavity and order monotonicity]
\label{thm:order-properties}
For every state $\rho_{ABC}$, the function
\begin{align}
 C_\rho(s)&{}:=s\I_{1/(1+s)}(A;C|B)_\rho,
 \qquad 0\le s\le1 \ ,
\end{align}
is concave and nondecreasing, with $C_\rho(0)=0$.
Consequently, $\I_\alpha(A;C|B)_\rho$ is nondecreasing and
continuous in $\alpha$ on $[1/2,1]$.
\end{theorem}
\begin{proof}
The definition of $\I_\alpha$ in \eqref{eq:overview-definition} and the identity
$\norm{K_\rho^{\rm can}}_1=1$, proved in Proposition~\ref{prop:source-operator-properties}(i),
imply
\begin{align}
 C_\rho(s)&=-2\bits\idnorm[B'\to AB]{s}{K_\rho^{\rm can}},
 \qquad C_\rho(0)=0 \ .
\end{align}
Indeed, the interpolated norm at $s=0$ is the trace norm.
Since $K_\rho^{\rm can}\ne0$, Lemma~\ref{lem:interpolation-order} applies
with $Z=K_\rho^{\rm can}$ and the grouping $B'\to AB$: the function
$s\mapsto\bits\idnorm[B'\to AB]{s}{K_\rho^{\rm can}}$ is convex and
nonincreasing on $[0,1]$. Multiplying by $-2$ reverses both
inequalities, so $C_\rho$ is concave and nondecreasing.

For $0<s<t\le1$, writing $s=(s/t)t+(1-s/t)0$ and using
concavity and $C_\rho(0)=0$ gives
\begin{align}
 C_\rho(s)&{}\ge\frac{s}{t}C_\rho(t)
 +\left(1-\frac{s}{t}\right)C_\rho(0)
 =\frac{s}{t}C_\rho(t) \ .
\end{align}
Dividing by $s$ and substituting the definition of $C_\rho$ yields
\begin{align}
 \frac{C_\rho(s)}{s}&\ge\frac{C_\rho(t)}{t},
 \qquad
 \I_{1/(1+s)}\ge\I_{1/(1+t)} \ .
\end{align}
The change of variables $\alpha=1/(1+s)$ reverses order and maps $(0,1]$ onto
$[1/2,1)$. Thus, for $1/2\le\alpha<\beta<1$, taking
$s=(1-\beta)/\beta<t=(1-\alpha)/\alpha$ gives
$\I_\beta\ge\I_\alpha$. This proves that $\I_\alpha$ is
nondecreasing on $[1/2,1)$; the order-one limit extends the
inequality to $\beta=1$.
Continuity of the interpolated norm gives continuity for
$1/2\le\alpha<1$, and item (i) of Theorem~\ref{thm:properties}
supplies the order-one limit.
\end{proof}

\subsection{Proofs of the chain-rule bounds}\label{sec:entropy-comparison}
Here we prove the chain rules for R\'enyi conditional mutual information in item~(viii) of Theorem~\ref{thm:overview-properties}. The lower bound follows from establishing a norm inequality using multilinear interpolation.

\subsubsection{Proof of the lower chain rule}
\label{sec:entropy-comparison-proof}

Fix $1/2<\alpha<1$, set $s=(1-\alpha)/\alpha$ and
$\beta=\alpha/(2\alpha-1)$, and choose a purification
$|\psi\rangle_{ABCD}$ of $\rho_{ABC}$. Recall the operator
\begin{align*}
 K_\rho^{\rm pur}
 &{}=\Tr_A\bigl(|\psi\rangle_{ADBC}\langle\psi|_{ADCB}\bigr) \ .
\end{align*}
The ket and bra are the same vector with their registers ordered
so that $K_\rho^{\rm pur}$ maps $DC\otimes B$ to $D\otimes BC$.
By Proposition~\ref{prop:source-representations},
$\I_\alpha(A;C|B)_\rho=-(2/s)\log_2\idnorm[B\to DC]{s}{K_\rho^{\rm pur}}$.
Conditional entropy duality \cite[Theorem~10]{MLDSFT} gives
$-H_\alpha^\uparrow(A|BC)_\rho=H_\beta^\uparrow(A|D)_\psi$.
Thus the lower chain rule is equivalent to
\begin{align}
 \idnorm[B\to DC]{s}{K_\rho^{\rm pur}}
 &{}\le 2^{-\frac{s}{2}H_\beta^\uparrow(A|B)_\rho}\,
               2^{-\frac{s}{2}H_\beta^\uparrow(A|D)_\psi} \ .
 \label{eq:lower-chain-target}
\end{align}

The first term on the right depends on the $AB$ marginal, and
the second on the $AD$ marginal. We use the vectorization
from \eqref{eq:vectorization-definition} in the fixed product bases,
identifying the copied column registers with the corresponding registers
of $\psi$. Let $X_0:DC\to AB$ and $Y_0:BC\to AD$ be the unique operators satisfying
\begin{align}
 \operatorname{vec}(X_0)&{}=|\psi\rangle_{ABDC} \ ,
 &\operatorname{vec}(Y_0)&{}=|\psi\rangle_{ADBC} \ .
 \label{eq:lower-chain-matrix-entries}
\end{align}
By \eqref{eq:vectorization-partial-traces}, tracing out $DC$ and $BC$, respectively, gives
\begin{align*}
 X_0X_0^\dagger&{}=\rho_{AB} \ ,&
 Y_0Y_0^\dagger&{}=\rho_{AD} \ .
\end{align*}
We use a subscript on $\operatorname{vec}$ to specify the order of the registers after vectorization. In particular, reordering the registers of $\operatorname{vec}(X_0)$ from $ABDC$ to $ADCB$ gives
\begin{align}
 K_\rho^{\rm pur}
 &{}=\Tr_A\bigl(\operatorname{vec}_{ADBC}(Y_0)\,
             \operatorname{vec}_{ADCB}(X_0)^\dagger\bigr) \ .
 \label{eq:lower-chain-vectorized-source}
\end{align}

Consider the term involving $H_\beta^\uparrow(A|B)_\rho$.
Its definition introduces a reference state $\sigma_B$. Since
$X_0X_0^\dagger=\rho_{AB}$, we have
\begin{align*}
 \norm{(I_A\otimes\sigma_B^{-s/2})X_0}_{2\beta}^2
 &{}=\norm{(I_A\otimes\sigma_B^{-s/2})\rho_{AB}
                   (I_A\otimes\sigma_B^{-s/2})}_\beta \ .
\end{align*}
Substituting $s=(\beta-1)/\beta$ into
\eqref{eq:sandwiched-conditional-entropy} therefore gives
\begin{align}
 2^{-\frac{s}{2}H_\beta^\uparrow(A|B)_\rho}
 &{}=\inf_{\sigma_B}\norm{(I_A\otimes\sigma_B^{-s/2})X_0}_{2\beta} \ .
 \label{eq:lower-chain-B-infimum}
\end{align}
Here the infimum can be taken over full-rank density operators.
To obtain the matrix on the right while keeping $X_0$ in the
definition of $K_\rho^{\rm pur}$, write
\begin{align*}
 X_0
 &{}=(I_A\otimes\sigma_B^{s/2})
              \bigl[(I_A\otimes\sigma_B^{-s/2})X_0\bigr] \ .
\end{align*}
The positive power has $\norm{\sigma_B^{s/2}}_{2/s}=1$ since
$\Tr[\sigma_B]=1$. The same calculation on $D$, using $Y_0Y_0^\dagger=\rho_{AD}$
and a reference state $\tau_D$, gives the second term in
\eqref{eq:lower-chain-target}. It remains to bound the norm of $K_\rho^{\rm pur}$
for each choice of the two reference states. We do this by applying Lemma~\ref{lem:multilinear-complex-interpolation} to a trace-norm bound at $s=0$ and a dual causal
norm bound at $s=1$.

\begin{lemma}[Bound for fixed reference states]
\label{lem:lower-chain-interpolation}
For $0<s<1$, set $\beta=1/(1-s)$. For any full-rank density
operators $\sigma_B$ and $\tau_D$,
\begin{align}
 \idnorm[B\to DC]{s}{K_\rho^{\rm pur}}
 &{}\le \norm{(I_A\otimes\sigma_B^{-s/2})X_0}_{2\beta}\,
              \norm{(I_A\otimes\tau_D^{-s/2})Y_0}_{2\beta} \ .
 \label{eq:lower-chain-two-weights}
\end{align}
\end{lemma}

\begin{proof}
At a high level, the idea is to find a generalization of $K_\rho^{\rm pur}$ that depends on the two reference states, and then apply the multilinear interpolation theorem to this generalized map.  To that end, for a full-rank reference state $\sigma_B$, write $X_0=(I_A\otimes S)X$
by taking $S=\sigma_B^{s/2}$ and $X=(I_A\otimes\sigma_B^{-s/2})X_0$. Likewise, for $\tau_D$, write $Y_0=(I_A\otimes T)Y$ by taking $T=\tau_D^{s/2}$ and $Y=(I_A\otimes\tau_D^{-s/2})Y_0$.
Motivated by \eqref{eq:lower-chain-vectorized-source}, define
\begin{align}
 \Phi(X,Y,S,T)
 &{}:=\Tr_A\Bigl(
    \operatorname{vec}_{ADBC}\bigl((I_A\otimes T)Y\bigr)\,
    \operatorname{vec}_{ADCB}\bigl((I_A\otimes S)X\bigr)^\dagger
    \Bigr) \ ,
 \label{eq:lower-chain-weighted-source}
\end{align}
where we allow $X$, $Y$, $S$, and $T$ to vary independently. This is our generalization of $K_\rho^{\rm pur}$ with the reference states abstracted to operators. To apply Lemma~\ref{lem:multilinear-complex-interpolation} to $\Phi$, we first prove the two endpoint estimates.

At $s=0$, $\idnorm[B\to DC]{0}{\cdot}=\norm{\cdot}_1$, so our goal is to bound the trace norm of $\Phi(X,Y,S,T)$. For $|x\rangle$ on $ADCB$, $|y\rangle$ on $ADBC$, and
$K:DC\otimes B\to D\otimes BC$, the partial trace satisfies
\begin{align}
 \Tr\bigl[(\Tr_A\bigl[|y\rangle\langle x|\bigr])^\dagger K\bigr]
 &{}=\Tr\bigl[|x\rangle\langle y|(I_A\otimes K)\bigr]
 =\langle y|(I_A\otimes K)|x\rangle \ .
 \label{eq:lower-chain-partial-trace}
\end{align}
First multiply $X$ by $I_A\otimes S$ on the left, and multiply
$Y$ by $I_A\otimes T$ on the left. Vectorizing the resulting matrices gives the two vectors
\begin{equation}\label{eq:lower-chain-weighted-vectors}
\begin{aligned}
 |x\rangle&{}=\operatorname{vec}_{ADCB}\big[(I_A\otimes S)X\big] \ ,&
 |y\rangle&{}=\operatorname{vec}_{ADBC}\big[(I_A\otimes T)Y\big] \ .
\end{aligned}
\end{equation}
Equation~\eqref{eq:lower-chain-weighted-source} now reads
$\Phi(X,Y,S,T)=\Tr_A(|y\rangle\langle x|)$. Substituting these vectors
into \eqref{eq:lower-chain-partial-trace} gives
\begin{align}
 \Tr(\Phi(X,Y,S,T)^\dagger K)
 &{}=\langle y|(I_A\otimes K)|x\rangle \ .
 \label{eq:lower-chain-matrix-element}
\end{align}
For $\norm K\le1$, apply Cauchy--Schwarz to the two vectors
$|y\rangle$ and $(I_A\otimes K)|x\rangle$, then use the definition of
the operator norm to bound the norm of the second vector.
\begin{align*}
 |\langle y|(I_A\otimes K)|x\rangle|
 {}\le \norm{y}\,\norm{(I_A\otimes K)|x\rangle}
 {}\le \norm{y}\,\norm{I_A\otimes K}\,\norm{x}
 \le \norm{y}\,\norm{x} \ .
\end{align*}
The last step uses $\norm{I_A\otimes K}=\norm K\le1$.
Vectorization preserves the Hilbert--Schmidt norm, so using \eqref{eq:lower-chain-weighted-vectors} gives
\begin{align*}
 |\Tr(\Phi(X,Y,S,T)^\dagger K)|
 &{}\le \norm{(I_A\otimes T)Y}_2\,\norm{(I_A\otimes S)X}_2 \ .
\end{align*}

If $P:H_1\to H_2$ and $M:H_2\to H_3$, then, by \cite[Eq.~(1.175)]{WatrousTQI} with $p=2$,
$\norm{MP}_2\le\norm M\norm P_2$. Applying this inequality to each term gives
\begin{align*}
 \norm{(I_A\otimes T)Y}_2
 &{}\le \norm T\norm Y_2 \ ,&
 \norm{(I_A\otimes S)X}_2
 &{}\le \norm S\norm X_2 \ .
\end{align*}
Combining the above bounds and using trace-norm duality gives
\begin{align}\label{eq:upper-bound-trace-norm-in-chain-rule-lowerbound}
 \norm{\Phi(X,Y,S,T)}_1
 &{}=\sup_{\norm K\le1}|\Tr(\Phi(X,Y,S,T)^\dagger K)|
 \le \norm X_2\norm Y_2\norm S\norm T \ .
\end{align}

At $s=1$, $\idnorm[B\to DC]{1}{\cdot}=\hdnorm[B\to DC]{\cdot}$, so our goal is to bound the dual causal norm of $\Phi(X,Y,S,T)$. To bound this dual norm, take a factorization of $K$ as in
\eqref{eq:factor-map},
\begin{align*}
 K&{}=(L\otimes I_{BC})(I_{DC}\otimes R) \ ,&
 R&{}:B\to E\otimes BC \ ,&
 L&{}:DC\otimes E\to D \ .
\end{align*}
By the definition of vectorization in \eqref{eq:vectorization-definition},
left multiplication of $X$ by $I_A\otimes S$ acts on the $B$ register of
$\operatorname{vec}_{ADCB}(X)$. Likewise, left multiplication of $Y$
by $I_A\otimes T$ acts on the $D$ register of $\operatorname{vec}_{ADBC}(Y)$.
Thus the vectors in \eqref{eq:lower-chain-weighted-vectors} satisfy
\begin{align*}
 |x\rangle{}=(I_A\otimes I_{DC}\otimes S)\operatorname{vec}_{ADCB}(X) \ ,\quad
 \langle y|{}=\operatorname{vec}_{ADBC}(Y)^\dagger
                 (I_A\otimes T^\dagger\otimes I_{BC}) \ .
\end{align*}
Substituting these into $\langle y|(I_A\otimes K)|x\rangle$
in \eqref{eq:lower-chain-matrix-element}, we obtain
\begin{align*}
& \operatorname{vec}_{ADBC}(Y)^\dagger (I_A\otimes T^\dagger\otimes I_{BC})(I_A\otimes K)(I_A\otimes I_{DC}\otimes S) \operatorname{vec}_{ADCB}(X)\\
 &= \operatorname{vec}_{ADBC}(Y)^\dagger \left(I_A\otimes\bigl[(T^\dagger\otimes I_{BC})K(I_{DC}\otimes S)\bigr]\right) \operatorname{vec}_{ADCB}(X) \ .
\end{align*}
Our interest is then simplifying the term in parentheses. To this end, we substitute $K=(L\otimes I_{BC})(I_{DC}\otimes R)$ and group terms to find
\begin{align*}
 (T^\dagger\otimes I_{BC})K(I_{DC}\otimes S) {}=\bigl[(T^\dagger L)\otimes I_{BC}\bigr]
             \bigl[I_{DC}\otimes(RS)\bigr] \ .
\end{align*}
To bound the resulting matrix element, vectorize
$T^\dagger L:DC\otimes E\to D$ and apply $X:DC\to AB$ to its $DC$
register. Similarly, vectorize $(RS)^\dagger:E\otimes BC\to B$ and
apply $Y:BC\to AD$ to its $BC$ register. Using the vectorization
of \eqref{eq:vectorization-definition}, these vectors are
\begin{align*}
 |\ell\rangle
 &{}:=(I_D\otimes X\otimes I_E)\operatorname{vec}(T^\dagger L) \ ,\\
 |r\rangle
 &{}:=(I_B\otimes I_E\otimes Y)\operatorname{vec}\bigl((RS)^\dagger\bigr) \ .
\end{align*}
Their registers occur in the orders $DABE$ and $BEAD$,
respectively. Reordering both to $ADBE$, we claim that
\begin{align}
 \Tr\bigl(\Phi(X,Y,S,T)^\dagger K\bigr)
 &{}=\langle r|\ell\rangle \ 
 \label{eq:lower-chain-two-vector-overlap}
\end{align}
as we will now prove.

Both sides of \eqref{eq:lower-chain-two-vector-overlap} are linear in $T^\dagger L:DC\otimes E\to D$ and $RS:B\to E\otimes BC$ separately. It therefore suffices to verify the identity for every pair of basis operators. Let $u$ and $v$ index basis vectors of $DC$ and $BC$, respectively, and take
\begin{align*}
 T^\dagger L&{}=|d\rangle\langle u|\otimes\langle e| \ ,&
 RS&{}=|e'\rangle\otimes|v\rangle\langle b| \ .
\end{align*}
Apply the two maps in order to a basis vector
$|u'\rangle_{DC}\otimes|b'\rangle_B$. The first map gives
\begin{align*}
 (I_{DC}\otimes RS)(|u'\rangle\otimes|b'\rangle)
 &{}=\langle b|b'\rangle\,
 |u'\rangle_{DC}\otimes|e'\rangle_E\otimes|v\rangle_{BC} \ .
\end{align*}
The second map acts on $DC$ and $E$ and leaves $BC$ unchanged. On
the three basis registers its action is
\begin{align*}
 \bigl((T^\dagger L)\otimes I_{BC}\bigr)
 (|u'\rangle\otimes|e'\rangle\otimes|v\rangle)
 &{}=\langle u|u'\rangle\langle e|e'\rangle\,
 |d\rangle_D\otimes|v\rangle_{BC} \ .
\end{align*}
Multiplying by $\langle b|b'\rangle$ from the first step,
the output is
$\delta_{e,e'}\langle u,b|u',b'\rangle\,|d,v\rangle$.
Since this holds for every input basis vector,
\begin{align*}
 \bigl((T^\dagger L)\otimes I_{BC}\bigr)(I_{DC}\otimes RS)
 &{}=\delta_{e,e'}\,|d,v\rangle\langle u,b| \ .
\end{align*}
Tensoring this operator with $I_A$ and taking its matrix element
between $\operatorname{vec}_{ADBC}(Y)$ and $\operatorname{vec}_{ADCB}(X)$ gives
\begin{align*}
 &\delta_{e,e'}\,
 \Big\langle (I_A\otimes\langle d|)Y|v\rangle,\,
             (I_A\otimes\langle b|)X|u\rangle\Big\rangle \ .
\end{align*}
Note the inner product is the standard one as both vectors lie in $\mathcal H_A$.
On the other hand, $|\ell\rangle$ in order $DABE$ is
$|d\rangle\otimes X|u\rangle\otimes|e\rangle$, and $|r\rangle$
in order $BEAD$ is $|b\rangle\otimes|e'\rangle\otimes Y|v\rangle$.
Taking their inner product register by register gives the same expression. Thus, we have verified \eqref{eq:lower-chain-two-vector-overlap} for every pair of basis operators, and hence for arbitrary $T^\dagger L$ and $RS$.

As in the trace-norm estimate \eqref{eq:upper-bound-trace-norm-in-chain-rule-lowerbound},
Cauchy--Schwarz and the Hilbert--Schmidt norm of the vectorized operators give
\begin{align*}
 |\langle r|\ell\rangle|
 &{}\le \norm r\,\norm\ell
 \le \norm Y\norm{RS}_2\,\norm X\norm{T^\dagger L}_2 \ .
\end{align*}
Applying the same Schatten norm inequality as before, then taking
the infimum of $\norm R\norm L$ over factorizations of $K$ and using
duality \eqref{eq:nu}, gives
\begin{align*}
 \hdnorm[B\to DC]{\Phi(X,Y,S,T)}
 &{}\le\norm X\norm Y\norm S_2\norm T_2 \ .
\end{align*}

Lemma~\ref{lem:multilinear-complex-interpolation}
requires complex linearity in each variable. The definition of $\Phi$ given in \eqref{eq:lower-chain-weighted-source} involves $X$ and $S$ being inside an adjoint, so multiplying either by $\lambda$ multiplies $\Phi$ by $\overline\lambda$. We therefore take $X$ and $S$ in
their \textit{conjugate} matrix spaces (the space with the same matrices,
addition, and norm, but with scalar multiplication defined by
$\lambda\cdot M:=\overline\lambda M$). With this convention $\Phi$ is
complex-linear in $X$ and $S$, as it already is in $Y$ and $T$, so the
interpolation theorem applies to the two estimates.

For clarity, before applying the interpolation theorem, we summarize the pairs of norms for each operator in the following table. We specify the matrix and the two norms at the endpoints $s=0$ and $s=1$.
\begin{align}
\begin{array}{lcc}
 \text{Matrix} & \text{Norm at }s=0 & \text{Norm at }s=1 \\ \hline
 X:DC\to AB & \norm{\cdot}_2 & \norm{\cdot}_\infty \\
 Y:BC\to AD & \norm{\cdot}_2 & \norm{\cdot}_\infty \\
 S:B\to B   & \norm{\cdot}_\infty & \norm{\cdot}_2 \\
 T:D\to D   & \norm{\cdot}_\infty & \norm{\cdot}_2 \\
 \Phi(X,Y,S,T):DCB\to DBC & \norm{\cdot}_1 & \hdnorm[B\to DC]{\cdot}
\end{array}
\end{align}
At each endpoint, the multilinear norm of $\Phi$ is the supremum of
the output norm when each input lies in its corresponding unit ball.
At $s=0$, take $\norm X_2,\norm Y_2,\norm S_\infty,\norm T_\infty\le1$.
Then \eqref{eq:upper-bound-trace-norm-in-chain-rule-lowerbound} gives
\begin{align}
 \norm{\Phi(X,Y,S,T)}_1
 &\le \norm X_2\norm Y_2\norm S_\infty\norm T_\infty \le 1\ . \notag
\end{align}
At $s=1$, take $\norm X_\infty,\norm Y_\infty,\norm S_2,\norm T_2\le1$.
The dual causal norm estimate gives
\begin{align}
 \hdnorm[B\to DC]{\Phi(X,Y,S,T)}
 &\le \norm X_\infty\norm Y_\infty\norm S_2\norm T_2 \le 1\ . \notag
\end{align}
Taking the supremum over the indicated inputs at each endpoint gives
a bound of one in both cases. Thus we may apply
Lemma~\ref{lem:multilinear-complex-interpolation} with $F=\Phi$,
the five pairs in the table, and $M_0=M_1=1$. Writing each pair in terms of its two norms as in
\eqref{eq:Ns}, we obtain
\begin{align}
 &\norm{\Phi(X,Y,S,T)}_{[\norm{\cdot}_1,\hdnorm[B\to DC]{\cdot}]_s}  \notag\\
 &\quad\le
 \norm{X}_{[\norm{\cdot}_2,\norm{\cdot}_\infty]_s}
 \norm{Y}_{[\norm{\cdot}_2,\norm{\cdot}_\infty]_s}
 \norm{S}_{[\norm{\cdot}_\infty,\norm{\cdot}_2]_s}
 \norm{T}_{[\norm{\cdot}_\infty,\norm{\cdot}_2]_s}\ . \notag
\end{align}
For the $r_0$- and $r_1$-Schatten norms on each space, the interpolated norm is the Schatten $r$-norm, where $1/r=(1-s)/r_0+s/r_1$ and $1/\infty=0$. Thus the first four rows give
\begin{align}
 X,Y:\qquad \frac1p &= \frac{1-s}{2}+\frac{s}{\infty}
                      =\frac{1-s}{2}\ , & p&=\frac{2}{1-s}=2\beta\ , \notag\\
 S,T:\qquad \frac1q &= \frac{1-s}{\infty}+\frac{s}{2}
                      =\frac{s}{2}\ , & q&=\frac{2}{s}\ . \notag
\end{align}
For the output row, the interpolated norm is precisely
$\idnorm[B\to DC]{s}{\cdot}$ by \eqref{eq:Ns}.
Substituting these norms into the preceding bound gives
\begin{align}
 \idnorm[B\to DC]{s}{\Phi(X,Y,S,T)}
 &{}\le \norm X_p\norm Y_p\norm S_q\norm T_q \ .
 \label{eq:lower-chain-interpolation}
\end{align}
In \eqref{eq:lower-chain-interpolation}, take
\begin{align}
 X&=(I_A\otimes\sigma_B^{-s/2})X_0 \ ,\quad S=\sigma_B^{s/2} \ ,\quad Y=(I_A\otimes\tau_D^{-s/2})Y_0 \ ,\quad T=\tau_D^{s/2}\ . \notag
\end{align}
Since the reference states have full rank,
\begin{align}
 (I_A\otimes S)X&=(I_A\otimes\sigma_B^{s/2}\sigma_B^{-s/2})X_0=X_0 \ ,\quad (I_A\otimes T)Y=(I_A\otimes\tau_D^{s/2}\tau_D^{-s/2})Y_0=Y_0\ . \notag
\end{align}
Thus \eqref{eq:lower-chain-weighted-source} gives
$\Phi(X,Y,S,T)=\Tr_A\bigl(\operatorname{vec}_{ADBC}(Y_0)
\operatorname{vec}_{ADCB}(X_0)^\dagger\bigr)=K_\rho^{\rm pur}$.
With $p=2\beta$ and $q=2/s$, \eqref{eq:lower-chain-interpolation} becomes
\begin{align}
 \idnorm[B\to DC]{s}{K_\rho^{\rm pur}}
 &\le \norm{(I_A\otimes\sigma_B^{-s/2})X_0}_{2\beta}\,
       \norm{(I_A\otimes\tau_D^{-s/2})Y_0}_{2\beta}\,
       \norm{\sigma_B^{s/2}}_{2/s}\,\norm{\tau_D^{s/2}}_{2/s}\ . \notag
\end{align}
The last two norms are
$\norm{\sigma_B^{s/2}}_{2/s}=(\Tr[\sigma_B])^{s/2}=1$ and
$\norm{\tau_D^{s/2}}_{2/s}=(\Tr[\tau_D])^{s/2}=1$.
In total, this shows \eqref{eq:lower-chain-two-weights} and completes the proof.
\end{proof}

\begin{lemma}[Lower chain rule]\label{lem:lower-chain-rule}
Let \(\rho_{ABC}\) be a state and \(1/2\le\alpha\le1\). Set
\(\beta=\alpha/(2\alpha-1)\) for \(\alpha>1/2\) and \(\beta=\infty\)
for \(\alpha=1/2\). Then
\[
 H_\beta^\uparrow(A|B)_\rho-H_\alpha^\uparrow(A|BC)_\rho
 \le \I_\alpha(A;C|B)_\rho .
\]
\end{lemma}

\begin{proof}
Fix $1/2<\alpha<1$ and set $s=(1-\alpha)/\alpha$, so that
$\beta=1/(1-s)$. Let $|\psi\rangle_{ABCD}$ be the purification of $\rho_{ABC}$
used to define $K_\rho^{\rm pur}$ and the matrices $X_0$ and $Y_0$ in \eqref{eq:lower-chain-matrix-entries}. Writing
$\psi_{ABCD}=|\psi\rangle\langle\psi|$, we have
$\Tr_D[\psi_{ABCD}]=\rho_{ABC}$. The state in
$H_\beta^\uparrow(A|D)_\psi$ is its marginal
$\psi_{AD}=\Tr_{BC}[\psi_{ABCD}]$.
For every pair of full-rank density operators
$\sigma_B$ and $\tau_D$, Lemma~\ref{lem:lower-chain-interpolation} gives
\begin{align}
 \idnorm[B\to DC]{s}{K_\rho^{\rm pur}}
 &{}\le \norm{(I_A\otimes\sigma_B^{-s/2})X_0}_{2\beta}\,
              \norm{(I_A\otimes\tau_D^{-s/2})Y_0}_{2\beta} \ . \notag
\end{align}
Taking the infimum over these reference states gives
\begin{align}
 \idnorm[B\to DC]{s}{K_\rho^{\rm pur}}
 &{}\le \inf_{\sigma_B,\tau_D}
       \left(\norm{(I_A\otimes\sigma_B^{-s/2})X_0}_{2\beta}\,
             \norm{(I_A\otimes\tau_D^{-s/2})Y_0}_{2\beta}\right) \notag\\
 &{}= \left(\inf_{\sigma_B}
             \norm{(I_A\otimes\sigma_B^{-s/2})X_0}_{2\beta}\right)
       \left(\inf_{\tau_D}
             \norm{(I_A\otimes\tau_D^{-s/2})Y_0}_{2\beta}\right) \notag\\
 &{}= 2^{-\frac{s}{2}H_\beta^\uparrow(A|B)_\rho}\,
             2^{-\frac{s}{2}H_\beta^\uparrow(A|D)_\psi} \ . \notag
\end{align}
The inequality holds because the left-hand side is independent of
both reference states. The first equality uses the fact that the two norms
are nonnegative and that $\sigma_B$ and $\tau_D$ can be chosen independently
to approach their respective infima. The second equality
uses \eqref{eq:lower-chain-B-infimum} for $X_0$ and the same identity
for $Y_0$ with $D$ in place of $B$, since $Y_0Y_0^\dagger=\psi_{AD}$.

Taking logarithms yields
\begin{align}
 \I_\alpha(A;C|B)_\rho
 &{}= -\frac{2}{s}\log_2\idnorm[B\to DC]{s}{K_\rho^{\rm pur}} \notag\\
 &{}\ge H_\beta^\uparrow(A|B)_\rho+H_\beta^\uparrow(A|D)_\psi \notag\\
 &{}= H_\beta^\uparrow(A|B)_\rho-H_\alpha^\uparrow(A|BC)_\rho \ . \notag
\end{align}
The first equality is Proposition~\ref{prop:source-representations}.
Multiplication by $-2/s<0$ reverses the inequality after taking $\log_2$.
The last equality uses conditional entropy duality on
$|\psi\rangle_{ABCD}$ for the orders $\alpha$ and $\beta$, which satisfy
$1/\alpha+1/\beta=2$.
Letting $\alpha\downarrow1/2$ gives the stated bound at $\beta=\infty$
by continuity. The duality relation at these orders is
$H_{\min}(A|D)_\psi=-H_{\max}(A|BC)_\rho$ \cite[Eq.~(9)]{MLDSFT}.
At $\alpha=1$ the bound is the identity
$I(A:C|B)_\rho=H(A|B)_\rho-H(A|BC)_\rho$.
\end{proof}


\subsubsection{Proof of the upper bound chain rule}
\label{sec:chain-upper-proof}
We now turn to proving the upper bound. Throughout this subsection we will work with a fixed purification of the state $\rho_{ABC}$, which we denote by $|\psi\rangle_{ABCD}$. The proof will rely on Lemma \ref{lem:causal-moment-bound}, which provides a bound on the interpolated R\'{e}nyi QCMI in terms of expectation values of certain powers of full-rank reference states.

To motivate this lemma, consider the ordinary chain
rule. Purity gives $H(AB)_\psi=H(DC)_\psi$ and $H(ABC)_\psi=H(D)_\psi$,
so $I(A:C|B)_\rho=[H(BC)_\psi-H(D)_\psi]-[H(B)_\psi-H(DC)_\psi]$.
Each difference is the derivative of a logarithm at $t=0$, with powers
taken on the supports of the marginals. Specifically,
\begin{align}
 \left.\frac{d}{dt}\bits\langle\psi|
      \psi_D^t\otimes\psi_{BC}^{-t}|\psi\rangle\right|_{t=0}
 &{}=H(BC)_\psi-H(D)_\psi \text{ and} \notag\\
 \left.\frac{d}{dt}\bits\langle\psi|
      \psi_{DC}^t\otimes\psi_B^{-t}|\psi\rangle\right|_{t=0}
 &{}=H(B)_\psi-H(DC)_\psi \ . \notag
\end{align}
This can be shown using that each expectation equals one at $t=0$ and
differentiating the logarithm in the first line gives the expectation of
$\log_2\psi_D-\log_2\psi_{BC}$. The second line follows in the
same way. From this perspective, the following lemma can be viewed as a strengthening of the same ideas. We replace the QCMI with the interpolated R\'{e}nyi QCMI by considering the difference of logarithms at two powers $x$ and $y$ rather than the derivative. Moreover, it considers arbitrary full-rank states $\eta_{DC}$ and $\sigma_{BC}$ in place of the marginals of the purification. Lemma~\ref{lem:upper-chain-rule} uses these quantities to bound the
R\'enyi QCMI by the difference of two sandwiched R\'enyi divergences, with
reference operators $I_A\otimes\sigma_{BC}$ and $I_A\otimes\sigma_B$,
respectively, as in \eqref{eq:chain-upper-fixed-reference}.

To see how to prove this, recall that for $0<s\le1$, $\I_{1/(1+s)}(A;C|B)_\rho=-(2/s)\bits\idnorm[B\to DC]{s}{K_\rho^{\rm pur}}$. Since the coefficient of the logarithm is negative, it suffices to lower bound $\idnorm[B\to DC]{s}{K_\rho^{\rm pur}}$. The duals of the operator norm and the causal norm in
\eqref{eq:upper-chain-strip-norm} are the trace norm and the dual causal
norm, respectively.
Specializing the dual formula \eqref{eq:app-interpolation-duality} to these norms gives
\begin{align}
 \idnorm[B\to DC]{s}{K_\rho^{\rm pur}}
 &{}=\sup_{\inorm[B\to DC]{s}{K}\le1}
       |\Tr((K_\rho^{\rm pur})^\dagger K)| \ ,
 \label{eq:upper-chain-dual-unit-ball}
\end{align}
where the supremum is over all $K:DC\otimes B\to D\otimes BC$. The trace in this formula is the Hilbert--Schmidt inner product of $K_\rho^{\rm pur}$ with $K$. Since $K_\rho^{\rm pur}$ is the partial trace over $A$ in
\eqref{eq:purified-source}, we can evaluate this inner product via the purification:
\begin{align}
 \Tr((K_\rho^{\rm pur})^\dagger K)
 &{}=\langle\psi|_{ADBC}(I_A\otimes K)|\psi\rangle_{ADCB} \ . \notag
\end{align}

The proof will also use the strip definition of complex interpolation to bound
the norm of an operator $K:DC\otimes B\to D\otimes BC$. Fix $0<s<1$
and consider matrix-valued functions $G$ that are bounded and continuous
on $0\le\Re z\le1$, analytic in the interior, and satisfy $G(s)=K$.
Then
\begin{align}
 \inorm[B\to DC]{s}{K}
 &{}=\inf_{G(s)=K}\max\left\{
      \sup_{t\in\mathbb R}\norm{G(it)}_\infty \ ,
      \sup_{t\in\mathbb R}\hnorm[B\to DC]{G(1+it)}\right\} \ .
 \label{eq:upper-chain-strip-norm}
\end{align}
The first supremum measures $G$ in the operator norm on the line
$\Re z=0$, and the second measures it in the causal norm on $\Re z=1$.
Thus, to prove $\inorm[B\to DC]{s}{K}\le1$, it suffices to construct
one such $G$ for which both suprema are at most one.

\begin{lemma}\label{lem:causal-moment-bound}
Let $\rho_{ABC}$ be a density operator on $ABC$ and $|\psi\rangle_{ABCD}$ a purification of it. Choose full-rank density operators $\eta_{DC},\sigma_{BC}$. Fix $0<s\leq1$.
For $x,y>0$ with $1/x-1/y=2/s$,
\begin{align}
 \bits\idnorm[B\to DC]{s}{K_\rho^{\rm pur}}
 &{}\ge \frac{s}{2x}\bits
   \langle\psi|\eta_{DC}^{x}\otimes\sigma_B^{-x}|\psi\rangle -\frac{s}{2y}\bits
   \langle\psi|\eta_D^{y}\otimes\sigma_{BC}^{-y}|\psi\rangle \ .
 \label{eq:chain-moment-bound}
\end{align}
 
\end{lemma}

\begin{proof}
For notational simplicity, define the two operators
\begin{align}
 X=\eta_{DC}\otimes\sigma_B^{-1} \ ,\quad
 Y=\eta_D^{-1}\otimes\sigma_{BC} \ ,
 \label{eq:chain-moment-weights}
\end{align}
and write $M_X=\langle\psi|X^x|\psi\rangle$ and
$M_Y=\langle\psi|Y^{-y}|\psi\rangle$. To use \eqref{eq:upper-chain-dual-unit-ball}, we construct $K$ from powers of $X$ and $Y$. Recall that $U:DC\otimes B\to D\otimes BC$ reorders the registers. We multiply $U$ on the right by a power of the input operator $X$ and on the left by a
power of the output operator $Y$. For fixed $u,v\in\mathbb R$, set
\begin{align}
 K_z^{u,v}&=Y^{z/2+iu}U X^{z/2+iv} \ ,\qquad 0\le\Re z\le1 \ .
 \label{eq:upper-chain-analytic-test}
\end{align}
Our goal is to show that $\inorm[B\to DC]{s}{K_s^{u,v}}\le1$
so that we can use $K_s^{u,v}$ in \eqref{eq:upper-chain-dual-unit-ball}.
By the definition of the interpolated norm, it suffices to show that the
analytic family in \eqref{eq:upper-chain-analytic-test} satisfies
\begin{align}
 \norm{K_{it}^{u,v}}_\infty&{}\le1 \ ,
 &\hnorm[B\to DC]{K_{1+it}^{u,v}}&{}\le1
 \qquad (t\in\mathbb R) \ . \notag
\end{align}
These bounds reduce to two calculations. At $z=0$ we check the
operator norm of $K_0^{0,0}=U$, and at $z=1$ we check the causal norm
of $K_1^{0,0}=Y^{1/2}UX^{1/2}$. Varying $t,u,v$ multiplies these
operators on the left and right by local unitaries, so the estimates
extend to both boundary lines.

At $z=it$, we have $K_{it}^{u,v}=Y^{i(t/2+u)}U X^{i(t/2+v)}$.
Since $X$ and $Y$ are positive definite, their imaginary powers are
unitary. Thus $K_{it}^{u,v}$ is a product of three unitaries and preserves the
norm of every vector, so $\norm{K_{it}^{u,v}}_\infty=1$. We now turn to bounding the causal norm. To do so, we first factor $K_1^{0,0}=Y^{1/2}UX^{1/2}$ as in \eqref{eq:factor-map}.
For this factorization, write $C_{\rm in}$ and $C_{\rm out}$ for the input and output copies of
$C$. Let $E \cong C$ and let $\Pi$ reorder $B C_{\rm out} E$ as $E B C_{\rm out}$. Then define the operations for the factorization, $R:B\to E\otimes BC_{\rm out}$ and $L:DC_{\rm in}\otimes E\to D$, by
\begin{align}
 R=\Pi\,(\sigma_{BC_{\rm out}}^{1/2}\otimes I_E)
            (\sigma_B^{-1/2}\otimes|\Omega\rangle_{C_{\rm out}E}) \ ,\quad
 L=\eta_D^{-1/2}(I_D\otimes\langle\Omega|_{C_{\rm in}E})
            (\eta_{DC_{\rm in}}^{1/2}\otimes I_E) \ ,
 \label{eq:upper-chain-local-factors}
\end{align}
where $|\Omega\rangle$ is the unnormalized maximally entangled vector defined in \eqref{eq:bell-vectors}.

Substituting \eqref{eq:upper-chain-local-factors} gives
\begin{align}
 (L\otimes I_{BC_{\rm out}})(I_{DC_{\rm in}}\otimes R)
 &=\Bigl[\eta_D^{-1/2}(I_D\otimes\langle\Omega|_{C_{\rm in}E})
           (\eta_{DC_{\rm in}}^{1/2}\otimes I_E)\;\otimes I_{BC_{\rm out}}\Bigr] \notag\\[-2pt]
 &\qquad{}\cdot\Bigl[I_{DC_{\rm in}}\otimes
         \Pi(\sigma_{BC_{\rm out}}^{1/2}\otimes I_E)
              (\sigma_B^{-1/2}\otimes|\Omega\rangle_{C_{\rm out}E})\Bigr] \notag\\
 &=(\eta_D^{-1/2}\otimes\sigma_{BC_{\rm out}}^{1/2})
      (I_D\otimes\langle\Omega|_{C_{\rm in}E}\otimes I_{BC_{\rm out}})
      (I_{DC_{\rm in}}\otimes\Pi) \notag\\[-2pt]
 &\qquad{}\cdot(I_{DC_{\rm in}B}\otimes|\Omega\rangle_{C_{\rm out}E})
        (\eta_{DC_{\rm in}}^{1/2}\otimes\sigma_B^{-1/2}) \notag\\
 &=(\eta_D^{-1/2}\otimes\sigma_{BC_{\rm out}}^{1/2})
        U(\eta_{DC_{\rm in}}^{1/2}\otimes\sigma_B^{-1/2}) \notag\\
 &{}=Y^{1/2}UX^{1/2}=K_1^{0,0} \ .
\end{align}
In the second equality, $R$ leaves $DC_{\rm in}$ untouched, so $\eta_{DC_{\rm in}}^{1/2}$ can be moved to the right. Likewise, $L$ leaves $BC_{\rm out}$ untouched, so $\sigma_{BC_{\rm out}}^{1/2}$ can be moved to the left. For the third equality, the ket, permutation, and bra together send $|d\rangle|c\rangle|b\rangle$ to
$|d\rangle|b\rangle|c\rangle$. Indeed, the contraction on $E$ satisfies
$(\langle\Omega|_{C_{\rm in}E}\otimes I_{C_{\rm out}})
(|c\rangle_{C_{\rm in}}\otimes|\Omega\rangle_{EC_{\rm out}})
=|c\rangle_{C_{\rm out}}$. This is precisely the action of $U$.
Substituting $R$ from \eqref{eq:upper-chain-local-factors} and
using $\Pi^\dagger\Pi=I$ gives
\begin{align}
 R^\dagger R
 &{}=\sigma_B^{-1/2}
 \underbrace{(I_B\otimes\langle\Omega|_{C_{\rm out}E})
 (\sigma_{BC_{\rm out}}\otimes I_E)
 (I_B\otimes|\Omega\rangle_{C_{\rm out}E})}
 _{\Tr_{C_{\rm out}}[\sigma_{BC_{\rm out}}]=\sigma_B}
 \sigma_B^{-1/2}=I_B \ . \notag
\end{align}
The same calculation for $L$ gives $LL^\dagger=I_D$. It follows that $\norm L\norm R=1$, so the causal norm of $K_1^{0,0}$ is at most one. Moreover, by definition, we have $K_{1+it}^{u,v}=Y^{i(t/2+u)}K_1^{0,0}X^{i(t/2+v)}$. These imaginary powers are tensor products of local unitaries on the output and input, respectively, so $\hnorm[B\to DC]{K_{1+it}^{u,v}}\le1$ for all $t,u,v\in\mathbb R$.

For fixed $u,v\in\mathbb R$ and $0<s<1$, take $G(z)=K_z^{u,v}$
from \eqref{eq:upper-chain-analytic-test} in \eqref{eq:upper-chain-strip-norm}.
The two boundary estimates just proved give
\begin{align}
 \inorm[B\to DC]{s}{K_s^{u,v}}
 &{}\le\max\left\{\sup_{t\in\mathbb R}\norm{K_{it}^{u,v}}_\infty \ ,
                 \sup_{t\in\mathbb R}\hnorm[B\to DC]{K_{1+it}^{u,v}}\right\}
 \le 1 \ . \notag
\end{align}
We may therefore take $K=K_s^{u,v}$ in \eqref{eq:upper-chain-dual-unit-ball}.
Substituting \eqref{eq:upper-chain-analytic-test} into the trace
pairing gives, for all $u,v\in\mathbb R$,
\begin{align}
 \idnorm[B\to DC]{s}{K_\rho^{\rm pur}}
 &{}\geq |\Tr[(K_\rho^{\rm pur})^\dagger K_s^{u,v}]| \notag\\
 &{}=\left|{}_{ADBC}\langle\psi|(I_A\otimes K_s^{u,v})
                  |\psi\rangle_{ADCB}\right| \notag\\
 &{}=\left|{}_{ADBC}\langle\psi|
       (I_A\otimes Y^{s/2+iu}U X^{s/2+iv})
                  |\psi\rangle_{ADCB}\right| \notag\\
 &{}=\left|{}_{ADBC}\langle\psi|
       \bigl(I_A\otimes Y^{s/2+iu}(U X^{s/2+iv}U^\dagger)\bigr)
                  |\psi\rangle_{ADBC}\right| \notag\\
 &{}=\left|\left\langle Y^{s/2+iu}X^{s/2+iv}\right\rangle\right| \ .
 \label{eq:chain-independent-rotations}
\end{align}
Here $X^{s/2+iv}$ acts on $DCB$, $U$ reorders $DCB$ as $DBC$,
and $Y^{s/2+iu}$ acts on $DBC$. In the third equality we use
$|\psi\rangle_{ADCB}=(I_A\otimes U^\dagger)|\psi\rangle_{ADBC}$
from \eqref{eq:source-purification-reordering}. Thus
$U X^{s/2+iv}U^\dagger$ is the same power of $X$ written in the output
order $DBC$. The last line leaves this reordering implicit. The above bound includes $s=1$ by the bound in the causal norm.

To apply Hadamard's three-lines lemma, define
\begin{align}
 f(z)&=\left\langle
 Y^{s/2-(s+y)z/2}X^{s/2-(s-x)z/2}
 \right\rangle \ .
\end{align}
At $z=s/(s+y)$, the exponent of $Y$ is zero and the exponent of $X$ is $x$
by $1/x-1/y=2/s$.
Thus $f(s/(s+y))=\langle X^x\rangle=M_X$.
Equation~\eqref{eq:chain-independent-rotations} bounds
$|f(it)|$ by $\idnorm[B\to DC]{s}{K_\rho^{\rm pur}}$. At $z=1+it$, Cauchy--Schwarz gives
\begin{align}
 |f(1+it)| \le
 \norm{Y^{-y/2+i(s+y)t/2}\psi}\,
 \norm{X^{x/2-i(s-x)t/2}\psi}
 =\sqrt{M_YM_X} \ .
\end{align}
Only powers of the same operator are commuted in these norm
identities. Applying Lemma~\ref{lem:hadamard-three-lines} at $z=s/(s+y)$ gives
\begin{align}
 M_X=\left|f\!\left(\frac{s}{s+y}\right)\right| 
 {}&\le \left(\sup_{t\in\mathbb R}|f(it)|\right)^{y/(s+y)}
            \left(\sup_{t\in\mathbb R}|f(1+it)|\right)^{s/(s+y)} \notag\\
 &{}\le \bigl(\idnorm[B\to DC]{s}{K_\rho^{\rm pur}}\bigr)^{y/(s+y)}
               (M_XM_Y)^{s/(2(s+y))} \ .
\end{align}
Taking base-two logarithms in the last inequality and multiplying by $(s+y)/y$ gives
$\frac{s+y}{y}\bits M_X\le \bits\idnorm[B\to DC]{s}{K_\rho^{\rm pur}}
+\frac{s}{2y}(\bits M_X+\bits M_Y)$.
Subtracting the last term gives \eqref{eq:chain-moment-bound}, since the coefficient
of $\bits M_X$ becomes $(s+y)/y-s/(2y)=1+s/(2y)=s/(2x)$ by $1/x-1/y=2/s$.
\end{proof}

\begin{lemma}[Upper chain rule]\label{lem:upper-chain-rule}
Let $\rho_{ABC}$ be a density operator on $ABC$ and $|\psi\rangle_{ABCD}$ a purification of it. Let $\frac{1}{2}\le\alpha<1$, and $1<\gamma<\delta\le\infty$ satisfy
$\frac{1}{\gamma-1}-\frac{1}{\delta-1}\ge \frac{2\alpha}{1-\alpha}$,
where $\frac{1}{\delta-1}=0$ for $\delta=\infty$. Then
\begin{align}
 \I_\alpha(A;C|B)_\rho
 &{}\le H_\gamma^\uparrow(A|B)_\rho-H_\delta^\uparrow(A|BC)_\rho \ . \notag
\end{align}
\end{lemma}

\begin{proof}
First suppose $\delta<\infty$ and equality holds in \eqref{eq:chain-upper-orders}.
Since $s=\frac{1-\alpha}{\alpha}$, we have
\begin{equation}
 \frac{\gamma}{\gamma-1}-\frac{\delta}{\delta-1}
 =\frac{1}{\gamma-1}-\frac{1}{\delta-1}=\frac{2}{s}.
\end{equation}
Thus Lemma~\ref{lem:causal-moment-bound} applies with
$x=\frac{\gamma-1}{\gamma}$ and $y=\frac{\delta-1}{\delta}$. The reference operators in $M_X$ and $M_Y$ thus appear as
$\sigma_B^{-x}$ and $\sigma_{BC}^{-y}$. Splitting each power into two equal
factors gives the exponents $\frac{1-\gamma}{2\gamma}$ and
$\frac{1-\delta}{2\delta}$ in the definitions of $H_\gamma^\uparrow(A|B)_\rho$
and $H_\delta^\uparrow(A|BC)_\rho$, respectively.

Fix full-rank density operators $\sigma_{BC}$ and $\eta_{DC}$. Multiplying \eqref{eq:chain-moment-bound}
by $-\frac{2}{s}$ gives
\begin{align}
 \I_\alpha(A;C|B)_\rho
 &{}\le \frac{\delta}{\delta-1}\bits M_Y-\frac{\gamma}{\gamma-1}\bits M_X \ . \label{eq:upper-chain-log-moments}
\end{align}
Our goal is to convert the right-hand side into the difference of two conditional entropies. We thus first expand the definitions of $M_X$ and $M_Y$ in terms of the purification $|\psi\rangle_{ABCD}$ and bound them.

To see how $M_X$ depends on $\eta_{DC}$, write
\begin{align}
 M_X {}=\langle\psi|\eta_{DC}^{\frac{\gamma-1}{\gamma}}\otimes\sigma_B^{\frac{1-\gamma}{\gamma}}|\psi\rangle &=\Tr_{ABCD}\!\left[\eta_{DC}^{\frac{\gamma-1}{\gamma}}\,\sigma_B^{\frac{1-\gamma}{2\gamma}}
      |\psi\rangle\langle\psi|\sigma_B^{\frac{1-\gamma}{2\gamma}}\right] \notag\\
 &{}=\Tr_{DC}\!\left[\eta_{DC}^{\frac{\gamma-1}{\gamma}}\,
      \underbrace{\Tr_{AB}\!\left[\sigma_B^{\frac{1-\gamma}{2\gamma}}|\psi\rangle\langle\psi|
      \sigma_B^{\frac{1-\gamma}{2\gamma}}\right]}_{\displaystyle \Gamma_{DC}}\right] \ .
\end{align}
In the second equality we split $\sigma_B^{\frac{1-\gamma}{\gamma}}$ into two copies of
$\sigma_B^{\frac{1-\gamma}{2\gamma}}$, each of which commutes with $\eta_{DC}^{\frac{\gamma-1}{\gamma}}$ because they act
on different registers. Since $\eta_{DC}^{\frac{\gamma-1}{\gamma}}$ acts only on $DC$, we can take
the trace over $AB$ first. For $M_Y$, we use the same argument with $\eta_D^{\frac{\delta-1}{\delta}}$:
\begin{align}
 M_Y
 {}=\langle\psi|\eta_D^{\frac{\delta-1}{\delta}}\otimes\sigma_{BC}^{\frac{1-\delta}{\delta}}|\psi\rangle =\Tr_D\!\left[\eta_D^{\frac{\delta-1}{\delta}}\,
      \underbrace{\Tr_{ABC}\!\left[\sigma_{BC}^{\frac{1-\delta}{2\delta}}|\psi\rangle\langle\psi|
      \sigma_{BC}^{\frac{1-\delta}{2\delta}}\right]}_{\displaystyle \Delta_D}\right] \ .
\end{align}
For $M_Y$, apply H\"older's inequality with conjugate exponents
$\delta$ and $\frac{\delta}{\delta-1}$ to obtain
\begin{align}
 M_Y
 &{}\le \norm{\Delta_D}_{\delta}\,
       \norm{\eta_D^{\frac{\delta-1}{\delta}}}_{\frac{\delta}{\delta-1}}
 =\bigl(\Tr[\Delta_D^{\delta}]\bigr)^{\frac{1}{\delta}} \ .
\end{align}
Indeed, raising $\eta_D^{\frac{\delta-1}{\delta}}$ to the power
$\frac{\delta}{\delta-1}$ gives $\eta_D$, whose trace is one.
Hence the second norm is one.
Choosing $\eta_{DC}$ in $M_X$ also fixes its marginal $\eta_D$ in $M_Y$.
The bound $M_Y\le\norm{\Delta_D}_\delta$ holds for every such marginal.
Substituting it into \eqref{eq:upper-chain-log-moments} gives
\begin{align*}
 \I_\alpha(A;C|B)_\rho
 &{}\le \frac{\delta}{\delta-1}\bits\norm{\Delta_D}_{\delta}
          -\frac{\gamma}{\gamma-1}\bits M_X \ .
\end{align*}
Only $M_X$ now depends on $\eta_{DC}$. Since its logarithm has a
negative coefficient, we obtain the smallest right-hand side by maximizing
$M_X$. Applying H\"older's inequality as above gives
$M_X\le\norm{\Gamma_{DC}}_\gamma$. Equality holds when
$\eta_{DC}$ is proportional to $\Gamma_{DC}^{\gamma}$, since these are
the two factors in the trace raised to their respective conjugate powers.
Normalizing to trace one gives
\begin{align}
 \eta_{DC}^*&=\frac{\Gamma_{DC}^{\gamma}}{\Tr[\Gamma_{DC}^{\gamma}]} \ .
 \label{eq:chain-input-tilt}
\end{align}
Raising $\eta_{DC}^*$ to the power $\frac{\gamma-1}{\gamma}$ gives
$\frac{\Gamma_{DC}^{\gamma-1}}{(\Tr[\Gamma_{DC}^{\gamma}])^{\frac{\gamma-1}{\gamma}}}$, so
\begin{equation}
 M_X=(\Tr[\Gamma_{DC}^{\gamma}])^{\frac{1}{\gamma}}.
\end{equation}

By definition, $\Gamma_{DC}=\Tr_{AB}\bigl[|\phi\rangle\langle\phi|\bigr]$, where
$|\phi\rangle=\sigma_B^{\frac{1-\gamma}{2\gamma}}|\psi\rangle$. Since
$\sigma_B$ acts only on $B$, the reduction on $AB$ is
\begin{align*}
 \Tr_{DC}\bigl[|\phi\rangle\langle\phi|\bigr]
 &{}=\sigma_B^{\frac{1-\gamma}{2\gamma}}
       \bigl(\Tr_{DC}\bigl[|\psi\rangle\langle\psi|\bigr]\bigr)
       \sigma_B^{\frac{1-\gamma}{2\gamma}}
 =\sigma_B^{\frac{1-\gamma}{2\gamma}}\rho_{AB}
       \sigma_B^{\frac{1-\gamma}{2\gamma}} \ .
\end{align*}
The $DC$ marginal $\Gamma_{DC}$ and the $AB$ marginal
$\sigma_B^{\frac{1-\gamma}{2\gamma}}\rho_{AB}\sigma_B^{\frac{1-\gamma}{2\gamma}}$
of $|\phi\rangle\langle\phi|$ have the same
nonzero eigenvalues, so the traces of their $\gamma$-th powers agree. Thus
\begin{align}
 \Tr[\Gamma_{DC}^{\gamma}]
 &=\Tr\left[\bigl(\sigma_B^{\frac{1-\gamma}{2\gamma}}\rho_{AB}
       \sigma_B^{\frac{1-\gamma}{2\gamma}}\bigr)^{\gamma}\right] \ .
\end{align}
For $\Delta_D$, use $|\chi\rangle=\sigma_{BC}^{\frac{1-\delta}{2\delta}}|\psi\rangle$
across $ABC:D$. Its marginal on $D$ is $\Tr_{ABC}\bigl[|\chi\rangle\langle\chi|\bigr]=\Delta_D$,
and its marginal on $ABC$ is
\begin{align*}
 \Tr_D\bigl[|\chi\rangle\langle\chi|\bigr]
 &{}=\sigma_{BC}^{\frac{1-\delta}{2\delta}}
       \bigl(\Tr_D\bigl[|\psi\rangle\langle\psi|\bigr]\bigr)
       \sigma_{BC}^{\frac{1-\delta}{2\delta}}
 =\sigma_{BC}^{\frac{1-\delta}{2\delta}}\rho_{ABC}
       \sigma_{BC}^{\frac{1-\delta}{2\delta}} \ .
\end{align*}
As the $D$ marginal $\Delta_D$ and the $ABC$ marginal
$\sigma_{BC}^{\frac{1-\delta}{2\delta}}\rho_{ABC}\sigma_{BC}^{\frac{1-\delta}{2\delta}}$
of $|\chi\rangle\langle\chi|$ have the same nonzero eigenvalues, we obtain
\begin{align}
 \Tr[\Delta_D^{\delta}]
 &=\Tr\left[\bigl(\sigma_{BC}^{\frac{1-\delta}{2\delta}}\rho_{ABC}\sigma_{BC}^{\frac{1-\delta}{2\delta}}\bigr)^{\delta}\right] \ .
\end{align}
Substituting these bounds on $M_X$ and $M_Y$ into
\eqref{eq:upper-chain-log-moments} and using the definition of the
sandwiched R\'enyi divergence gives
\begin{equation}\label{eq:chain-upper-fixed-reference}
 \I_\alpha(A;C|B)_\rho
 \le \widetilde D_{\delta}(\rho_{ABC}\Vert I_A\otimes\sigma_{BC})
      -\widetilde D_{\gamma}(\rho_{AB}\Vert I_A\otimes\sigma_B).
\end{equation}
If $\eta_{DC}^*$ is singular, use the full-rank mixture
$\eta_{DC}^{(\varepsilon)}=(1-\varepsilon)\eta_{DC}^*+
\varepsilon\frac{I_{DC}}{d_{DC}}$. The output H\"older bound holds
uniformly for its normalized marginal, while
$\Tr(\Gamma_{DC}(\eta_{DC}^{(\varepsilon)})^{\frac{\gamma-1}{\gamma}})\to(\Tr[\Gamma_{DC}^{\gamma}])^{\frac{1}{\gamma}}$.
Thus the same conclusion follows without assumptions on the rank
of the source or continuity of inverse marginal powers.

For every full-rank $\sigma_{BC}$, the definition
\eqref{eq:sandwiched-conditional-entropy} gives
$-\wt{D}_{\gamma}(\rho_{AB}\Vert I_A\otimes\sigma_B)
\le H_{\gamma}^{\uparrow}(A|B)_\rho$.
Substituting this bound into \eqref{eq:chain-upper-fixed-reference} and taking
the infimum over full-rank $\sigma_{BC}$ gives the upper bound in \eqref{eq:overview-chain}.
At $\delta=\infty$, the exponent $\frac{\delta-1}{\delta}$ takes its limiting value $1$. We
replace the output H\"older estimate by
$\Tr(\Delta_D\eta_D)\le\norm{\Delta_D}$; this yields the max-divergence
and the equality-curve order ${\gamma}=1+\frac{s}{2}$.
For a larger gap in \eqref{eq:chain-upper-orders}, decrease ${\gamma}$
from its equality-curve value. Monotonicity of the sandwiched
conditional entropy in its order can only increase the right
side of the upper bound in \eqref{eq:overview-chain}. The proof already includes
$s=1$, hence $\alpha=\frac{1}{2}$.
\end{proof}

\part{State redistribution and the strong-converse exponent}

\section[NS-assisted state redistribution with free backward classical communication]{NS-assisted state redistribution with free backward classical communication}\label{sec:operational-model}
Here we present the task we consider and restate our main result, the strong-converse exponent.

Let $\rho_{RABC}=|\psi\rangle\langle\psi|_{RABC}$ be a purification of the source $\rho_{RBC}$. Alice holds $AC$, Bob holds $B$, and neither party can act on $R$. Alice must transfer $C$ to Bob while retaining $A$ and preserving the full state. The target $\rho_{RABC'}$ is the same state with $C$ relabelled as $C'\cong C$ at Bob. This is the standard goal of quantum state redistribution. The following are the resources we allow for quantum state redistribution.

\begin{definition}[NS-assisted redistribution protocols with free backward communication]\label{def:ns-redistribution}
For an integer $m\geq0$, let $\mathfrak P^{\rm NS}(m)$ be the set of finite protocols using local quantum operations, quantum non-signalling (NS) boxes, free classical communication from Bob to Alice, and at most $m$ classical bits from Alice to Bob in the worst case. The protocol may depend on the source and adapt to previous outcomes and messages. All auxiliary resources are initially independent of $RABC$.
\end{definition}

First, recall that an NS box is a channel $\mathcal P:A'B'\to A''B''$ for which there exist channels $\mathcal P_A:A'\to A''$ and $\mathcal P_B:B'\to B''$ satisfying
\begin{align}
 \Tr_{B''}\circ\mathcal P
 &{}=\mathcal P_A\circ\Tr_{B'} \ ,
 &\Tr_{A''}\circ\mathcal P
 &{}=\mathcal P_B\circ\Tr_{A'} \ .
 \label{eq:ns-assisting-box}
\end{align}
Also recall an NS box with trivial inputs can prepare any shared state, so Definition \ref{def:ns-redistribution} considers more powerful assistance than the entanglement-assistance normally used in quantum state redistribution.

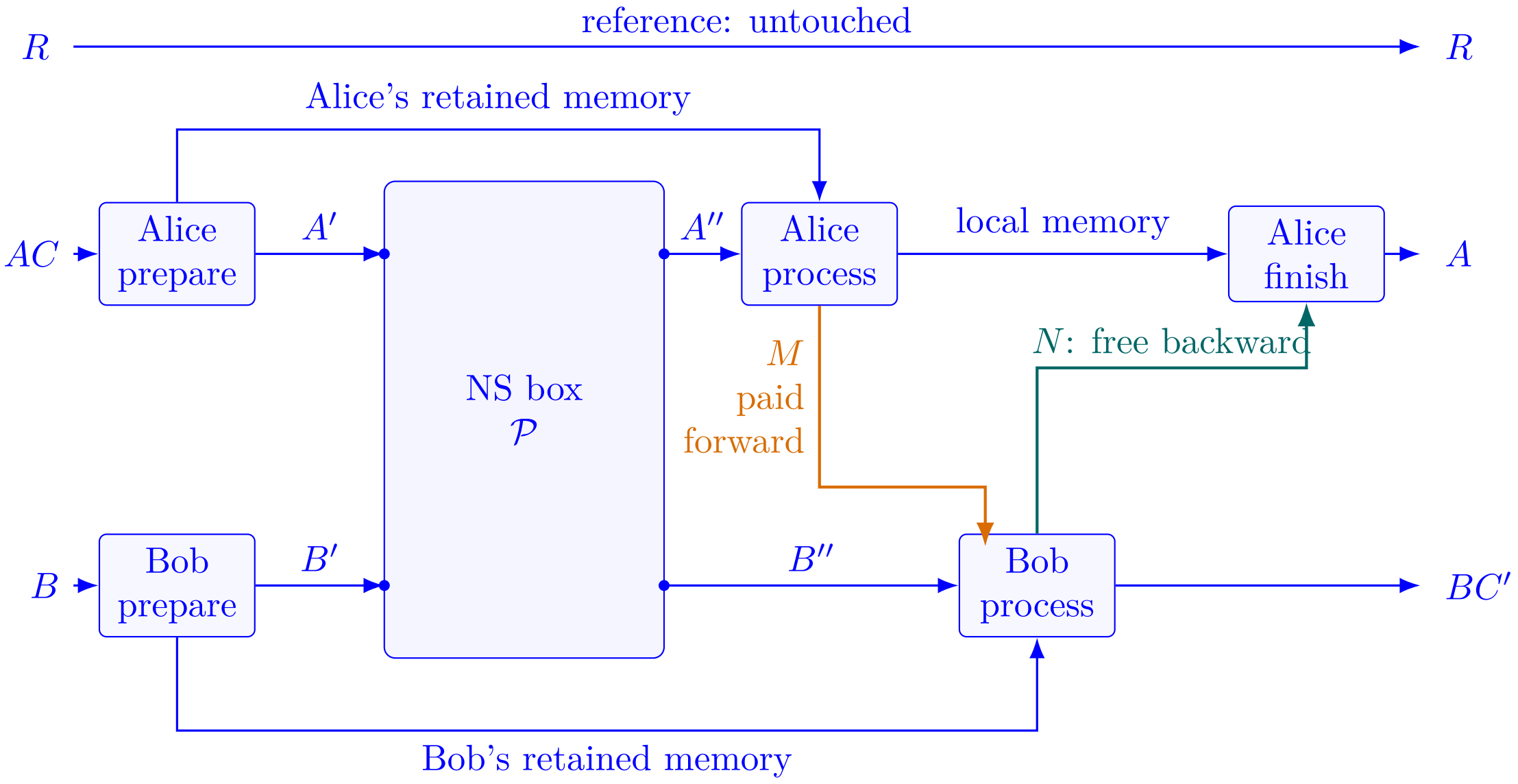
\begin{figure}[!htb]
\centering
\begin{tikzpicture}[
 >=Latex, font=\small, text=blue,
 local/.style={draw=blue, rounded corners=2pt, align=center,
               minimum width=1.5cm, minimum height=0.75cm, fill=blue!3},
 wire/.style={->,draw=blue,semithick}]
 \node[anchor=east] at (-0.1,2) {$R$};
 \draw[wire] (0,2) -- node[above] {reference: untouched} (13,2);
 \node[anchor=west] at (13.1,2) {$R$};

 \node[local] (apre) at (1,0) {Alice\\prepare};
 \node[local] (bpre) at (1,-3.2) {Bob\\prepare};
 \node[local] (astep) at (7.2,0) {Alice\\process};
 \node[local] (bstep) at (9.3,-3.2) {Bob\\process};
 \node[local] (afinal) at (11.9,0) {Alice\\finish};
 \node[anchor=east] at (0,0) {$AC$};
 \node[anchor=east] at (0,-3.2) {$B$};
 \draw[wire] (0,0) -- (apre.west);
 \draw[wire] (0,-3.2) -- (bpre.west);

 \draw[draw=blue,rounded corners=3pt,fill=blue!4]
     (3,-3.9) rectangle (5.7,0.7);
 \node[align=center] at (4.35,-1.5)
     {NS box\\$\mathcal P$};
 \draw[wire] (apre.east) -- node[above] {$A'$} (3,0);
 \draw[wire] (5.7,0) -- node[above] {$A''$} (astep.west);
 \draw[wire] (bpre.east) -- node[above] {$B'$} (3,-3.2);
 \draw[wire] (5.7,-3.2) -- node[above] {$B''$} (bstep.west);
 \fill[blue] (3,0) circle(1.5pt) (5.7,0) circle(1.5pt)
             (3,-3.2) circle(1.5pt) (5.7,-3.2) circle(1.5pt);

 \draw[wire] (apre.north) -- (1,1.2) --
     node[above] {Alice's retained memory} (7.2,1.2) -- (astep.north);
 \draw[wire] (bpre.south) -- (1,-4.6) --
     node[below] {Bob's retained memory} (9.3,-4.6) -- (bstep.south);
 \draw[wire] (astep.east) -- node[above] {local memory} (afinal.west);

 \draw[->,thick,draw=orange!85!black]
     (astep.south) -- node[left,align=right,text=orange!85!black]
     {$M$\\paid\\forward} (7.2,-2.25) -- (8.8,-2.25) -- (8.8,-2.825);
 \draw[->,thick,draw=teal!80!black]
     (bstep.north) -- (9.3,-1.1) --
     node[above,text=teal!80!black] {$N$: free backward}
     (11.9,-1.1) -- (afinal.south);
 \draw[wire] (afinal.east) -- (13,0);
 \node[anchor=west] at (13.1,0) {$A$};
 \draw[wire] (bstep.east) -- (13,-3.2);
 \node[anchor=west] at (13.1,-3.2) {$BC'$};
\end{tikzpicture}
\caption[One round of NS-assisted state redistribution]{One round of NS-assisted state redistribution. Only Alice's message $M$ counts towards the limit of $m$ forward bits over all rounds. Bob's reply $N$ is free.}
\label{fig:redistribution-setup}
\end{figure}

Second, in Figure~\ref{fig:redistribution-setup} we depict the task in Definition \ref{def:ns-redistribution}. It may look like both parties supply their inputs first, but we also allow one party's output of the NS box to be used as part of the other party's input to the NS box as in previous work \cite{OFB,ZZW}. As explained in more detail in subsequent sections, this is causal because of the way non-signalling constraints allow one to decompose the NS box. In particular, we will use that Alice may receive $A''$ and send a message to Bob before he supplies $B'$. This message counts towards the $m$ forward bits.

To measure the success of the quantum state redistribution protocols, we measure the optimal fidelity.
\begin{definition}[Optimal fidelity and strong-converse exponent]\label{def:ns-fidelity-exponent}
For $\Pi\in\mathfrak P^{\rm NS}(m)$, let $\omega^\Pi_{RABC'}(\rho)$ be the final state after discarding auxiliary registers and averaging over all measurement outcomes. Since the target is pure, the optimal squared fidelity introduced in Section~\ref{sec:summary-results} is
\begin{align}
 f^{\rm NS}(\rho,m)
 &{}:=\sup_{\Pi\in\mathfrak P^{\rm NS}(m)}
 F\bigl(\omega^\Pi_{RABC'}(\rho),\rho_{RABC'}\bigr)
 \label{eq:operational-optimal-fidelity}\\
 &{}=\sup_{\Pi\in\mathfrak P^{\rm NS}(m)}
 \langle\psi|\omega^\Pi_{RABC'}(\rho)|\psi\rangle \ .
 \label{eq:operational-target-overlap}
\end{align}
This value is independent of the purification since Alice can convert between purifications by local isometries on $A$, adding pure ancillas if necessary.

For a forward rate $r\geq0$ in bits per copy, we define the strong-converse exponent by
\begin{align}
 E_{\rm sq}^{\rm NS}(\rho,r)
 &{}:=\lim_{n\to\infty}-\frac1n\bits f^{\rm NS}(\rho^{\otimes n},\lfloor nr\rfloor) \ .
 \label{eq:exponent-definition}
\end{align}
\end{definition}

Our main result is the following.
\begin{theorem}[Strong-converse exponent]
\label{thm:ns-exponent}
For every finite-dimensional source $\rho_{RBC}$ and every forward rate $r\geq0$, the limit in \eqref{eq:exponent-definition} exists and satisfies
\begin{align}
 E^{\rm NS}_{\rm sq}(\rho,r)
  &=\max_{0\leq s\leq1}
      \{C_\rho(s)-sr\}\label{eq:ns-exact-exponent}\\
  &=\max_{1/2\leq\alpha\leq1}
      \frac{1-\alpha}{\alpha}
        \{\I_\alpha(R;C|B)_\rho-r\} \ ,
\end{align}
where $C_\rho(s)=s\I_{1/(1+s)}(R;C|B)_\rho$ as in item (vii) of Theorem~\ref{thm:properties}.
\end{theorem}

We prove the converse in Section~\ref{sec:converse} and achievability in Section~\ref{sec:ns-achievability}.

\begin{remark}[Comparison with standard quantum state redistribution]
\label{rem:standard-qsr-comparison}
With unlimited shared entanglement, teleportation and superdense coding make $k$ forward qubits equivalent to $2k$ forward classical bits~\cite[Section~II-A]{YD}. Thus the standard redistribution threshold of $\tfrac12 I(R:C|B)_\rho$ qubits per copy~\cite[Theorem~1]{YD} corresponds to the threshold of $I(R:C|B)_\rho$ bits per copy in Corollary~\ref{cor:zero-rate}.

Let $f^{\rm QSR}(\rho,k)$ denote the optimal squared fidelity for standard redistribution with at most $k$ forward qubits. By teleportation and Theorem~\ref{thm:converse},
\begin{align}
 f^{\rm QSR}(\rho,k)
 &{}\le f^{\rm NS}(\rho,2k)
 \le 2^{-s[\I_{1/(1+s)}(R;C|B)_\rho-2k]} \ ,
 \qquad 0<s\le1 \ .
 \label{eq:standard-qsr-converse-comparison}
\end{align}
Hence the strong-converse exponent for standard redistribution at $q$ qubits per copy is at least $E_{\rm sq}^{\rm NS}(\rho,2q)$. This bound is tight for state merging and splitting (Corollary~\ref{cor:ea-merging-splitting}) and can be strict for general redistribution (Proposition~\ref{prop:ea-forward-counterexample}).
\end{remark}

\section[Exact channel simulation and proof of the converse]{Exact channel simulation and proof of the converse}\label{sec:converse}

The converse of the strong-converse exponent splits into a few steps. First, we prove the equivalence of a type of channel simulation and a partial order on bipartite channels. We use this to define error functions that bound the optimal fidelity of the state redistribution protocol from above. We use this to prove a one-shot converse in terms of the interpolated R\'enyi QCMI quantities. As these quantities are additive over tensor products (Item (iii) of Theorem \ref{thm:overview-properties}), the asymptotic converse follows almost immediately.

\subsection{Exact channel simulation using NS-assistance and free backward communication}\label{sec:exact-channel-simulation}
We begin with establishing the correspondence between channel simulation and a partial ordering on bipartite channels.
\begin{theorem}[Exact non-signalling-assisted simulation]
\label{thm:ns-exact-simulation}
Let $\Lambda:AB\to A'B'$ be a CPTP map, and let $M\geq1$ be an
integer. The following conditions are equivalent:
\begin{enumerate}
\item $\Lambda$ can be implemented exactly using quantum
non-signalling assistance, free backward classical communication, and
a single forward classical message with an alphabet of size $M$.
\item The same exact simulation is possible with the same communication
when the assistance consists of shared entanglement and at most one use
of a bipartite non-signalling box whose entire output to Alice is
classical. Both parties may supply quantum inputs to the box, and Bob
may receive a quantum output.
\item $g(J(\Lambda))\leq M$.
\item There is a CPTP map $\Omega:AB\to A'B'$ with no signalling from Alice
(input $A$, output $A'$) to Bob (input $B$, output $B'$) such that
$\Lambda\leq_{\rm CP}M\Omega$.
\end{enumerate}
Even allowing multiple adaptive forward messages, the least number
of forward classical bits for exact simulation is
$\lceil\bits g(J(\Lambda))\rceil$.
\end{theorem}

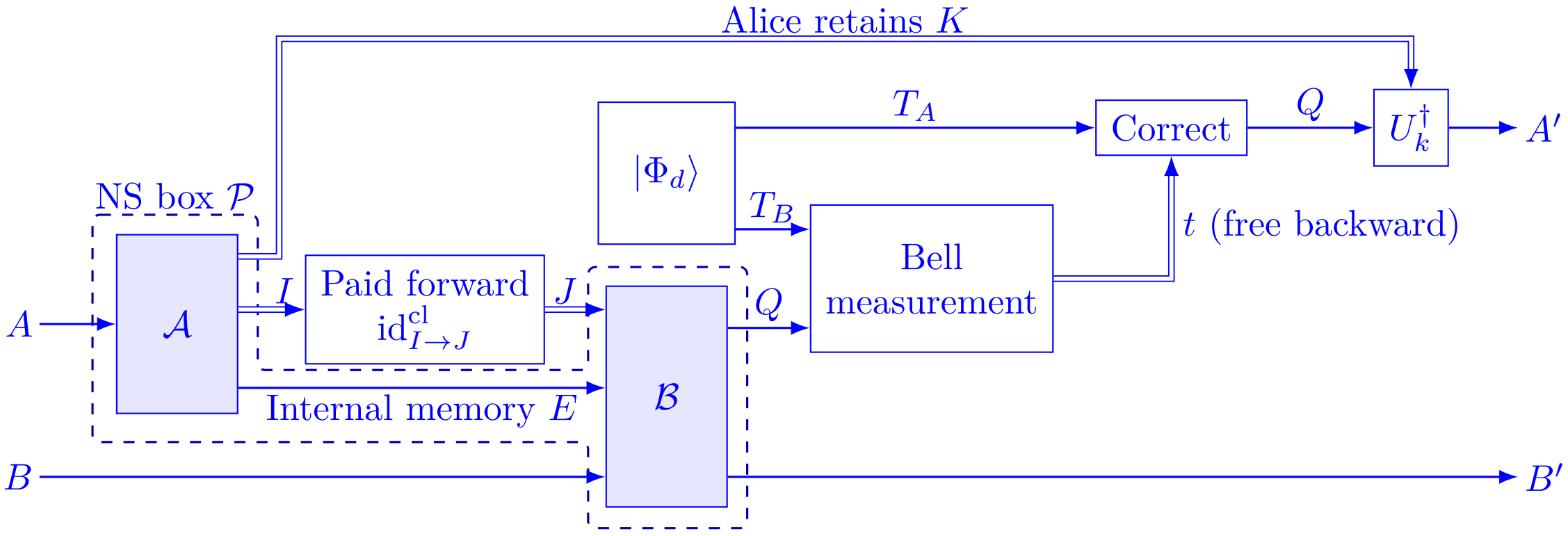
\begin{figure}[!ht]
\centering
\begin{tikzpicture}[
  x=0.97cm, y=0.92cm, font=\small, text=blue,
  quantum/.style={draw=blue, semithick, -{Latex[length=1.8mm]}},
  classical/.style={draw=blue, double=white, double distance=1.1pt,
                    line width=0.35pt, -{Latex[length=1.9mm]}},
  gate/.style={draw=blue, fill=white, align=center, inner sep=4pt},
  stage/.style={gate, fill=blue!10, inner sep=0pt},
  port/.style={font=\small, inner sep=1.5pt}]

  \draw[draw=blue!70!black, dashed, semithick, rounded corners=2pt]
    (0.82,1.67) -- (2.44,1.67) -- (2.44,0.065) -- (5.68,0.065)
    -- (5.68,1.13) -- (7.24,1.13) -- (7.24,-1.57)
    -- (5.68,-1.57) -- (5.68,-0.68) -- (0.82,-0.68) -- cycle;
  \node[above,port] at (1.63,1.67) {NS box $\mathcal P$};
  \node[stage, minimum width=1.15cm, minimum height=1.7cm]
    (alice) at (1.65,0.54) {$\mathcal A$};
  \node[stage, minimum width=1.15cm, minimum height=2.1cm]
    (bob) at (6.45,-0.21) {$\mathcal B$};
  \node[gate] (forward) at (4.08,0.69)
    {Paid forward\\$\id^{\rm cl}_{I\to J}$};
  \node[gate, minimum height=1.35cm, minimum width=1.3cm]
    (pair) at (6.45,2.10) {$|\Phi_d\rangle$};
  \node[gate, minimum height=1.40cm, minimum width=1.7cm]
    (bell) at (9.05,1.01) {Bell\\measurement};
  \node[gate] (correct) at (11.40,2.57) {Correct};
  \node[gate] (decrypt) at (13.75,2.57) {$U_k^\dagger$};

  \draw[quantum] (0.30,0.54) node[left,port] {$A$} -- (alice.west);
  \draw[quantum] (0.30,-1.04) node[left,port] {$B$} -- (bob.west |- 0,-1.04);
  \draw[classical] (alice.east |- 0,1.24) -- (2.65,1.24) -- (2.65,3.49)
    -- node[above,port] {Alice retains $K$} (13.75,3.49) -- (decrypt.north);
  \draw[classical] (alice.east |- 0,0.69) -- node[pos=0.69,above,port] {$I$} (forward.west);
  \draw[classical] (forward.east) -- node[pos=0.33,above,port] {$J$} (bob.west |- 0,0.69);
  \draw[quantum] (alice.east |- 0,-0.12) -- node[below,port] {Internal memory $E$}
    (bob.west |- 0,-0.12);

  \draw[quantum] (bob.east |- 0,0.50) -- node[above,port] {$Q$} (bell.west |- 0,0.50);
  \draw[quantum] (bob.east |- 0,-1.04) -- (14.80,-1.04) node[right,port] {$B'$};
  \draw[quantum] (pair.east |- 0,1.52) -- node[above,port] {$T_B$} (bell.west |- 0,1.52);
  \draw[quantum] (pair.east |- 0,2.57) -- node[above,port] {$T_A$} (correct.west);
  \draw[classical] (bell.east) -- (11.40,1.01) -- (correct.south);
  \node[right,port] at (11.45,1.55) {$t$ (free backward)};
  \draw[quantum] (correct.east) -- node[above,port] {$Q$} (decrypt.west);
  \draw[quantum] (decrypt.east) -- (14.80,2.57) node[right,port] {$A'$};
\end{tikzpicture}
\caption[Circuit for exact channel simulation]{Circuit for
\eqref{eq:ns-wired-simulation} for $M\geq2$, read from left to right. Single wires are quantum channels and double wires are classical channels. The dashed outline encloses the NS box $\mathcal P$,
including Alice's stage $\mathcal A$, Bob's stage $\mathcal B$,
and their internal memory $E$.
Alice sends $i$ over the paid channel, so Bob inputs $j=i$. To return $Q$,
they share a maximally entangled state $|\Phi_d\rangle_{T_A T_B}$ with
$d=\dim A'$. Bob measures $Q T_B$ in the Bell basis and sends the outcome
$t$ to Alice using free backward communication. She corrects $T_A$ to
recover $Q$, then uses $k$ to decrypt it.}
\label{fig:exact-simulation-circuit}
\end{figure}

Before proving Theorem \ref{thm:ns-exact-simulation}, we first relate $g(J(\Lambda))$ to the number of forward bits used to implement $\Lambda$ in an adaptive NS-assisted protocol.
\begin{definition}[Implementation of a bipartite channel]\label{def:channel-implementation}
For a protocol $\Pi$, let $\Lambda_\Pi(\rho_{AB})$ be its output
state on $A'B'$ for input $\rho_{AB}$, averaged over internal measurement
outcomes and with auxiliary registers discarded. We say that $\Pi$
\emph{implements} a channel $\Lambda:AB\to A'B'$ exactly if
$\Vert\Lambda_\Pi-\Lambda\Vert_\diamond=0$.
\end{definition}

\begin{lemma}[Forward-message domination]\label{lem:message-domination}
Suppose a non-signalling-assisted protocol implements a channel
$\Lambda:AB\to A'B'$ using $t$ forward classical messages with
alphabet sizes $M_1,\ldots,M_t$. Then
\begin{equation}
 g(J(\Lambda))\leq\prod_{\ell=1}^tM_\ell.
\end{equation}
In particular, if at most $m$ bits are forwarded, then $g(J(\Lambda))\leq2^m$.
\end{lemma}
\begin{proof}
Fix a protocol implementing $\Lambda$. By Proposition~\ref{prop:causal-domination},
it suffices to construct a channel $\Omega$ with no signalling from Alice to Bob
such that $\Lambda\leq_{\rm CP}(\prod_{\ell=1}^t M_\ell)\Omega$.
First, consider a single classical message register $M$. The noiseless classical channel $\Delta_M$ and the replacer channel $\mathcal R_{\pi_M}$ satisfy
\begin{align}
 \Delta_{M} \leq_{\rm CP} \vert M \vert \cdot \,\mathcal R_{\pi_{M}} \ .
 \label{eq:classical-message-replacer}
\end{align}
Indeed, writing the CP ordering in terms of Choi operators gives
\begin{align*}
      \sum_{m \in [\vert M \vert]} \dyad{m} \otimes \dyad{m} \leq \vert M \vert \sum_{m \in [\vert M \vert]} \dyad{m} \otimes \pi_{M}  
      \iff 0 \leq \sum_{m \in [\vert M \vert]} \dyad{m} \otimes (I_{M}-\dyad{m}) \ ,
\end{align*}
where $|M|\pi_M=I_M$. As the last line is a sum of tensor
products of two positive semidefinite operators, this proves
\eqref{eq:classical-message-replacer}.

Now let $\Omega_\ell$ be the channel obtained from the protocol $\Pi$
by replacing its first $\ell$ forward messages with replacer channels that prepare the appropriately sized maximally mixed state. Then $\Omega_0=\Lambda_\Pi=\Lambda$ by assumption and Definition~\ref{def:channel-implementation}. For $1\leq\ell\leq t$, the protocols for $\Omega_{\ell-1}$ and $\Omega_\ell$ differ only in the channel used for message $\ell$. Denote the corresponding noiseless classical channel by $\Delta_\ell$ and the appropriate maximally mixed replacer channel by $\mathcal R_\ell$.

Write $X_\ell$ for the classical register Alice sends in round $\ell$,
$Y_\ell$ for the register Bob receives, and $W_\ell$ for all other
registers retained at this step, including the classical transcript
and the private memory of any assisting box whose second stage is still pending.
Let $\mathcal E_\ell:AB\to X_\ell W_\ell$ be the channel describing the
protocol up to this transmission, and let
$\mathcal D_\ell:Y_\ell W_\ell\to A'B'$ describe the rest of the protocol.
Both channels are the same for $\Omega_{\ell-1}$ and $\Omega_\ell$.
In particular, $\mathcal D_\ell$ takes the received symbol and the stored
transcript as inputs, so it includes all later choices that depend on them.
The two protocol channels are therefore
\begin{align*}
 \Omega_{\ell-1} =\mathcal D_\ell\circ
       (\Delta_\ell\otimes\id_{W_\ell})\circ\mathcal E_\ell  \text{ and }
 \Omega_\ell =\mathcal D_\ell\circ
       (\mathcal R_\ell\otimes\id_{W_\ell})\circ\mathcal E_\ell \ .
\end{align*}
Multiplying the second equality by $M_\ell$ and subtracting the first gives
\begin{align*}
 M_\ell\Omega_\ell-\Omega_{\ell-1}
 =\mathcal D_\ell\circ
       \bigl[M_\ell(\mathcal R_\ell\otimes\id_{W_\ell})
             -(\Delta_\ell\otimes\id_{W_\ell})\bigr]\circ\mathcal E_\ell
 =\mathcal D_\ell\circ
       \bigl[(M_\ell\mathcal R_\ell-\Delta_\ell)\otimes\id_{W_\ell}\bigr]
       \circ\mathcal E_\ell \ .
\end{align*}
The difference $M_\ell\mathcal R_\ell-\Delta_\ell$ is completely
positive by \eqref{eq:classical-message-replacer}. Tensoring it with
$\id_{W_\ell}$ and composing with the channels $\mathcal E_\ell$ and
$\mathcal D_\ell$ preserves complete positivity. Thus
$\Omega_{\ell-1}\leq_{\rm CP}M_\ell\Omega_\ell$.
Applying this inequality successively gives
\begin{align}
 \Lambda=\Omega_0
 &\leq_{\rm CP}\Bigl(\prod_{\ell=1}^t M_\ell\Bigr)\Omega_t \ .
\end{align}
In the protocol for $\Omega_t$, Bob generates each forward message
locally and independently of Alice's symbol. Only local operations,
non-signalling assistance, and communication from Bob to Alice remain,
so $\Omega_t$ has no signalling from Alice to Bob. Indeed, each box's marginal on Bob's side depends only on his input, and this property is preserved by the remaining local operations and backward messages.
Proposition~\ref{prop:causal-domination} now gives
$g(J(\Lambda))\leq\prod_{\ell=1}^t M_\ell$. For the final statement of the lemma, if message $\ell$ uses a $b_\ell$-bit register, then $M_\ell\leq2^{b_\ell}$.
Thus if at most $m$ bits are forwarded, $\prod_{\ell=1}^t M_\ell\leq2^{\sum_\ell b_\ell}\leq2^m$.
\end{proof}

We now prove Theorem~\ref{thm:ns-exact-simulation}.
\begin{proof}[Proof of Theorem~\ref{thm:ns-exact-simulation}]
Items~3 and~4 are equivalent by \eqref{eq:causal-domination} in Proposition~\ref{prop:causal-domination}. Item 2 implies Item 1 as Item 2 is more restrictive than Item 1. Item 1 implies Item 4 as this is the special case of Lemma \ref{lem:message-domination} where $t = 1$ and $M_{1}=M$. Thus, it suffices to prove that Item~4 implies Item~2 to complete the proof. Let $\Omega:AB\to A'B'$ be a channel with no signalling from Alice to Bob such that $\Lambda\leq_{\rm CP}M\Omega$. We use this to construct the simulation of $\Lambda$ when $M\geq2$.
This will require introducing a few auxiliary maps and registers.

First, for $i,j\in\{1,\ldots,M\}$ define CP maps
\begin{equation}\label{eq:ns-branch-maps}
 \mathcal C_{i|j}:=
 \begin{cases}
  M^{-1}\Lambda,&i=j,\\[2pt]
  [M(M-1)]^{-1}(M\Omega-\Lambda),&i\ne j.
 \end{cases}
\end{equation}
Note this means when $i=j$, it implements $\Lambda$ perfectly up to normalization. They satisfy the channel identities
\begin{equation}\label{eq:ns-branch-identities}
 \sum_i\mathcal C_{i|j}=\Omega \quad \text{ and } \quad \Tr\circ\mathcal C_{i|j}=M^{-1}\Tr
  \ .
\end{equation}
The first equality is by linearity. To see the second equality, let $X$ be any operator on $AB$. Both $\Lambda$ and $\Omega$ preserve the trace. If $i=j$, then $\Tr[\mathcal C_{i|i}(X)]=\Tr[\Lambda(X)]/M=\Tr[X]/M$. If $i\ne j$, then \eqref{eq:ns-branch-maps} gives
\begin{align*}
 \Tr[\mathcal C_{i|j}(X)]
 =\frac{M\Tr[\Omega(X)]-\Tr[\Lambda(X)]}{M(M-1)}
 =\frac{(M-1)\Tr[X]}{M(M-1)}
 =\frac{\Tr[X]}{M} \ .
\end{align*}
Second, let $\{U_k\}_{k=1}^{d^2}$ be the discrete Weyl operators acting on $Q \cong A'$ where $d = \vert A' \vert$. These will be used to implement a quantum one-time pad. Third, introduce classical registers $I$ and $J$ of dimension $M$ and a classical register $K$ of dimension $d^2$. The register $I$ will store Alice's message to Bob, while $J$ is part of Bob's input to the NS box. The register $K$ is kept by Alice and will be used to decrypt $Q$ after teleportation.

Now we define the map $\mathcal{P}_{ABJ \to IKQB'}$ where Alice's input and output spaces are $A$ and $IK$, respectively, and Bob's input and output spaces are $BJ$ and $QB'$, respectively (see Fig.~\ref{fig:exact-simulation-circuit} for visualization) via the following decomposition:
\begin{equation}\label{eq:ns-padded-box}
 \mathcal P(\xi_{ABJ})
  =\frac1{d^2}\sum_{i,j,k}
    |i,k\rangle\langle i,k|_{IK}\otimes
    (U_k\otimes I_{B'})
    \mathcal C_{i|j}\bigl(\langle j|\xi|j\rangle_J\bigr)
    (U_k^\dagger\otimes I_{B'}) \ , 
\end{equation}
where $\cC_{i\vert j}:\Lin(A\otimes B)\to\Lin(Q\otimes B')$.
To interpret the equation, let us sketch what the box does. The box samples $i$ and $k$ independently and uniformly. For the value $j$ in the classical input $J$, it applies the channel $M\cC_{i\vert j}$ to $AB$. The output system $Q$ that Bob receives is encrypted with a quantum one-time pad due to the conjugation by $U_{k}$. The choice of $i \in [M]$ as well as the encryption key is output on Alice's side in registers $I$ and $K$.

We now show $\cP$ is in fact an NS channel. First, $\cP$ is completely positive as can be verified by the form and using that the maps $\cC_{i \vert j}$ are CP.  Second, to compute Alice's marginal, define
$\xi_{AB}^{j}:=\langle j|\xi_{ABJ}|j\rangle_J$. Tracing out $QB'$ in \eqref{eq:ns-padded-box} takes the full trace of each output on $QB'$. Conjugation by $U_k\otimes I_{B'}$ preserves this trace, so
\begin{align}
 \Tr_{QB'}[\mathcal P(\xi)]
 =\frac{1}{d^2}\sum_{i,j,k}|i,k\rangle\langle i,k|_{IK}\,
            \Tr[\mathcal C_{i|j}(\xi_{AB}^{j})]&=\frac{1}{Md^2}\sum_{i,k}|i,k\rangle\langle i,k|_{IK}
            \sum_j\Tr[\xi_{AB}^{j}] \notag\\
 &=\pi_I\otimes\pi_K\,\Tr[\xi] \ .
 \label{eq:ns-alice-marginal}
\end{align}
The second equality uses $\Tr\circ\mathcal C_{i|j}=M^{-1}\Tr$
from \eqref{eq:ns-branch-identities}. For the last line, one uses $\sum_{j} \Tr[\xi^{j}] = \Tr[\xi]$ and that the uniform average of the $Md^2$ projectors $|i,k\rangle\langle i,k|_{IK}$ is
$\pi_I\otimes\pi_K$. This shows $\cP$ is non-signalling from Bob to Alice. It also shows that $\cP$ is trace-preserving and thus a channel.

Finally, we show $\cP$ is NS from Alice to Bob. Since $\Omega$ has no signalling from Alice to Bob, there is a channel $\mathcal N:B\to B'$ such that $\Tr_{A'}\circ\Omega=\mathcal N\circ\Tr_A$.
To compute Bob's marginal, trace out $IK$ in
\eqref{eq:ns-padded-box}. Each projector $|i,k\rangle\langle i,k|_{IK}$
has trace one, so
\begin{align}
 \Tr_{IK}[\mathcal P(\xi)]
 &=\frac{1}{d^2}\sum_{j,k}(U_k\otimes I_{B'})
       \Bigl(\sum_i\mathcal C_{i|j}(\xi_{AB}^{j})\Bigr)
       (U_k^\dagger\otimes I_{B'}) \notag\\
 &=\frac{1}{d^2}\sum_{j,k}(U_k\otimes I_{B'})
       \Bigl(\Omega(\xi_{AB}^{j})\Bigr)
       (U_k^\dagger\otimes I_{B'}) \notag\\
 &=\frac{1}{d^2}\sum_k(U_k\otimes I_{B'})
       \Omega(\Tr_J[\xi])(U_k^\dagger\otimes I_{B'}) \notag\\
 &=\pi_Q\otimes\Tr_{A'}[\Omega(\Tr_J[\xi])] \notag\\
 &=\pi_Q\otimes\mathcal N(\Tr_{AJ}[\xi]) \ .
 \label{eq:ns-bob-marginal}
\end{align}
The second equality uses $\sum_i\mathcal C_{i|j}=\Omega$ in \eqref{eq:ns-branch-identities}. The third uses $\sum_j\xi_{AB}^{j}=\Tr_J[\xi]$. The fourth uses the fact that averaging over the Weyl operators on
$Q$ replaces the state on $Q$ by the maximally mixed state $\pi_Q$ and
leaves the $B'$ marginal. Equations~\eqref{eq:ns-alice-marginal} and
\eqref{eq:ns-bob-marginal} prove both non-signalling conditions of $\cP$, so $\cP$ is an NS channel.

With the preliminary channels defined, we explain the protocol. As shown in Fig.~\ref{fig:exact-simulation-circuit}, the protocol is:
\begin{enumerate}[itemsep=0pt]
      \item Alice puts her input system $A$ into $\cP$, obtaining outputs $i$ and $k$,
      \item Alice transmits $i$ to Bob over a classical channel while keeping the value $k$,
      \item Bob receives $i$, which we treat as now in register $J \cong I$, and he puts registers $J$ and $B$ into the non-signalling box to obtain outcomes $Q$ and $B'$ where the $Q$ system has undergone conjugation by the discrete Weyl operator $U_{k}$,
      \item Bob applies a Bell measurement on $Q$ and Bob's half of the shared entanglement to obtain outcome $t \in [d^{2}]$ and teleport $Q$ to Alice up to correction,
      \item Bob sends the Bell measurement outcome $t$ to Alice to correct the teleported system,
      \item Alice undoes the conjugation by the discrete Weyl operator $U_{k}$.
\end{enumerate} 
Our claim is this perfectly implements $\Lambda$ as we will show. However, before doing so, we first explain why Alice can receive $i,k$ before Bob chooses $j$ in the protocol.
Equation~\eqref{eq:ns-alice-marginal} says that Bob's inputs $B,J$
cannot signal to Alice's output $IK$. By the semicausality theorem of
Eggeling, Schlingemann, and Werner~\cite{ESW}, there is a quantum register $E$ together with channels $\mathcal A:A\to IKE$ and $\mathcal B:EBJ\to QB'$ such that, up to reordering registers,
\begin{align}
 \mathcal P
 &{}=(\id_{IK}\otimes\mathcal B)\circ
             (\mathcal A\otimes\id_{BJ}) \ .
 \label{eq:ns-alice-first-realization}
\end{align}
The map $\cA$ only acts on $A$ and returns $I,K$ to Alice. As $I,K$ are classical registers, Alice can read $I,K$ and send a copy of $I$ stored in register $J$ to Bob before he applies $\cB$. This is depicted in Fig.~\ref{fig:exact-simulation-circuit}.\footnote{Observe that to show Alice can send her output to Bob before he inserts his input, we only used the NS from Bob to Alice of $\mathcal P$. The condition from Alice to Bob was used to obtain Bob's marginal in \eqref{eq:ns-bob-marginal}. So we do in fact need both NS directions.}

With the physical possibility of feeding Alice's output to Bob's input addressed, we prove the protocol implements $\Lambda$. Alice sends her message to Bob through $\Delta_{I\to J}$. Let $\mathcal D:KQB'\to A'B'$ denote steps 4--6 of the protocol. The resulting channel from $AB$ to $A'B'$ is
\begin{align}
 \mathcal D\circ(\id_K\otimes\mathcal B)\circ
 (\Delta_{I\to J}\otimes\id_{KEB})\circ
 (\mathcal A\otimes\id_B) \ .
 \label{eq:ns-wired-simulation}
\end{align}
We show this equals $\Lambda$. Fix an input operator $X$ on $AB$. If Bob supplies the value $j$
and Alice records $i,k$, the corresponding unnormalized output on $QB'$
is the $(i,k)$ diagonal block of \eqref{eq:ns-padded-box},
\begin{align*}
 \sigma_{i,k|j}(X) 
 :=\langle i,k|_{IK}\,\mathcal P(X\otimes|j\rangle\langle j|_J)
                \,|i,k\rangle_{IK}=\frac{1}{d^2}(U_k\otimes I_{B'})\,
            \mathcal C_{i|j}(X)\,(U_k^\dagger\otimes I_{B'}) \ .
\end{align*}
In \eqref{eq:ns-wired-simulation}, Alice obtains $i,k$
and the channel $\Delta_{I\to J}$ sends $|i\rangle\langle i|_I$ to
$|i\rangle\langle i|_J$. Thus for the input to $\cB$, it is always the case $j=i$. In summary, we have 
\begin{align}
      (\id_K\otimes\mathcal B)\circ
 (\Delta_{I\to J}\otimes\id_{KEB})\circ
 (\mathcal A\otimes\id_B)(X) = \sum_{i,k}|k\rangle\langle k|_K\otimes\sigma_{i,k|i}(X) \ ,
\end{align}
which defines the input to $\cD$. Teleportation with the Bell correction transmits $Q$ to Alice by the
identity channel. She then uses $k$ to decrypt $Q$, giving
\begin{align*}
 \mathcal D\bigl(|k\rangle\langle k|_K\otimes\sigma_{i,k|i}(X)\bigr)
 &=(U_k^\dagger\otimes I_{B'})\,\sigma_{i,k|i}(X)\,(U_k\otimes I_{B'})
 =\frac{1}{d^2}\mathcal C_{i|i}(X) \ .
\end{align*}
Summing over $i,k$ and using $\mathcal C_{i|i}=\Lambda/M$ from
\eqref{eq:ns-branch-maps} gives the channel in \eqref{eq:ns-wired-simulation} as
\begin{align}
 \frac1{d^2}\sum_{i,k}\mathcal C_{i|i}
 &{}=\sum_{i=1}^M\mathcal C_{i|i}
 =\sum_{i=1}^M\frac1M\Lambda=\Lambda \ .
\end{align}
Thus, the protocol implements $\Lambda$ for $M \geq 2$. If $M=1$, the positive map
$\Omega-\Lambda$ has zero trace on every positive input and is zero;
hence $\Lambda=\Omega$. Semicausal semilocalizability gives an
implementation using only local operations and a quantum message from Bob
to Alice~\cite{ESW}. Teleporting this message uses shared entanglement
and free backward classical communication, so Item~2 also holds
for $M=1$. This proves that Item~4 implies Item~2, completing the proof.
\end{proof}

\begin{remark}[Comparison with non-signalling superchannel-assistance]\label{rem:ns-superchannels}
Zhu, Zhao, and Wang take Alice-to-Bob non-signalling bipartite superchannels as free operations for channel simulation~\cite[Definition~11]{ZZW}. By Proposition~\ref{prop:causal-domination}, their max-relative entropy of one-way classical communication~\cite[Definition~6 and Eq.~(29)]{ZZW} satisfies $\mathfrak D_{\max}^{\rightarrow}(\Lambda)=\bits g(J(\Lambda))$. For $g(J(\Lambda))>1$, the proof of~\cite[Theorem~6]{ZZW} gives $\lceil g(J(\Lambda))\rceil$ as the minimum forward alphabet size for exact simulation. If $g(J(\Lambda))=1$, $\Lambda$ cannot signal from Alice to Bob, so the superchannel can ignore its input and return $\Lambda$. Theorem~\ref{thm:ns-exact-simulation} gives an operational realization of the communication cost characterized by Zhu, Zhao, and Wang. In particular, we show that this cost is achievable using shared entanglement, free backward classical communication, and at most one NS box whose output to Alice is classical.
\end{remark}

\subsection{Step 1: One-shot converse}\label{sec:converse-one-shot}
\label{sec:variational-characterization}
We now turn to considering one-shot state redistribution of $C$ from Alice to Bob with pure target $|\psi\rangle_{RABC'}$. Recall Alice's input and output registers are $AC$ and $A$, respectively, and Bob's are $B$ and $BC'$. By Lemma~\ref{lem:message-domination},
a protocol using $m$ forward bits induces a channel $\Lambda\le_{\rm CP}2^m\Omega$
for some channel $\Omega$ with no signalling from Alice to Bob. Allowing
trace-nonincreasing operations gives $f^{\rm NS}(\rho,m)\le V(\rho,2^m)$,
where for $M\geq1$ we define
\begin{align}\label{eq:one-shot-V}
 V(\rho,M)
 &=\sup_{\substack{\Phi\ \text{CPTNI} \\ \Omega\ \text{CPTP, no Alice-to-Bob signalling}\\
                    \Phi\le_{\rm CP}M\Omega}}
 \langle\psi|(\id_R\otimes\Phi)(\rho_{RABC})|\psi\rangle .
\end{align}
To penalize larger amounts of forward communication, we define
\begin{align}\label{eq:one-shot-Q}
 Q_s(\rho)&=\sup_{M\ge1}M^{-s}V(\rho,M),\qquad 0\le s\le1.
\end{align}

\begin{theorem}[Variational formula and one-shot norm bound]
\label{thm:variational-norm-bound}\label{prop:variational-comparisons}
For every source $\rho_{RBC}$ and $0\le s\le1$, define
$\rho_{ABC'} \coloneq \Tr_R[|\psi\rangle\langle\psi|_{RABC'}]$ and let
\begin{align}
 K_\rho^{\rm pur}:=\rho_{ABC'}U:\ AC\otimes B\longrightarrow A\otimes BC',
 \qquad U|a,c,b\rangle=|a,b,c\rangle_{ABC'}.
\end{align}
Then
\begin{equation}\label{eq:rankone-Q}
 \sqrt{Q_s(\rho)}
 =\sup_{K\ne0}\frac{|\Tr[(K_\rho^{\rm pur})^\dagger K]|}
 {\norm{K}^{1-s}\hnorm[B\to AC]{K}^s}
 \le \idnorm[B\to AC]{s}{K_\rho^{\rm pur}}.
\end{equation}
Consequently, with $C_\rho(s)=s\I_{1/(1+s)}(R;C|B)_\rho$ for
$0<s\le1$ and $C_\rho(0)=0$,
\begin{equation}\label{eq:Q-norm-bound}
 Q_s(\rho)\le
       \bigl(\idnorm[B\to AC]{s}{K_\rho^{\rm pur}}\bigr)^2
       =2^{-C_\rho(s)}.
\end{equation}
\end{theorem}
\begin{proof}
      We have done effectively all of the technical work in previous sections and now we simply make the appropriate identifications and minor manipulations. 
      
      We begin by modifying how we express $V(\rho,M)$ in \eqref{eq:one-shot-V}. The Kraus expansion in \eqref{eq:overview-recovery-sdp}, with $K_\rho^{\rm pur}$ in place of $K_\rho^{\rm can}$, also applies to a completely positive trace-nonincreasing map $\Phi$, so the objective is $\Tr[J(K_\rho^{\rm pur})J(\Phi)]$. Second, the trace non-increasing condition of a completely positive map $\Phi: H_{\rm{in}} \to H_{\rm{out}}$ can be expressed in terms of its Choi matrix as $\Tr_{H_{\rm{out}}}[J(\Phi)] \leq I_{H_{\rm in}}$. Thus, since a CP map's Choi operator is positive semidefinite, we could also write the trace non-increasing property in terms of the operator norm: $\Vert \Tr_{H_{\rm{out}}}[J(\Phi)] \Vert \leq 1$. Using the definition of the $k$ functional in \eqref{eq:k}, we can express the trace non-increasing constraint as $k(J(\Phi)) \leq 1$. Finally, using Proposition~\ref{prop:causal-domination}, we can re-express $\Phi \leq_{\rm CP} M \Omega$ as $g(J(\Phi)) \leq M$. In total, we have 
      \begin{align}\label{eq:one-shot-V-choi}
            V(\rho,M)=\sup_{\substack{\Phi\ \mathrm{CP}\\ k(J(\Phi))\le1,\ g(J(\Phi))\le M}} \Tr[J(K_\rho^{\rm pur})J(\Phi)] \ .
      \end{align}

      Now, substituting \eqref{eq:one-shot-V-choi} into \eqref{eq:one-shot-Q}, we aim to rewrite $Q_{s}(\rho)$ in terms of the norms. Namely, we claim that
      \begin{equation}\label{eq:Q-homogeneous}
            Q_s(\rho)=\sup_{\substack{\Phi\ \mathrm{CP}\\ \Phi\ne0}}
 \frac{\Tr[J(K_\rho^{\rm pur})J(\Phi)]}{k(J(\Phi))^{1-s}g(J(\Phi))^s}.
      \end{equation}
      We prove this by bounding it from above and below. For the upper bound, fix $M\ge1$ and a nonzero $\Phi$ feasible in \eqref{eq:one-shot-V-choi}. Its two constraints are $k(J(\Phi))\le1$ and $g(J(\Phi))\le M$. Since $0\le s\le1$, $k(J(\Phi))^{1-s}g(J(\Phi))^s \le 1^{1-s}M^s=M^s$. As $\Tr[J(K_\rho^{\rm pur})J(\Phi)] \geq 0$, dividing by the smaller denominator gives
      \begin{align*}
            \frac{\Tr[J(K_\rho^{\rm pur})J(\Phi)]}{M^s}
            \le \frac{\Tr[J(K_\rho^{\rm pur})J(\Phi)]}{k(J(\Phi))^{1-s}g(J(\Phi))^s} \leq \sup_{\substack{\Phi\ \mathrm{CP}\\ \Phi\ne0}}
 \frac{\Tr[J(K_\rho^{\rm pur})J(\Phi)]}{k(J(\Phi))^{1-s}g(J(\Phi))^s} \ .
      \end{align*}
      Note the right side is the supremum in \eqref{eq:Q-homogeneous}. Now, this held for any $M \geq 1$ and any nonzero $\Phi$ feasible in \eqref{eq:one-shot-V-choi}, so taking the supremum first over feasible $\Phi$ gives
      $M^{-s}V(\rho,M)$, and then taking the supremum over $M\ge1$ gives
      $Q_s(\rho)$ by \eqref{eq:one-shot-Q}. This proves $Q_{s}(\rho)$ is upper-bounded by the RHS of \eqref{eq:Q-homogeneous}.
      
      To prove the reverse inequality, first note that for nonzero CP $\Phi:H_{\rm in} \to H_{\rm out}$, $0 < k(J(\Phi)) \leq g(J(\Phi))$ as follows from the fact that if $J(\Phi) \leq t J(\Omega)$ for CPTP $\Omega$, then $\Vert \Tr_{H_{\rm out}}[J(\Phi)] \Vert_{\infty} \leq t \Vert I_{H_{\rm in}} \Vert_{\infty} = t$. Thus, take any nonzero CP map $\Phi$ on the right of \eqref{eq:Q-homogeneous}. Divide $\Phi$ by $k(J(\Phi))$ and set $M = g(J(\Phi))/k(J(\Phi))\ge1$. By the definitions of the functions $k(\cdot)$ and $g(\cdot)$, the scaled map has $k=1$ and $g=M$, so it is feasible in \eqref{eq:one-shot-V-choi}. Its contribution to \eqref{eq:one-shot-Q} is
      \begin{align*}
             M^{-s}\frac{\Tr[J(K_\rho^{\rm pur})J(\Phi)]}{k(J(\Phi))}
             &=\frac{\Tr[J(K_\rho^{\rm pur})J(\Phi)]}{k(J(\Phi))^{1-s}g(J(\Phi))^s}.
      \end{align*}
      Thus, $Q_s(\rho) \geq \sup_{\substack{\Phi\ \mathrm{CP}\\ \Phi\ne0}} \frac{\Tr[J(K_\rho^{\rm pur})J(\Phi)]}{k(J(\Phi))^{1-s}g(J(\Phi))^s}$. In sum, we have proven \eqref{eq:Q-homogeneous}.

      We now need to replace the supremum over nonzero CP maps $\Phi$ with a supremum over nonzero operators $K$. For every $\Phi$ such that $\Tr[J(K_\rho^{\rm pur})J(\Phi)] > 0$, the rank-one construction in the proof of Proposition~\ref{prop:dual-sdp} gives an operator $K$ such that $J(K)\le J(\Phi)$ and $\Tr[J(K_\rho^{\rm pur})J(K)]=\Tr[J(K_\rho^{\rm pur})J(\Phi)]$. By \eqref{eq:k} and \eqref{eq:g}, $J(K)\le J(\Phi)$ implies $k(J(K))\le k(J(\Phi))$ and $g(J(K))\le g(J(\Phi))$, so the denominator in \eqref{eq:Q-homogeneous} cannot increase when replacing $J(\Phi)$ with $J(K)$. Since
      \begin{equation}
             \Tr(J(K_\rho^{\rm pur})J(K))=|\Tr[(K_\rho^{\rm pur})^\dagger K]|^2,\qquad k(J(K))=\norm K^2,\qquad g(J(K))=\hnorm[B\to AC]{K}^2,
      \end{equation}
      this proves the equality in \eqref{eq:rankone-Q}.
      
      Now we prove the inequality in \eqref{eq:rankone-Q}. For $0<s<1$, the first inequality in \eqref{eq:interpolated-norm-endpoint-bounds-causal-bounds},
      with Alice's input $AC$ and Bob's input $B$, gives
      \begin{align*}
       \inorm[B\to AC]{s}{K}
       &{}\le \norm{K}^{1-s}\hnorm[B\to AC]{K}^{s} \ .
      \end{align*}
      For any $K\ne0$, replacing the denominator in \eqref{eq:rankone-Q} by this
      smaller norm and then taking the supremum over all nonzero operators $H$
      with the same input and output spaces as $K$ gives
      \begin{align}
       \frac{|\Tr[(K_\rho^{\rm pur})^\dagger K]|}{\norm{K}^{1-s}\hnorm[B\to AC]{K}^{s}}
       &{}\le \frac{|\Tr[(K_\rho^{\rm pur})^\dagger K]|}{\inorm[B\to AC]{s}{K}}
       \le \sup_{H\ne0}\frac{|\Tr[(K_\rho^{\rm pur})^\dagger H]|}{\inorm[B\to AC]{s}{H}}
       = \idnorm[B\to AC]{s}{K_\rho^{\rm pur}} \ .
      \end{align}
      The last equality is the dual norm formula \eqref{eq:app-interpolation-duality}
      applied to $K_\rho^{\rm pur}$. Taking the supremum over $K\ne0$ on the left proves
      the inequality in \eqref{eq:rankone-Q}. At $s=0$ and $s=1$, the same supremum
      equals the trace norm and the dual causal norm of $K_\rho^{\rm pur}$, respectively.
      
      Squaring \eqref{eq:rankone-Q} gives the inequality in \eqref{eq:Q-norm-bound} once the identifications are made. Explicitly, for $0<s\le1$, the definition of $C_\rho(s)$ and the definition of $\I_\alpha$ in \eqref{eq:overview-definition}, written in terms of $K_\rho^{\rm pur}$ using \eqref{eq:source-representations}, give
      \begin{align*}
       2^{-C_\rho(s)} &{}=2^{-s\I_{1/(1+s)}(R;C|B)_\rho}
       =\bigl(\idnorm[B\to AC]{s}{K_\rho^{\rm pur}}\bigr)^2.
      \end{align*}
      At $s=0$, the equality reads $2^{-C_\rho(0)}=1=\norm{K_\rho^{\rm pur}}_1^2$.
\end{proof}

\begin{theorem}[Arimoto converse]\label{thm:converse}
For every source $\rho_{RBC}$ and integer $m\ge0$,
\begin{equation}\label{eq:converse}
 f^{\rm NS}(\rho,m)\le
 2^{-s[\I_{1/(1+s)}(R;C|B)_\rho-m]},\qquad 0<s\le1.
\end{equation}
\end{theorem}
\begin{proof}
Fix $0<s\le1$. By Lemma~\ref{lem:message-domination},
every protocol using at most $m$ forward bits induces a channel feasible for
$V(\rho,2^m)$ in \eqref{eq:one-shot-V}. Thus its target fidelity is at most
$V(\rho,2^m)$, and the same bound holds for the optimal fidelity
$f^{\rm NS}(\rho,m)$. Since $M=2^m$ is one of the choices in the supremum
defining $Q_s(\rho)$ in \eqref{eq:one-shot-Q}, we obtain
\begin{align*}
 2^{-ms}f^{\rm NS}(\rho,m)
 &\le 2^{-ms}V(\rho,2^m)\le Q_s(\rho).
\end{align*}
Multiplying by $2^{ms}$ and applying $Q_s(\rho)\le 2^{-C_\rho(s)}$
from \eqref{eq:Q-norm-bound} gives
\begin{align}
 f^{\rm NS}(\rho,m)
 &\le 2^{ms}Q_s(\rho)
 \le 2^{ms-C_\rho(s)}
 =2^{-s[\I_{1/(1+s)}(R;C|B)_\rho-m]}.
\end{align}
Substituting $C_\rho(s)=s\I_{1/(1+s)}(R;C|B)_\rho$ in the last step gives \eqref{eq:converse}.
\end{proof}

\subsection{Step 2: Asymptotic converse}\label{sec:converse-asymptotic}

\begin{proof}[Proof of the converse direction of Theorem~\ref{thm:ns-exponent}]
Fix a rate $r\ge0$ and set $m_n=\lfloor nr\rfloor$. For each $0<s\le1$,
apply the Arimoto converse \eqref{eq:converse} to $\rho^{\otimes n}$ with
$m_n$ forward bits. By additivity of $\I_{1/(1+s)}$
(Proposition~\ref{thm:additivity}), $C_{\rho^{\otimes n}}(s)=nC_\rho(s)$, so
\begin{align*}
 f^{\rm NS}(\rho^{\otimes n},m_n)
 &\le 2^{s m_n-C_{\rho^{\otimes n}}(s)}
 =2^{s m_n-nC_\rho(s)}.
\end{align*}
Taking $-\frac1n\log_2$ of both sides and using $m_n/n\le r$ gives
\begin{align*}
 -\frac1n\bits f^{\rm NS}(\rho^{\otimes n},m_n)
 &\ge C_\rho(s)-s\frac{m_n}{n}
 \ge C_\rho(s)-sr.
\end{align*}
The same bound holds at $s=0$ because $C_\rho(0)=0$ and the fidelity is at most one.
Taking the limit inferior in $n$ and then maximizing over $s$ gives
\begin{equation}\label{eq:exponent}
 \liminf_{n\to\infty}-\frac1n\bits
 f^{\rm NS}(\rho^{\otimes n},\lfloor nr\rfloor)
 \ge\max_{0\le s\le1}\{C_\rho(s)-sr\}.
\end{equation}
If $r<I(R:C|B)_\rho$, the order-one limit in Theorem~\ref{thm:order-one}
gives $\I_{1/(1+s)}(R;C|B)_\rho>r$ for all sufficiently small $s>0$.
For such an $s$, $C_\rho(s)-sr=s[\I_{1/(1+s)}(R;C|B)_\rho-r]>0$.
\end{proof}

\section{Proof of achievability}
\label{sec:ns-achievability}

We prove achievability in Theorem~\ref{thm:ns-exponent} and then
Corollary~\ref{cor:zero-rate}. Step~1 applies the simulation theorem proved in
Section~\ref{sec:exact-channel-simulation} to compare the one-shot
fidelity with $V(\rho,2^m)$. The two differ by at most a factor of two. Step~2 regularizes the
variational coefficient, evaluates the program's exponent, and
transfers it to the operational fidelity.

\subsection{Step 1: One-shot achievability}\label{sec:achievability-one-shot}

To lower-bound the achievable fidelity, we complete a feasible operation
for $V(\rho,M)$ to a channel and use Theorem~\ref{thm:ns-exact-simulation}
to implement it.

\begin{lemma}[Completion]\label{lem:completion}
For every CPTNI map $\Phi:AB\to A'B'$, there is a channel
$\Lambda\ge_{\rm CP}\Phi$ such that $g(J(\Lambda))\le g(J(\Phi))+1$.
\end{lemma}
\begin{proof}
Since $\Phi$ is trace nonincreasing,
\begin{equation}
 0\le D_{AB}:=I_{AB}-\Tr_{A'B'}[J(\Phi)]\le I_{AB}.
\end{equation}
Letting $\tau_{A'}$ and $\sigma_{B'}$ be density matrices, define
\begin{equation}
 C_{ABA'B'}=D_{AB}\otimes\tau_{A'}\otimes \sigma_{B'},\qquad
 J(\Lambda)=J(\Phi)+C_{ABA'B'}.
\end{equation}
Then $J(\Lambda)\ge J(\Phi)$ and $\Tr_{A'B'}[J(\Lambda)]=I_{AB}$, so
$\Lambda$ is a channel and $\Phi\le_{\rm CP}\Lambda$. Moreover,
\begin{equation}
 \Tr_{A'}[C_{ABA'B'}]=D_{AB}\otimes \sigma_{B'}
 \le I_A\otimes(I_B\otimes\sigma_{B'}).
\end{equation}
Thus, if $T_{BB'}$ is feasible for $g(J(\Phi))$ in \eqref{eq:g},
then $T_{BB'}+I_B\otimes\sigma_{B'}$ is feasible for $g(J(\Lambda))$.
Its partial trace over $B'$ is $\Tr_{B'}[T_{BB'}]+I_B$, increasing the
objective by one. Taking the infimum gives $g(J(\Lambda))\le g(J(\Phi))+1$.
\end{proof}

\begin{corollary}[Exact one-shot program and comparison]
\label{cor:ns-finite-program}
For every source $\rho$ and integer $m\geq0$,
\begin{equation}\label{eq:ns-finite-program}
 f^{\rm NS}(\rho,m)
   =\max_{\substack{\Lambda\ {\rm CPTP}\\
                  g(J(\Lambda))\leq2^m}}
      \Tr(J(K_\rho^{\rm pur})J(\Lambda)).
\end{equation}
For $m\geq1$, the trace-nonincreasing relaxation satisfies
\begin{equation}\label{eq:ns-fidelity-sandwich}
 (1-2^{-m})V(\rho,2^m)
   \leq V(\rho,2^m-1)
   \leq f^{\rm NS}(\rho,m)
   \leq V(\rho,2^m).
\end{equation}
At zero forward communication,
\begin{equation}\label{eq:ns-zero-forward}
 f^{\rm NS}(\rho,0)=V(\rho,1)
   =\Frec(R;C|B)_\rho.
\end{equation}
\end{corollary}

\begin{proof}[Proof of Corollary~\ref{cor:ns-finite-program}]
By \eqref{eq:operational-optimal-fidelity}--\eqref{eq:operational-target-overlap},
$f^{\rm NS}(\rho,m)$ is the supremum of the target overlap over all allowed
protocols using at most $m$ forward bits. If such a protocol $\Pi$ induces
the channel $\Lambda$, then its output is
$\omega^\Pi(\rho)=(\id_R\otimes\Lambda)(\rho_{RABC})$. Its target overlap is
\begin{align*}
 \langle\psi|\omega^\Pi(\rho)|\psi\rangle
 &=\langle\psi|(\id_R\otimes\Lambda)(\rho_{RABC})|\psi\rangle
 =\Tr[J(K_\rho^{\rm pur})J(\Lambda)],
\end{align*}
where the last equality follows from the Kraus expansion used in \eqref{eq:one-shot-V-choi} for the purified source operator $K_\rho^{\rm pur}$. Theorem~\ref{thm:ns-exact-simulation} says that these
protocols induce exactly the channels satisfying $g(J(\Lambda))\le2^m$.
For fixed $M\geq1$, the feasible Choi pairs $(J(\Phi),J(\Omega))$ in \eqref{eq:one-shot-V} form a closed subset of the product of two compact sets, namely the CPTNI and CPTP Choi operators, respectively. Since the objective $\Tr[J(K_\rho^{\rm pur})J(\Phi)]$ is continuous in $J(\Phi)$, some feasible pair attains the supremum. The same holds if we require $\Phi$ to be trace preserving, since this adds a closed constraint. Thus optimizing over protocols gives the channel maximum in \eqref{eq:ns-finite-program}.

Next we establish \eqref{eq:ns-fidelity-sandwich} from right to left. We begin with the rightmost inequality. By Proposition~\ref{prop:causal-domination}, a CPTNI map $\Phi$ admits a channel $\Omega$ satisfying the conditions in \eqref{eq:one-shot-V} if and only if $g(J(\Phi))\leq M$. We may therefore write the supremum in \eqref{eq:one-shot-V-choi} as a maximum,
\begin{equation}\label{eq:relaxed-V}
 V(\rho,M)=\max_{\substack{\Phi\ {\rm CP}\\
 k(J(\Phi))\le1,\ g(J(\Phi))\le M}}\Tr[J(K_\rho^{\rm pur})J(\Phi)].
\end{equation}
Every channel in \eqref{eq:ns-finite-program} is feasible in
\eqref{eq:relaxed-V} when $M=2^m$, so $f^{\rm NS}(\rho,m)\le V(\rho,2^m)$
for every $m\ge0$. This proves the rightmost bound in \eqref{eq:ns-fidelity-sandwich}.

We now prove the middle inequality in \eqref{eq:ns-fidelity-sandwich}. For $m\ge1$, let $M=2^m$ and take an optimizer $\Phi$ of $V(\rho,M-1)$.
Lemma~\ref{lem:completion} gives a channel $\Lambda\ge_{\rm CP}\Phi$ with
$g(J(\Lambda))\le g(J(\Phi))+1\le M$. Since $J(K_\rho^{\rm pur})\ge0$ and
$J(\Lambda)\ge J(\Phi)$, the target overlap of $\Lambda$ is at least that of
$\Phi$. Its feasibility in \eqref{eq:ns-finite-program} gives
$V(\rho,M-1)\le f^{\rm NS}(\rho,m)$.

For the leftmost inequality in \eqref{eq:ns-fidelity-sandwich}, let $1\le M\le M'$. Scaling an optimizer for $M'$ by $M/M'$ gives a feasible map for $M$ with
the same factor in its overlap. Hence
\begin{equation}\label{eq:relaxed-scaling}
 V(\rho,M)\geq\frac{M}{M'}V(\rho,M'),\qquad 1\leq M\leq M'.
\end{equation}
Applying \eqref{eq:relaxed-scaling} at $M-1$ and $M=2^m$ gives
$(1-2^{-m})V(\rho,2^m)\le V(\rho,2^m-1)$, completing
\eqref{eq:ns-fidelity-sandwich}.

Finally, we establish the claim for zero forward communication. At $m=0$, by \eqref{eq:one-shot-V}, an optimizer $\Phi$ of $V(\rho,1)$ satisfies
$\Phi\le_{\rm CP}\Omega$ for a channel $\Omega$ with no signalling from
Alice to Bob. Since $\Omega-\Phi$ is completely
positive, $(\id_R\otimes(\Omega-\Phi))(\rho_{RABC})\ge0$. Its expectation
in the target state $|\psi\rangle_{RABC'}$ is therefore nonnegative, so
\begin{align*}
 V(\rho,1)
 &=\langle\psi|(\id_R\otimes\Phi)(\rho_{RABC})|\psi\rangle
 \le \langle\psi|(\id_R\otimes\Omega)(\rho_{RABC})|\psi\rangle
 \le f^{\rm NS}(\rho,0).
\end{align*}
The first equality holds because $\Phi$ attains $V(\rho,1)$, and the last
inequality holds because $\Omega$ is feasible in \eqref{eq:ns-finite-program}
with zero forward bits. The upper bound $f^{\rm NS}(\rho,0)\le V(\rho,1)$
then gives equality.
At $M=1$, the constraint $g(J(\Phi))\le1$ implies $k(J(\Phi))\le1$.
Proposition~\ref{prop:dual-sdp} then evaluates the maximum, and the
fidelity-of-recovery identity in Theorem~\ref{thm:half}, using
\eqref{eq:source-representations}, gives
\begin{equation}\label{eq:one-shot-V-recovery}
 V(\rho,1)=\bigl(\hdnorm[B\to AC]{K_\rho^{\rm pur}}\bigr)^{2}
       =\Frec(R;C|B)_\rho>0.
\end{equation}
This proves \eqref{eq:ns-zero-forward}.
\end{proof}

\subsection{Step 2: Asymptotic achievability}\label{sec:achievability-asymptotic}

\subsubsection{The asymptotic norm identity}
\label{sec:regularization-proof}

In this subsection, we first identify the supremum in \eqref{eq:rankone-Q} with a real interpolation norm of $K_\rho^{\rm pur}$. We then compare this norm with the complex interpolation norm defining the R\'enyi conditional mutual information. The comparison factor grows at most linearly in the number $n$ of copies, so the $n$th roots of the two norms have the same limit.

Equip the space of linear maps $Z:X\otimes Y\to X'\otimes Y'$ with the trace norm and the dual causal norm. We now do real interpolation on these norms following the construction in Bergh and L\"ofstr\"om~\cite[Section~3.1, Eq.~(5)]{BLinterpolation}. For this pair of norms, the $K$-functional at $t>0$ and a norm at $0<s<1$ are given by
\begin{align}\label{eq:real-k-definition}
 \mathcal K(t,Z)&=\inf_{Z=D+B}\{\norm{D}_1+t\hdnorm[Y\to X]{B}\},\qquad
 \mathcal R_s(Z)=\sup_{t>0}t^{-s}\mathcal K(t,Z)\ .
\end{align}
In the notation of \cite[Section~3.1, Eq.~(5)]{BLinterpolation}, $\mathcal R_s$ is the norm obtained from the real interpolation functor $K_{\theta,q}$ with $\theta=s$ and $q=\infty$. In particular, $\mathcal R_s(Z)$ is the smallest constant $C$ such that $\mathcal K(t,Z)\le C t^s$ for every $t>0$.

\begin{lemma}[Real interpolation formula for the one-shot quantity]\label{lem:one-shot-real-interpolation}
Let $0<s<1$. For every linear map $Z:X\otimes Y\to X'\otimes Y'$, we have
\begin{align*}
 \mathcal R_s(Z) &{}=\sup_{K\ne0}\frac{|\Tr[Z^\dagger K]|}{\norm{K}^{1-s}\hnorm[Y\to X]{K}^s} \ ,
\end{align*}
where $K$ has the same domain and codomain as $Z$. In particular, for $Z=K_\rho^{\rm pur}$ as in Theorem~\ref{thm:variational-norm-bound}, with $X=AC$, $Y=B$, $X'=A$ and $Y'=BC'$, we have $\mathcal R_s(K_\rho^{\rm pur})=\sqrt{Q_s(\rho)}$.
\end{lemma}

\begin{proof}
Fix $t>0$. Since $\mathcal K(t,\cdot)$ is a norm on a finite-dimensional space, $\mathcal K(t,Z)$ is the supremum of $|\Tr[Z^\dagger K]|$ over its dual unit ball. We first identify this ball.

Suppose $K$ belongs to the dual unit ball, so $|\Tr[Z^\dagger K]|\leq\mathcal K(t,Z)$ for every $Z$. Taking $(D,B)=(Z,0)$ or $(0,Z)$ in \eqref{eq:real-k-definition} gives $\mathcal K(t,Z)\le\norm{Z}_1$ and $\mathcal K(t,Z)\le t\hdnorm[Y\to X]{Z}$, respectively. Thus $|\Tr[Z^\dagger K]| \leq \min\{\norm{Z}_{1}, t\hdnorm[Y\to X]{Z}\}$ for every $Z$. By trace-norm duality \eqref{eq:trace-operator-duality} and causal-norm duality \eqref{eq:nu}, taking the supremum over $\norm{Z}_1\le1$ in the first inequality gives $\norm{K}\le1$, and taking the supremum over $\hdnorm[Y\to X]{Z}\le1$ in the second gives $\hnorm[Y\to X]{K}\le t$. Here we have again used that the dual of the dual norm equals the original norm in finite dimensions. Thus both bounds are necessary for $K$ to be an element of the dual unit ball.

Conversely, if $K$ satisfies both $\norm{K}\le1$ and $\hnorm[Y\to X]{K}\le t$, then every decomposition $Z=D+B$ gives
\begin{align}
 |\Tr[Z^\dagger K]| &{}\le|\Tr[D^\dagger K]|+|\Tr[B^\dagger K]|\notag\\
 &{}\le\norm{D}_1\norm{K}+\hdnorm[Y\to X]{B}\hnorm[Y\to X]{K}\notag\\
 &{}\le\norm{D}_1+t\hdnorm[Y\to X]{B}\ .
\end{align}
The second inequality uses trace-norm duality \eqref{eq:trace-operator-duality} for $D$ and a rearrangement of \eqref{eq:nu} for $B$.
Taking the infimum of the last bound over $Z=D+B$ gives $|\Tr[Z^\dagger K]|\le\mathcal K(t,Z)$ by \eqref{eq:real-k-definition}. We have thus shown that this inequality holds for every $Z$ if and only if $\norm K\le1$ and $\hnorm[Y\to X]{K}\le t$. Equivalently, the dual norm of $\mathcal K(t,\cdot)$ at $K$ is $\max\{\norm K,\hnorm[Y\to X]{K}/t\}$. Thus, for each fixed $Z$,
\begin{align}\label{eq:K-func-as-dual-norm-opt}
 \mathcal K(t,Z) &{}=\sup_{\substack{\norm K\le1\\ \hnorm[Y\to X]{K}\le t}}|\Tr[Z^\dagger K]|\ .
\end{align}

To remove the constraints from the supremum in \eqref{eq:K-func-as-dual-norm-opt}, fix any $K\ne0$. For $\lambda>0$, the operator $K/\lambda$ satisfies both constraints exactly when $\lambda\ge\norm K$ and $\lambda\ge\hnorm[Y\to X]{K}/t$. Since $|\Tr[Z^\dagger(K/\lambda)]|=|\Tr[Z^\dagger K]|/\lambda$, the largest value for this $K$ is obtained with the smallest allowed $\lambda$, namely $\max\{\norm K,\hnorm[Y\to X]{K}/t\}$. Taking the supremum over $K\ne0$ gives
\begin{align}\label{eq:real-k-dual}
 \mathcal K(t,Z)&=\sup_{K\ne0}\frac{|\Tr[Z^\dagger K]|}{\max\{\norm{K},\hnorm[Y\to X]{K}/t\}}\ .
\end{align}

In $\mathcal R_s(Z)=\sup_{t>0}t^{-s}\mathcal K(t,Z)$ we may now take the supremum over $t$ for each fixed $K\ne0$. Write $a=\norm K$ and $b=\hnorm[Y\to X]{K}$. The denominator $t^s\max\{a,b/t\}=\max\{t^sa,t^{s-1}b\}$ is minimized at $t=b/a$, since its first term increases with $t$ and its second decreases. Its minimum is $a^{1-s}b^s$. Hence
\begin{align}\label{eq:real-ratio}
 \mathcal R_s(Z)&=\sup_{K\ne0}\frac{|\Tr[Z^\dagger K]|}{\norm{K}^{1-s}\hnorm[Y\to X]{K}^s}\ .
\end{align}
For $Z=K_\rho^{\rm pur}$, $X=AC$, and $Y=B$, the right-hand side is exactly the expression for $\sqrt{Q_s(\rho)}$ in \eqref{eq:rankone-Q}. This completes the proof.
\end{proof}

\begin{remark}[Failure of multiplicativity]\label{rem:failure-of-mult}
The real interpolation norm \(\mathcal R_s\) in \eqref{eq:real-k-definition} need not be multiplicative over tensor products, even for two copies of the same source. Let \(A\) and \(B\) be trivial and take a pure state \(\rho_{RC}\) of two qubits with \(\rho_C=\operatorname{diag}(2/3,1/3)\). Identifying \(C'\) with \(C\), we have \(K_\rho^{\rm pur}=\rho_C\). As in the proof of Proposition~\ref{prop:examples}, the causal norm of \(K\) is its trace norm.

Set \(s=1/2\). By homogeneity in \eqref{eq:real-ratio}, we may take \(\norm K=1\). Writing \(t=\norm K_1\), we have \(1\le t\le 2\) and

\begin{equation*}
 \frac{|\Tr[(K_\rho^{\rm pur})^\dagger K]|}{\sqrt{\norm K\,\norm K_1}}
 =\frac{|\Tr K+\langle 0|K|0\rangle|}{3\sqrt t}
 \le \frac{t+1}{3\sqrt t}
 \le \frac{1}{\sqrt 2}.
\end{equation*}

The last inequality follows since \((t+1)/\sqrt t\) is increasing on \([1,2]\). Taking \(K=I_C\) attains equality, so \(\mathcal R_{1/2}(K_\rho^{\rm pur})=1/\sqrt 2\). On two copies, \((K_\rho^{\rm pur})^{\otimes 2}=\operatorname{diag}(4,2,2,1)/9\). Taking \(K=\operatorname{diag}(1,1,1,0)\) in \eqref{eq:real-ratio} gives

\begin{equation*}
 \mathcal R_{1/2}((K_\rho^{\rm pur})^{\otimes 2})
 \ge \frac{4+2+2}{9\sqrt 3}
 =\frac{8}{9\sqrt 3}
 >\frac12
 =\mathcal R_{1/2}(K_\rho^{\rm pur})^2.
\end{equation*}

Thus \(Q_{1/2}(\rho^{\otimes 2})>Q_{1/2}(\rho)^2\) by Lemma~\ref{lem:one-shot-real-interpolation}. This motivates comparing \(\mathcal R_s\) with the complex interpolation norm, which is multiplicative by Proposition~\ref{prop:norm-tensor}.
\end{remark}

For the asymptotic identity, it suffices to find $C_n$ with $C_n^{1/n}\to1$
such that
\begin{align*}
 \sqrt{Q_s(\rho^{\otimes n})}
 &\le \bigl(\idnorm[B\to AC]{s}{K_\rho^{\rm pur}}\bigr)^n
 \le C_n\sqrt{Q_s(\rho^{\otimes n})}.
\end{align*}
The first inequality follows from \eqref{eq:rankone-Q} and multiplicativity over tensor products. The following lemma establishes the other inequality.

\begin{lemma}\label{lem:dyadic-comparison}
Let \(D>1\). Suppose that every linear map \(Z:X\otimes Y\to X'\otimes Y'\) satisfies
\begin{align}\label{eq:dyadic-comparison-assumption}
      D^{-1}\norm{Z}_1\le\hdnorm[Y\to X]{Z}\le\norm{Z}_1 \ .
\end{align}
Then for every such \(Z\),
\begin{equation}
 \mathcal R_s(Z)\le \idnorm[Y\to X]{s}{Z}
 \le 2^{5/4}\lceil\bits D\rceil\,\mathcal R_s(Z),\qquad 0<s<1.
\end{equation}
\end{lemma}

\begin{proof}
Let $Z,K: X \otimes Y \to X' \otimes Y'$. We have the sequence of inequalities
\begin{equation}
 |\Tr[Z^\dagger K]|
 \le \idnorm[Y\to X]{s}{Z}\inorm[Y\to X]{s}{K}
 \le \idnorm[Y\to X]{s}{Z}\norm{K}^{1-s}\hnorm[Y\to X]{K}^s.
\end{equation}
The first inequality follows from the dual norm formula \eqref{eq:app-interpolation-duality}, and the second follows from applying \eqref{eq:interpolated-norm-endpoint-bounds-causal-bounds} to the norm on $K$.
Dividing both sides by $\norm{K}^{1-s}\hnorm[Y\to X]{K}^s$ and taking the supremum
over $K\ne0$ gives $\mathcal R_s(Z)\le\idnorm[Y\to X]{s}{Z}$ by \eqref{eq:real-ratio}.

For the second inequality, we adapt the proof method of ``the fundamental lemma of interpolation theory'' in Bergh and L\"ofstr\"om~\cite[Lemma~3.3.2]{BLinterpolation}. The idea is to write $Z$ as a sum of operators $\{w_j\}_{j=1}^{\lceil\bits D\rceil}$ whose interpolated norms are each bounded by a constant times $\mathcal R_s(Z)$, independently of $j$. The triangle inequality will then allow us to establish the wanted bound.

For $j=0,\ldots,\lceil\bits D\rceil$, let $t_{j} = 2^{j}$ and let $Z=a_j+b_j$ be a minimizing decomposition for $\cK(t_{j},Z)$. We will first show that we can let $(a_{0},b_{0}) = (0,Z)$ and $(a_{\lceil \log_{2}(D) \rceil}, b_{\lceil \log_{2}(D) \rceil}) = (Z,0)$. With these choices, the sum telescopes as follows.
\begin{align}\label{eq:telescope-sum}
 \sum_{j=1}^{\lceil\bits D\rceil}(a_j-a_{j-1})
 &{}=a_{\lceil\bits D\rceil}-a_0=Z \ .
\end{align}

For $t = 1$ and any decomposition $Z=a+b$, we have
\begin{align}
 \hdnorm[Y\to X]{Z} \leq \hdnorm[Y\to X]{a}+\hdnorm[Y\to X]{b} \leq \norm{a}_1+\hdnorm[Y\to X]{b} \ ,
\end{align}
where the first inequality follows from the triangle inequality and the second uses that the dual causal norm is upper bounded by the trace norm (recall \eqref{eq:dual-causal-trace-bounds}). Taking $a=0$ and $b=Z$ attains equality, so $\cK(1,Z)=\hdnorm[Y\to X]{Z}$. As $t_{0} = 1$, this allows us to conclude $(a_{0},b_{0})=(0,Z)$ without loss of generality.

Next, for $t\ge D$ and any decomposition $Z=a+b$, we have
\begin{align}
 \norm{Z}_1 \leq \norm{a}_1+\norm{b}_1 \leq \norm{a}_1+\frac{t}{D}\norm{b}_1 \leq \norm{a}_1+t\hdnorm[Y\to X]{b} \ ,
\end{align}
where we used the triangle inequality, that $t \geq D$, and then the assumption of the lemma given in \eqref{eq:dyadic-comparison-assumption}. Taking $a=Z$ and $b=0$ attains equality, so $\cK(t,Z)=\norm{Z}_1$ for any $t \geq D$. As $t_{\lceil\bits D\rceil} = 2^{\lceil\bits D\rceil} \geq D$, we may in particular conclude $(a_{\lceil\bits D\rceil},b_{\lceil\bits D\rceil}) = (Z,0)$ without loss of generality. Thus, we have proven \eqref{eq:telescope-sum}.

To bound both norms of each summand in \eqref{eq:telescope-sum}, observe that $a_j+b_j=a_{j-1}+b_{j-1}=Z$. Thus the increment in $a_j$ is the negative of the increment in $b_j$,
\begin{equation}
 a_j-a_{j-1}=b_{j-1}-b_j \eqqcolon w_{j} \ ,\qquad j=1,\ldots,\lceil\bits D\rceil \ .
\end{equation}
Next note that by the definition of the $K$-functional $\cK$ and the interpolated norm $\cR_{s}$ (recall \eqref{eq:real-k-definition}), each minimizing decomposition satisfies
\begin{equation}
 \norm{a_j}_1+2^j\hdnorm[Y\to X]{b_j}
 =\mathcal K(2^j,Z)\le 2^{js}\mathcal R_s(Z).
\end{equation}
Note this bounds both terms on the left-hand side. Using the triangle inequality and the above bound,
\begin{equation}\label{eq:dyadic-trace-bound}
 \norm{w_j}_1
 \le \norm{a_j}_1+\norm{a_{j-1}}_1 \le \bigl(2^{js}+2^{(j-1)s}\bigr)\mathcal R_s(Z)
 \le 2\cdot 2^{js}\mathcal R_s(Z) \ ,
\end{equation}
and similarly
\begin{align}
 \hdnorm[Y\to X]{w_j}
 \le \hdnorm[Y\to X]{b_{j-1}}+\hdnorm[Y\to X]{b_j} &\le \bigl(2^{(j-1)(s-1)}+2^{j(s-1)}\bigr)\mathcal R_s(Z) \\
 &\le 2\cdot 2^{(j-1)(s-1)}\mathcal R_s(Z) \ , \label{eq:dyadic-dual-causal-bound}
\end{align}
where the final inequality uses $s-1 < 0$.

We apply \eqref{eq:interpolated-norm-endpoint-bounds-trace-bounds} to $w_j$ and substitute the bound on $\norm{w_j}_1$ from \eqref{eq:dyadic-trace-bound} and the bound on $\hdnorm[Y\to X]{w_j}$ from \eqref{eq:dyadic-dual-causal-bound}. This gives
\begin{align}
 \idnorm[Y\to X]{s}{w_j}
 &{}\le \norm{w_j}_1^{1-s}\bigl(\hdnorm[Y\to X]{w_j}\bigr)^s \notag\\
 &{}\le \bigl(2\cdot 2^{js}\mathcal R_s(Z)\bigr)^{1-s}
              \bigl(2\cdot 2^{(j-1)(s-1)}\mathcal R_s(Z)\bigr)^s \notag\\
 &{}= 2\cdot 2^{js(1-s)+(j-1)(s-1)s}\mathcal R_s(Z) \notag\\
 &{}= 2\cdot 2^{s(1-s)}\mathcal R_s(Z) \notag\\
 &{}\le 2^{5/4}\mathcal R_s(Z) \ ,
\end{align}
where the second equality uses $js(1-s)+(j-1)(s-1)s=(j-(j-1))s(1-s)=s(1-s)$ and the last inequality uses $s(1-s)\le 1/4$.
Since \(Z=\sum_{j=1}^{\lceil\bits D\rceil} w_j\) as shown in \eqref{eq:telescope-sum}, the triangle inequality finishes the proof.
\end{proof}

\begin{theorem}[Asymptotic norm characterization]
\label{thm:regularization}
For every source $\rho_{RBC}$ and $0\le s\le1$, allowing arbitrary
joint CPTNI operations on tensor powers gives
\begin{equation}\label{eq:reg}
 \lim_{n\to\infty}Q_s(\rho^{\otimes n})^{1/n}
 =\bigl(\idnorm[B\to AC]{s}{K_\rho^{\rm pur}}\bigr)^2
 =2^{-C_\rho(s)}.
\end{equation}
\end{theorem}
\begin{proof}[Proof of Theorem~\ref{thm:regularization}]
Fix $0<s<1$. In state redistribution, Alice initially holds $AC$ and retains $A$, while Bob initially holds $B$ and receives $C$ in the register $C'$. Accordingly, the source operator in Theorem~\ref{thm:variational-norm-bound} is $K_\rho^{\rm pur}=\rho_{ABC'}U:AC\otimes B\to A\otimes BC'$. For $n$ copies, we choose the purification $|\psi\rangle_{RABC}^{\otimes n}$ and group each party's input and output registers to apply Lemma~\ref{lem:dyadic-comparison}. In particular, we choose
\begin{align*}
 K_{\rho^{\otimes n}}^{\rm pur}
 &{}=\rho_{ABC'}^{\otimes n}U^{\otimes n}=(K_\rho^{\rm pur})^{\otimes n}\colon
 \underbrace{(AC)^{\otimes n}}_{X}\otimes\underbrace{B^{\otimes n}}_{Y}
 \longrightarrow
 \underbrace{A^{\otimes n}}_{X'}\otimes\underbrace{(BC')^{\otimes n}}_{Y'} \ .
\end{align*}
The dimension of Alice's input $X$ is $(d_A d_C)^n$. Thus \eqref{eq:dual-causal-trace-bounds} gives, for every linear map $Z$ between these spaces,
\begin{align*}
 (d_A d_C)^{-n}\norm{Z}_1
 &{}\le \hdnorm[B^{\otimes n}\to (AC)^{\otimes n}]{Z}\le \norm{Z}_1 \ .
\end{align*}
For $d_A d_C>1$, this means the assumption in \eqref{eq:dyadic-comparison-assumption} for Lemma~\ref{lem:dyadic-comparison} holds with $D=(d_A d_C)^n$. Thus, applying Lemma~\ref{lem:dyadic-comparison} to $(K_\rho^{\rm pur})^{\otimes n}$,
we have
\begin{align}
      \cR_{s}((K_\rho^{\rm pur})^{\otimes n}) \leq \norm{(K_\rho^{\rm pur})^{\otimes n}}_{(Y \to X)^{s}}^{\ast} \leq 2^{5/4}\lceil \log_{2}(D) \rceil \cR_{s}((K_\rho^{\rm pur})^{\otimes n})\, .
\end{align}
By Lemma~\ref{lem:one-shot-real-interpolation}, $\cR_{s}((K_\rho^{\rm pur})^{\otimes n}) =\sqrt{Q_s(\rho^{\otimes n})}$. By the multiplicativity over the tensor product of the interpolated norm (Proposition~\ref{prop:norm-tensor}), $\norm{(K_\rho^{\rm pur})^{\otimes n}}_{(Y \to X)^{s}}^{\ast} = \bigl(\idnorm[B\to AC]{s}{K_\rho^{\rm pur}}\bigr)^n$. Using these substitutions, defining $C_{n} \coloneq 2^{5/4}\lceil n\bits(d_A d_C)\rceil$, and re-arranging and squaring the inequalities gives
\begin{equation}
      C_{n}^{-2}\bigl(\idnorm[B\to AC]{s}{K_\rho^{\rm pur}}\bigr)^{2n}
 \le Q_s(\rho^{\otimes n})
 \le \bigl(\idnorm[B\to AC]{s}{K_\rho^{\rm pur}}\bigr)^{2n}.
\end{equation}
If instead $d_A d_C=1$, then Alice's full input $X=(AC)^{\otimes n}$ has dimension $(d_A d_C)^n=1$. Applying \eqref{eq:causal-elementary-bounds} with Alice's input $X$ and Bob's input $Y=B^{\otimes n}$ gives
\begin{align*}
 \norm K &{}\leq \hnorm[Y\to X]{K}\leq (d_A d_C)^n\norm K=\norm K \ .
\end{align*}
Thus the causal norm coincides with the operator norm. Substituting into \eqref{eq:real-ratio} and using trace-norm duality \eqref{eq:trace-operator-duality}, we obtain
\begin{align*}
 \mathcal R_s(Z)
 &{}=\sup_{K\ne0}\frac{|\Tr[Z^\dagger K]|}{\norm K^{1-s}\norm K^s}
 =\sup_{K\ne0}\frac{|\Tr[Z^\dagger K]|}{\norm K}
 =\norm Z_1 \ .
\end{align*}
Applying \eqref{eq:interpolated-norm-endpoint-bounds-trace-bounds} with the same input systems gives
\begin{align*}
 \norm Z_1 &{}=(d_A d_C)^{-ns}\norm Z_1\leq \idnorm[Y\to X]{s}{Z}\leq \norm Z_1 \ .
\end{align*}
Hence both interpolation norms equal $\norm Z_1$, so we may take $C_n=1$ for every $n$. In either case, because $\lim_{n \to \infty} C_{n}^{1/n} = 1$, taking the $n$-th root proves
\begin{equation}
 \lim_{n\to\infty}Q_s(\rho^{\otimes n})^{1/n}
 =\bigl(\idnorm[B\to AC]{s}{K_\rho^{\rm pur}}\bigr)^2.
\end{equation}
This proves \eqref{eq:reg} for $0<s<1$.
At \(s=0\), \eqref{eq:rankone-Q} gives
\(Q_0=\bigl(\norm{K_\rho^{\rm pur}}_1\bigr)^2\), and at \(s=1\), it gives
\(Q_1=\bigl(\hdnorm[B\to AC]{K_\rho^{\rm pur}}\bigr)^{2}\).
Multiplicativity of the trace norm and the dual causal norm
establishes \eqref{eq:reg} at $s=0$ and $s=1$, respectively. This completes the proof.
\end{proof}

\subsubsection{Exponent of the one-shot program}
\label{sec:relaxed-exponent}

Fix the source $\rho$. We apply the one-shot program \eqref{eq:one-shot-V} to $\rho^{\otimes n}$, grouping each party's input and output registers as in the proof of Theorem~\ref{thm:regularization}. Theorem~\ref{thm:regularization} determines the asymptotic behaviour of $Q_s(\rho^{\otimes n})$, which involves optimizing $M^{-s}V(\rho^{\otimes n},M)$ over $M$. We now want to determine the exponent of the optimal target overlap at a fixed rate $r$ while allowing for CPTNI maps. For $n\geq 1$ and $r\geq 0$, define the fidelity exponent for $n$ copies by
\begin{align}\label{eq:finite-error-exponent}
 e_n(r) &{}:=-\frac1n\bits V(\rho^{\otimes n},2^{nr}) \ .
\end{align}
We then define the strong-converse exponent of the task as
\begin{align}\label{eq:relaxed-limit}
 e_{\rm NS,QSR}(r) &{}\coloneq \lim_{n\to\infty}e_n(r)
 =\lim_{n\to\infty}-\frac1n\bits V(\rho^{\otimes n},2^{nr}) \ .
\end{align}

Lemma~\ref{lem:relaxed-exponent-properties} below proves that this limit exists. To see why it gives the strong-converse exponent of the task even though we allow CPTNI maps in \eqref{eq:one-shot-V}, let $m_n=\lfloor nr\rfloor$. For $m_n\geq 1$, applying \eqref{eq:ns-fidelity-sandwich} to $\rho^{\otimes n}$ and using $1-2^{-m_n}\geq 1/2$ gives
\begin{align}
 \frac12 V(\rho^{\otimes n},2^{m_n})
 &{}\leq f^{\rm NS}(\rho^{\otimes n},m_n)\leq V(\rho^{\otimes n},2^{m_n}) \ .
\end{align}
For $m_n=0$, \eqref{eq:ns-zero-forward} gives $f^{\rm NS}(\rho^{\otimes n},0)=V(\rho^{\otimes n},1)$, so the same bounds hold. Taking $-\frac1n\bits$ reverses the inequalities and gives
\begin{align*}
 e_n(m_n/n)
 &{}\leq -\frac1n\bits f^{\rm NS}(\rho^{\otimes n},m_n)\leq e_n(m_n/n)+\frac1n \ .
\end{align*}
It remains to account for rounding $nr$ down to $m_n$ bits. By \eqref{eq:relaxed-scaling} with $M=2^{m_n}$ and $M'=2^{nr}$ and by monotonicity of $V(\rho^{\otimes n},\cdot)$,
\begin{align*}
 2^{m_n-nr}V(\rho^{\otimes n},2^{nr})
 &{}\leq V(\rho^{\otimes n},2^{m_n})\leq V(\rho^{\otimes n},2^{nr}) \ .
\end{align*}

Thus $0\leq e_n(m_n/n)-e_n(r)\leq (nr-m_n)/n<1/n$. Combining the two bounds gives

\begin{align*}
 0 &{}\leq -\frac1n\bits f^{\rm NS}(\rho^{\otimes n},\lfloor nr\rfloor)-e_n(r)<\frac2n \ .
\end{align*}

Taking $n\to\infty$ and using \eqref{eq:exponent-definition} and \eqref{eq:relaxed-limit}, we obtain

\begin{align}\label{eq:ns-qsr-operational-exponent}
 E_{\rm sq}^{\rm NS}(\rho,r)
 &{}=\lim_{n\to\infty}-\frac1n\bits f^{\rm NS}(\rho^{\otimes n},\lfloor nr\rfloor)
 =e_{\rm NS,QSR}(r) \ .
\end{align}

\begin{lemma}[Existence and properties of the exponent]\label{lem:relaxed-exponent-properties}
For every $r\geq 0$, the limit in \eqref{eq:relaxed-limit} exists. The function $e_{\rm NS,QSR}$ is convex, nonincreasing and $1$-Lipschitz, and $e_{\rm NS,QSR}(r)=0$ for $r\geq 2\bits d_C$. Moreover, $e_n$ converges uniformly to $e_{\rm NS,QSR}$ on $[0,2\bits d_C]$.
\end{lemma}

\begin{proof}
We first establish properties of the finite-$n$ fidelity exponent $e_n$ and then show that they pass to the limit.

\textit{Zero for $r\geq 2\bits d_C$.} As every feasible map in \eqref{eq:one-shot-V} is trace nonincreasing, $V(\rho^{\otimes n},M)\leq 1$. Moreover, the $C^n$ registers can be perfectly transmitted to Bob by quantum teleportation. Teleportation uses a single classical message with $d_C^{2n}$ possible values. By Theorem~\ref{thm:ns-exact-simulation}, the resulting channel $\Lambda$ satisfies $g(J(\Lambda))\leq d_C^{2n}$. Thus \eqref{eq:relaxed-V} gives $V(\rho^{\otimes n},M)=1$ for $M\geq d_C^{2n}$. In particular, $e_n(r)=0$ for $r\geq 2\bits d_C$.

\textit{Nonincreasing and $1$-Lipschitz.} Increasing $M$ enlarges the feasible set in \eqref{eq:one-shot-V}, so $V(\rho,M)$ is nondecreasing in $M$. Combining this with the scaling bound in \eqref{eq:relaxed-scaling}, we have for $0\leq r\leq r'$
\begin{align*}
 2^{-n(r'-r)}V(\rho^{\otimes n},2^{nr'})
 &{}\leq V(\rho^{\otimes n},2^{nr})\leq V(\rho^{\otimes n},2^{nr'}) \ .
\end{align*}
Taking $r'=2\bits d_C$ shows that the overlap is also positive for $r<2\bits d_C$. Applying $-\frac1n\log_2$ to the inequalities reverses their order and gives
\begin{align*}
 e_n(r') &{}\leq e_n(r)\leq e_n(r')+r'-r \ .
\end{align*}
Thus $e_n$ is nonincreasing and $1$-Lipschitz for every $n$.

\textit{Existence of the limit.} Next, we can apply feasible operations independently to the first $n$ copies and the remaining $m$ copies. If $\Phi_i\leq_{\rm CP}M_i\Omega_i$ for $i=1,2$, then $\Phi_1\otimes\Phi_2\leq_{\rm CP}M_1M_2(\Omega_1\otimes\Omega_2)$. The product operation is trace nonincreasing, the product channel still has no signalling from Alice to Bob, and the target overlaps multiply. Hence
\begin{align}\label{eq:relaxed-product-bound}
 V(\rho^{\otimes(n+m)},M_1M_2)
 &{}\geq V(\rho^{\otimes n},M_1)V(\rho^{\otimes m},M_2) \ .
\end{align}
Setting $M_1=2^{nr}$ and $M_2=2^{mr}$ and taking the negative logarithm gives
\begin{align*}
 (n+m)e_{n+m}(r) &{}\leq n e_n(r)+m e_m(r) \ .
\end{align*}
For each fixed $r$, the sequence $n e_n(r)$ is therefore subadditive and nonnegative. By Fekete's lemma, the limit in \eqref{eq:relaxed-limit} exists and equals $\inf_{n\geq1}e_n(r)$.

Now fix $0\leq r\leq r'$. Taking $n\to\infty$ in $e_n(r')\leq e_n(r)\leq e_n(r')+r'-r$ gives
\begin{align*}
 e_{\rm NS,QSR}(r') &{}\leq e_{\rm NS,QSR}(r)\leq e_{\rm NS,QSR}(r')+r'-r \ .
\end{align*}
The first inequality shows that $e_{\rm NS,QSR}$ is nonincreasing. Together the inequalities give $0\leq e_{\rm NS,QSR}(r)-e_{\rm NS,QSR}(r')\leq r'-r$, so $e_{\rm NS,QSR}$ is $1$-Lipschitz. For $r\geq 2\bits d_C$, we have $e_n(r)=0$ for every $n$, so $e_{\rm NS,QSR}(r)=\lim_{n\to\infty}e_n(r)=0$.

\textit{Convexity.} Fix $r_1,r_2\geq0$ and $0<\lambda<1$. For sufficiently large $n$, use rate $r_1$ on the first $k_n=\lfloor\lambda n\rfloor$ copies and rate $r_2$ on the remaining $n-k_n$ copies. The resulting average rate is $(k_n r_1+(n-k_n)r_2)/n$. Applying \eqref{eq:relaxed-product-bound} with $M_1=2^{k_n r_1}$ and $M_2=2^{(n-k_n)r_2}$ and taking $-\frac1n\log_2$ gives
\begin{equation}
 e_n\!\left(\frac{k_n}{n}r_1+
                   \frac{n-k_n}{n}r_2\right)
 \leq \frac{k_n}{n}e_{k_n}(r_1)
       +\frac{n-k_n}{n}e_{n-k_n}(r_2).
\end{equation}
Since $e_n$ is $1$-Lipschitz, replacing the rate on the left by $\lambda r_1+(1-\lambda)r_2$ changes the left side by at most $|k_n/n-\lambda|\,|r_1-r_2|$, which tends to zero. Both $k_n$ and $n-k_n$ tend to infinity, so taking the limit gives
\begin{align*}
 e_{\rm NS,QSR}(\lambda r_1+(1-\lambda)r_2)
 &{}\leq\lambda e_{\rm NS,QSR}(r_1)+(1-\lambda)e_{\rm NS,QSR}(r_2) \ .
\end{align*}
Thus, the exponent is convex by definition.

\textit{Uniform convergence.} By applying Fekete's lemma above, we established that $e_n(r)\to e_{\rm NS,QSR}(r)$ for each fixed $r\geq 0$. This gives pointwise convergence. To prove uniform convergence, fix $\varepsilon>0$ and choose finitely many rates $r_1,\ldots,r_k\in[0,2\bits d_C]$ such that every $r$ in this interval satisfies $|r-r_i|\leq\varepsilon/3$ for some $i$. For each $i$, pointwise convergence at $r_i$ gives an integer $N_i$ such that $|e_n(r_i)-e_{\rm NS,QSR}(r_i)|\leq\varepsilon/3$ for every $n\geq N_i$. Since there are only finitely many chosen rates, we can take $N=\max_{1\leq i\leq k}N_i$. The bound then holds simultaneously at all $k$ rates whenever $n\geq N$.

Now fix any $r\in[0,2\bits d_C]$ and choose $i$ such that $|r-r_i|\leq\varepsilon/3$. For every $n\geq N$, we have
\begin{align*}
 |e_n(r)-e_{\rm NS,QSR}(r)|
 &{}\leq |e_n(r)-e_n(r_i)|+|e_n(r_i)-e_{\rm NS,QSR}(r_i)|+|e_{\rm NS,QSR}(r_i)-e_{\rm NS,QSR}(r)|\\
 &{}\leq |r-r_i|+\frac{\varepsilon}{3}+|r_i-r|\\
 &{}\leq \varepsilon \ ,
\end{align*}
where the second inequality uses the $1$-Lipschitz property of $e_n$ and $e_{\rm NS,QSR}$ for the first and third terms, respectively, and the choice of $N$ for the middle term. Since $N$ is independent of $r$, the convergence is uniform on $[0,2\bits d_C]$.
\end{proof}

\begin{theorem}[Norm characterization of the strong-converse exponent]\label{thm:relaxed-exponent}
For every $r\geq0$, the exponent defined in \eqref{eq:relaxed-limit} satisfies
\begin{equation}\label{eq:relaxed-exact-exponent}
 e_{\rm NS,QSR}(r)=
 \max_{0\leq s\leq1}\left\{-2\bits \idnorm[B\to AC]{s}{K_\rho^{\rm pur}}-sr\right\}.
\end{equation}
\end{theorem}

\begin{proof}
We first use Theorem~\ref{thm:regularization} and the uniform convergence in Lemma~\ref{lem:relaxed-exponent-properties} to express $C_\rho(s)$ as $\min_{r'\geq0}\{e_{\rm NS,QSR}(r')+sr'\}$ for each fixed $s\in[0,1]$. We then use the properties of $e_{\rm NS,QSR}$ from the same lemma to show that for each fixed rate $r\geq0$ we can choose $s\in[0,1]$ so that $r$ is one of the minimizing rates.

\textit{Expressing $C_\rho(s)$ in terms of $e_{\rm NS,QSR}$.} Fix $0\leq s\leq1$. As shown in the proof of Lemma~\ref{lem:relaxed-exponent-properties}, $V(\rho^{\otimes n},M)=1$ for $M\geq d_C^{2n}$. On this range $M^{-s}V(\rho^{\otimes n},M)=M^{-s}\leq d_C^{-2ns}$, with equality at $M=d_C^{2n}$. Thus we can restrict the supremum in defining $Q_{s}$ in \eqref{eq:one-shot-Q} to $[1,d_C^{2n}]$. Since the finite-$n$ fidelity exponent $e_n$ is $1$-Lipschitz by the proof of Lemma~\ref{lem:relaxed-exponent-properties}, $V(\rho^{\otimes n},\cdot)$ is continuous by \eqref{eq:finite-error-exponent}. Hence the supremum is attained and we have
\begin{align}\label{eq:Q-budget-transform}
 Q_s(\rho^{\otimes n})
 &{}=\max_{1\leq M\leq d_C^{2n}}M^{-s}V(\rho^{\otimes n},M) \ .
\end{align}
As $M$ ranges from $1$ to $d_C^{2n}$, the rate $r=\frac1n\bits M$ ranges from $0$ to $2\bits d_C$. By the definition of $e_n$, the objective in \eqref{eq:Q-budget-transform} becomes
\begin{align*}
 2^{-nsr}V(\rho^{\otimes n},2^{nr})
 &{}=2^{-nsr}2^{-ne_n(r)}=2^{-n(e_n(r)+sr)} \ .
\end{align*}
Maximizing this expression is equivalent to minimizing $e_n(r)+sr$. Thus
\begin{equation}\label{eq:relaxed-finite-transform}
 -\frac1n\bits Q_s(\rho^{\otimes n})
 =\min_{0\leq r\leq 2\bits d_C}\{e_n(r)+sr\}.
\end{equation}
By Lemma~\ref{lem:relaxed-exponent-properties}, for every $\varepsilon>0$ and all sufficiently large $n$, we have $|e_n(r)-e_{\rm NS,QSR}(r)|\leq\varepsilon$ for every $r\in[0,2\bits d_C]$. Thus replacing $e_n$ by $e_{\rm NS,QSR}$ changes the minimum in \eqref{eq:relaxed-finite-transform} by at most $\varepsilon$. The left side of \eqref{eq:relaxed-finite-transform} is $-\bits\bigl(Q_s(\rho^{\otimes n})^{1/n}\bigr)$, which tends to $C_\rho(s)$ by Theorem~\ref{thm:regularization}. We conclude that
\begin{equation}\label{eq:relaxed-Legendre}
 C_\rho(s)=-2\bits \idnorm[B\to AC]{s}{K_\rho^{\rm pur}}
 =\min_{0\leq r\leq 2\bits d_C}\{e_{\rm NS,QSR}(r)+sr\}.
\end{equation}

\textit{Recovering the exponent at a fixed rate.} Fix $r\geq0$ and let $s\in[0,1]$. Since $e_{\rm NS,QSR}(r')=0$ for $r'\geq 2\bits d_C$ and $sr'$ is nondecreasing in $r'$, extending the minimum in \eqref{eq:relaxed-Legendre} to all nonnegative rates leaves its value unchanged. Thus
\begin{align*}
 C_\rho(s) &{}=\min_{r'\geq0}\{e_{\rm NS,QSR}(r')+sr'\} \ .
\end{align*}
Since $r'=r$ is a feasible choice in this minimization, we have
\begin{align*}
 C_\rho(s) &{}\leq e_{\rm NS,QSR}(r)+sr \ .
\end{align*}
Subtracting $sr$ from both sides gives $C_\rho(s)-sr\leq e_{\rm NS,QSR}(r)$. Since this holds for every $s\in[0,1]$, we obtain
\begin{align}\label{eq:error-exponent-as-max-over-s-bound-1}
 \max_{0\leq s\leq1}\{C_\rho(s)-sr\}
 &{}\leq e_{\rm NS,QSR}(r) \ .
\end{align}

For each fixed $s\in[0,1]$, \eqref{eq:relaxed-Legendre} guarantees that there is at least one minimizing rate. This rate may depend on $s$ and need not be unique. We will show that for every $r\geq0$ there exists an $s\in[0,1]$ such that
\begin{align*}
 r &{}\in\operatorname*{arg\,min}_{r'\geq0}\{e_{\rm NS,QSR}(r')+sr'\} \ .
\end{align*}
For such an $s$, we have $C_\rho(s)=e_{\rm NS,QSR}(r)+sr$, which gives equality in \eqref{eq:error-exponent-as-max-over-s-bound-1}.

We break this into cases. First, suppose $0<r<2\bits d_C$. If $e_{\rm NS,QSR}$ were differentiable at $r$, choosing $s=-e'_{\rm NS,QSR}(r)$ would make the derivative of $e_{\rm NS,QSR}(r')+sr'$ vanish at $r'=r$. By convexity, $r$ would then be a global minimizer. In general, $e_{\rm NS,QSR}$ is convex by Lemma~\ref{lem:relaxed-exponent-properties} and $r$ is an interior point of $[0,\infty)$, so $e_{\rm NS,QSR}$ admits a \emph{subgradient} at $r$~\cite[Sections~1 and~2.1]{BoydSubgradients}. We write this subgradient as $-s$. By definition, for every $r'\geq0$,
\begin{align}\label{eq:ns-qsr-subgradient}
 e_{\rm NS,QSR}(r') &{}\geq e_{\rm NS,QSR}(r)-s(r'-r) \ .
\end{align}
For $r'>r$, monotonicity gives $-s(r'-r)\leq e_{\rm NS,QSR}(r')-e_{\rm NS,QSR}(r)\leq 0$, so $s\geq0$. For $0\leq r'<r$, we combine \eqref{eq:ns-qsr-subgradient} with the $1$-Lipschitz property of $e_{\rm NS,QSR}$ from Lemma~\ref{lem:relaxed-exponent-properties} to obtain
\begin{align*}
 s(r-r') &{}\leq e_{\rm NS,QSR}(r')-e_{\rm NS,QSR}(r) {}\leq |e_{\rm NS,QSR}(r')-e_{\rm NS,QSR}(r)|{}\leq |r'-r|=r-r' \ .
\end{align*}
Dividing by $r-r'>0$ gives $s\leq1$. Thus $s\in[0,1]$. Rearranging \eqref{eq:ns-qsr-subgradient} gives $e_{\rm NS,QSR}(r')+sr'\geq e_{\rm NS,QSR}(r)+sr$ for every $r'\geq0$, so $r$ is a minimizer for this $s$.

Next, suppose $r=0$. Applying the $1$-Lipschitz property in Lemma~\ref{lem:relaxed-exponent-properties} to $0$ and any $r'\geq0$ gives
\begin{align*}
 e_{\rm NS,QSR}(0)-e_{\rm NS,QSR}(r')
 {}\leq |e_{\rm NS,QSR}(0)-e_{\rm NS,QSR}(r')|{}\leq |0-r'|=r' \ .
\end{align*}
Rearranging gives $e_{\rm NS,QSR}(r')+r'\geq e_{\rm NS,QSR}(0)$, with equality at $r'=0$. Hence $C_\rho(1) = \min_{r' \geq 0}\{e_{\rm NS,QSR}(r')+r'\} = e_{\rm NS,QSR}(0)$.

Finally, for $r\geq 2\bits d_C$, take $s=0$, since $e_{\rm NS,QSR}(r)=0$ is already the minimum of $e_{\rm NS,QSR}$. This also covers $d_C=1$, when $2\bits d_C=0$.

In summary, in all three cases the chosen $s$ gives
\begin{align*}
 e_{\rm NS,QSR}(r) &{}=C_\rho(s)-sr\leq\max_{0\leq u\leq1}\{C_\rho(u)-ur\} \ .
\end{align*}
Substituting the expression for $C_\rho(s)$ from \eqref{eq:relaxed-Legendre} proves \eqref{eq:relaxed-exact-exponent} and completes the proof.
\end{proof}

\subsubsection{Attainment of the operational exponent}

\begin{proof}[Proof of the achievability direction of Theorem~\ref{thm:ns-exponent}]
Combining \eqref{eq:ns-qsr-operational-exponent} with Theorem~\ref{thm:relaxed-exponent} and using \eqref{eq:relaxed-Legendre} gives
\begin{align*}
 E_{\rm sq}^{\rm NS}(\rho,r)
 &{}=e_{\rm NS,QSR}(r)=\max_{0\leq s\leq 1}\{C_\rho(s)-sr\} \ .
\end{align*}
Substituting $s=(1-\alpha)/\alpha$ and $C_\rho(s)=s\I_{1/(1+s)}(R;C|B)_\rho$ gives the last expression in Theorem~\ref{thm:ns-exponent}.
\end{proof}

\begin{corollary}[Zero rate and first-order threshold]\label{cor:zero-rate}
The exact zero-rate exponent is
$E_{\rm sq}^{\rm NS}(\rho,0)=-\bits\Frec(R;C|B)_\rho$.
The exponent is positive for $r<I(R:C|B)_\rho$ and zero for
$r\geq I(R:C|B)_\rho$. Rates strictly above this threshold admit
fidelity tending to one.
\end{corollary}
\begin{proof}
The zero-rate identity follows from \eqref{eq:ns-zero-forward} and
multiplicativity of fidelity of recovery \cite[Proposition 2]{BTRecovery}. Positivity below the threshold follows from the converse bound given in \eqref{eq:exponent}. At and above the threshold, \eqref{eq:ordinary-cmi-upper-bound} gives $C_\rho(s)\leq sI(R:C|B)_\rho\leq sr$. Hence the maximum in \eqref{eq:ns-exact-exponent} is zero, attained at $s=0$. Ordinary state redistribution and
teleportation already attain fidelity tending to one at every rate strictly above $I(R:C|B)_\rho$~\cite{DY,YD}. This completes the proof.
\end{proof}

\clearpage
\appendix
\section{Entanglement-assisted rounding for merging and splitting}
\label{app:ea-rounding}

In this appendix, we show that the one-shot NS bound can be attained within a universal
constant using shared entanglement and forward communication
alone in two cases: full state merging, where Alice retains no output,
and state splitting, where Bob has no input.
Write $f^{\rm EA,\to}(\rho,m)$ for the optimal squared fidelity
with shared entanglement, at most $m$ forward classical bits, and no
backward communication. We retain $f^{\rm EA}(\rho,m)$ for the larger
EA protocol class in which backward classical communication is free,
as used in Section~\ref{sec:flat-ea-achievability}. Both fidelities
use the source and target in \eqref{eq:operational-optimal-fidelity}.

\subsection{Achievability from a common rounding lemma}

We first recall the operator-space Grothendieck inequality and use it to prove a rounding lemma common to merging and splitting. We then give the factorization needed in each case. Throughout the norm argument,
$A,B$ label arbitrary local input spaces and $A',B'$ their outputs,
as in Section~\ref{sec:norms-interpolation}.

We will use \eqref{eq:haagerup-factorization} in both directions. To make the connection explicit, we write the vector-valued matrices of Regev and Vidick as finite families of ordinary matrices. For a family $X=(X_i)_i$ of operators with common input and output spaces, define the row and column norms by

\begin{align*}
 r(X) &{}:=\norm{\sum_i X_i X_i^\dagger}^{1/2} \ ,
 &c(X) &{}:=\norm{\sum_i X_i^\dagger X_i}^{1/2} \ .
\end{align*}

\noindent\textbf{Definition} (Regev and Vidick~\cite[Definition~4.18]{RVGrothendieck}). Let $\varphi$ be a linear functional on operators $S:AB\to A'B'$. Define $\omega_{\rm os}(\varphi):=\sup_S|\varphi(S)|$, where $S$ admits two finite product expansions

\begin{gather}
 S=\sum_i X_i\otimes Y_i=\sum_j \widetilde X_j\otimes\widetilde Y_j
 \label{eq:ea-os-expansions}\\
 \shortintertext{subject to}
 \max\{r(X),c(Y),c(\widetilde X),r(\widetilde Y)\}\leq 1 \ .
 \label{eq:ea-os-constraints}
\end{gather}

Here $X_i,\widetilde X_j:A\to A'$ and $Y_i,\widetilde Y_j:B\to B'$. For square matrices, Regev and Vidick write $\varphi(S)=\Tr[SM]$ and denote the resulting supremum by $\omega_{\rm os}(M)$.

Since \eqref{eq:haagerup-factorization} takes an infimum over all product expansions of $S$, any particular expansion gives an upper bound. For $\hnorm{S}$, we use the first expansion in \eqref{eq:ea-os-expansions}. For $\hnorm[A\to B]{S}$, interchanging Alice and Bob in \eqref{eq:haagerup-factorization} puts the row norm on Bob's operators and the column norm on Alice's, so we use the second expansion. Explicitly,

\begin{align*}
 \hnorm{S}
 &{}=\inf_{S=\sum_e L_e\otimes R_e} r(L)c(R)
 \leq r(X)c(Y)\leq 1 \ ,\\
 \hnorm[A\to B]{S}
 &{}=\inf_{S=\sum_e L_e\otimes R_e} c(L)r(R)
 \leq c(\widetilde X)r(\widetilde Y)\leq 1 \ ,
\end{align*}

where the last inequality in each line follows from \eqref{eq:ea-os-constraints}. Conversely, if both causal norms are at most one, the proof of Lemma~\ref{lem:factor} gives a factorization by contractions in each direction. Expanding the contractions in a basis of the memory register gives \eqref{eq:ea-os-expansions} and \eqref{eq:ea-os-constraints}. Thus

\begin{align}
 \omega_{\rm os}(\varphi)
 &{}=\sup\bigl\{|\varphi(S)|:\hnorm{S}\leq1,\ \hnorm[A\to B]{S}\leq1\bigr\} \ .
 \label{eq:ea-os-causal}
\end{align}

\noindent\textbf{Operator-space Grothendieck inequality} (Regev and Vidick~\cite[Theorem~6.3]{RVGrothendieck}). If $S$ admits the expansions in \eqref{eq:ea-os-expansions} with $r(X)c(Y)+c(\widetilde X)r(\widetilde Y)\leq 2$, then for every linear functional $\varphi$ as above,

\begin{align}
 |\varphi(S)|
 &{}\leq 2\sup_{E_A,E_B,V,W,\xi,\eta}
 \left|\varphi\!\left((I_{A'B'}\otimes\langle\eta|)(V\otimes W)(I_{AB}\otimes|\xi\rangle)\right)\right| \ .
 \label{eq:ea-os-grothendieck}
\end{align}

The supremum is over finite auxiliary registers $E_A,E_B$, contractions $V:AE_A\to A'E_A$ and $W:BE_B\to B'E_B$, and unit vectors $|\xi\rangle,|\eta\rangle$ on $E_AE_B$. Since \eqref{eq:ea-os-constraints} bounds each product by one, \eqref{eq:ea-os-grothendieck} also holds with $\omega_{\rm os}(\varphi)$ on the left.

In \eqref{eq:ea-os-grothendieck} we have written the operator norm in~\cite[Theorem~6.3]{RVGrothendieck} as the supremum of absolute matrix elements between unit vectors. To pass from square to rectangular matrices, embed each local operator as a block of a square matrix by padding with zeros. Extend $\varphi$ by extracting these blocks before applying it. Padding preserves the row and column norms, and extracting a block of a contraction still gives a contraction, including in the presence of the auxiliary registers.

For a linear operator $T$, let $\operatorname{Ad}_T$ denote the completely positive map $X\mapsto TXT^\dagger$.

\begin{lemma}[Rounding two causal norm bounds]
\label{lem:ea-two-norm-rounding}
Let $T:AB\to A'B'$ and let $q\ge1$ be an integer. If
\begin{equation}\label{eq:ea-two-norm-hypothesis}
 \hnorm{T}\le q,\qquad \norm{T}_{A\to B}\le1,
\end{equation}
there is an entanglement-assisted channel $\Gamma:AB\to A'B'$,
using one forward quantum register of dimension $q$
and no backward communication, such that
\begin{equation}\label{eq:ea-common-rounding}
 \Gamma\ge_{\rm CP}\tfrac19\operatorname{Ad}_T.
\end{equation}
Teleportation implements its forward register with $q^2$
classical message values.
\end{lemma}

\begin{proof}
We will apply the operator-space Grothendieck inequality~\cite{PSGrothendieck,HMGrothendieck} to an operator whose two causal norms are at most one. To account for the factor $q$ in \eqref{eq:ea-two-norm-hypothesis}, we include the message register $Q$.

Let $Q_A$ be Alice's copy of $Q$ before transmission and $Q_B$ Bob's copy after transmission. For $V_0:A\to A'Q_A$ and $W_0:Q_B B\to B'$, sending $Q$ amounts to composing the two operators. Define the linear map $\mathcal C_Q$ by
\begin{align}
 \mathcal C_Q(V_0\otimes W_0) &{}=(I_{A'}\otimes W_0)(V_0\otimes I_B) \ .
\end{align}
To obtain $T$ under $\mathcal C_Q$, set
\begin{align}
 \tau_q(T)&{}:=\frac1q T\otimes\mathbf 1_{Q_B\to Q_A}
       : A\otimes Q_B B\longrightarrow A'Q_A\otimes B' \ ,
 \label{eq:ea-wire-lift}
\end{align}
where the tensor factors are reordered as indicated. The map $\mathcal C_Q$ sums over the common index of $Q_A$ and $Q_B$, so $\mathcal C_Q(\tau_q(T))=\Tr[I_Q]T/q=T$. The protocol only sends $Q$ from Alice to Bob.

By the \hyperref[ex:causal-transmission]{transmission example} in Section~\ref{sec:norms-interpolation}, $\mathbf 1_{Q_B\to Q_A}$ has causal norm one in the Bob-to-Alice direction and $q$ in the Alice-to-Bob direction. Thus Proposition~\ref{prop:norm-tensor} gives
\begin{align}
 \hnorm[Q_B B\to A]{\tau_q(T)} &{}=\frac1q\hnorm{T}\le1 \ ,\\
 \hnorm[A\to Q_B B]{\tau_q(T)} &{}=\hnorm[A\to B]{T}\le1 \ .
\end{align}
Thus $\tau_q(T)$ is feasible in \eqref{eq:ea-os-causal} with local inputs $A,Q_B B$ and outputs $A'Q_A,B'$. For any linear functional $\ell$ on operators from $AB$ to $A'B'$, set $\varphi=\ell\circ\mathcal C_Q$. Since $\mathcal C_Q(\tau_q(T))=T$, \eqref{eq:ea-os-causal} and \eqref{eq:ea-os-grothendieck} give

\begin{align}
 |\ell(T)| &{}=|\varphi(\tau_q(T))|\leq\omega_{\rm os}(\varphi)\leq 2\sup_K|\ell(K)| \ .
 \label{eq:ea-rounding-functional}
\end{align}

Here $K$ is obtained by applying $\mathcal C_Q$ to the operator inside $\varphi$ in \eqref{eq:ea-os-grothendieck}. Explicitly, Alice and Bob share $|\xi\rangle_{E_AE_B}$. Alice applies $V:AE_A\to A'Q_AE_A$ and sends $Q$ to Bob, who applies $W:Q_B B E_B\to B'E_B$. Write $U:AB\to A'B'E_AE_B$ for the resulting operator. Then $K$ and the map $\Psi$ obtained by discarding $E_AE_B$ are given by
\begin{align}
 K&{}=(I_{A'B'}\otimes\langle\eta|)U \ ,
 \notag\\
 \Psi(H)&{}=\Tr_{E_AE_B}(UHU^\dagger) \ .
 \label{eq:ea-auxiliary-discard}
\end{align}
Choose an orthonormal basis $\{|e_r\rangle\}_r$ with $|e_1\rangle=|\eta\rangle$ and put $K_r=(I_{A'B'}\otimes\langle e_r|)U$. Since $K_1=K$, expanding the partial trace gives \cite[Proposition~2.20]{WatrousTQI}
\begin{align}
 \Psi&{}=\operatorname{Ad}_K+
       \sum_{r\ge2}\operatorname{Ad}_{K_r}
       \ge_{\rm CP}\operatorname{Ad}_K \ .
 \label{eq:ea-unheralded-domination}
\end{align}
In particular, Alice and Bob need only discard their own registers, even if $|\eta\rangle$ is entangled. Completing each local contraction to a channel adds CP terms. Alice sends the same register $Q$ for every outcome, so each $K$ gives a forward-only EA channel dominating $\operatorname{Ad}_K$.

Since Alice can absorb any phase into her contraction, \eqref{eq:ea-rounding-functional} implies by separation that $T/2$ lies in the closed convex hull of the operators $K$. Choose a finite convex combination $L$ of these operators so close to $T/2$ that the absolute values of the entries of $T-2L$ sum to at most one. In a product basis each basis operator is a product of local contractions. Thus $T-2L$ is also a convex combination of admissible operators, using zero for the remaining probability. This gives a finite decomposition
\begin{align}
 \tfrac13 T&{}=\tfrac23 L+\tfrac13(T-2L)=\sum_j p_jK_j \ ,\qquad p_j\ge0 \ ,\quad \sum_jp_j=1 \ .
\end{align}
Use shared randomness to run the channel $\Gamma_j$ corresponding to $K_j$ with probability $p_j$. This gives
\begin{align}
 \Gamma:=\sum_jp_j\Gamma_j
 &{}\ge_{\rm CP}\sum_jp_j\operatorname{Ad}_{K_j}
 =\tfrac19\operatorname{Ad}_T+\sum_jp_j\operatorname{Ad}_{K_j-T/3}
 \ge_{\rm CP}\tfrac19\operatorname{Ad}_T \ ,
\end{align}
where the equality follows by expanding the last sum and using $\sum_jp_jK_j=T/3$. Teleporting $Q$ requires $q^2$ forward classical message values.
\end{proof}

We now apply Lemma~\ref{lem:ea-two-norm-rounding} to state merging and splitting. For an integer $M\geq1$, the rank-one reduction in the proof of Theorem~\ref{thm:variational-norm-bound} gives an operator $K:AB\to A'B'$ satisfying
\begin{align}
 \norm K\le1 \ ,\qquad \hnorm K\le\sqrt M \ .
 \label{eq:ea-rank-one-constraints}
\end{align}
In each case, it suffices to show that $\hnorm[A\to B]{K}\leq1$. Indeed, setting $q=\lfloor\sqrt M\rfloor$ and $T=qK/\sqrt M$ then gives
\begin{align}
 \hnorm T\le q \ ,\qquad \hnorm[A\to B]{T}\le q/\sqrt M\le1 \ .
\end{align}
Lemma~\ref{lem:ea-two-norm-rounding} and teleportation therefore give an entanglement-assisted protocol using a single forward classical message with $q^2\leq M$ possible values and no backward communication. Since $M$ is an integer and $M<(q+1)^2$, we have $M\leq q^2+2q\leq3q^2$. Hence the resulting channel satisfies
\begin{align*}
 \Gamma &{}\ge_{\rm CP}\tfrac19\operatorname{Ad}_T
       =\frac{q^2}{9M}\operatorname{Ad}_K
       \ge_{\rm CP}\tfrac1{27}\operatorname{Ad}_K \ .
\end{align*}

\begin{proposition}[State merging]\label{prop:ea-merging-rounding}
Suppose $A'$ is trivial. Let $M\geq1$ be an integer and let $K:AB\to B'$ satisfy \eqref{eq:ea-rank-one-constraints}. Using only shared entanglement and one forward classical message with at most $M$ possible values, Alice and Bob can implement a channel $\Gamma:AB\to B'$ satisfying
\begin{align}
 \Gamma &{}\ge_{\rm CP}\tfrac1{27}\operatorname{Ad}_K \ .
 \label{eq:ea-merging-rounding}
\end{align}
\end{proposition}
\begin{proof}
Since Alice retains no output, she can pass $A$ to Bob as the memory in the Alice-to-Bob factorization. Bob then applies $K$ to $AB$. By \eqref{eq:causal-elementary-bounds} and \eqref{eq:factor},
\begin{align}
 \norm K &{}\le\hnorm[A\to B]{K}\le\norm{I_A}\norm K=\norm K \ .
 \label{eq:ea-merging-reverse-collapse}
\end{align}
Thus \eqref{eq:ea-rank-one-constraints} gives $\hnorm[A\to B]{K}\leq1$, and the preceding application of Lemma~\ref{lem:ea-two-norm-rounding} proves \eqref{eq:ea-merging-rounding}. The memory $A$ in the factorization is unrestricted. The protocol sends only the teleportation outcome.
\end{proof}

\begin{proposition}[State splitting]\label{prop:ea-splitting-rounding}
Suppose $B$ is trivial. Let $M\geq1$ be an integer and let $K:A\to A'B'$ satisfy \eqref{eq:ea-rank-one-constraints}. Using only shared entanglement and one forward classical message with at most $M$ possible values, Alice and Bob can implement a channel $\Gamma:A\to A'B'$ satisfying
\begin{align}
 \Gamma &{}\ge_{\rm CP}\tfrac1{27}\operatorname{Ad}_K \ .
 \label{eq:ea-splitting-rounding}
\end{align}
\end{proposition}
\begin{proof}
Since Bob has no input, Alice can apply $K$ herself in the Alice-to-Bob factorization. She keeps $A'$ and passes the memory $B'$ to Bob, who applies the identity. By \eqref{eq:causal-elementary-bounds} and \eqref{eq:factor},
\begin{align}
 \norm K &{}\le\hnorm[A\to B]{K}\le\norm K\norm{I_{B'}}=\norm K \ .
\end{align}
Thus $\hnorm[A\to B]{K}\leq1$ by \eqref{eq:ea-rank-one-constraints}, and the same application of Lemma~\ref{lem:ea-two-norm-rounding} proves \eqref{eq:ea-splitting-rounding}.
\end{proof}

\begin{samepage}
\begin{corollary}[One-shot comparison and exponent equality]
\label{cor:ea-merging-splitting}
For a source $\rho_{RABC}$ with either $A$ trivial (full merging)
or $B$ trivial (splitting), and every integer $m\ge0$,
\begin{align}
 \frac1{27}V(\rho,2^m)
 \le f^{\rm EA,\to}(\rho,m)\le f^{\rm EA}(\rho,m) \le f^{\rm NS}(\rho,m)\le V(\rho,2^m) \ .
 \label{eq:ea-ns-rounding-comparison}
\end{align}
The fidelity exponents for forward-only EA protocols and for
EA protocols with free backward communication both exist and satisfy
\begin{align}
 E^{\rm EA,\to}_{\rm sq}(\rho,r)
 &{}= E^{\rm EA}_{\rm sq}(\rho,r)\notag\\*
 &=E^{\rm NS}_{\rm sq}(\rho,r)
 =\max_{0\le s\le1}\{C_\rho(s)-sr\} \ ,\qquad r\ge0 \ .
 \label{eq:ea-forward-exponent}
\end{align}
Here each EA exponent is defined by the tensor-power limit
in \eqref{eq:exponent-definition}, with $f^{\rm NS}$ replaced by
the corresponding EA fidelity.
\end{corollary}
\end{samepage}
\begin{proof}
Set $M=2^m$ and apply the rank-one reduction in the proof of Theorem~\ref{thm:variational-norm-bound} to an optimizer of \eqref{eq:relaxed-V}. With $AC$ as Alice's input, the resulting $K$ satisfies \eqref{eq:ea-rank-one-constraints} and $|\Tr[(K_\rho^{\rm pur})^\dagger K]|^2=V(\rho,2^m)$. Apply Proposition~\ref{prop:ea-merging-rounding} if $A$ is trivial or Proposition~\ref{prop:ea-splitting-rounding} if $B$ is trivial. In either case, applying the CP inequality to the source while leaving $R$ unchanged and using the Kraus expansion from \eqref{eq:one-shot-V-choi} gives
\begin{align}
 \langle\psi|(\id_R\otimes\Gamma)(\rho_{RABC})|\psi\rangle
 &{}\ge \tfrac1{27}|\Tr[(K_\rho^{\rm pur})^\dagger K]|^2
 =\tfrac1{27}V(\rho,2^m) \ .
 \label{eq:ea-rounded-overlap}
\end{align}
Since $\Gamma$ uses at most $m$ forward bits and no backward communication, this proves the first inequality in \eqref{eq:ea-ns-rounding-comparison}. The others follow from inclusion of the protocol classes and Corollary~\ref{cor:ns-finite-program}.

Apply \eqref{eq:ea-ns-rounding-comparison} to $\rho^{\otimes n}$ with $m=\lfloor nr\rfloor$. Taking $-\frac1n\bits$ of the two outer terms gives a difference of $\frac1n\bits 27$, which vanishes as $n\to\infty$. Since Theorem~\ref{thm:ns-exponent} gives the limit for NS assistance, both EA limits have the same value, including at $r=0$.
\end{proof}

\clearpage
\subsection[Backward communication and the strong-converse exponent]{Backward communication and the strong-converse exponent}
\label{sec:ea-forward-counterexample}
\label{sec:flat-ea-achievability}

In Corollary~\ref{cor:ea-merging-splitting}, we saw that backward communication does not change the strong-converse exponent for state merging or splitting. One might wonder whether the same holds for quantum state redistribution in general. After all, with shared entanglement and forward communication alone, Alice and Bob can already achieve any rate above $I(R:C|B)_\rho$ bits per copy~\cite{DY,YD}.

To see how backward communication could be useful, suppose Alice cannot send any information to Bob. Bob can still try to recover $\rho_{RBC}$ by acting on $B$ alone. However, we would like to preserve the entire pure state on $RABC$. If Bob can communicate with Alice, he can teleport the environment of his recovery channel to her. We now show that allowing Alice to act jointly on $AC$ and this environment can make the fidelity decay strictly more slowly, even when Alice and Bob have unlimited shared entanglement.

Let $R,A,B$ and $C$ be qubits and consider the state
\begin{align}
 |\psi\rangle_{RABC}
 &{}=\frac1{\sqrt2}|0\rangle_R|0\rangle_B
                |\Phi^+\rangle_{AC}
       +\frac1{\sqrt2}|1\rangle_R|1\rangle_B|00\rangle_{AC} \ ,
       \label{eq:ea-gap-source}\\
 |\Phi^+\rangle_{AC}
 &{}=\frac{|00\rangle+|11\rangle}{\sqrt2} \ ,\qquad
 \rho_{RBC}=\Tr_A\bigl[|\psi\rangle\langle\psi|\bigr] \ .\notag
\end{align}
Alice would like to transfer $C$ to Bob. Since she retains the qubit $A$ and Bob initially holds the qubit $B$, neither Proposition~\ref{prop:ea-merging-rounding} nor Proposition~\ref{prop:ea-splitting-rounding} applies.

\begin{proposition}[Advantage of backward communication for state redistribution]
\label{prop:ea-forward-counterexample}
For the source in \eqref{eq:ea-gap-source} and integers $n\geq1$ and $m\geq0$, we have
\begin{align}
 f^{\rm EA,\to}(\rho^{\otimes n},m)
 &{}\le 2^{9m/10}\left(\frac{9021}{10000}\right)^n \ ,
       \label{eq:ea-gap-fidelity}\\
 \Frec(R;C|B)_\rho
 &{}>\frac{113}{125}=0.904 \ .
       \label{eq:ea-gap-recovery}
\end{align}
If we allow free backward classical communication, we obtain
\begin{align}
 f^{\rm EA}(\rho^{\otimes n},m)
 &{}\ge \bigl(\Frec(R;C|B)_\rho\bigr)^n>(0.904)^n \ .
       \label{eq:ea-gap-backward-fidelity}
\end{align}
In particular, at zero forward rate,
\begin{align}
 E^{\rm EA,\to}_{\rm sq}(\rho,0)
 &{}\ge-\log_2(0.9021)>0.14864 \ ,\notag\\
 E^{\rm NS}_{\rm sq}(\rho,0)
 &{}=E^{\rm EA}_{\rm sq}(\rho,0)
       <-\log_2(0.904)<0.14561 \ .
       \label{eq:ea-gap-exponents}
\end{align}
More generally, the difference between the two strong-converse exponents satisfies
\begin{align}
 E^{\rm EA,\to}_{\rm sq}(\rho,r)-E^{\rm EA}_{\rm sq}(\rho,r)
 &{}\ge\log_2\frac{0.904}{0.9021}-\frac9{10}r>0
       \label{eq:ea-gap-positive-rate}
\end{align}
for every $0\le r<\frac{10}{9}\log_2(0.904/0.9021)=0.003372671119\ldots$ bits per copy.
\end{proposition}

\subsubsection[Causal norm bounds for protocols without backward communication]{Causal norm bounds for protocols without backward communication}

Consider first the case $m=0$. Given \eqref{eq:ea-gap-recovery}, we can prove \eqref{eq:ea-gap-backward-fidelity} by giving a protocol for one copy that achieves $\Frec(R;C|B)_\rho>0.904$ and repeating it $n$ times. For \eqref{eq:ea-gap-fidelity}, however, we need to show that without backward communication the fidelity is at most $(0.9021)^n$ even when each party acts jointly on all $n$ copies.

We start by computing $K_\rho^{\rm pur}$ for \eqref{eq:ea-gap-source}. Since Alice's input is supported on $\operatorname{span}\{|00\rangle,|11\rangle\}_{AC}$, we can identify $|xx\rangle_{AC}$ with $|x\rangle_X$. Write $Z:XB\to A(BC)$ for the resulting purified source operator, dropping the prime on Bob's copy of $C$. Tracing out $R$ as in Theorem~\ref{thm:variational-norm-bound} gives
\begin{align}
 Z_{y,(b,y);x,b}&{}=(Z_y)_{xb} \ ,\qquad
 Z_0=\begin{pmatrix}1/4&1/2\\1/4&0\end{pmatrix} \ ,\quad
 Z_1=\begin{pmatrix}1/4&0\\1/4&0\end{pmatrix} \ .
 \label{eq:ea-gap-coefficients}
\end{align}
Here $x,y,b\in\{0,1\}$, the rows and columns of $Z_y$ are indexed by $x$ and $b$, respectively, and all other entries of $Z$ vanish. Indeed, tracing out $R$ removes the cross terms in \eqref{eq:ea-gap-source}. The first summand contributes $1/4$ for each $x,y$ when $b=0$, and the second contributes $1/2$ for $x=y=0$ and $b=1$.

For any $W$ of the form \eqref{eq:ea-gap-coefficients} with arbitrary $2\times2$ matrices in place of $Z_0,Z_1$, we can restrict the supremum in \eqref{eq:nu} to $K$ of the same form. To see this, average over matching phases on Bob's input and output. This removes all entries of $K$ for which the two values of $b$ differ. Similarly, averaging over opposite phases on the outputs $A$ and $C$ forces the two values of $y$ to agree. Both averages preserve $\Tr[W^\dagger K]$ and, by local unitary invariance and convexity, cannot increase either causal norm.

We can now simplify the SDP in \eqref{eq:gamma}. Tracing out $A$ from $J(K)$ leaves one block for each $y$, given by $|\operatorname{vec}K_y\rangle\langle\operatorname{vec}K_y|$. Here we list the entries of $K_y$ in the order $(x,b)$, row by row. Thus $\hnorm[B\to X]{K}\leq1$ if and only if there exist $T_0,T_1\geq0$ such that
\begin{align}
 I_X\otimes T_y&{}\ge |\operatorname{vec}K_y\rangle
                    \langle\operatorname{vec}K_y| \ ,\qquad
 \sum_y\operatorname{diag}T_y\le(1,1) \ .
 \label{eq:ea-gap-back-constraint}
\end{align}
For the opposite direction, tracing out $BC$ leaves one block for each pair $(y,b)$. This time the vector defining the block is column $b$ of $K_y$, denoted by $K_y(:,b)$. Thus $\hnorm[X\to B]{K}\leq1$ if and only if there exist $S_0,S_1\geq0$ such that
\begin{align}
 S_y&{}\ge |K_y(:,b)\rangle\langle K_y(:,b)| \ ,
 \qquad\sum_y S_y\le I_X \ .
 \label{eq:ea-gap-forward-constraint}
\end{align}
In both cases, averaging over the same phases allows us to take the optimization variable in \eqref{eq:gamma} to be block diagonal. Setting the blocks outside the indicated support to zero can only decrease the partial trace in the objective.

To see why we need both bounds, let $\Gamma$ be the channel implemented on $n$ copies using shared entanglement and at most $m$ bits from Alice to Bob, with no backward communication. The rank-one reduction in the proof of Theorem~\ref{thm:variational-norm-bound} gives $J(K)\leq J(\Gamma)$ while preserving the squared fidelity $f_\Gamma$ with the target.

By Lemma~\ref{lem:message-domination}, $\Gamma\leq_{\rm CP}2^m\Omega$ for some channel $\Omega$ with no signalling from Alice to Bob. Furthermore, since Bob never sends a message to Alice, $\Gamma$ itself has no signalling from Bob to Alice. We can therefore apply Proposition~\ref{prop:causal-domination} twice to $\operatorname{Ad}_K$, first using $\operatorname{Ad}_K\leq_{\rm CP}2^m\Omega$ and then interchanging the parties and using $\operatorname{Ad}_K\leq_{\rm CP}\Gamma$. By \eqref{eq:gamma}, we obtain
\begin{align}
 f_\Gamma
 &{}=|\Tr\left[(Z^{\otimes n})^\dagger K\right]|^2 \ ,\qquad
 \hnorm[X^n\to B^n]{K}\le1 \ ,\qquad
 \hnorm[B^n\to X^n]{K}\le2^{m/2} \ .
 \label{eq:ea-gap-protocol-constraints}
\end{align}

\subsubsection[Interpolation between the two causal norms]{Interpolation between the two causal norms}

How can we use both inequalities in \eqref{eq:ea-gap-protocol-constraints} to upper bound $f_\Gamma$? We will apply the three-lines lemma using $\hnorm[X^n\to B^n]{K}\leq1$ on the line $\Re z=0$ and $\hnorm[B^n\to X^n]{K}\leq2^{m/2}$ on the line $\Re z=1$. Only the second bound depends on $m$, so evaluating at $z=9/10$ and squaring gives the factor $2^{9m/10}$ in \eqref{eq:ea-gap-fidelity}.

We therefore need an analytic function $F$ with $F(9/10)=Z$ for which we can bound the appropriate dual causal norm on each boundary line. To construct $F$, let $P$ on $X$ and $D$ on $BC$ be the positive definite operators given by
\begin{align}
 P&{}=\frac1{1000}
       \begin{pmatrix}955&-45\\-45&1049\end{pmatrix} \ ,\notag\\
 D|b,y\rangle&{}=d_{yb}|b,y\rangle \ ,\qquad
 (d_{yb})_{y,b}=\begin{pmatrix}1&959/1000\\941/1000&1\end{pmatrix} \ .
 \label{eq:ea-gap-path-matrices}
\end{align}
For $0\leq\Re z\leq1$, let
\begin{align}
 F(z)&{}=(I_A\otimes D^{10z-9})Z
                         (P^{10z-9}\otimes I_B) \ ,\notag\\
 F(9/10)&{}=Z \ ,\qquad W_0:=F(0) \ ,\quad W_1:=F(1) \ .
 \label{eq:ea-gap-analytic-path}
\end{align}
We chose $10z-9$ so that it vanishes at $z=9/10$ and takes integer values at $z=0$ and $z=1$. Thus we can compute $W_0$ and $W_1$ exactly using rational arithmetic. In the notation of \eqref{eq:ea-gap-coefficients}, we have
\begin{align}
 (W_0)_y&{}=P^{-9}Z_y
                     \operatorname{diag}(d_{y0}^{-9},d_{y1}^{-9}) \ ,\notag\\
 (W_1)_y&{}=P Z_y
                     \operatorname{diag}(d_{y0},d_{y1}) \ .
 \label{eq:ea-gap-endpoint-coefficients}
\end{align}

\begin{lemma}[Bounds on the dual causal norms]
\label{lem:ea-gap-certificates}
For $Z$ in \eqref{eq:ea-gap-coefficients} and $W_0,W_1$ in \eqref{eq:ea-gap-analytic-path}, we have
\begin{align}
 \hdnorm[X\to B]{W_0}&{}\le c_0:=\frac{2217}{1000} \ ,
       \notag\\
 \hdnorm[B\to X]{W_1}&{}\le c_1:=\frac{2161}{2500} \ ,
       \label{eq:ea-gap-endpoint-bounds}\\
 \bigl(\hdnorm[B\to X]{Z}\bigr)^2
 &{}>\frac{113}{125} \ .
       \label{eq:ea-gap-certificate-recovery}
\end{align}
\end{lemma}

We defer the proof of Lemma~\ref{lem:ea-gap-certificates} to Section~\ref{sec:ea-gap-rational-checks}. We first show how the two upper bounds give \eqref{eq:ea-gap-fidelity} and how the lower bound gives \eqref{eq:ea-gap-recovery}.

\begin{proof}[Proof of Proposition~\ref{prop:ea-forward-counterexample}]
Fix $\Gamma$ and $K$ as in \eqref{eq:ea-gap-protocol-constraints} and define
\begin{align}
 g(z)&{}=\Tr\left[\bigl(F(\overline z)^\dagger\bigr)^{\otimes n}K\right] \ .
\end{align}
Note that we use $F(\overline z)$ since taking the adjoint conjugates the entries. Thus $g$ is analytic in the interior of the strip and bounded and continuous on the strip. Since $F(9/10)=Z$, we have $f_\Gamma=|g(9/10)|^2$.

For $j=0,1$, $F(j-it)$ differs from $W_j$ only by the local unitaries $D^{-10it}$ and $P^{-10it}$, which preserve both dual causal norms. Applying \eqref{eq:nu} on each boundary line and using multiplicativity (Proposition~\ref{prop:norm-tensor}), \eqref{eq:ea-gap-protocol-constraints} and Lemma~\ref{lem:ea-gap-certificates}, we obtain
\begin{align}
 |g(it)|&{}\le \bigl(\hdnorm[X\to B]{W_0}\bigr)^n\hnorm[X^n\to B^n]{K}\le c_0^n \ ,\notag\\
 |g(1+it)|&{}\le \bigl(\hdnorm[B\to X]{W_1}\bigr)^n\hnorm[B^n\to X^n]{K}\le c_1^n 2^{m/2} \ .
\end{align}
Applying Lemma~\ref{lem:hadamard-three-lines} at $z=9/10$ and squaring, we obtain
\begin{align}
 f_\Gamma
 &{}\le (c_0^n)^{2/10}(c_1^n2^{m/2})^{18/10}
 =2^{9m/10}\bigl(c_0^{1/5}c_1^{9/5}\bigr)^n \notag\\
 &{}<2^{9m/10}\left(\frac{9021}{10000}\right)^n \ .
\end{align}
The last inequality follows from $c_0c_1^9<(9021/10000)^5$. Taking the supremum over $\Gamma$ gives \eqref{eq:ea-gap-fidelity}.

For the protocol with backward communication, recall that $\Frec(R;C|B)_\rho=(\hdnorm[B\to X]{Z})^2$ by Theorem~\ref{thm:half} and Proposition~\ref{prop:source-representations}. Thus \eqref{eq:ea-gap-certificate-recovery} gives \eqref{eq:ea-gap-recovery}.

To achieve this fidelity for the full state, Bob applies an isometric extension $V:B\to B'C'E$ of an optimal recovery channel. At this point, $ACE$ purifies the recovered state on $RB'C'$, but Alice only holds $AC$. Bob now teleports $E$ to Alice. By Uhlmann's theorem, Alice can then apply a channel to $ACE$ to achieve fidelity $\Frec(R;C|B)_\rho$ with the pure target. Repeating this protocol independently on each copy gives \eqref{eq:ea-gap-backward-fidelity} without using any forward communication.

For either class of protocols, running protocols for $n$ and $n'$ copies independently shows that the negative logarithm of the optimal fidelity is subadditive, since $\lfloor nr\rfloor+\lfloor n'r\rfloor\leq\lfloor(n+n')r\rfloor$. Thus both exponents exist. Setting $m=\lfloor nr\rfloor$, taking $-\frac1n\bits$ of \eqref{eq:ea-gap-fidelity} and \eqref{eq:ea-gap-backward-fidelity} and letting $n\to\infty$ gives
\begin{align}
 E^{\rm EA,\to}_{\rm sq}(\rho,r)
 &{}\ge\bigl[-\log_2(0.9021)-\tfrac9{10}r\bigr]_+ \ ,\\
 E^{\rm EA}_{\rm sq}(\rho,r)
 &{}\le-\log_2\Frec(R;C|B)_\rho<-\log_2(0.904) \ .
       \label{eq:ea-gap-backward-exponent}
\end{align}
Subtracting gives \eqref{eq:ea-gap-positive-rate}. At $r=0$, inclusion of the protocol classes and Corollary~\ref{cor:zero-rate} give $E^{\rm EA}_{\rm sq}(\rho,0)\geq E^{\rm NS}_{\rm sq}(\rho,0)=-\log_2\Frec(R;C|B)_\rho$. This matches the upper bound in \eqref{eq:ea-gap-backward-exponent} and proves \eqref{eq:ea-gap-exponents}.
\end{proof}

This example also explains why we needed the second causal norm bound in Lemma~\ref{lem:ea-two-norm-rounding}. If we could omit it, even at the cost of a subexponential factor in the fidelity, the proof of Corollary~\ref{cor:ea-merging-splitting} would give the same exponent with and without backward communication for every source.

The range of rates in \eqref{eq:ea-gap-positive-rate} may seem rather restrictive. However, if we allow the source to depend on the rate, we can obtain a separation at any finite forward rate by grouping copies of \eqref{eq:ea-gap-source}.

\begin{corollary}[Separation at positive forward rates]
\label{cor:ea-gap-positive-messages}
For the source in \eqref{eq:ea-gap-source} and any positive integer $m$, we have $f^{\rm EA,\to}(\rho^{\otimes n},m)<f^{\rm EA}(\rho^{\otimes n},m)$ whenever
\begin{align}
 n>\frac{9m}{10\log_2(0.904/0.9021)} \ .
       \label{eq:ea-gap-positive-message-length}
\end{align}
In particular, if Alice can send at most one bit, the inequality holds for every $n\geq297$. More generally, for any sequence of nonnegative integers $m_n=o(n)$, we have
\begin{align}
 \liminf_{n\to\infty}\frac1n
 \log_2\frac{f^{\rm EA}(\rho^{\otimes n},m_n)}
 {f^{\rm EA,\to}(\rho^{\otimes n},m_n)}
 &{}\ge\log_2\frac{0.904}{0.9021}>0 \ .
       \label{eq:ea-gap-sublinear-messages}
\end{align}
Furthermore, for every finite $r>0$, there exists a finite-dimensional source $\sigma$ such that
\begin{align}
 E^{\rm EA,\to}_{\rm sq}(\sigma,r)
       >E^{\rm EA}_{\rm sq}(\sigma,r) \ .
       \label{eq:ea-gap-every-prescribed-rate}
\end{align}
\end{corollary}

\begin{proof}
Combining the upper bound in \eqref{eq:ea-gap-fidelity} with the lower bound in \eqref{eq:ea-gap-backward-fidelity} gives
\begin{align}
 \frac{f^{\rm EA,\to}(\rho^{\otimes n},m)}
 {f^{\rm EA}(\rho^{\otimes n},m)}
 &{}<2^{9m/10}\left(\frac{0.9021}{0.904}\right)^n \ .
       \label{eq:ea-gap-fidelity-ratio}
\end{align}
The right-hand side is less than one precisely when \eqref{eq:ea-gap-positive-message-length} holds. To obtain \eqref{eq:ea-gap-sublinear-messages}, set $m=m_n$ and take $-\frac1n\bits$ of both sides of \eqref{eq:ea-gap-fidelity-ratio}. The term due to forward communication vanishes since $m_n/n\to0$.

Now fix $r>0$ and set $\sigma=\rho^{\otimes k}$, where $k$ is large enough that $r/k$ lies in the interval in \eqref{eq:ea-gap-positive-rate}. Note that sending $\lfloor nr\rfloor$ bits for $n$ copies of $\sigma$ is equivalent to sending $\lfloor kn(r/k)\rfloor$ bits for $kn$ copies of $\rho$. Since we normalize by $n$ for $\sigma$ and by $kn$ for $\rho$, \eqref{eq:ea-gap-positive-rate} gives
\begin{align}
 E^{\rm EA,\to}_{\rm sq}(\sigma,r)
       -E^{\rm EA}_{\rm sq}(\sigma,r)
 &{}\ge k\log_2\frac{0.904}{0.9021}-\frac9{10}r>0 \ .
       \label{eq:ea-gap-blocked-source}
\end{align}
This proves \eqref{eq:ea-gap-every-prescribed-rate}.
\end{proof}

Thus, even though backward communication does not change the optimal rate for state redistribution, it can change how quickly the fidelity goes to zero below this rate. Our argument gives no lower bound on the amount of backward communication required.

\subsubsection[Proof of the bounds on the dual causal norms]{Proof of the bounds on the dual causal norms}
\label{sec:ea-gap-rational-checks}

\begin{proof}[Proof of Lemma~\ref{lem:ea-gap-certificates}]
By the definition of the dual causal norm in \eqref{eq:nu}, to prove \eqref{eq:ea-gap-endpoint-bounds} we need to upper bound $|\Tr[W_j^\dagger K]|$ for every $K$ satisfying the corresponding causal norm constraint. For the lower bound in \eqref{eq:ea-gap-certificate-recovery}, it suffices to exhibit one feasible $K$.

We use the following observation for both upper bounds. For any vector $k$ of the appropriate dimension,
\begin{align*}
 \begin{pmatrix}U&w\\ w^\dagger&q\end{pmatrix}
 &{}\ge0 \quad\Longrightarrow\quad |w^\dagger k|^2\le q\,k^\dagger U k \ .
\end{align*}
To see this, multiply the block matrix on the left by $\operatorname{diag}(k^\dagger,1)$ and on the right by $\operatorname{diag}(k,1)$. The resulting $2\times2$ matrix is positive semidefinite, so its determinant is nonnegative.

We give the matrices explicitly so that the inequalities can be checked exactly. The largest matrix we need to check is $5\times5$. For ease of presentation, we multiply the entries below by $N=10^9$. The directory \path{internal/forward-only-ea-counterexample/} contains these values in \texttt{certificate.json} and a script, \texttt{verify.py}, which checks the inequalities using rational arithmetic.

We first bound $\hdnorm[X\to B]{W_0}$. Since \eqref{eq:ea-gap-forward-constraint} bounds the outer product of each column of $K_y$ separately, we choose a positive semidefinite matrix $U_{yb}$ and a scalar $q_{yb}$ for each $y,b$, together with a common positive semidefinite matrix $H$, such that
\begin{align}
 H-\sum_bU_{yb}&{}\ge0 \ ,\qquad
 \begin{pmatrix}U_{yb}&(W_0)_y(:,b)\\
 (W_0)_y(:,b)^\dagger&q_{yb}\end{pmatrix}\ge0 \ ,\notag\\
 \Tr[H]&{}\le c_0 \ ,\qquad\sum_{y,b}q_{yb}\le c_0 \ .
 \label{eq:ea-gap-forward-certificate}
\end{align}
\begingroup\small
\setlength{\arraycolsep}{3pt}
\begin{align}
 NU_{00}&{}=\begin{pmatrix}559463678&320818802\\320818802&221652663\end{pmatrix} \ ,\notag\\
 NU_{01}&{}=\begin{pmatrix}1237763046&333970443\\333970443&145544125\end{pmatrix} \ ,\notag\\
 NU_{10}&{}=\begin{pmatrix}1595594831&687805076\\687805076&415462783\end{pmatrix} \ ,\notag\\
 NU_{11}&{}=\begin{pmatrix}108089261&-14038862\\-14038862&1824414\end{pmatrix} \ ,\notag\\
 NH&{}=\begin{pmatrix}1798099766&661502670\\661502670&418881111\end{pmatrix} \ ,\notag\\
 N(q_{yb})_{y,b}&{}=\begin{pmatrix}471901466&1134322681\\610753731&1000\end{pmatrix} \ .\notag
\end{align}
\endgroup

For $K$ satisfying \eqref{eq:ea-gap-forward-constraint}, we apply the above observation to $w=(W_0)_y(:,b)$ and $k=K_y(:,b)$. Summing over $y,b$ and applying Cauchy--Schwarz gives
\begin{align}
 |\Tr[W_0^\dagger K]|^2
 &{}\le\left(\sum_{y,b}q_{yb}\right)
       \sum_{y,b}K_y(:,b)^\dagger U_{yb}K_y(:,b)\notag\\
 &{}\le c_0\sum_y\Tr(S_yH)\le c_0\Tr[H]\le c_0^2 \ .
\end{align}
For the second inequality, we used \eqref{eq:ea-gap-forward-constraint} to bound $K_y(:,b)^\dagger U_{yb}K_y(:,b)$ by $\Tr[S_yU_{yb}]$. Summing over $b$ and using $\sum_b U_{yb}\leq H$ gives at most $\Tr[S_yH]$ for each $y$. The next inequality follows from $\sum_y S_y\leq I_X$.

We next bound $\hdnorm[B\to X]{W_1}$. In this case, \eqref{eq:ea-gap-back-constraint} bounds the outer product of $\operatorname{vec}K_y$, so we can treat the two columns together. We choose positive semidefinite matrices $G_y$ on $X\otimes B$ and vectors $v,q$ satisfying
\begin{align}
 \operatorname{diag}v-\Tr_X[G_y]&{}\ge0 \ ,\qquad
 \begin{pmatrix}G_y&\operatorname{vec}(W_1)_y\\
 \operatorname{vec}(W_1)_y^\dagger&q_y\end{pmatrix}\ge0 \ ,\notag\\
 \sum_bv_b&{}\le c_1 \ ,\qquad\sum_yq_y\le c_1 \ .
 \label{eq:ea-gap-back-certificate}
\end{align}
\begingroup\small
\setlength{\arraycolsep}{3pt}
\begin{align}
 NG_0&{}=\begin{pmatrix}166686923&111570179&105015406&-16814281\\111570179&372116250&175069582&-9919973\\105015406&175069582&163911564&-50205112\\-16814281&-9919973&-50205112&28110068\end{pmatrix} \ ,\notag\\
 NG_1&{}=\begin{pmatrix}191109767&0&210849672&0\\0&147077696&0&0\\210849672&0&232630748&0\\0&0&0&147077696\end{pmatrix} \ ,\notag\\
 Nv&{}=\begin{pmatrix}423741515&440656665\end{pmatrix} \ ,\notag\\
 Nq&{}=\begin{pmatrix}624586411&239807769\end{pmatrix} \ .\notag
\end{align}
\endgroup

For any $K$ satisfying \eqref{eq:ea-gap-back-constraint}, applying the same observation with $w=\operatorname{vec}(W_1)_y$ and $k=\operatorname{vec}K_y$ and using Cauchy--Schwarz gives
\begin{align}
 |\Tr[W_1^\dagger K]|^2
 &{}\le\left(\sum_yq_y\right)
      \sum_y\langle\operatorname{vec}K_y|G_y|
                              \operatorname{vec}K_y\rangle\notag\\
 &{}\le c_1\sum_y\Tr\bigl[(\Tr_X[G_y])T_y\bigr]
       \le c_1\sum_bv_b\le c_1^2 \ .
\end{align}
Here we first use \eqref{eq:ea-gap-back-constraint} to bound the outer product of $\operatorname{vec}K_y$ by $I_X\otimes T_y$. Tracing over $X$ then gives $\Tr[(\Tr_X[G_y])T_y]$. Finally, $\Tr_X[G_y]\leq\operatorname{diag}v$ and $\sum_y\operatorname{diag}T_y\leq(1,1)$ bound the sum of these terms by $\sum_b v_b$. Taking the supremum over the respective choices of $K$ proves \eqref{eq:ea-gap-endpoint-bounds}.

It remains to lower bound $\hdnorm[B\to X]{Z}$. We choose $K$ and the corresponding $T_0,T_1$ in \eqref{eq:ea-gap-back-constraint} as follows.
\begingroup\small
\setlength{\arraycolsep}{3pt}
\begin{align}
 NK_0&{}=\begin{pmatrix}631213632&971195531\\154814437&238200003\end{pmatrix} \ ,\notag\\
 NK_1&{}=\begin{pmatrix}537383402&0\\537383402&0\end{pmatrix} \ ,\notag\\
 NT_0&{}=\begin{pmatrix}422411832&649928156\\649928156&999991000\end{pmatrix} \ ,\notag\\
 NT_1&{}=\begin{pmatrix}577580168&0\\0&1000\end{pmatrix} \ .\notag
\end{align}
\endgroup
Substituting these values gives
\begin{align}
 \begin{pmatrix}I_X\otimes T_y&\operatorname{vec}K_y\\
 (\operatorname{vec}K_y)^\dagger&1\end{pmatrix}
 &{}>0 \ ,\qquad\sum_y\operatorname{diag}T_y\le(1,1) \ ,\notag\\
 \Tr[Z^\dagger K]&{}=0.95079648375 \ ,\qquad
  (\Tr[Z^\dagger K])^2>0.904 \ .
 \label{eq:ea-gap-recovery-certificate}
\end{align}
Taking the Schur complement of the bottom-right entry in \eqref{eq:ea-gap-recovery-certificate} gives \eqref{eq:ea-gap-back-constraint}. Thus $\hnorm[B\to X]{K}\leq1$, and substituting this choice of $K$ into \eqref{eq:nu} proves \eqref{eq:ea-gap-certificate-recovery}.

To check positivity in \eqref{eq:ea-gap-forward-certificate}, \eqref{eq:ea-gap-back-certificate} and \eqref{eq:ea-gap-recovery-certificate}, we computed an $LDL^{\t}$ decomposition of each block matrix and each matrix difference. All the pivots are strictly positive rational numbers.
\end{proof}

\section{Special cases of interpolated R\'enyi QCMI}\label{sec:examples}
In this section we establish formulae for the interpolated R\'{e}nyi QCMI when the state being evaluated has some special property.

\subsection{Pure states and elementary examples}

\begin{proposition}[Pure and classical-copy normalizations]\label{prop:examples}
For a pure bipartite source
with Schmidt spectrum \(\lambda\),
\begin{equation}\label{eq:pure}
 \I_\alpha(A;C)=2H_{\alpha/(2\alpha-1)}(\lambda).
\end{equation}
For a classical copy \(P_{AC}(a,c)=p_a\delta_{a,c}\),
\begin{equation}\label{eq:copy}
 \I_\alpha(A;C)=H_{2\alpha/(3\alpha-1)}(p).
\end{equation}
The formulas include the limits as $\alpha\downarrow1/2$ and $\alpha\uparrow1$.
\end{proposition}
\begin{proof}
For a pure bipartite source the map is
$C\otimes\mathbf1\to\mathbf1\otimes C$.
Lemma~\ref{lem:factor} reduces to the trace-norm factorization of a
matrix, so \(\hnorm[\mathbf1\to C]{\cdot}=\norm{\cdot}_1\) and \(\hdnorm[\mathbf1\to C]{\cdot}=\norm{\cdot}\).
Therefore \(\idnorm[\mathbf1\to C]{s}{\rho_C}=\norm{\rho_C}_{1/(1-s)}\), proving
\eqref{eq:pure}.

For the copy state, apply the classical formula \eqref{eq:classical-I}
to $W(c|a)=\delta_{a,c}$. H\"older's inequality gives
\begin{equation}
 \max_{\sigma_C}\sum_a p_a\sigma_a^{(1-\alpha)/(2\alpha)}
 =\left(\sum_a p_a^{\beta}\right)^{1/{\beta}},
 \qquad {\beta}=\frac{2\alpha}{3\alpha-1},
\end{equation}
with optimizer $\sigma_a=p_a^{\beta}/\sum_b p_b^{\beta}$.
Substitution proves \eqref{eq:copy}; continuity gives the value at $\alpha=1$. The classical formula follows independently from
Theorem~\ref{thm:club-mutual-information}.
\end{proof}

For a general classical source \(P_{AC}(a,c)=p_aW(c|a)\) with trivial
\(B\), Theorem~\ref{thm:club-mutual-information} gives the explicit
variational expression
\begin{equation}\label{eq:classical-I}
 \I_\alpha(A;C)_P
 =-\frac{2\alpha}{1-\alpha}\bits\max_{q_C}
 \sum_ap_a\left[\sum_cW(c|a)^\alpha q_c^{1-\alpha}
                \right]^{1/(2\alpha)},\qquad \tfrac12\le\alpha<1.
\end{equation}
Diagonal phase averaging decreases the club trace functional in
the minimizing $A$ weight by convexity and increases it in the
maximizing $C$ weight by concavity. Thus both weights may be
taken diagonal. Perform the scalar optimization over the $A$ weight.
The remaining output weight is $q_C$, giving the displayed expression.

\begin{corollary}[Pure tripartite reduction]\label{cor:pure-tripartite}
If \(\rho_{ABC}\) is pure, then
\begin{equation}
 \I_\alpha(A;C|B)_{\rho_{ABC}}=\I_\alpha(A;C)_{\rho_{AC}}.
\end{equation}
\end{corollary}
\begin{proof}
Choose a trivial purifier \(D\) and apply Theorem~\ref{thm:duality}.
\end{proof}

\begin{proposition}[Failure of symmetry under exchange of $A$ and $C$]\label{prop:asymmetry}
In general \(\I_\alpha(A;C|B)\ne\I_\alpha(C;A|B)\).
\end{proposition}
\begin{proof}
Take trivial \(B\) and the classical distribution
\begin{equation}
 P_{AC}=\begin{pmatrix}1/2&0\\1/4&1/4\end{pmatrix}.
\end{equation}
Optimizing the independently prepared recovered variable gives
\begin{equation}
\begin{aligned}
 \Frec(A;C)_P&=\sum_c\left(\sum_a\sqrt{P_{ac}p_a}\right)^2
 =\frac{2+\sqrt2}{4},\\
 \Frec(C;A)_P&=\sum_a\left(\sum_c\sqrt{P_{ac}p_c}\right)^2
 =\frac{5+\sqrt3}{8}.
\end{aligned}
\end{equation}
These differ, so Theorem~\ref{thm:half} gives a counterexample at
\(\alpha=1/2\). By continuity the difference persists for some orders
strictly above one half. Purification duality exchanges the conditioning
and purifying systems while keeping the two terminals fixed.
\end{proof}

\subsection{An independent conditioner and club-sandwiched mutual information}
\label{sec:club-mutual-information}
If $\rho_{ABC}=\rho_{AC}\otimes\rho_B$, tensor additivity gives
$\I_\alpha(A;C|B)_\rho=\I_\alpha(A;C)_{\rho_{AC}}$.
The remaining mutual information has an explicit quantum formula.

\begin{theorem}[Club-sandwiched mutual information]
\label{thm:club-mutual-information}
Let $1/2<\alpha<1$, $s=(1-\alpha)/\alpha$, and
$\lambda=(1-2\alpha)/(1-\alpha)$. Then
\begin{align}
 \I_\alpha(A;C)_\rho
 &=\inf_{\sigma_C}\sup_{\omega_A}
 \frac{1}{\alpha-1}\log_2 Q_\alpha(\rho;\omega_A,\sigma_C) \ ,
 \label{eq:club-mutual-information}\\
 Q_\alpha(\rho;\omega,\sigma)
 &:=\Tr\left[\left(\rho_{AC}^{1/2}
 \left(\rho_A^{1/2}\omega_A^{(1-2\alpha)/\alpha}
       \rho_A^{1/2}\otimes\sigma_C^{(1-\alpha)/\alpha}\right)
 \rho_{AC}^{1/2}\right)^\alpha\right]  \ .
 \label{eq:club-mutual-information-trace}
\end{align}
The optimized operators are normalized states, with $\omega_A$
full rank on $\supp\rho_A$; boundary values are obtained by limits.
The two optimizations may be exchanged. The values at $\alpha=1/2$ and $\alpha=1$ are
\begin{equation}
 \I_{1/2}(A;C)_\rho
 =-\log_2\max_{\sigma_C}F(\rho_{AC},\rho_A\otimes\sigma_C),
 \qquad \I_1(A;C)_\rho=I(A:C)_\rho.
\end{equation}
\end{theorem}

This uses the trivariate trace functional of Rubboli--Goodarzi--Tomamichel
\cite{RGT} at $z=\alpha$ and
$\lambda=(1-2\alpha)/(1-\alpha)$, with its two reference operators
$\rho_A\otimes\sigma_C$ and $\omega_A\otimes\sigma_C$.
These are the boundary club-sandwiched parameters used for conditional
entropy; mutual information additionally optimizes the output reference
$\sigma_C$. In particular, this is not a difference of two independently
optimized conditional entropies.

The proof is given in Appendix~\ref{app:club-mutual-information}.

The next proof compares two redistribution tasks using their
variational coefficients. For $M\ge1$, let $V(\rho,M)$ be the largest
overlap with the pure target over completely positive, trace-nonincreasing
maps dominated in CP order by $M$ times a channel with no signalling from Alice to Bob.
For $0\le s\le1$, put $Q_s(\rho)=\sup_{M\ge1}M^{-s}V(\rho,M)$.
We write $Q_s(A;C|B)$ when Bob initially holds $B$ and $Q_s(A;BC)$
when he initially holds a trivial register and receives $BC$.
Equations~\eqref{eq:one-shot-V} and \eqref{eq:one-shot-Q} give the full optimizations.

\begin{corollary}[Club bounds with a correlated conditioner]
\label{cor:club-correlated-bounds}
For every pure $\rho_{ABCD}$ and $1/2\le\alpha\le1$,
\begin{equation}\label{eq:club-correlated-bounds}
 \I_\alpha(A;C|B)_\rho
 \le\min\{\I_\alpha(A;BC)_\rho,\I_\alpha(A;DC)_\rho\}.
\end{equation}
Both quantities on the right are the optimized club-sandwiched mutual
information of Theorem~\ref{thm:club-mutual-information}. If
$\rho_{AB}=\rho_A\otimes\rho_B$, the first bound is an equality,
even when $B$ and $C$ are correlated. The analogous equality holds
for the second bound when $\rho_{AD}=\rho_A\otimes\rho_D$.
\end{corollary}
\begin{proof}
Returning the input $B$ to the holder of $DC$ is a free backward
operation. Composing it with any CPTNI operation for splitting the
joint system $BC$ preserves trace nonincrease, the target overlap,
and every admissible domination budget. By \eqref{eq:one-shot-Q},
the variational coefficients therefore obey
$Q_s(A;C|B)\ge Q_s(A;BC)$. Apply the regularization in
Theorem~\ref{thm:regularization} and take logarithms. Purification
duality gives the second bound. For equality under independence, consider the reverse source
conversion. In the splitting task, the holder of $DBC$ has the
entire accessible input. Give the receiver a register $\widehat B$
in state $\rho_B$, with a fixed purification $E\widehat B$ shared
between the parties; this is a free resource. The joint marginal
of $A\widehat B$ is $\rho_A\otimes\rho_B=\rho_{AB}$.
Uhlmann's theorem therefore gives a local isometry on $DBCE$,
with ancillary registers added as needed, that prepares exactly
the original redistribution input with $\widehat B$ in place of
$B$. This is a zero-forward source conversion in the opposite
direction to returning $B$. Composing either conversion with a
CPTNI operation preserves its admissible budget and target overlap.
Hence the two variational coefficients agree;
Theorem~\ref{thm:regularization} gives equality of the information
quantities. Purification duality gives the complementary equality,
and continuity gives the order-one statements.
\end{proof}

\subsection{Classical distributions}
\label{sec:classical-markov-distance}

Let $P_{ABC}$ be a finite classical distribution and let $B'$ be a
copy of $B$, with $P_{AB'}=P_{AB}$. A recovery channel takes $B'$
as input and produces $BC$; the original and recovered distributions
are therefore compared on $ABC$.

\begin{theorem}[Classical evaluation]
\label{thm:classical-U-equals-norm}
For $0\le s\le1$,
\begin{equation}\label{eq:classical-information-evaluation}
 C_P(s)=\min_{\theta_{AB'BC}}\left\{
 D(\theta_{ABC}\Vert P_{ABC})+
 D(\theta_{AB'}\Vert P_{AB'})+
 sI(A:BC|B')_\theta\right\}.
\end{equation}
The minimum is over normalized joint distributions with finite
displayed divergences. For $0<s\le1$,
$\I_{1/(1+s)}(A;C|B)_P=C_P(s)/s$; order one follows by continuity.
\end{theorem}

Eliminating the joint distribution $\theta$ gives a formula in terms
of the classical R\'enyi divergence defined in \eqref{eq:classical-renyi-divergence}.

\begin{theorem}[Classical R\'enyi-divergence saddle formula]
\label{thm:classical-divergence-saddle}
For $1/2\le\alpha\le1$, put $\beta=\alpha/(2\alpha-1)$,
with $\beta=\infty$ at $\alpha=1/2$. Let $Q_{AB'}$ range over
normalized distributions satisfying $P_{AB'}\ll Q_{AB'}$, and
let $T:B'\to BC$ range over stochastic channels. Define
\begin{align}
 Q^T_{ABC}(a,b,c)
   &:=\sum_{b'}Q_{AB'}(a,b')T(b,c|b') \ ,\\
 \Phi_\alpha(Q,T)
   &:=D_\alpha(P_{ABC}\Vert Q^T_{ABC})
             -D_\beta(P_{AB'}\Vert Q_{AB'}) \ .
 \label{eq:classical-divergence-saddle-objective}
\end{align}
Then
\begin{equation}\label{eq:classical-divergence-saddle}
 \I_\alpha(A;C|B)_P
       =\min_T\sup_Q\Phi_\alpha(Q,T)
       =\sup_Q\min_T\Phi_\alpha(Q,T).
\end{equation}
\end{theorem}

For each trial input $Q$, the inner minimum in the last expression
is over the $ABC$ marginals of Markov extensions
$M_{AB'BC}=Q_{AB'}T_{BC|B'}$. The input distribution is optimized
as well, with the subtracted divergence accounting for its change
from $P_{AB'}$; in particular, $Q_A$ need not equal $P_A$.
Proofs of both theorems are given in
Appendix~\ref{app:classical-evaluation}.

\paragraph[Orders one-half and one and the Markov structure.]{Orders one-half and one and the Markov structure.}
At $\alpha=1/2$, $Q=P_{AB'}$ is optimal for every $T$. Let
$\mathsf M_P$ consist of the extensions
\begin{equation}\label{eq:classical-half-Markov-extension}
 M^T(a,b',b,c):=P_{AB'}(a,b')T(b,c|b'),
\end{equation}
where $T:B'\to BC$ ranges over stochastic channels.
The formulas at $\alpha=1/2$ and $\alpha=1$ are
\begin{align}
 \I_{1/2}(A;C|B)_P
 &=\min_{M\in\mathsf M_P}D_{1/2}(P_{ABC}\Vert M_{ABC}) \ ,
 \label{eq:classical-half-Markov-marginal}\\
 \I_1(A;C|B)_P
 &=\min_{Q_{ABC}:A-B-C}D(P\Vert Q)
   =D(P\Vert P_{AB}P_{C|B}) \ .
\end{align}
The half-order formula gives the negative logarithm of the fidelity of recovery, since
$D_{1/2}=-\log_2F$. Stochastic recovery suffices: input dephasing
leaves $P_{AB'}$ unchanged, and output dephasing fixes the target
and cannot decrease fidelity. Its Markov chain is $A-B'-(B,C)$: conditioned on the input
$B'$, $A$ is independent of the joint output $BC$. After discarding
$B'$, the recovered $ABC$ marginal need not be Markov on $A-B-C$.
In particular, recovery is allowed to change the conditioner;
requiring $B=B'$ restricts the optimization. At intermediate orders,
the input optimization and subtraction in
\eqref{eq:classical-divergence-saddle} are essential in general.


\subsection{Proof of the club-sandwiched formula}
\label{app:club-mutual-information}

\begin{proof}[Proof of Theorem~\ref{thm:club-mutual-information}]
Put $s=(1-\alpha)/\alpha$, $p=2\alpha=2/(1+s)$, and $t=1-s$.
Choose the canonical pure extension $\rho_{ACD}=|\psi\rangle\langle\psi|$
on $D\simeq AC$ and define
\begin{equation}
 W=(\rho_A^{1/2}\otimes I_C)\rho_{AC}^{1/2}:D\longrightarrow AC.
\end{equation}
Compressing the input support of $K_\rho^{\rm pur}=\rho_{DC}$ by its Schmidt
isometry identifies its tensor entries with those of $W$, regrouped as
$A\to DC$. Conjugate input factors are understood throughout.
For a general tensor $W:D\to AC$, every norm below with a
$\mathbf1\to A$ subscript, including interpolation parameter zero, uses
this regrouping as $A\otimes\mathbf1\to D\otimes C$.
Unlabelled matrix norms use the
displayed realization $D\to AC$. The norm identities at $s=0$ and $s=1$ are
\begin{align}
 \idnorm[\mathbf1\to A]{0}{W}&=\Tr\left[\sqrt{\Tr_C[WW^\dagger]}\right] \ ,
 &\inorm[\mathbf1\to A]{0}{W}&=\bigl\|\Tr_C[WW^\dagger]\bigr\|^{1/2} \ ,\\
 \hdnorm[\mathbf1\to A]{W}&=\max_{\sigma_C}\norm{(I_A\otimes\sigma_C^{1/2})W}_1 \ ,
 &\hnorm[\mathbf1\to A]{W}&=\inf_{\sigma_C}
       \|(I_A\otimes\sigma_C^{-1/2})W\| \ .
\end{align}
The last two identities follow directly from the one-message
factorization and its Hilbert--Schmidt dual. The infimum defining
$\hnorm[\mathbf1\to A]{\cdot}$ is through full-rank $\sigma_C$; equivalently, its objective
is $+\infty$ unless $\operatorname{ran}W\subseteq
A\otimes\supp\sigma_C$, and the inverse is taken on that support.

Write $Q(\omega,\sigma)=\Tr\bigl[|X|^p\bigr]$, where
$X=(\omega^{-t/2}\otimes\sigma^{s/2})W$.
The trace-power convexity in \cite[Lemma~B.1]{RGT} makes $Q$ convex
in $\omega$. Operator concavity of $\sigma^s$, followed by the
monotone concavity of $\Tr[Y^\alpha]$, makes it concave in $\sigma$.
Sion's theorem gives
\begin{equation}
 q:=\max_\sigma\inf_{\omega>0}Q(\omega,\sigma)
   =\inf_{\omega>0}\max_\sigma Q(\omega,\sigma).
\end{equation}
First suppose $\rho_{AC}$ is full rank, so $W$ is invertible.
If $WW^\dagger\ge mI$ with $m>0$, then
$Q\ge m^\alpha\Tr[\omega^{-t\alpha}]\Tr[\sigma^{s\alpha}]$.
Thus minimizing $\omega$ stays uniformly away from its boundary.
A maximizing $\sigma$ is also full rank: filling its kernel by weight
$\varepsilon$ adds a positive term of order $\varepsilon^{s\alpha}$,
whereas scaling its original support loses only $O(\varepsilon)$.
Indeed, eigenvalue interlacing bounds the original-support contribution
from below, and invertibility of $W$ bounds the new eigenvalues below by
constant multiples of $\varepsilon^s$.
Consequently a saddle with full-rank optimizing states exists.

At this saddle let $H=(XX^\dagger)^\alpha$. Stationarity gives
\begin{equation}\label{eq:club-saddle-marginals}
 \Tr_C[H]=q\omega,\qquad \Tr_A[H]=q\sigma.
\end{equation}
For completeness, the $\omega$ gradient is
$\alpha Df_\omega[\omega^{t/2}(\Tr_C[H])\omega^{t/2}]$,
where $f(x)=x^{-t}$ and $Df$ denotes the Fr\'echet derivative.
In an eigenbasis of $\omega$, nonzero divided differences of $f$
force $\Tr_C[H]$ to be diagonal when this gradient is scalar.
Its diagonal entries are $-\alpha t(\Tr_C[H])_{ii}/\omega_i$;
normalization gives the first identity. The calculation with
$g(x)=x^s$ gives the second identity in the same way.

Consider the primal and dual analytic strips
\begin{align}
 F_z&=(\omega^{(1-z)/2}\otimes\sigma^{-z/2})
          X|X|^{p(1+z)/2-1} \ ,\\
 G_z&=(\omega^{-(1-z)/2}\otimes\sigma^{z/2})
          X|X|^{p(1-z)/2-1} \ .
\end{align}
Here $F_s=W$. Imaginary powers act as local unitaries on $A,C$
and as a right unitary on $D$, preserving the norms at $s=0$ and $s=1$.
Equation~\eqref{eq:club-saddle-marginals} gives
$\idnorm[\mathbf1\to A]{0}{F_0}=\sqrt q$ and $\inorm[\mathbf1\to A]{0}{G_0}=\sqrt q$.
For every state $\zeta_C$, Schatten H\"older yields
\begin{equation}
 \norm{\zeta^{1/2}\sigma^{-1/2}X|X|^{p-1}}_1
 \le\sqrt{\Tr\bigl[\zeta\sigma^{-1/2}(\Tr_A[H])\sigma^{-1/2}\bigr]}
       \sqrt{\Tr\bigl[|X|^p\bigr]}=q,
\end{equation}
so $\hdnorm[\mathbf1\to A]{F_1}\le q$. If $X=U|X|$ is its polar decomposition,
$G_1=\sigma^{1/2}U$, giving $\hnorm[\mathbf1\to A]{G_1}\le1$.
Interpolation therefore gives
$\idnorm[\mathbf1\to A]{s}{W}\le q^{(1+s)/2}$ and
$\inorm[\mathbf1\to A]{s}{G_s}\le q^{(1-s)/2}$.
Since $\Tr[W^\dagger G_s]=q$, norm duality proves
$\idnorm[\mathbf1\to A]{s}{W}=q^{(1+s)/2}=q^{1/(2\alpha)}$.
Taking logarithms proves the asserted formula.

Finally the saddle value is continuous in $W$, including singular
sources. To see this, restrict the minimization to
$\omega\ge\varepsilon I_A/d_A$, giving a continuous value
$q_\varepsilon(W)$ by compactness. Replacing any $\omega$ with
$(1-\varepsilon)\omega+\varepsilon I_A/d_A$ and using operator
antitonicity of $x^{-t}$ gives
\begin{equation}
 q(W)\le q_\varepsilon(W)
       \le(1-\varepsilon)^{-t\alpha}q(W).
\end{equation}
These bounds imply uniform convergence on bounded sets, since choosing
$\omega=I_A/d_A$ uniformly bounds $q(W)$ there.
Approximation by full-rank sources, together with continuity of the
source norm, proves the general case. At $s=1$ the $\omega$ weight
disappears and the trace is root fidelity. At $s=0$ use the already
proved order-one limit.
\end{proof}

\subsection{Proofs of the classical formulas}
\label{app:classical-evaluation}

\subsubsection{The joint-distribution formula}

\begin{proof}[Proof of Theorem~\ref{thm:classical-U-equals-norm}]
Put $Y=(B,C)$, $P^{\rm out}_{AY}=P_{ABC}$, and
$P^{\rm in}_{AB'}=P_{AB'}$.
First assume full support and $0<s<1$, and denote the minimum in
\eqref{eq:classical-information-evaluation} by $u_*$. Identify the populated
Alice-input and Alice-output subspaces with $X$ and $X'$,
respectively. The canonical purifications then become
\begin{equation}
 |\psi_{\rm in}\rangle=
 \sum_{a,b}\sqrt{P^{\rm in}(a,b)}
 |a\rangle_A|a,b\rangle_X|b\rangle_{B'},\qquad
 |\psi_{\rm out}\rangle=
 \sum_{a,y}\sqrt{P^{\rm out}(a,y)}
 |a\rangle_A|a,y\rangle_{X'}|y\rangle_Y.
\end{equation}
These identifications preserve the causal and interpolation norms:
their inverse maps are local isometries, and local compression channels
act as their inverses on the populated subspaces. Unused dimensions
can therefore be removed or restored without changing the source norms.
Write $Z:X\otimes B'\to X'\otimes Y$ for the canonical source operator $K_P^{\rm can}$ after these identifications. It has one rectangular block for each $a$, with entries
\begin{equation}\label{eq:classical-pair-source-operator}
 Z_{a,y;b}=\sqrt{P^{\rm out}(a,y)P^{\rm in}(a,b)}.
\end{equation}

The matched block subspace is a common contractive retract for $\norm{\cdot}_1$
and $\hdnorm[B'\to X]{\cdot}$. To see this, project onto the equal-label subspaces of
$XB'$ and $X'Y$, and average Alice's diagonal phases to match her
input and output $a$ labels. These are commuting self-adjoint
projections and contract the trace norm. Each equal-label projector
is also a backward-only single-Kraus filter: Bob coherently copies
his label to Alice, who checks it against hers and erases the copy.
Thus the projections contract $\hnorm[B'\to X]{\cdot}$ by causal composition, and
self-adjointness gives contraction for its dual $\hdnorm[B'\to X]{\cdot}$.

For a matched matrix $K$, tracing Alice's output in its rank-one Choi
operator gives one rank-one block for each $(a,y)$. Diagonal phase
averaging makes the causal witness diagonal, with entries $t_{yb}$.
Its domination constraint is
$\sum_b|K_{a,y;b}|^2/t_{yb}\le1$, and its cost is
$\max_b\sum_y t_{yb}$. Consequently
\begin{align}
 \hnorm[B'\to X]{K}&=\inf_{T:Y\leftarrow B'}
 \max_{a,y}\left(\sum_b\frac{|K_{a,y;b}|^2}{T(y|b)}\right)^{1/2} \ ,
 \label{eq:classical-matched-gamma}\\
 \hdnorm[B'\to X]{W}&=\max_{T:Y\leftarrow B'}
 \sum_{a,y}\left(\sum_bT(y|b)|W_{a,y;b}|^2\right)^{1/2} \ .
 \label{eq:classical-matched-nu}
\end{align}
Here $T$ is stochastic, with the usual support convention at zero
denominators. The second identity follows by dualizing the first.
Both expressions are unaffected by entrywise phases.

Choose a minimizing joint tilt $\theta$. Its $AY$ and $AB'$
marginals are strictly positive. Indeed, the entropy part of the
objective is
\begin{equation}
 -H(AY)-(1-s)H(AB')-sH(B')-sH(A|YB').
\end{equation}
Mixing with a full-support trial decreases the first or second term
by order $\varepsilon\log(1/\varepsilon)$ if the corresponding
marginal has a zero entry; concavity bounds the other entropy changes
from above by $O(\varepsilon)$, and the linear reference terms are
finite. Put
\begin{equation}
 u_{ay}=\frac{\theta_{AY}(a,y)}{P^{\rm out}(a,y)},\qquad
 v_{ab}=\frac{\theta_{AB'}(a,b)}{P^{\rm in}(a,b)},\qquad
 \lambda=2^{u_*/s},\qquad
 T_*(y|b)=\frac{\theta_{YB'}(y,b)}{\theta_{B'}(b)}.
\end{equation}
Every nonzero $YB'$ block of $\theta$ is positive for every $a$:
otherwise inserting a missing entry strictly lowers its
$s\sum_a\theta_{ayb}\log_2\theta_{ayb}$ term. Stationarity on
active blocks gives
\begin{equation}\label{eq:classical-U-stationarity}
 \theta_{ayb}=\lambda\,\theta_{AB'}(a,b)T_*(y|b)
                         (u_{ay}v_{ab})^{-1/s}.
\end{equation}
The gradient, up to an additive constant, is
\begin{equation}
 \log_2u_{ay}+\log_2v_{ab}
 +s\log_2\frac{\theta_{ayb}\theta_{B'}(b)}
                  {\theta_{AB'}(a,b)\theta_{YB'}(y,b)};
\end{equation}
its constant value is its $\theta$-average $u_*$.
On inactive blocks the one-sided optimality condition is
\begin{equation}\label{eq:classical-U-inactive-block}
 \sum_a\theta_{AB'}(a,b)(u_{ay}v_{ab})^{-1/s}
 \le\frac{\theta_{B'}(b)}{\lambda}.
\end{equation}
For example, insert mass $\varepsilon q_a$ into that block and scale
the previous trial by $1-\varepsilon$. Minimizing the directional
derivative over $q$ by the Gibbs identity gives exactly this
inequality. Equality holds on active blocks by summing
\eqref{eq:classical-U-stationarity} over $a$.

Define the primal analytic strip
\begin{equation}\label{eq:classical-U-analytic-extremal}
 F(z)_{a,y;b}=Z_{a,y;b}
             (u_{ay}v_{ab})^{(s-z)/(2s)}.
\end{equation}
Then $F(s)=Z$. Each $a$ block of $F(it)$ is rank one, with row and
column magnitudes $\sqrt{\theta_{AY}(a,y)}$ and
$\sqrt{\theta_{AB'}(a,b)}$. Their $A$ marginals agree, so
$\norm{F(it)}_1=\sum_a\theta_A(a)=1$.
At the other boundary, \eqref{eq:classical-matched-nu} gives
$\hdnorm[B'\to X]{F(1+it)}=\max_T h(T)$, where
\begin{equation}
 h(T)=\sum_{a,y}\left[
 \theta_{AY}(a,y)u_{ay}^{-1/s}
 \sum_b\theta_{AB'}(a,b)v_{ab}^{-1/s}T(y|b)
 \right]^{1/2}.
\end{equation}
Stationarity gives $h(T_*)=\lambda^{-1/2}$ and
\begin{equation}
 \left.\frac{\partial h}{\partial T(y|b)}\right|_{T_*}
 =\frac{\sqrt\lambda}{2}
   \sum_a\theta_{AB'}(a,b)(u_{ay}v_{ab})^{-1/s}
 \le\frac{\theta_{B'}(b)}{2\sqrt\lambda},
\end{equation}
with equality wherever $T_*(y|b)>0$. Concavity of $h$ therefore
shows $\hdnorm[B'\to X]{F(1+it)}=\lambda^{-1/2}$. Interpolation yields
$\idnorm[B'\to X]{s}{Z}\le\lambda^{-s/2}$.

For the reverse inequality use the dual analytic strip
\begin{equation}
 G(z)_{a,y;b}=
 \frac{\theta_{ayb}}
 {\sqrt{\theta_{AY}(a,y)\theta_{AB'}(a,b)}}
 (u_{ay}v_{ab})^{z/(2s)}.
\end{equation}
Weighted Cauchy--Schwarz shows that each block of $G(0)$ is an
operator contraction: its two weighted sums are precisely the two
marginals of $\theta$. The imaginary factors are separate row and
column phases, so $\|G(it)\|\le1$.
At the other boundary, \eqref{eq:classical-U-stationarity} gives
\begin{equation}
 \sum_b\frac{|G(1+it)_{a,y;b}|^2}{T_*(y|b)}
 =\frac{\lambda}{\theta_{AY}(a,y)}\sum_b\theta_{ayb}
 =\lambda.
\end{equation}
Thus $\hnorm[B'\to X]{G(1+it)}\le\sqrt\lambda$. Interpolation duality gives
$\inorm[B'\to X]{s}{G(s)}\le\lambda^{s/2}$, whereas
\begin{equation}
 \langle Z,G(s)\rangle=\sum_{a,y,b}\theta_{ayb}=1.
\end{equation}
Hence $\idnorm[B'\to X]{s}{Z}\ge\lambda^{-s/2}$, proving equality entirely from
the trace norm and the dual causal norm. Thus $C_P(s)=-2\log_2\idnorm[B'\to X]{s}{Z}=u_*$.

For sources with zeros, mix $P$ with a full-support distribution.
The source operators and their finite-dimensional norms converge.
Lower semicontinuity of relative entropy and compactness give the
lower limit for the displayed minimum, while an optimizer on the original
support gives the upper limit. Finally continuity in $s$ supplies
$s=0,1$.
\end{proof}

\subsubsection{The R\'enyi-divergence saddle formula}
\label{sec:classical-divergence-saddle}

\begin{proof}[Proof of Theorem~\ref{thm:classical-divergence-saddle}]
First take $1/2<\alpha<1$ and set $s=(1-\alpha)/\alpha$.
Abbreviate $p=P_{AY}$, $r=P_{AB'}$, and $Y=(B,C)$.
The relative-entropy chain rule gives
\begin{align}
 s\I_\alpha
 =\min_{\theta,T}\bigl\{
 D(\theta_{AY}\Vert p)+(1-s)D(\theta_{AB'}\Vert r)
                       +sD(\theta\Vert rT)\bigr\} \ .
 \label{eq:classical-saddle-KL-rewrite}
\end{align}
Indeed, minimizing $D(\theta\Vert\theta_{AB'}T)$ over $T$
gives $I(A:Y|B')_\theta$.

For fixed $T$, use the normalized KL dual
\begin{equation}
 D(\theta_{AB'}\Vert r)
 =\sup_\sigma\sum_{a,b'}\theta_{AB'}(a,b')
                         \log_2\frac{\sigma(a,b')}{r(a,b')},
\end{equation}
where $\sigma$ is positive and normalized on $\supp r$.
Convex duality exchanges the minimum over $\theta$ with this
supremum. Define
\begin{equation}
 V_\sigma(a,b')=r(a,b')^{1/s}
                   \sigma(a,b')^{-(1-s)/s},\qquad
 Z_{ay}=\sum_{b'}V_\sigma(a,b')T(y|b').
\end{equation}
Minimizing first over $\theta_{B'|AY}$ and then over $\theta_{AY}$
by the Gibbs identity yields
\begin{align}
 U_s(T)&=-(1+s)\log_2\inf_\sigma K_s(T,\sigma) \ ,\\
 K_s(T,\sigma)&:=\sum_{a,y}p(a,y)^\alpha Z_{ay}^{1-\alpha} \ .
 \label{eq:classical-saddle-power-form}
\end{align}
Here $U_s(T)$ denotes the minimum over $\theta$ in
\eqref{eq:classical-saddle-KL-rewrite} for fixed $T$.
This is the analytic elimination of the joint tilt.

For fixed $\sigma$, $K_s$ is continuous and concave in $T$.
For fixed $T$, it is convex in $\sigma$: each term is of the form
$(\sum_i c_i x_i^{-t})^k$ with $c_i\ge0$, $t>0$, and $k>0$,
whose Hessian is positive semidefinite by Cauchy--Schwarz.
Sion's theorem, with the compact channel simplex and the convex
positive $\sigma$ simplex, therefore gives
\begin{equation}
 \max_T\inf_\sigma K_s(T,\sigma)
       =\inf_\sigma\max_T K_s(T,\sigma).
\end{equation}
Applying the decreasing function $-(1+s)\log_2(\cdot)$
converts this to the required minimum--supremum interchange.

To express the result through normalized distributions, put
$z_\sigma=\sum_{a,b'}V_\sigma(a,b')$ and
$Q=V_\sigma/z_\sigma$. This is a bijective change of variables
on the positive distributions supported on $\supp r$.
Since $\beta=1/(1-s)$, direct substitution gives
\begin{equation}
 D_\beta(r\Vert Q)=\log_2z_\sigma,\qquad
 -\frac{1+s}{s}\log_2K_s(T,\sigma)
       =D_\alpha(p\Vert Q^T)-D_\beta(r\Vert Q).
\end{equation}
This proves both saddle expressions on that support.
Allowing $Q$ outside $\supp r$ does not change either value:
if $m=Q(\supp r)$ and $\widetilde Q$ is its normalized restriction,
then $Q^T\ge m\widetilde Q^T$ and
$D_\beta(r\Vert Q)=D_\beta(r\Vert\widetilde Q)-\log_2m$.
Consequently $\Phi_\alpha(Q,T)\le\Phi_\alpha(\widetilde Q,T)$
for every $T$.

Zero source probabilities are handled by omitting coordinates outside
$\supp r$ and restricting the tilt to the source supports.
For a channel with zeros, first replace it by
$T_\delta=(1-\delta)T+\delta T_0$ with $T_0$ strictly positive.
Compactness and lower semicontinuity give the lower limit of the
primal values, while
$D(\theta\Vert rT_\delta)\le D(\theta\Vert rT)-\log_2(1-\delta)$
gives the upper limit. On the dual side
$\inf_\sigma K_s(T,\sigma)$ is concave and upper semicontinuous
in $T$, so it also converges along this mixture. Thus the same
identities hold with the usual support conventions.

At $\alpha=1/2$, let $d=D_\infty(r\Vert Q)$. The inequality
$r\le2^dQ$ implies $r^T\le2^dQ^T$, and hence
\begin{equation}
 D_{1/2}(p\Vert Q^T)-d\le D_{1/2}(p\Vert r^T).
\end{equation}
Equality is attained by $Q=r$ for every $T$. The saddle therefore
reduces to the fixed-input fidelity-of-recovery formula.

At $\alpha=1$, the channel
$T_0(b,c|b')=\mathbf1\{b=b'\}P(c|b)$ satisfies
\begin{equation}
 D(P_{ABC}\Vert Q_{AB}P_{C|B})-D(P_{AB'}\Vert Q_{AB'})
       =I(A:C|B)_P
\end{equation}
for every admissible $Q$, with the input labels identified in $Q_{AB}$.
This bounds the minimum--supremum from above by QCMI.
Conversely, choose $Q_{AB'}=P_AP_{B'}$. Its possible recovery
outputs are exactly $P_A S_{BC}$, giving
\begin{equation}
 \min_T\Phi_1(Q,T)=I(A:BC)_P-I(A:B)_P=I(A:C|B)_P.
\end{equation}
Weak minimax then makes both saddle expressions equal to QCMI.
\end{proof}

\clearpage
\phantomsection
\addcontentsline{toc}{section}{\refname}
\begingroup
\raggedright
\bibliographystyle{renyi-note}
\bibliography{interpolation-renyi-cmi-and-redistribution}
\endgroup

\end{document}